\documentclass[a4paper,fleqn,]{cas-sc}

\usepackage[authoryear]{natbib}
\usepackage{lipsum}
\usepackage{threeparttable}

\def\tsc#1{\csdef{#1}{\textsc{\lowercase{#1}}\xspace}}
\tsc{WGM}
\tsc{QE}
\begin{document}
\let\WriteBookmarks\relax
\def\floatpagepagefraction{1}
\def\textpagefraction{.001}

\shorttitle{Advances in Transonic Shock Buffet: A Review}    
% \shorttitle{On Transonic Shock Buffet}

\shortauthors{A. Sansica, D.J. Lusher and S. Timme}

\title [mode = title]{Advances in Transonic Shock Buffet: A Review Integrating Experiments, Simulations, and Data-Driven Methods}

\author[1]{Andrea Sansica}[orcid=0000-0003-1950-2636]%[<options>]

\cormark[1]

\ead{sansica.andrea@jaxa.jp}

\credit{Conceptualisation, Investigation, Writing - Original Draft, Writing - Review \& Editing}

\affiliation[1]{organization={Japan Aerospace Exploration Agency (JAXA), Aviation Technology Directorate},
            addressline={Chofu Aerospace Center, 7-44-1 Jindaiji Higashi-mach}, 
            city={Chofu-shi},
%          citysep={}, % Uncomment if no comma needed between city and postcode
            postcode={182-8522}, 
            state={Tokyo},
            country={Japan}}

\author[1]{David J. Lusher}[orcid=0000-0001-8874-5290]

% Email id of the second author
\ead{lusher.david@jaxa.jp}

\credit{Conceptualisation, Investigation, Writing - Original Draft, Writing - Review \& Editing}

\author[2]{Sebastian Timme}[orcid=0000-0002-2409-1686]

% Footnote of the second author

% Email id of the second author
\ead{sebastian.timme@liverpool.ac.uk}


\credit{Conceptualisation, Investigation, Writing - Original Draft, Writing - Review \& Editing}

\affiliation[2]{organization={University of Liverpool},
            addressline={Brownlow Hill}, 
            city={Liverpool},
%          citysep={}, % Uncomment if no comma needed between city and postcode
            postcode={L69 3GH}, 
            state={England},
            country={UK}}

\cortext[1]{Andrea Sansica}

\begin{abstract}
Transport category aircraft form the backbone of global air travel, and the drive for fuel efficiency has led to modern high-aspect-ratio swept wings operating close to the transonic edges of the flight envelope. Under off-design conditions, these configurations are susceptible to transonic shock buffet, an unsteady shock-wave/boundary-layer interaction that can trigger structural vibrations, degrade handling qualities, and impose stringent certification limits. Advances in experimental campaigns and diagnostics, industrial and scale-resolving simulations, and stability and data-driven modal analyses have reshaped our understanding of its onset mechanisms, three-dimensional dynamics, aeroelastic aspects, and the influence of boundary-layer state. This review surveys the last decade of progress in predicting, characterising, and controlling transonic shock buffet across both canonical geometries and realistic aircraft models. It covers three major avenues of physical understanding: (i) on finite wings and full aircraft, investigated through industrial simulation capability and large-scale wind-tunnel testing; (ii) on wide-span extruded aerofoils, studied using scale-resolving simulations and academic wind-tunnel experiments; and (iii) on narrow-span aerofoils, for non-turbulent interactions. The gamut of emerging coherent modal dynamics including fluid-structure coupling is contextualised. Advances in passive and active buffet control are presented, alongside the growing role of machine learning in prediction, optimisation, and control. In response to the rapid growth in the literature, this review synthesises progress, identifies open research questions, and provides a foundation for researchers entering the field.
\end{abstract}


\maketitle

\tableofcontents

\section{Recap of physical mechanisms, previous reviews and historical papers}\label{sec:label}

At relevant combinations of flight speed and angle of attack, shock waves can form on the main wing and separate the predominantly turbulent boundary layer, which under certain conditions leads to unsteady force oscillations. This phenomenon, known as transonic (or shock) buffet, is characterised by large-amplitude, self-sustained shock-wave excursions arising from the non-linear interaction between a shock wave and a separated shear layer. The resulting unsteady loads from this class of shock-wave/boundary-layer interaction (SBLI)~\citep{Babinsky2011} are of significant industrial concern, as their frequency typically aligns with lower-frequency airframe modes, causing excessive structural vibration that degrades handling qualities and threaten structural fatigue life. Determining the buffet-onset boundary in flight tests is difficult, and current certification guidelines for transport category aircraft use different criteria to define acceptable limits, such as pilot qualitative evaluation or correlated acceleration levels (typically a maximum normal acceleration of $\pm0.05$g), tailored to the specific aircraft and sensor dynamics~\citep{ac-25-7D}. Ultimately, the aircraft must be shown to be free from structural vibrations and buffeting, which can be achieved by determining the cruise conditions that allow a positive normal acceleration increment of $0.3$g without crossing the buffet-onset boundary~\citep{14-cfr-25.251,CS25}.

Historically, early investigations on this topic described the abrupt shock-induced separation and deterioration of aerofoil performance in the transonic regime as the `compressibility burble'~\citep{Stack1938}, with wartime aircraft such as the Supermarine Spitfire experiencing it during high-speed dives \citep{Wood1960}. Much of the foundational theory of compressibility effects on aerofoils in this era was outlined by \cite{VonKarman1941} and colleagues. \citet{Hilton1947} subsequently provided one of the first known direct observations of unsteady buffet-like shock motion over a transonic aerofoil using photographs separated by millisecond intervals, accompanied by simultaneous surface-pressure measurements. Similar experiments by \cite{Humphreys1952} outlined the now familiar amplification of shock-induced pressure oscillations as function of increasing freestream Mach number and angle of attack, while \cite{Pearcey1958} laid many of the foundations for buffet-onset detection on rigid aerofoil models. One of the earliest dedicated reviews of buffet was provided by \citet{Wood1960}, covering topics such as buffet prediction, shape optimisation for design considerations, and the use of vortex generators and blowing/suction control devices for buffet suppression and delay. \cite{Holder1964} provided further insights on the topic of transonic aerofoils, discussing the role of the separation bubble, its influence on the conditions at the trailing edge, and the subsequent amplification of unsteady fluctuations associated with the SBLI. The ensuing decades saw an ever-increasing interest in the topic with both civil and military aircraft applications; notable contributions and summaries from this period include \cite{Tijdeman1977}, \cite{Roos1980}, \cite{Tijdeman1980}, and \cite{Lee1990}, among others.

The present review on advances in transonic buffet research builds on the comprehensive summaries provided by \cite{Lee2001} and \cite{Giannelis2017}, consolidating the significant progress made in the field over the past decade. 
\citet{Lee2001} clarified the classical understanding of the phenomenon, including shock-induced and trailing-edge separation, the classification of shock-motion regimes, buffet-onset criteria, shock-wake interactions, and emerging passive and active control concepts. Self-sustained shock motion was interpreted primarily through a feedback loop in which disturbances generated near the shock propagate downstream through the separated boundary layer, while upstream-travelling waves return from the trailing edge through the subsonic flow outside the separated flow~\citep{Lee1990}. Numerical methods had already reproduced several features of the phenomenon, including oscillation frequencies and surface-pressure fluctuations, but their predictions of buffet boundaries remained dependent on turbulence modelling, and a general explanation applicable across Mach number, angle of attack, Reynolds number and aerofoil geometry was still lacking. By the time of the last review by \citet{Giannelis2017}, substantial progress had been made across experiments, numerical simulation and theoretical interpretation, though the focus had moved from a broad range of aerofoil geometries to supercritical aerofoils and wings representative of transport category aeroplanes. 

Experimental investigations of the ONERA OAT15A supercritical aerofoil provided a comprehensive benchmark for two-dimensional (2D) transonic buffet~\citep{Jacquin2009}. By combining high-quality steady and unsteady pressure and velocity fields, this campaign showed clear evidence of the coupled mechanism between shock-wave oscillation and boundary-layer separation. Schlieren and oil flow visualisations were also used to evaluate shock-wave structures, flow separation, and surface shear stress patterns. The mechanism sustaining the instability has nevertheless been described by competing models. The acoustic feedback loop of \citet{Lee1990} and its variants~\citep{Deck2005,Jacquin2009,Hartmann2013} described the 2D phenomenon with some success, whereas \citet{Crouch2007,Crouch2009} identified buffet as a global instability, in which a single global mode of the stationary flow becomes unstable through a supercritical Hopf bifurcation and leads to a periodic state. The previous review~\citep{Giannelis2017} noted that evidence for the global-instability interpretation was accumulating but that no universally accepted model of buffet onset and dynamics had been established, and it recommended investigating a wider range of aerofoils and reconciling the competing descriptions of the mechanism.

Numerical simulation of buffet remains a challenge for conventional computational fluid dynamics (CFD) approaches due to the extreme sensitivity of results to various simulation parameters, foremost the specificities of numerical schemes for spatial and temporal discretisation and the varied choices of turbulence models \citep{Barakos2000,Goncalves2004,Thiery2005,Thiery2006,Crouch2009,Iovnovich2012,Iovnovich2015,Sartor2015}. Unsteady Reynolds-averaged Navier-Stokes (URANS) methods have been shown to capture the low-frequency shock-motion characteristics, while exhibiting significant scatter and struggling to reliably predict buffet onset (often failing to identify an unsteady solution altogether). By their design, they do not give the broadband turbulent dynamics of separated flows. %~\citep{Deck2005}. 
Scale-resolving approaches have addressed some of these limitations on periodic narrow-domain unswept aerofoils~\citep{Deck2005,Grossi2014} and full-aircraft configurations \citep{Brunet2008,Illi2013,Ishida2017,Sartor2017}, but their accuracy, grid sensitivity and computational cost remain major concerns. While explaining the necessity for continued developments in numerical approaches, \citet{Giannelis2017} suggested how reduced-order models (ROMs) based on, for example, proper orthogonal decomposition (POD) or dynamic mode decomposition (DMD) may represent a potential route for incorporating buffet constraints efficiently into aerodynamic design and optimisation.

%While discussing the extensive literature on 2D investigations, 
Research into three-dimensional (3D) transonic buffet on swept wings and full-aircraft configurations had shown that the coherent 2D periodicity does not fully carry over to complex planforms, with buffet often manifesting as a broadband spectral bump rather than a narrow peak~\citep{Dandois2016,Koike2016}. These 3D mechanisms were associated with the spanwise propagation of separation-based `buffet cells'~\citep{Iovnovich2015}, which convect outboard with characteristic frequencies higher than that of the 2D aerofoil mode. The effects of sweep, taper, twist and other geometrical features remained far less documented. Studies had also moved beyond rigid, static aerofoils to externally forced shock dynamics, using heave-pitch rigs and acoustic excitation. In particular, \citet{Hartmann2012,Hartmann2013} demonstrated that the shock motion is highly receptive to acoustic disturbances, with an external acoustic source able to lock the shock-oscillation frequency onto the forcing frequency. Most of this work concentrated on 2D geometries, so extending the investigations to practical aircraft structures remained to be done. Control development was also limited by the incomplete understanding of 3D mechanisms. Closed-loop actuation of trailing-edge deflectors and vortex generators showed promise for suppressing buffet, but the effectiveness of shock-control bumps and pulsed fluidic vortex generators still required systematic demonstration. \citet{Giannelis2017} therefore highlighted the need to improve the understanding of buffet mechanisms on 3D wings, to extend investigations of fluid-structure interaction to representative aircraft structures, and to further develop and validate effective buffet-control strategies.

The research priorities mentioned in the preceding paragraphs provide the background for assessing subsequent studies and identifying the unresolved and newly emerging challenges addressed in the present review. The proliferation of modes reported in the transonic-buffet literature requires critical examination. Therefore, a structured classification that distinguishes well-established modes from less agreed-upon interpretations is provided in \S~\ref{sec:mode_classification}. To enable a deeper understanding of buffet mechanisms, \S~\ref{sec:advances} describes: advances in optical measurement techniques and dedicated wind-tunnel campaigns involving both extruded aerofoils and full-aircraft configurations; developments in numerical methods, from approaches based on the Reynolds-averaged Navier-Stokes (RANS) equations to scale-resolving simulations; and the use of operator-based and data-driven modal analyses to characterise complex buffet dynamics and identify the dominant modes associated with onset. With a primary focus on turbulent transonic buffet, \S~\ref{sec:turbudistinguishing} examines how buffet instabilities depend on the geometric complexity, distinguishing between quasi-2D aerofoils (\S~\ref{subsec:2Dbuffet}), the coexistence of 2D and 3D mechanisms on infinite wings (\S~\ref{subsec:buffetcells}), and complex finite-wing configurations (\S~\ref{subsec:complexgeometries}). 

It is essential to delineate the discussion between transonic `shock buffet', the characteristic aerodynamic pre-stall instability occurring under certain freestream conditions, and `buffeting', the associated structural response and fluid-structure interaction~\citep{Mabey1989}. Buffeting is not exclusive to the unsteady aerodynamics due to shock buffet and may also arise, for example, from complex vortex dynamics or wake interactions with the airframe. Although these terms are often used interchangeably in the literature, they describe distinct (although connected) physical phenomena, and maintaining the distinction is important when discussing the aircraft aeroelastic dynamics. The coupling between unsteady aerodynamic loads and the structural dynamics is therefore examined separately in the dedicated \S~\ref{subsec:aeroelasticity}. 
Another topic that has gained prominence since the previous review is the impact of the upstream boundary-layer state, summarised in \S~\ref{sec:BLstate}, including laminar and transitional shock interactions and their differences from classical turbulent buffet. Advances in shape optimisation and passive and active flow control techniques, including shock-control bumps, vortex generators, trailing-edge devices and porous surfaces, open-loop jets and plasma actuation, are reported in \S~\ref{sec:delay_suppression}. 

The organisation of the review also distinguishes between the application and development of data-driven techniques. Mature unsupervised methods for dimensionality reduction and modal identification, including POD, DMD, and related variants, are integrated into the discussion of conventional experimental and operator-based numerical approaches. By contrast, less mature and often exploratory-in-nature machine-learning ideas, frequently based on deep-learning frameworks, are reviewed separately in \S~\ref{sec:machine_learning}. These approaches are expected to become increasingly important and may form a central topic of future buffet-focused reviews. Finally, \S~\ref{sec:outlook} presents the remaining open challenges that continue to define the frontiers of transonic-buffet research.

Although shock-induced unsteady phenomena have also been reported in other transonic applications, including turbomachinery \citep{Klinner2021} %,RanjanMajhi2023}
and wind turbine blades \citep{Aditya2025}, payload fairings \citep{Liu2019} and launch vehicles \citep{Soranna2026}, the scope of the present review is broadly restricted to fixed-wing applications, such as aerofoils, isolated wings and aircraft configurations, where transonic buffet directly constrains the permissible flight envelope. While most contributions in the transonic-buffet literature have considered moderate-to-high Reynolds numbers, typically $Re=O(10^5{-}10^7)$, representative of canonical wind-tunnel experiments and conventional aircraft applications, some have examined shock-buffet-like low-frequency oscillations at lower Reynolds numbers \citep{Kojima2020,%Fujino2024,
Moise2024}. Such low-Reynolds-number studies are not discussed further, since their parameter regime is not directly representative of the conditions prioritised herein.

\section{Classification of modes observed in transonic buffet}
\label{sec:mode_classification}

While the review by \cite{Giannelis2017} focused on 2D turbulent transonic buffet, later work has shifted towards 3D buffet dynamics and the effects of boundary-layer states. A more intricate picture of the flow physics has emerged, with a diverse range of features and mechanisms. To contextualise the discussion herein, we first classify the observed buffet modes hierarchically by geometric dimensionality. This provides definitions and reflects the fact that dimensionality determines which modes emerge and the character of the resulting unsteadiness.

\begin{figure}%[]
  \centering
    \includegraphics[width=1.\textwidth]{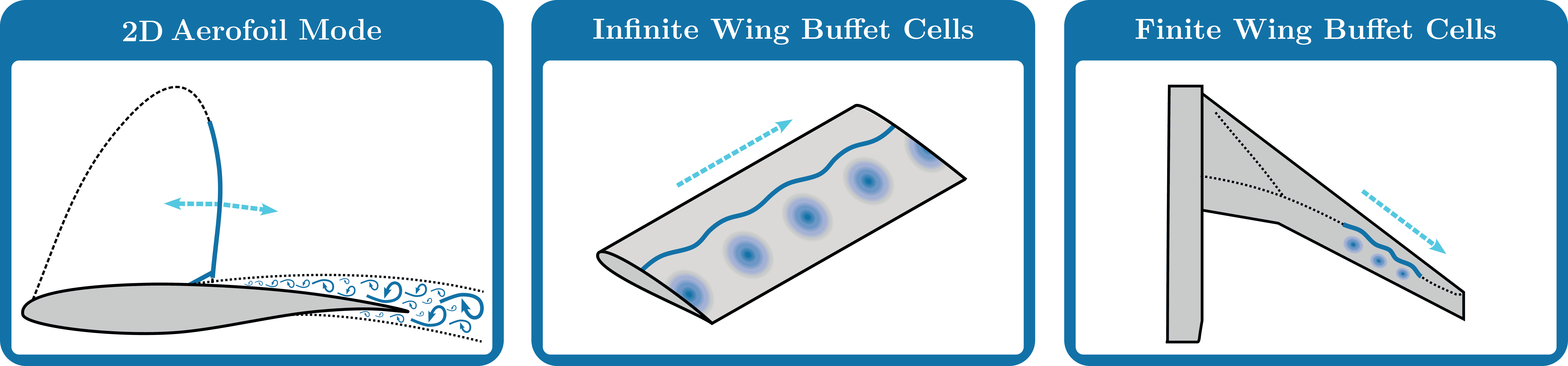}
    \caption{Schematic summary of commonly reported turbulent shock-buffet modes, from 2D aerofoil buffet to buffet-cell structures on infinite and finite wings.}\label{fig:aerofoilModeSketch}
\end{figure}

In the simplest case of a 2D aerofoil, \cite{Crouch2007,Crouch2009a,Crouch2009} introduced the idea of the aerofoil buffet mode, visualised in Figure~\ref{fig:aerofoilModeSketch} (left). Obtained through global stability analysis (GSA) and now the distinguishing feature in turbulent flow, the aerofoil buffet mode refers to an absolute instability describing oscillator-type dynamics. % in the flow due to the low-frequency chordwise motion of the shock wave. 
This mode is found at a low Strouhal number $St \sim 0.1$ (while initially \cite{Dandois2016} stated a non-dimensional frequency range of $St \sim 0.06$ to $0.07$, the estimate of $St \sim 0.1$ covers a wider range of studies including laminar and turbulent boundary-layer states and different aerofoil geometries) corresponding to large chordwise shock motion of typically $10\%$ to $20\%$ chord excursions, synchronised with periodic separation and reattachment of the post-shock boundary layer. In the context of computational studies, the dynamics of the shock motion is heavily influenced by the numerical approach chosen. In time-marching methods, like URANS or higher-fidelity scale-resolving simulations, said shock excursions can be observed in the unsteady time-series data. Time-averaged pressure distributions over the aerofoil then show a smoothed shock profile, and the modal spatial amplitudes derived from POD or DMD (and variants thereof) analyses of the time-domain data appear to be smeared out. In contrast, linearised methods (such as GSA) linearise the flow around a sharp, steady-state shock location. The modal amplitudes are consequently highly localised at the steady shock position, alongside smoother structures in the wake. While linearising around a time-averaged mean flow field rather than a time-invariant steady flow field remains a point of discussion \citep{Barkley2006,Meliga2012,Mettot2014}, this distinction will only be briefly explored herein.
Using resolvent analysis, \cite{Sartor2015} expanded the understanding of aerofoil modes by identifying distinct wake modes ($St \sim 1$ to $3$), now often referred to as the von K\'arm\'an vortex shedding modes~\citep{Szubert2015,Moise2022,Plath2024}. These modes becomes prominent in the energy gain due to the pronounced scale separation introduced by the shock dynamics. 
While in-depth discussions of the wide range of numerical methods used to obtain buffet solutions are provided in \S~\ref{subsec:advances_numerical}, 
it is important to note that the simulation fidelity itself directly dictates the geometric requirements of the numerical domain when trying to capture the aerofoil and wake modes. While RANS calculations of perfectly 2D aerofoils can generally be performed on a 2D grid (or a single-cell spanwise extrusion), scale-resolving simulations require a small but finite aspect ratio, $A\!R$, defined as the span over chord length, combined with spanwise-periodic boundary conditions to allow the development of 3D turbulence. This remains necessary even when the coherent, low-frequency buffet dynamics are predominantly quasi-2D. The large-scale vortical structures produced by strictly 2D scale-resolving simulations are not physically representative of the turbulent boundary layers that develop when 3D motions are admitted within the flow. In particular, 2D turbulence lacks vortex stretching and exhibits an inverse kinetic-energy cascade that promotes large-scale, long-lived coherent vortices \citep{Boffetta2012}. 
In experimental studies, a perfectly 2D setup is physically unattainable due to the presence of confining walls (top, bottom, sides) and lateral geometric gaps. However, quasi-2D modes and dynamics can still be isolated \citep{Jacquin2009} and will be discussed in detail in \S~\ref{subsec:2Dbuffet}.

Adding a spanwise-periodic dimension with some finite aspect ratio, typically exceeding one, creates an infinite wing, that permits the emergence of quasi-3D buffet modes. 
By adding a side slip angle to the oncoming flow, unswept and swept configurations can be distinguished.  
In the context of GSA, the infinite wing can be modelled alternatively by enforcing spanwise homogeneity on a 2D domain. 
Unlike a pure 2D simulation, the solver accounts for a spanwise velocity component (capturing the effect of the wing sweep), but it assumes an identical base flow at every cross-section along the span. At the same time, perturbations are extended periodically in the spanwise direction with a specified wavelength/wavenumber. This approach is frequently categorised as 2.5D or `biglobal' in the global stability literature, whereas the span-periodic finite-aspect-ratio wing is then considered `triglobal' \citep{Theofilis2003}. 
Under the assumption of fully turbulent flow, two groups of modes have been identified. 
The first of these, illustrated in Figure~\ref{fig:aerofoilModeSketch}~(middle), comprises `buffet cells', following the terminology coined by \cite{Iovnovich2015}. Linked to localised separation along the span, their specific characteristics depend heavily on the wing sweep angle \citep{Crouch2019,Crouch2020,Paladini2019b,Plante2020,Plante2021,He2021,Lusher2026} and manifest as stationary (near-) zero-frequency structures (sometimes referred to as shock-distortion modes) or as outboard-travelling buffet-cell modes with frequencies $St\sim 0.2$ to $0.6$.
This frequency range corresponds to sweep angles encountered on aircraft main wings ($20^{\circ} \leq \Lambda \leq 35^{\circ}$), whereas frequencies below the 2D aerofoil mode ($St \lesssim 0.1$) can be observed at lower sweep angles ($\Lambda \leq 10^{\circ}$)~\citep{Plante2020, He2021, Lusher2025, Lusher2026}. %In addition to the buffet-cell modes,
For the second group, the span-uniform aerofoil mode re-emerges at very long spanwise wavelengths, typically exceeding ten chord lengths while remaining at low frequencies ($St<0.1$). On swept wings, this long-wavelength mode splits into inboard- and outboard-propagating branches, with the inboard-running branch reported to %exhibit the larger growth rate and therefore expected to 
dominate \citep{Crouch2019,He2021,Plante2021}. When the unstable shock-distortion modes on the unswept case are allowed to grow until saturated through non-linear effects, spanwise homogeneity is lost in the base flow through the shock typically appearing wavy along the span. %The underlying biglobal assumptions are then not valid, necessitating the triglobal formulation. 
While the triglobal modes resulting from this new base state appear as complex conjugate pairs, similar to those following the typical Hopf bifurcation, their exact nature is less well established~\citep{Plante2020,Plante2021,He2021,Lusher2025}. These canonical infinite wings are essential for bridging the gap between aerofoil physics and finite wings, and a detailed overview of recent work on the coexistence of 2D and 3D buffet modes is given in \S~\ref{subsec:buffetcells}.

For geometries featuring high complexity, such as finite wings or full-aircraft configurations consisting of wing-fuselage junctions, taper, twist and engine nacelles, the prototypical modes identified on simpler geometries often become less clear or are replaced by more complex interactions. The outboard-travelling buffet-cell modes ($St \sim 0.2$ to $0.6$) persist and become the defining feature on complex 3D wings, maintaining characteristics similar to those observed on infinite wings of comparable sweep angle (see Figure~\ref{fig:aerofoilModeSketch} (right)). The 3D equivalent to the aerofoil wake mode can be similarly identified through resolvent analysis~\citep{Houtman2023a}. While research suggests that finite-wing effects attenuate quasi-2D buffet oscillations \citep{DAguanno2023}, low-frequency, long-wavelength modes have nevertheless been reported on finite wings under both near- and post-onset conditions \citep{Dandois2016,Masini2017,Masini2020,Koike2016,Sugioka2018,Sugioka2021,Ohmichi2018,Sansica2023,Houtman2023a,Waldmann2023,Ohmichi2026,Volkl2026a}. Whether these structures should be regarded as the finite-wing counterpart of the classical 2D aerofoil mode remains unresolved, although several studies suggest a possible connection modified by finite-span effects and spanwise-varying geometry. These modes may propagate either inboard or outboard, with no consistent directional behaviour yet established \citep{Dandois2016,Masini2017,Masini2020,Houtman2023a,Waldmann2023,Volkl2026a}.
Complex 3D geometries can also give rise to unique dynamics, such as the side-of-body modes near the wing-fuselage junction emerging at high incidences \citep{Sansica2023}. Although the appearance of these modes may be influenced by the tendency of RANS methods to overpredict the extent of flow separation, experimental observations of inboard wing separation developing into streamwise vortical structures that impinge on the horizontal tailplane have been reported \citep{Lutz2023}. While these observations qualitatively resemble some features of the side-of-body mode, a direct correspondence has not yet been established. Moreover, the presence of side-of-body separation does not necessarily imply a connection to shock buffet, as it may arise from local flow topology changes that are independent of the buffet-instability mechanism. A summary of turbulent buffet on complex geometries is given in \S~\ref{subsec:complexgeometries}.

While the above geometrical hierarchy primarily relates to turbulent buffet conditions, the upstream boundary-layer state (laminar, transitional or turbulent) at the SBLI location can strongly influence the physical mechanisms and resulting modes. At present, detailed understanding of these non-turbulent interactions is limited to quasi-2D aerofoil simulations and a few experimental studies, which have found that the primary shock-oscillation mode occurs at similar frequencies ($St \sim 0.1$) and is considered to share the same physical origin as in turbulent interactions \citep{Moise2023,Song2024,Lusher2026a}. A notable feature of laminar and transitional interactions is the presence of additional intermediate- and higher-frequency modes not observed in turbulent cases. 
The intermediate-frequency modes ($St \sim 0.4$ at $Re = 0.5\times 10^6$, increasing to $St \sim 1$ at $Re = 3 \times 10^6$) are associated with features such as the breathing/growth/collapse of laminar separation bubbles~\citep{Dandois2018, Zauner2023}, whereas the higher-frequency modes ($St \sim 1$ to $2$) are associated with shock-foot oscillations and vortex shedding from the base of the SBLI~\citep{Brion2017,Dandois2018,Lusher2026a}. Additionally, some of these laminar studies reported that the large-scale chordwise shock excursions typical of turbulent buffet were replaced by the higher-frequency shock-foot unsteadiness~\citep{Brion2017,Dandois2018}, but it is unclear whether these cases simply reported data at pre-onset conditions, as several other studies gave the low-frequency buffet response under laminar conditions \citep{Zauner2019,Moise2022,Moise2023,Lusher2024, Lusher2026a}.

Another peculiarity of some laminar buffet studies is the complex unsteady multi-shock/expansion system observed on the suction side of the aerofoil \citep{Zauner2019,Moise2022,Polivanov2026}, instead of the conventional single shock topology seen in turbulent interactions (Figure~\ref{fig:aerofoilModeSketch} (left)). Recent literature demonstrated that this multi-shock/expansion topology is primarily %a low Reynolds number effect, only 
observed in certain laminar interactions under very specific conditions \citep{Zauner2023,Lusher2026a}, i.e.~moderate-to-low Reynolds numbers $Re \lesssim \mathcal{O}(10^5)$ and free transition. Laminar buffet was then shown to revert to the conventional single shock topology via either increases in Reynolds number%($Re \geq \mathcal{O}(10^6)$,
~\citep{Dandois2018,Zauner2023} or, equivalently, by the addition of weak upstream perturbations at moderate Reynolds numbers~\citep{Lusher2026a}. Finally, shear layer modes, linked to Kelvin-Helmholtz-type instabilities near the SBLI region, also appeared at frequencies higher than the von K\'arm\'an vortex shedding wake modes \citep{Plath2024}. The characteristic modes of non-turbulent buffet are therefore observed to be highly sensitive to the upstream boundary-layer state and its influence on the separation characteristics at the shock foot. A detailed overview of recent work on laminar and transitional interactions is provided in \S~\ref{sec:BLstate}, whereas the primary focus of the review concentrates on turbulent interactions in \S~\ref{sec:turbudistinguishing} and elsewhere.

\section{Advances in experimental techniques and computational approaches}\label{sec:advances}

The insight into the variety of modes surrounding the edge-of-the-envelope aerodynamics, specifically transonic buffet, described in \S~\ref{sec:mode_classification} became possible due to combined advances in experimental (notably novel optical) techniques and new test entries, summarised in \S~\ref{subsec:advances_experiment}, in numerical analysis and computer facility access, discussed in \S~\ref{subsec:advances_numerical}, and in techniques for data processing from experiment and simulation, outlined in \S~\ref{subsubsec:advances_analysis_tools}, and more broadly artificial intelligence / machine learning, with literature related to transonic buffet summarised in~\S~\ref{sec:machine_learning}.

\subsection{Experimental campaigns and new measurement techniques}\label{subsec:advances_experiment}

We first describe the main experimental campaigns on transonic buffet from the last decade. Earlier landmark studies, reviewed by \cite{Lee2001} and \cite{Giannelis2017}, are not the focus here. The experiments fall %considered in the present review are broadly divided 
into two categories. The first, detailed in Table~\ref{tab:extruded_wing_exp}, concerns extruded aerofoil experiments, in which the resulting finite-aspect-ratio wing is clamped directly to the wind-tunnel side walls, to the top and bottom walls, or alternatively to some dedicated structural dynamics test rig. These configurations can be either unswept or swept. The second, detailed in Table~\ref{tab:full-aircraft_exp}, consists of 3D configurations, including finite wings, half-span models and full-span aircraft configurations. 
The tables summarise references, geometric parameters, flow conditions, and measurement techniques. 

\subsubsection{Experiments on extruded aerofoils}\label{subsubsec:exp_extruded_aerofoil}

Following early foundational studies on transonic buffet carried out on the NACA 4-digit, the NACA 64A006, and the NLR 7301 profiles (see \cite{Giannelis2017}), the seminal work by \cite{Jacquin2009} on the ONERA OAT15A supercritical aerofoil marked the beginning of a series of systematic investigations into 2D buffet on extruded aerofoils. This specific profile became the cornerstone of numerous subsequent studies conducted by several research groups, including ONERA, RWTH Aachen University, the University of the Bundeswehr Munich and Delft University of Technology. No less important, other supercritical aerofoils (such as the DRA 2303, the NASA Common Research Model (CRM) profile taken from the 65\% semispan station of the CRM wing, the P-184-15SR profile, and various in-house designs) have also been successfully deployed across different experimental campaigns.

These experiments cover a large parameter space of flow conditions, geometric features and diagnostic techniques. Experiments on extruded aerofoils are commonly conducted in relatively small wind tunnels, whose size limits the model span, typically to between $0.2$ and $0.8$~m, and hence the achievable aspect ratio. Some studies have reached aspect ratios of up to six, but at a fixed span this requires small chords, typically between $0.1$ and $0.2$~m, which creates practical challenges for both structure and instrumentation. Slender models may be more flexible, making the measured flow physics more sensitive to aeroelastic effects, and the reduced internal volume of small chords complicates the installation of steady and unsteady pressure sensors, limiting the spatial resolution. Wind-tunnel size therefore affects not only the geometry of buffet experiments but also the structural dynamics of the model and the measurement strategies available.

\begin{figure}%[]
  \centering
    \includegraphics[width=0.9\textwidth]{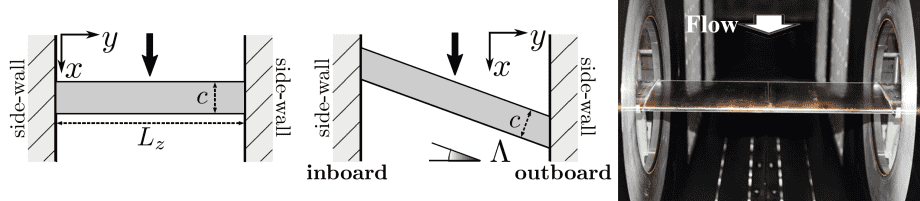}
    \caption{Extruded unswept and swept aerofoils (top view) and the CRM aerofoil model installed in the JAXA TWT2 transonic wind tunnel \citep{Sugioka2018a}.}
    \label{fig:extrudedaerofoilmodels}
    \vspace{-0.3cm}
\end{figure}

For campaigns utilising extruded aerofoils, the primary objective has typically been the isolated investigation of 2D buffet mechanisms. For this reason, the majority of the listed experiments utilise unswept wings where the incoming freestream flow direction is perpendicular to the wing leading edge. Two notable exceptions are the contributions by \cite{DAguanno2022} and \cite{Sugioka2022}, who deliberately investigated the effect of sweep on extruded aerofoils to reveal 3D buffet mechanisms. Figure~\ref{fig:extrudedaerofoilmodels} presents a schematic of the top-down view of the extruded, unswept and swept, aerofoil setups, featuring the CRM profile in the $0.45~\text{m} \times 0.8~\text{m}$ JAXA Transonic Wind Tunnel (JTWT2). While many of these unswept experiments claim to exhibit 2D buffet and are frequently used as benchmark validation data for numerical simulations investigating 2D mechanisms, the actual flow on the extruded aerofoil is far from being strictly 2D. Indeed, various studies~\citep{Sugioka2022,DAguanno2022,DAguanno2021a,DAguanno2023,Accorinti2022,Accorinti2023,Schauerte2025} indicate that corner separations occurring at the junction between the wing and the wind-tunnel side walls, along with other 3D effects, disrupt the spanwise uniformity of the flow. Despite a limited number of numerical investigations that have explicitly modelled the wind-tunnel side walls~\citep{Garbaruk2003,Thiery2006,Sansica2022,Petrocchi2024}, most numerical studies still assume these unswept extruded aerofoil experiments to be perfectly 2D. Consequently, routinely accounting for wall (and, more broadly, tunnel) effects in numerical work remains an open challenge for future work.

\begin{table*}[!t]
\scriptsize
\caption{Summary of recent experiments on extruded aerofoils. The tabulated ranges and measurement techniques are combined across the references listed in each row and are not necessarily present in every cited study.}\label{tab:extruded_wing_exp}
\begin{tabular*}{\tblwidth}{@{}LLCCCL@{}}
   \toprule
   \textbf{Institute} & & & & & \\
   Reference(s) & Profile & $M$ & $Re/10^6$ & $A\!R$ & Data  \\
   \midrule
   \textbf{ONERA} & & & & & \\
   \makecell[l]{\cite{Jacquin2009}} & OAT15A & $0.73$ & $3.0$ & $3.4$ & \makecell[l]{Taps, transducers, \\ schlieren, oil flow, LDV} \\ 
   \\[0.1pt]
   \makecell[l]{\cite{Themiot2026}} & \makecell[l]{OAT15A\\(heave-pitch FSI)} & $0.69$-$0.75$ & $3.0$ & $3.0$ & \makecell[l]{Taps, transducers, \\ accelerometers, PIV} \\
   \\[0.1pt]
   \makecell[l]{\cite{Brion2017,Brion2020}} & OALT25 & $0.69$-$0.80$ & $3.0$ & $3.5$ & \makecell[l]{Taps, transducers, \\ schlieren, infrared} \\
   \midrule   
   \textbf{RWTH Aachen University} & & & & & \\
   \makecell[l]{\cite{Hartmann2012,Hartmann2013,Hartmann2013a} \\ \cite{Feldhusen-Hoffmann2018,Feldhusen-Hoffmann2021} \\ \cite{Lagemann2024}} & DRA 2303 & $0.72$-$0.76$ & $1.9$-$2.8$ & $2.0,2.67$ & \makecell[l]{Taps, transducers, \\ schlieren, BOS, PIV}  \\
   \\[0.1pt]
   \makecell[l]{\cite{Schauerte2023,Schauerte2024,Schauerte2025}} & OAT15A & $0.68$-$0.80$ & $1.3$-$2.8$ & $2.0$-$4.0$ & \makecell[l]{Schlieren, PIV} \\
   \\[0.1pt]
   \makecell[l]{\cite{Schauerte2025a}} & \makecell[l]{OAT15A\\(+ tailplane)} & $0.72$ & $2.0$ & $2.66$ & \makecell[l]{Transducers, \\ schlieren, PIV} \\
   \midrule   
   \textbf{Institute of Aviation, Warsaw} & & & & & \\
   \makecell[l]{\cite{Stryczniewicz2016} \\ \cite{Placek2018}} & V2C & $0.3$-$0.7$ & $1.22$-$2.85$ & $3.0$ & \makecell[l]{Taps, wake rake, \\ schlieren, PIV}  \\  
   \midrule
   \textbf{Okayama University/JAXA} & & & & & \\
   \makecell[l]{\cite{Kouchi2016}} & NASA SC(2)-0518 & $0.7$ & $5.0$ & $2.25$ & \makecell[l]{Schlieren}  \\ 
   \\[0.1pt]
   \makecell[l]{\cite{Fukumoto2023}} & CRM & $0.70$-$0.76$ & $2.5$ & $4.5$ & \makecell[l]{Schlieren, uPSP}  \\   
   \midrule
   \textbf{JAXA} & & & & & \\
   \makecell[l]{\cite{Sugioka2018a}} & \makecell[l]{CRM} & $0.74$ & $5$ & $2.25$ & \makecell[l]{Taps, schlieren, uPSP}  \\
   \makecell[l]{\cite{Sugioka2022}} & \makecell[l]{CRM \\ (unswept/swept)} & $0.69$-$0.76$ & $2.5$ & $4.5$ & \makecell[l]{Taps, schlieren, \\ oil flow, uPSP}  \\
   \midrule
   \textbf{ITAM} & & & & & \\
   \makecell[l]{\cite{Sidorenko2019}} & P-184-15SR & $0.73$-$0.78$ & $2.64$-$2.80$ & $3.0$ & \makecell[l]{Taps, wake rake, \\ schlieren} \\ 
   \\[0.1pt]
   \makecell[l]{\cite{Polivanov2026}} & NLF & $0.62$-$0.72$ & $0.42$-$0.62$ & $2.29,2.71$ & \makecell[l]{Transducers, schlieren, \\ PIV}  \\
   \midrule
   \textbf{TsAGI} & & & & & \\
   \makecell[l]{\cite{Abramova2020}} & P-184-15SR & $0.70$-$0.81$ & $2.76$ & $3.0$ & \makecell[l]{Taps, transducers, \\ wake rake, schlieren} \\
   \midrule
   \textbf{Delft University of Technology} & & & & & \\
   \makecell[l]{\cite{DAguanno2021,DAguanno2021a,DAguanno2023a,DAguanno2023}} & OAT15A & $0.73$ & $2.6$ & $2.0$-$2.8$ & \makecell[l]{Schlieren, oil flow, \\ BOS, PIV}  \\
   \\[0.1pt]
   \makecell[l]{\cite{DAguanno2022}} & \makecell[l]{OAT15A \\ (finite wing)} & $0.70$-$0.81$ & $2.1$-$2.6$ & $2.8$-$3.125$ & \makecell[l]{BOS, oil flow, PIV}  \\
   \midrule
   \textbf{University of the Bundeswehr Munich} & & & & & \\
   \makecell[l]{\cite{Kokmanian2022}\\ \cite{Accorinti2022,Accorinti2023}} & OAT15A & $0.65$-$0.78$ & $2.8$-$3.1$ & $2.0$ & \makecell[l]{Deformations, balance, \\ transducers, BOS, PIV} \\ 
   \\[0.1pt] 
   \makecell[l]{\cite{Scharnowski2022,Scharnowski2024}\\ \cite{Korthauer2023,Korthauer2023a}} & \makecell[l]{OAT15A\\(pitch FSI)} & $0.70$-$0.77$ & $3.0$-$3.1$ & $2.0$ & \makecell[l]{Deformations, balance, \\ BOS, PIV} \\
   \midrule
      \textbf{Northwestern Polytechnical University} & & & & & \\
   \makecell[l]{\cite{Jia2025}} & NASA SC(2)-0714 & $0.75$ & not reported & $1.6$ & \makecell[l]{Taps, transducers}  \\
   \midrule
   \textbf{Xihua University} & & & & & \\
   \makecell[l]{\cite{Qi2026}} & in-house & $0.6-0.9$ & $5.5$-$8.5$ & $2.87$ & \makecell[l]{PSP, fluorescent tuft}  \\
   \bottomrule
  \end{tabular*}
  \vspace{-0.3cm}
\end{table*}

Table~\ref{tab:extruded_wing_exp} lists the main experiments on extruded aerofoils, grouped by research team, and ordered by first publication. 
Most studies concentrated on (nominally) rigid-wing turbulent buffet, but the table also shows increasing diversification. Departures from the canonical configuration include finite- and swept-wing effects \citep{DAguanno2022,Sugioka2022} and aeroelastic responses with pitch-only or coupled heave-pitch motion \citep{Scharnowski2022,Scharnowski2024,Korthauer2023,Korthauer2023a,Themiot2026}. Other campaigns tested buffet-control concepts, including vortex generators \citep{Kouchi2016}, plasma actuators \citep{Sidorenko2019}, shock-control bumps \citep{DAguanno2023a}, and jet-based techniques \citep{Abramova2020,Jia2025}. Tandem wing-tail interactions have also been studied \citep{Schauerte2025a}. Laminar and transitional regimes are receiving growing attention \citep{Stryczniewicz2016,Brion2017,Brion2020,Placek2018,Polivanov2026}.

Measurement techniques are also reported in the table. While an overview of each technique will be given in \S~\ref{subsubsec:exp_techniques}, it is important to note that, alongside classical steady pressure taps, wake rake measurements and oil flow visualisations, it is relatively standard to have unsteady techniques available. These include unsteady pressure transducers (indicated as `transducers'), particle image velocimetry (PIV), schlieren and background oriented schlieren (BOS) imaging. At least for these extruded aerofoil configurations, laser Doppler velocimetry (LDV), infrared, pressure-sensitive paint~(PSP) (especially unsteady PSP, uPSP), and tufts are used but less common.

\subsubsection{Experiments on full-aircraft configurations}\label{subsubsec:exp_full-aircraft}

Unlike extruded aerofoil models, finite-wing and full-aircraft configurations enable the direct observation and analysis of inherently 3D shock-buffet characteristics. Although buffet investigations have also been reported for other classes of transonic vehicles, including the SWiFT (Swept Wing Flow Test) blended-/hybrid-wing-body configuration developed within the NATO AVT-298 programme \citep{Coppin2025,Klein2026} and the F-16 fighter aircraft \citep{Jidovetski2026}, the present review focuses on the extensive body of experimental work conducted on conventional tube-and-wing transport configurations.

A series of successful European projects, such as AVERT (Aerodynamic Validation of Emission Reducing Technologies), FLIRET (FLIght REynolds number Testing), the French DTP Tremblement and ONERA's BUFET'N~Co, involved half-span model testing in different wind tunnels and collected large datasets of both steady and unsteady measurements at transonic conditions over a wide range of Reynolds numbers ($Re = 2 \times 10^6$ to $70 \times 10^6$). Notably, the wings of the AVERT and BUFET'N~Co models were based on the supercritical OAT15A aerofoil. For a concise overview of these projects, the reader is referred to \cite{Paladini2019}. Other relevant configurations include the German Aerospace Center (DLR) LEISA (Low-speed Experimental Investigation on a Swept-wing Aircraft) wing-fuselage model, used to evaluate RANS-based criteria for aerodynamic limits \citep{Wild2006}, and the NASA/Boeing TTBW (Transonic Truss-Braced Wing) concept \citep{Harrison2020}.

Among the configurations used for systematic experimental and numerical studies, the NASA CRM has become a central pillar of aircraft aerodynamic research \citep{Vassberg2008}. It represents a contemporary wide-body transport aircraft designed %with a supercritical wing designed 
for cruise Mach number $M=0.85$ and lift coefficient $C_L=0.5$. Collaborative NASA/DLR campaigns investigated the CRM at NASA Langley's National Transonic Facility (NTF), the NASA Ames 11-Foot Transonic Wind Tunnel, and the European Transonic Windtunnel (ETW) \citep{Rivers2014,Rivers2018}.
The publicly available geometry and experimental data\footnote{\url{https://commonresearchmodel.larc.nasa.gov/}, accessed on 13 November 2026} have established the CRM as an important benchmark in the community and have supported several AIAA CFD Drag Prediction Workshops (DPW) \citep{Tinoco2018}.
The CRM has subsequently been investigated by several institutions. As part of the ESWIRP (European Strategic Wind Tunnels Improved Research Potential) project, the University of Stuttgart and DLR conducted an extensive ETW campaign covering low-speed and transonic conditions at Reynolds numbers up to $30\times10^6$ \citep{Lutz2016}. JAXA also manufactured an $80\%$ scaled-down version (with respect to the original NASA wind-tunnel model) of the CRM and tested it in the $2\text{m} \times 2\text{m}$ JAXA Transonic Wind Tunnel (JTWT1) for a series of campaigns that spanned measurements from forces, moments and steady sectional surface pressure data to state-of-the-art temperature sensitive paint (TSP) and uPSP \citep{Ueno2013,Sugioka2018,Sugioka2021,Sugioka2024}. ONERA developed the Large Reference Model (LRM), a CRM derivative tested at scales of 1/16.835 and 1/50 in the S1MA and S2MA wind tunnels, respectively, and investigated several configurations including wing-body, horizontal- and vertical-tail arrangements \citep{Cartieri2018,Cartieri2020,Cartieri2025}. Covering Mach numbers from approximately $M=0.3$ to $0.95$, the LRM programme spanned the widest Mach-number range among the experimental campaigns reviewed.

Additional datasets were obtained using the ONERA M4 and RBC12 configurations. To investigate model-related buffet characteristics, the full-span ONERA M4 geometry was tested by Tohoku University, JAXA, and Kawasaki Heavy Industries in the Kawasaki 1-m Transonic Wind Tunnel (TWT) \citep{Uchida2021}. Originally developed as a calibration model rather than specifically for buffet research, the ONERA M4 features an untwisted wing with a symmetric profile. The experiments focused on unsteady surface-pressure measurements and comparison with the CRM.
The RBC12 was investigated within the European Clean Sky project BUCOLIC (BUffet COntroL of transonIC wings) \citep{Lawson2016}. This half-span configuration represents a commercial transport aircraft design of the 1970s/1980s. % and was designed primarily for $M_\infty=0.80$. 
The model was used for extensive experimental testing in the Aircraft Research Association (ARA) TWT and for RANS-level and scale-resolving simulations to identify distinct low-frequency and broadband buffet phenomena. A comprehensive overview of the measured data is given in \cite{Masini2017,Masini2020}. 

Another full-aircraft configuration used for transonic buffet research is the Airbus XRF-1 (eXternal Research~Forum~1) \citep{Mann2019}. The XRF-1 is a contemporary long-range, wide-body airliner, that formed the basis of several experimental campaigns conducted at ETW \citep{Lutz2023,Spinner2021,Spinner2024,Waldmann2023}. These campaigns investigated high-speed stall, Mach- and Reynolds-number effects, wing-wake interactions with the empennage, and the aerodynamic consequences of ultra-high-bypass-ratio (UHBR) nacelle integration.

\begin{table*}[!t]
%[width=.9\textwidth,cols=6,pos=h]
\scriptsize
\caption{Summary of recent full-aircraft experiments. The tabulated ranges and measurement techniques are combined across the references listed in each row and are not necessarily present in every cited study.}\label{tab:full-aircraft_exp}
\begin{tabular*}{\tblwidth}{@{}LLLLCCL@{}}
   \toprule
   \textbf{Institute} & & & & & & \\
   Reference(s) & Geometry & Configuration(s) & Wind Tunnel(s) & $M$ & $Re/10^6$ & Data  \\
   \midrule
   
   \textbf{NASA/DLR} & & & & & & \\
   \makecell[l]{\cite{Rivers2014} \\ \cite{Rivers2018} } & CRM & \makecell[l]{Full-span (blade sting)\\ WB, WB-NP, WB-HT}  & \makecell[l]{NTF, \\ Ames 11-ft, \\ ETW} & $0.25$-$0.87$ & $5$-$30$ & \makecell[l]{Forces \& moments, sectional \\ surface pressure (steady), \\ deformations.} \\   
    & & & & & \\
       
   \textbf{JAXA} & & & & & & \\
   \makecell[l]{\cite{Ueno2013} \\ \cite{Koike2016} \\ \cite{Sugioka2018,Sugioka2021,Sugioka2024}} & CRM & \makecell[l]{Full-span (blade sting) \\ WB-HT}  & \makecell[l]{JTWT1} & $0.85$ & $1.5, 2.23$ & \makecell[l]{Forces \& moments, sectional \\ surface pressure (steady \\ \& unsteady), deformations, \\ PSP, uPSP, TSP, \\ root-strain-gauge.} \\
    & & & & & \\
   
   \textbf{University~of Stuttgart/DLR} & & & & & & \\
   \makecell[l]{\cite{Lutz2016}} & CRM & \makecell[l]{Full-span (blade sting) \\ WB-HT}  & \makecell[l]{ETW} & \makecell[c]{$0.25$, \\ $0.70$-$0.87$} & $2.93$-$30.0$ & \makecell[l]{Forces \& moments, sectional \\ surface pressure (steady), \\ deformations, PIV.} \\
    & & & & & \\
   
   \textbf{ONERA} & & & & & & \\
   \makecell[l]{\cite{Cartieri2018} \\ \cite{Cartieri2025}} & \makecell[l]{LRM \\ (CRM)} & \makecell[l]{Full-span (Z sting) \\ WB, WB-HT, WB-VT, \\ WB-HT-VT}  & \makecell[l]{S1MA} & $0.3$-$0.95$ & $5$ & \makecell[l]{Forces \& moments, sectional \\ surface pressure (steady \\ \& unsteady), deformations, \\ oil flow.} \\

   \makecell[l]{\cite{Cartieri2020} } & \makecell[l]{LRM (1/50) \\ (CRM)} & \makecell[l]{Full-span (Z sting) \\ WB-HT-VT}  & \makecell[l]{S2MA} & $0.3$-$0.94$ & $1.8$-$3.6$ & \makecell[l]{Forces \& moments, sectional \\ surface pressure (steady), \\ deformations, infrared.} \\

   \midrule
   \textbf{ARA/University~of Liverpool}  & & & & & & \\
   \makecell[l]{ \cite{Lawson2016} \\ \cite{Masini2017,Masini2020} } & RBC12 & \makecell[l]{Half-span (mounted\\ on stand-off) \\ WB}  & \makecell[l]{ARA TWT} & $0.70$-$0.84$ & $3.4$-$3.7$ & \makecell[l]{Forces \& moments, sectional \\ surface pressure (steady \\ \& unsteady), PSP, uPSP, \\ root-strain-gauge.} \\
   \midrule
\textbf{Tohoku University/JAXA/KHI} & & & & & & \\
   \makecell[l]{\cite{Uchida2021}} & ONERA-M4 & \makecell[l]{Full-span (straight sting) \\WB-HT-VT}  & \makecell[l]{Kawasaki \\ 1-m TWT} & $0.84$ & $2$ & \makecell[l]{Sectional surface pressure \\ (steady), uPSP.} \\

   \midrule
 
   \textbf{University~of Stuttgart/DLR} & & & & & & \\
   \makecell[l]{\cite{Lutz2023} \\ \cite{Waldmann2023}} & \makecell[l]{Airbus \\ XRF-1} & \makecell[l]{Full-span (straight sting) \\ WB-HT-VT}  & \makecell[l]{ETW} & $0.84$-$0.90$ & $3.4$-$25$ & \makecell[l]{Forces \& moments, sectional \\ surface pressure (steady \\ \& unsteady), deformations, \\ PSP, uPSP, PIV.} \\
    & & & & & \\
   
   \textbf{DLR} & & & & & & \\
   \makecell[l]{\cite{Spinner2024} } & \makecell[l]{Airbus \\ XRF-1} & \makecell[l]{Full-span (straight sting) \\ WB-HT-VT-(UHBR)NP}  & \makecell[l]{ETW} & $0.84, 0.90$ & $3.3$-$25$ & \makecell[l]{Forces \& moments, sectional \\ surface pressure (steady \\ \& unsteady), deformations, \\ PSP, uPSP.} \\
  %  & & & & & \\
   \bottomrule
  \end{tabular*}
  \vspace{-0.2cm}
\end{table*}

\begin{figure}%[]
  \centering
    \includegraphics[width=1.\textwidth]{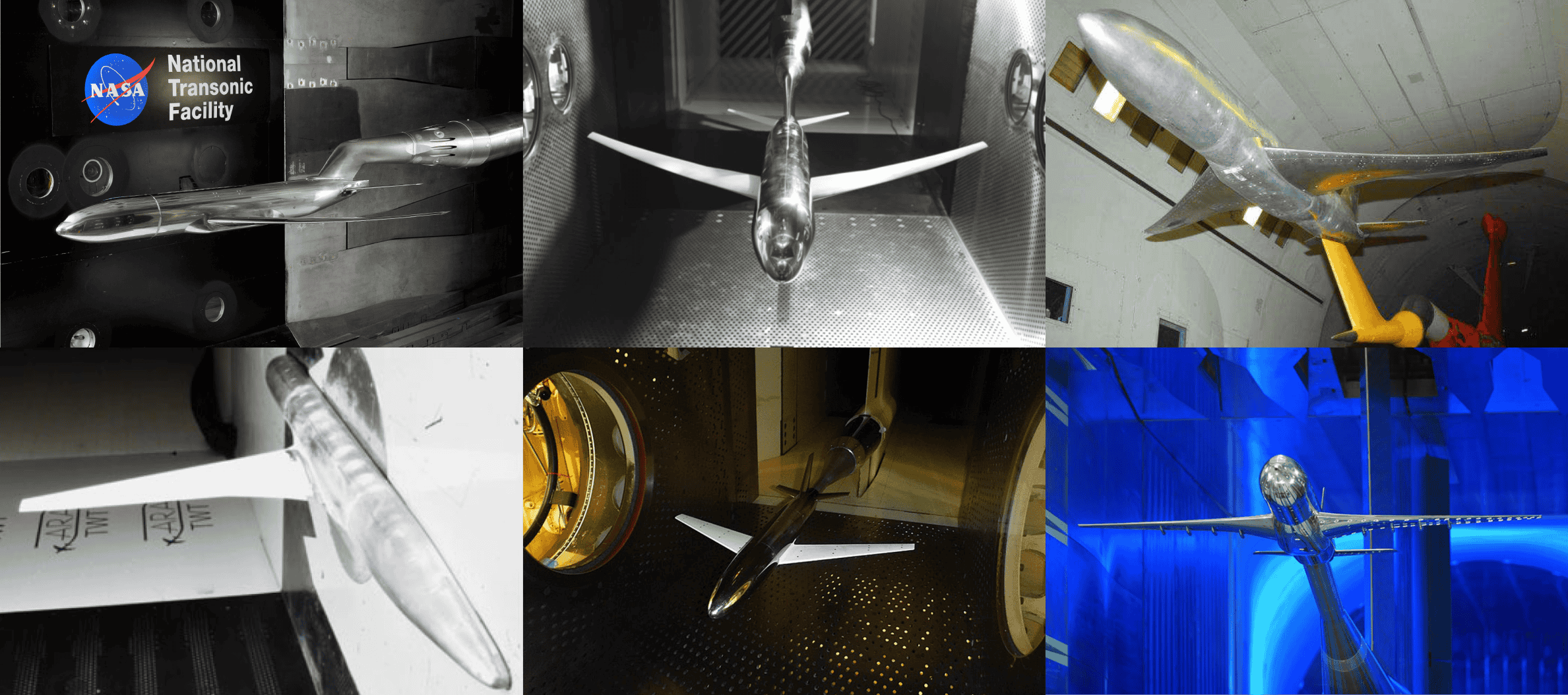}
    \caption{Representative full-aircraft models used in recent transonic buffet experiments. Top row (left to right): NASA CRM in NTF \citep{Rivers2018}, JAXA CRM in JTWT1 \citep[Reproduced from][with permission from Springer Nature]{Sugioka2018}, and ONERA LRM in S1MA \citep{Cartieri2018}. Bottom row (left to right): RBC12 in ARA TWT (image rotated $90^\circ$ counter-clockwise) \citep{Masini2020}, ONERA M4 in Kawasaki 1-m TWT \citep[Reproduced with permission from Springer Nature]{Uchida2021}, and Airbus XRF-1 in ETW \citep{Lutz2023}.}
    \label{fig:fullaircraftmodels}
    \vspace{-0.3cm}
\end{figure}

Table~\ref{tab:full-aircraft_exp} summarises the models, configurations, wind-tunnel facilities, operating conditions, and measurements. The configurations range from wing-body arrangements to more complete geometries incorporating nacelle-pylon systems and horizontal and vertical tails. Here, `WB' denotes wing-body, `NP' means nacelle-pylon, and `HT' and `VT' are the horizontal and vertical tails, respectively. Representative illustrations are shown in Figure~\ref{fig:fullaircraftmodels}. 

With the exception of the half-span RBC12 model, most recent experimental campaigns adopted full-span configurations. Half-span models offer practical advantages with simplified model support and instrumentation. However, their installation introduces specific interactions with the wind-tunnel boundary layer. Full-span models avoid these particular effects but typically require more complex support systems, with their own associated aerodynamic interference and structural dynamics. Thus, both setups are subject to distinct installation effects and sources of uncertainty, and the corresponding corrections depend on the model geometry, support arrangement, operating conditions, and wind-tunnel facility. For an in-depth overview on wind-tunnel corrections, the reader is referred to \cite{agard}. 
Model scale similarly represents a compromise between various parameters, including blockage, attainable Reynolds number, geometric fidelity, structural stiffness, and instrumentation. %, as summarised in 
Table~\ref{tab:full-aircraft_geom} summarises the principal geometric characteristics of the considered configurations, including aspect ratio, sweep angle, reference surface area, span, mean aerodynamic chord (MAC), wing twist, and aerofoil profile. Larger models can accommodate more extensive instrumentation and may enable testing at higher Reynolds numbers, whereas smaller models reduce blockage and can permit broader operating envelopes.

\begin{table*}[!t]
%[width=.9\textwidth,cols=6,pos=h]
\scriptsize
\caption{Summary of full-aircraft geometries used in recent transonic buffet experiments.}\label{tab:full-aircraft_geom}
\begin{threeparttable}
\begin{tabular*}{\tblwidth}{@{}LCCCCCC@{}}
   \toprule
    & \textbf{(NASA) CRM} & \textbf{(JAXA) CRM} & \textbf{(ONERA) LRM} & \textbf{RBC12} & \textbf{ONERA-M4} & \textbf{Airbus XRF-1} \\
   \midrule
   \textbf{Aspect ratio} & $9$ & $9$ & $9$ & $7.78$ & $7.31$ & $9.302$ \\
   \textbf{Sweep angle ($^{\circ}$)} & $35$ (quarter-chord) & $35$ (quarter-chord) & $35$ (quarter-chord) & $25$ (quarter-chord) & $30$ (leading-edge) & $\approx30$ (leading-edge)\\
   \textbf{Surface area (m$^2$)} & $0.2796382$ & $0.179014$ & $1.3538$ & $0.2959$ & 0.04925 & \\
   \textbf{Span length (m)} & $1.586738$ & $1.26927$ & $3.4905$ & (semi) $1.0846$ & 0.6 & \\
   \textbf{MAC (m)} & $0.18923$ & $0.15131$ & $0.4161$ & $0.2789$ & $0.084$ & $0.1965$ \\
   \textbf{Wing twist ($^{\circ}$)} & 8 & 8 & 8 & & 0 & \\
   \textbf{Profile} & Supercritical & Supercritical & Supercritical & Supercritical & Symmetric peaky & Supercritical\\

   \bottomrule
  \end{tabular*}

   \begin{tablenotes}
   \scriptsize
   \item The ONERA LRM is based on the CRM geometry and was manufactured at scales of 1/16.835 \citep[S1MA]{Cartieri2018,Cartieri2025} and 1/50 \citep[S2MA]{Cartieri2020}. The tabulated dimensions correspond to the larger S1MA model.
   \end{tablenotes}
  
\end{threeparttable}
\vspace{-0.3cm}
\end{table*}

The campaigns cover a broad range of Mach and Reynolds numbers, reflecting their different objectives and the capabilities of the respective wind-tunnel facilities. The CRM offers the most extensive multi-facility database, the LRM provides the broadest Mach-number coverage, and the XRF-1 campaigns enable detailed assessment of Reynolds-number and nacelle-installation effects under transonic conditions. The RBC12 and ONERA M4 provide complementary unsteady measurements at lower Reynolds numbers. Overall, these datasets provide complementary information for investigating Mach- and Reynolds-number effects and validating numerical methods. However, direct cross-facility comparisons remain challenging because of differences in model geometry, configuration, support arrangement, instrumentation, and the limited availability of closely matched test conditions.

\subsubsection{Experimental techniques}\label{subsubsec:exp_techniques}

While the specific findings of each campaign are discussed in later sections, a brief overview of the experimental techniques is provided here. Transonic buffet investigations have evolved from predominantly point-based diagnostics towards routine application of time-resolved, full-field optical techniques. Although these full-field optical techniques are not inherently new, they have now reached a level of technical maturity that enables their routine deployment in large-scale experiments, including the characterisation of complex buffet behaviour in the demanding environment of cryogenic high-Reynolds-number wind tunnels.

Conventional buffet detection relies on force-balance measurements, with onset often identified through breaks in lift or pitching-moment characteristics. A review of industrial buffet-onset criteria was provided by \citet{Breitenstein2023}. Local flow information is commonly obtained from steady pressure taps and unsteady pressure transducers (e.g.~Kulites) distributed across the aerodynamic surfaces. While pressure taps provide time-averaged pressure distributions and shock positions, unsteady sensors capture shock motion and pressure fluctuations suitable for spectral analysis. Deformation measurements obtained using strain gauges, photogrammetry, or optical tracking systems are also frequently employed to quantify static and dynamic aeroelastic effects and support the interpretation of aerodynamic loads and pressure distributions.

Surface flow patterns are frequently visualised using oil-flow techniques \citep{Jacquin2009,Sugioka2018,Sugioka2022}, which reveal time-averaged boundary-layer topology, including separation and reattachment lines. Because of their limited temporal response, oil-flow methods cannot capture rapidly evolving dynamics. For such applications, miniature tufts combined with computer-vision-based streamline reconstruction provide a simple means of visualising instantaneous flow structures and separation boundaries throughout the buffet cycle \citep{Qi2026}.

\begin{figure}%[]
  \centering
    \includegraphics[width=0.4\textwidth]{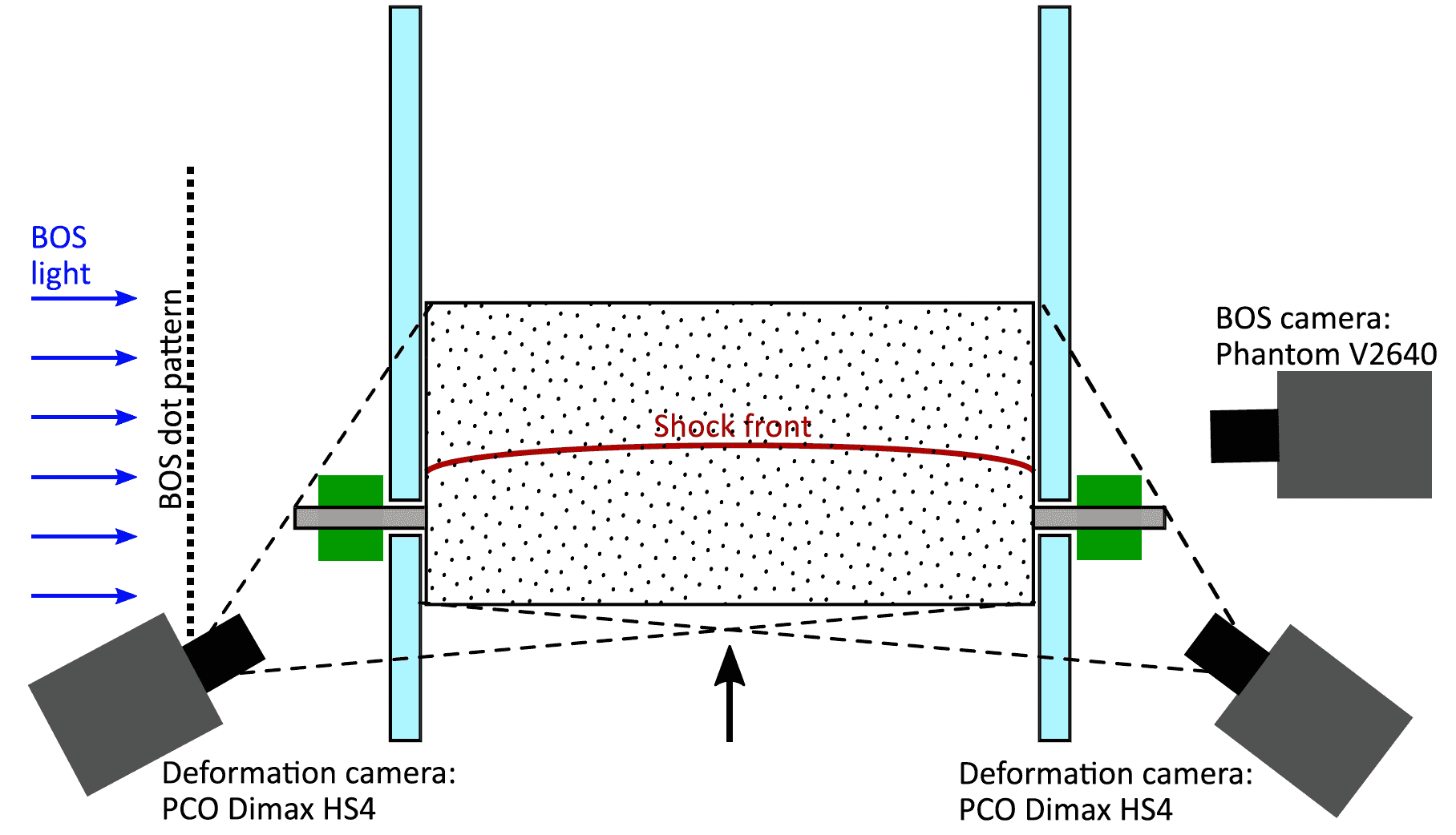} \hspace{0.5cm}
    \includegraphics[width=0.4\textwidth]{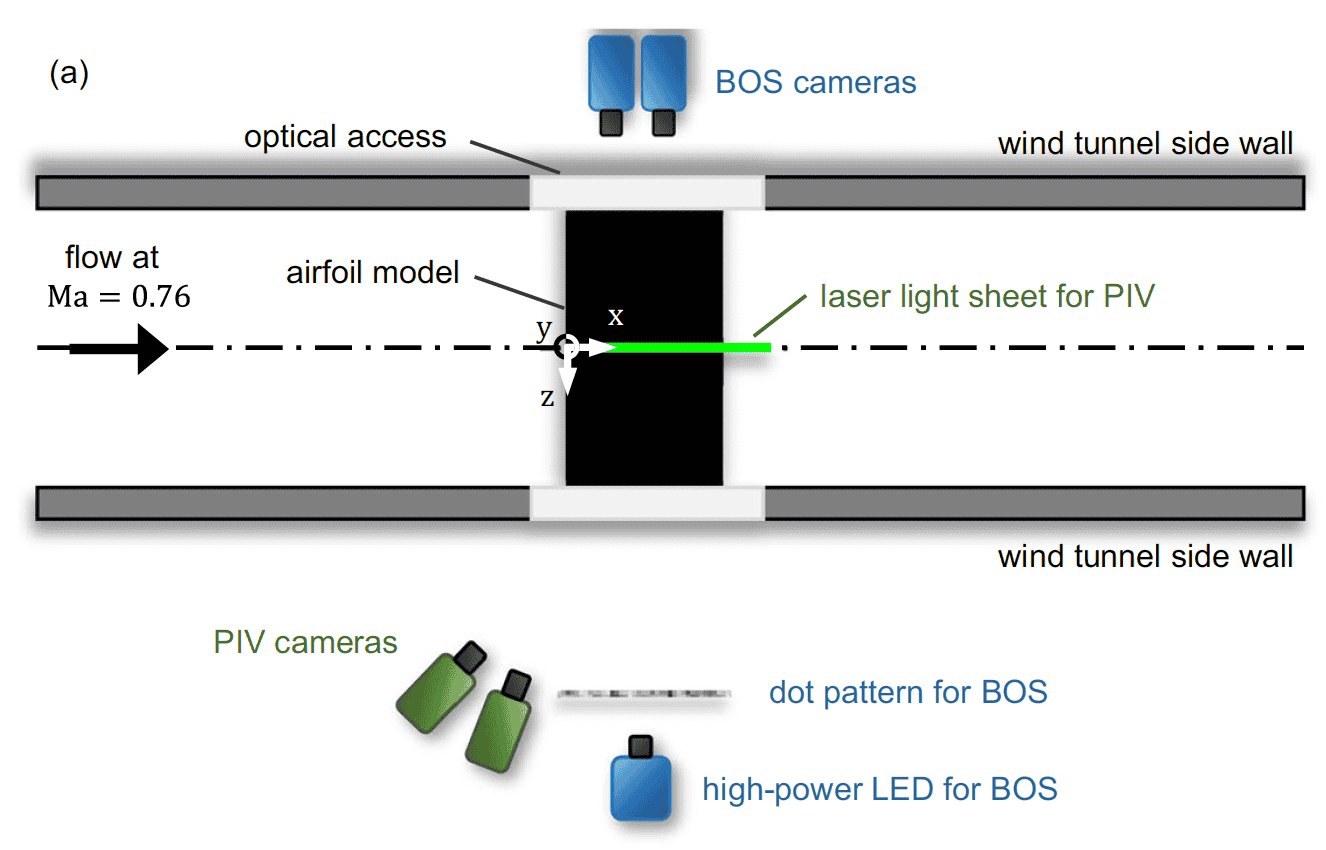}
    \caption{PIV \citep{Accorinti2022} and BOS \citep{Lagemann2024} setups on extruded aerofoil configurations.}
    \label{fig:extrudedwing_setup}
\end{figure}

\begin{figure}%[]
  \centering
    \includegraphics[width=0.655\textwidth]{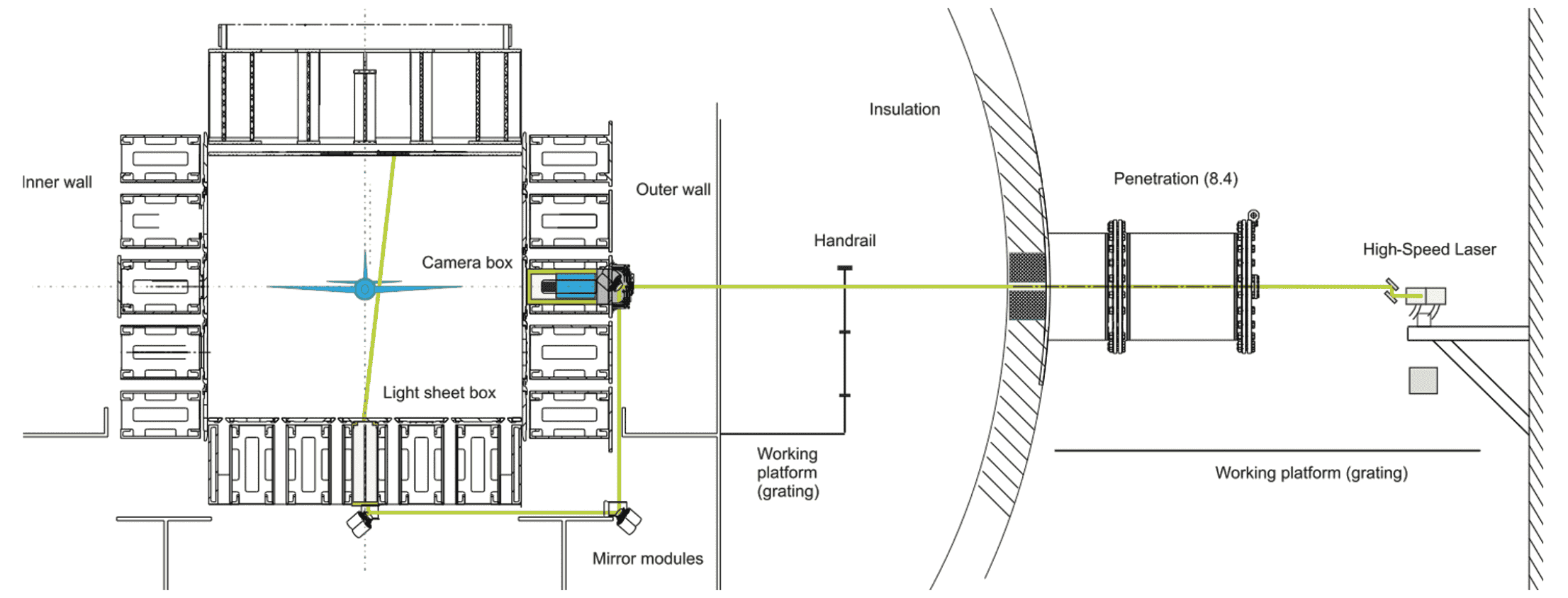}\hspace{0.5cm}
    \includegraphics[width=0.255\textwidth]{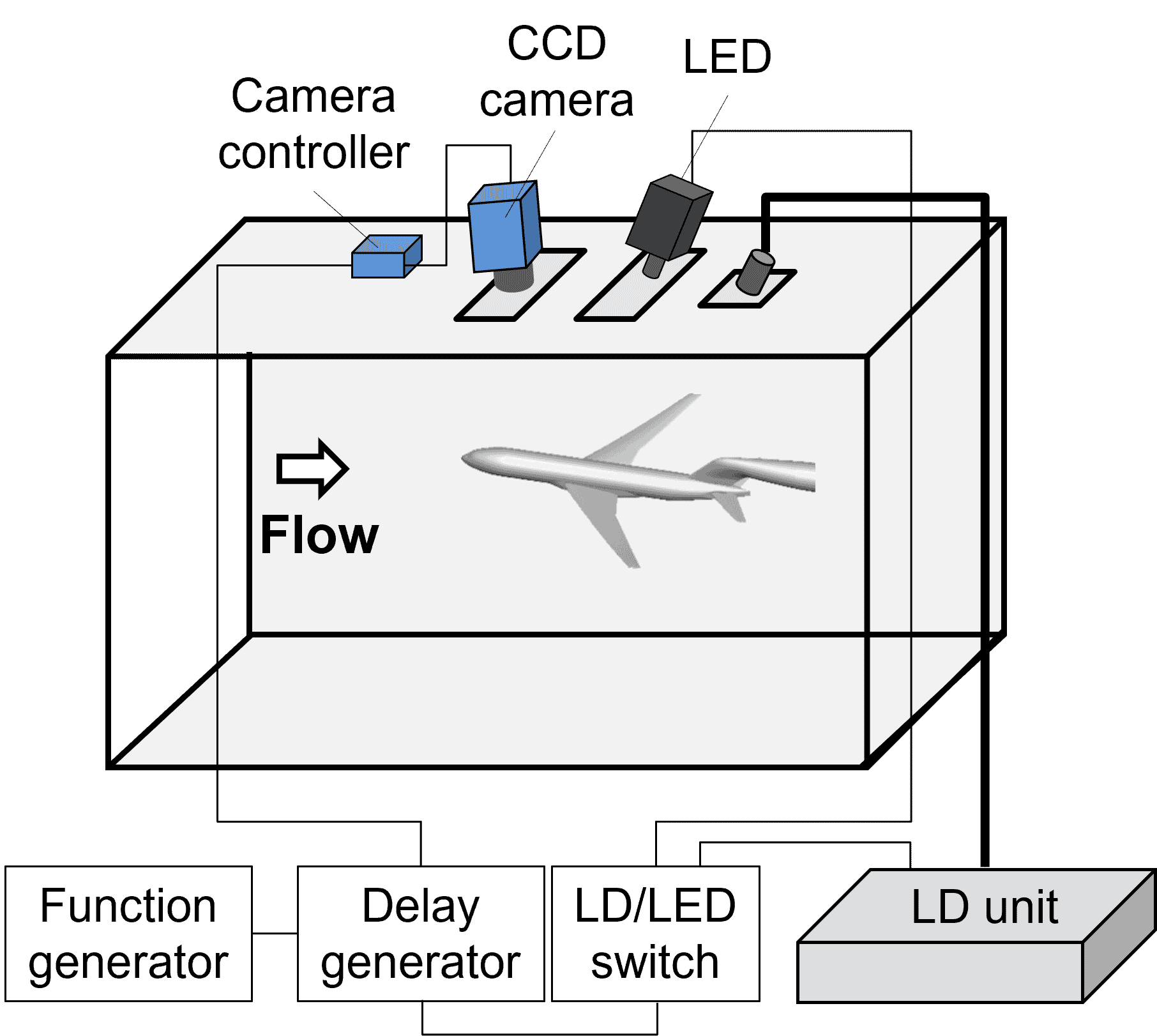}
    \caption{Cryogenic PIV setup in ETW \citep{Lutz2016,Konrath2018} and PSP/TSP setup in JAXA TWT1 \citep[\textcopyright{} IOP Publishing. Reproduced with permission. All rights reserved]{Sugioka2024}.}
    \label{fig:fullaircraft_setup}
    \vspace{-0.3cm}
\end{figure}

Beyond measurements performed directly on the model surface, advanced optical techniques provide non-intrusive, spatially resolved information on the surrounding flow field. The schlieren technique visualises density gradients and is particularly suited to tracking shock waves and expansion fans in transonic and supersonic flows. Two important variants of the technique are focusing schlieren and BOS. Focusing schlieren provides depth-resolved visualisation of the flow field \citep{Kouchi2016}, and a dual-layer implementation can simultaneously image two spanwise planes, revealing the 3D nature of buffet \citep{Fukumoto2023}. The BOS technique instead visualises density gradients by tracking the distortion of a background speckle pattern. It is effective when optical access is limited to a single side of the wind tunnel or when a top-down view of the wing is desired \citep{Accorinti2022, DAguanno2022}. 

While schlieren imaging visualises integrated density-gradient fields, LDV and PIV techniques directly measure fluid velocity. LDV captures velocity at a single point, whereas PIV uses pulsed laser sheets to illuminate tracer particles, capturing instantaneous velocity fields across an entire plane or volume. At ETW, time-resolved PIV measurements were performed under cryogenic conditions using specialised framing optimised exposure (FOX) charge-coupled device cameras~\citep{Lutz2016,Waldmann2023}, while a separate high-speed implementation was applied to measurements of the CRM wake~\citep{Konrath2018}. The FOX camera technology enables the acquisition of up to three laser-illuminated PIV images in rapid succession with microsecond-scale exposures for the first two frames, eliminating the long-exposure second frame of conventional double-shutter cameras and greatly improving measurements in bright environments \citep{Geisler2014,Geisler2017,Lutz2023}. More recently, extensive upgrades to the cryogenic PIV system enabled stereo-PIV and high-speed measurements at flight-relevant Mach and Reynolds numbers, demonstrating the capability of PIV under cryogenic conditions \citep{Bosbach2024}.

A significant leap forward in capability are PSP and TSP techniques, as they turn the entire surface of the wing into a high-resolution sensor \citep{Liu2021}. The wing is covered with a specialised paint containing probe molecules that absorb specific wavelengths from a light source, become excited, and then release energy by glowing. PSP and TSP rely on oxygen and thermal quenching, respectively, and visualise the pressure and temperature changes. By using fast-response binders, such as polymer/ceramic, and high-speed, high-resolution cameras, unsteady measurements can also be done through uPSP achieving kilohertz-range frequency resolution~\citep{Sugioka2018, Sugioka2022}. Since PSP relates pressure to the ratio of wind-off to wind-on light intensity, the wing deformation under heavy aerodynamic loads represents significant challenges for calibration. However, the luminescence lifetime (two-gate) method was found to be robust for buffet testing because it is independent of excitation light intensity variations and model deformation \citep{Bell2011,Sugioka2024}. Specialised paints and data reduction methods have also been developed for high-fidelity pressure mapping in cryogenic wind tunnels such as ETW \citep{Yorita2018,Yorita2024}. 

The physical setup of a wind-tunnel experiment varies drastically depending on whether the objective is to isolate fundamental 2D aerofoil physics or capture complex 3D aircraft aerodynamics. For extruded aerofoils, the model typically spans the entire width of the test section, requiring optical access through side or top wall windows (depending on the scope of the experiment). There is no universal setup and, depending on the facility, different configurations are needed, as shown in Figure~\ref{fig:extrudedwing_setup}. In contrast, full-aircraft configurations are mounted centrally in the tunnel (often on a rear-mounted sting or a bottom strut) distancing the regions of interest from the tunnel walls. This requires adjustments to the optical arrangements: PIV lasers and cameras must be mounted on complex external traversing rigs to project light sheets and capture images from multiple oblique angles, while PSP setups require wide-angle optical access from top, bottom, and side windows simultaneously to map the entire 3D geometry. As shown in Figure~\ref{fig:fullaircraft_setup}, additional challenges arise when wind-tunnel testing is conducted under cryogenic rather than ambient conditions.

\subsection{Numerical methods}\label{subsec:advances_numerical}

Advances over the past decade in the numerical simulation of transonic buffet can be broadly grouped into two complementary areas. The first concerns methods built on RANS-level flow modelling, for which much of the progress has been in global stability and resolvent analyses, adjoint formulations, and non-linear frequency-domain (or time spectral) tools. These methods extend the information that can be extracted from comparatively affordable RANS-based simulations and have enabled the analysis of realistic finite wings and full-aircraft configurations. The second area concerns scale-resolving methods, including hybrid RANS / large eddy simulations (LES), wall-modelled LES (WMLES) and wall-resolved LES (WRLES), and quasi-direct numerical simulations (qDNS). By explicitly computing an increased proportion of the turbulent scales, these higher-fidelity methods have been identified as a primary pathway to improve CFD predictions in unsteady, strongly separated flows~\citep{Spalart2015,Clark2025}.

As detailed by \citet{Fujii2025} in the context of industrial aeronautical flows, the need to move beyond RANS towards scale-resolving methods such as hybrid RANS/LES \citep{Spalart1997} and LES~\citep{Larsson2016,Bose2018} is clear. The accuracy of RANS models in the highly-separated boundary layers observed with off-design aerodynamic phenomena such as transonic buffet and stall is often poor. The concluding remarks of the previous review by \citet{Giannelis2017} state: ``\textit{the simulation of shock buffet through URANS becomes more so an art than a science. A demonstrable sensitivity to the selected turbulence model, numerical scheme and spatial and temporal discretisation exists in the literature. The successful reproduction of the transonic buffet phenomenon involves a complex interaction between these various simulation parameters}''. The developments reviewed below are motivated largely by this challenge, either by extracting additional physical insight from RANS-based solutions or by moving towards scale-resolving simulations that reduce reliance on turbulence-model assumptions.

It should be emphasised that the categorisation of fidelity is highly context-dependent. For instance, RANS-level aerodynamics is considered high-fidelity in multidisciplinary aeroelasticity, with a form of the inviscid governing equations (including linear potential flow aerodynamics) still an accepted task-dependent choice. Conversely, the use of a scale-resolving method does not by itself guarantee a reliable solution. Its accuracy remains dependent on factors including grid resolution, numerical dissipation, transition treatment, wall modelling and statistical convergence. Results at all levels of modelling should therefore be assessed on a case-by-case basis, supported by appropriate grid-refinement studies and numerical verification and validation.

\subsubsection{Analysis methods based on RANS-level modelling}
\label{sec:lowerRANS}

Starting with the RANS capability for global stability/resolvent analyses, that made it possible to explore complex aerospace systems at realistic flight Reynolds numbers at manageable cost, linearised frequency-domain (LFD) methods entered industrial simulation toolchains when such CFD based methods were routinely employed in computing the oscillatory aerodynamic derivatives useful in a loads and aeroelasticity context for external aerodynamics and aircraft applications~\citep{Lesoinne2001,Pechloff2006,Thormann2013,Jacobson2020}. 
An LFD solver computes the unsteady aerodynamic response to either structural forcing, applied through surface deformations resulting from rigid-body and elastic free-vibration mode shapes, or to a gust disturbance, usually modelled through field velocities imposed as mesh velocities. The essential building block is access to the Jacobian operator that is exact with respect to the spatial discretisation (including the turbulence model terms, without assuming frozen eddy viscosity~\citep{Reynolds1972,Crouch2007,Thormann2013}), either explicitly formed and stored in memory (often through hand-deriving and error-prone coding of the derivatives with respect to the state variables) or through matrix-free matrix-vector products enabled through (less accurate) finite differencing or (preferably) automatic differentiation. This philosophy is commonly referred to as the discrete (or first-discretise, then-linearise) approach~\citep{Newman1999}. Once the action of the Jacobian matrix onto an arbitrary vector is available, powerful preconditioned Krylov subspace methods~\citep{Saad2000}, akin to the linear equation solvers used in implicit time-steppers for converging the non-linear governing equations, make it possible to overcome the memory bottleneck of direct equation solvers and matrix factorisation. 
The requirement to solve a linear system of equations arises from the shift-invert spectral (or similar) transformation employed during the iterative eigenvalue search, often using either the implicitly restarted Arnoldi method~\citep{Sorensen1992} or the Krylov-Schur algorithm~\citep{Stewart2002}, to target a few selected, physically leading, interior eigenmodes. These developments were of numerical nature enabling such triglobal studies. The underlying limitation of modelling the flow physics is still linked to the choice of turbulence model to be able to reach the relevant high Reynolds numbers.

\begin{figure}%[]
  \centering
    \includegraphics[width=0.4\textwidth]{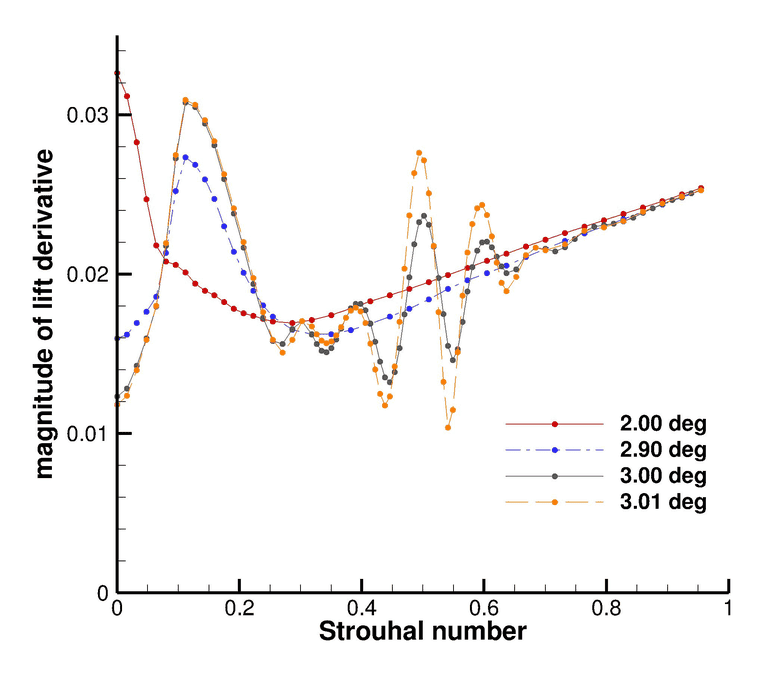}\hspace{0.02\textwidth}%
    \raisebox{0.13cm}{\includegraphics[width=0.38\textwidth]{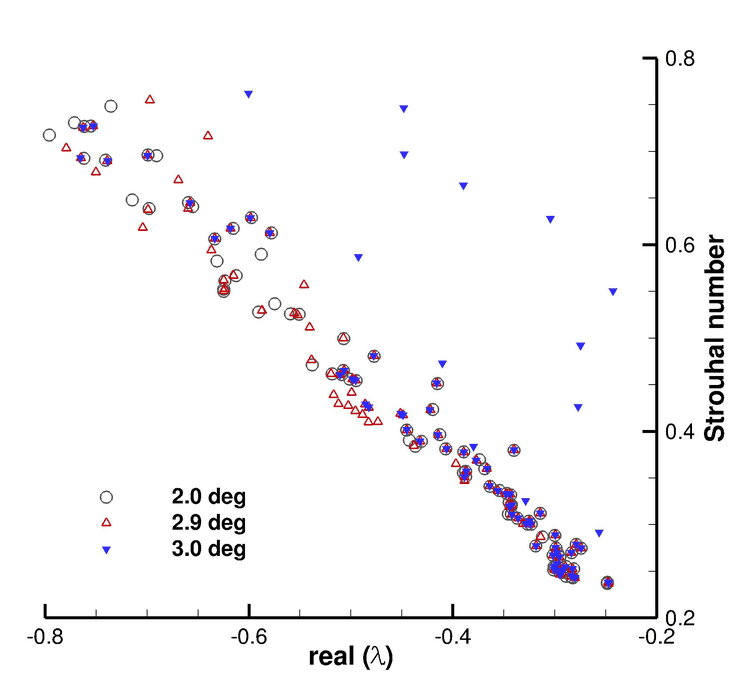}}
  \caption{Magnitude of frequency response function (left) and migration of eigenvalues (right) with increasing angle of attack for RBC12 configuration \citep{Timme2016}.}
  \label{fig:Timme2016}
\end{figure}

The various technology bricks, using a matrix-forming approach and a preconditioned iterative linear equation solver~\citep{Xu2016}, were initially demonstrated for the RBC12 case by~\cite{Timme2016}, contrasting the LFD response due to structural forcing with the triglobal stability results (see Figure~\ref{fig:Timme2016}). While \cite{Timme2016} did not present the spatial amplitudes (i.e.~eigenvector) of the identified modes, this was rectified by~\cite{Timme2019} revealing all the characteristic features of shock buffet on a wing. A more complete identification of the buffet dynamics on the CRM wing was later achieved by~\cite{Timme2020}. \cite{Houtman2023a} extended the CRM study through resolvent analysis, now also requiring the solution of the adjoint linear system, computing optimal forcing/response modes and associated energy gains, while \cite{Houtman2023} used the triglobal stability capability to achieve fluid-structure coupling on the same configuration with full span and modal structure. 
Revisiting the analysis by \cite{Timme2020} nearly a decade later, \cite{Edwards2026} reported significant performance gains driven by hardware and algorithmic advances. 
A similar, Jacobian-free strategy to solving the triglobal stability problem was presented by~\cite{Plante2022}, whereby the necessary product of the Jacobian matrix with a vector was approximated through residual evaluations and subsequent finite differencing. Arguably, a Jacobian-free implementation using automatic differentiation, as demonstrated by~\cite{Vevek2023}, is preferable. \cite{Sansica2023} chose an alternative solution approach for the triglobal primal eigenvalue problem by employing time-marching of the non-linear governing equations---this is in contrast to the more typical time-marching of the linearised form of the governing equations---to evaluate the Arnoldi vectors in the solution process. The time-stepping approach describes a (matrix) exponential spectral transformation. The chosen route allowed the use of an existing industry-grade flow solver without the need of lengthy code development to either linearise the existing discretised non-linear residual expressions or (in the continuous sense) to first linearise (and then discretise).

Meanwhile, besides the significant advances in triglobal stability studies within industrial CFD solvers applied to realistic aircraft cases, progress was also made in the tools available to bridge the knowledge gap between 2D aerofoil studies and 3D wings/aircraft, validating both. As mentioned in \S~\ref{sec:mode_classification}, a biglobal stability formulation assumes a span-uniform base flow that can include the effect of sweep angle through a non-zero spanwise velocity component, whereas the perturbations are 3D functions of space with two inhomogeneous spatial dimensions (describing the plane of the aerofoil) and extended periodically in the spanwise direction characterised by a given wavelength and corresponding wavenumber.  
The 2D proper aerofoil simulations can be considered a special case of biglobal analysis for zero spanwise velocity in the base flow and infinite spanwise wavelength in the perturbation field. \cite{Crouch2019}, \cite{Paladini2019b}, \cite{Plante2021} and \cite{Belyaev2022} all explored their respective implementations on unswept and swept infinite wings. Importantly, \cite{He2021} (and similarly \cite{Belyaev2022}), using their triglobal approach, demonstrated equivalence with the biglobal results, when using span-periodic boundary conditions for a finite-aspect-ratio geometry. While a wide range of (essentially continuous) wavenumbers can be analysed with the biglobal approach, triglobal analysis identifies
discrete modes from the continuous band with the possible wavenumbers dictated by the finite aspect ratio and associated integer numbers of buffet cells along the span. 

The RANS-level literature summarised so far has exclusively concentrated on the fully turbulent assumption which requires the coupling of the mean flow equations with a suitable turbulence model only. Then, the boundary layer is either turbulent from close to the leading-edge stagnation point (that is the production term in the turbulence model is active throughout) or a fixed transition location is user-specified (that is the production term in the turbulence model is typically deactivated upstream of the transition location). The latter scenario has been employed by e.g.~\citet{Szubert2016}, \citet{Garbaruk2021} and \cite{Moise2023}. The first and so far only global stability formulation based on a one-equation correlation-based transition model, coupled with the mean flow equations and a turbulence model, has been demonstrated in the work by \cite{Plath2024}. Therein, a modified $\gamma$ (intermittency) transition model, implemented in a high-order discontinuous Galerkin solver, was demonstrated on the laminar OALT25 aerofoil. Both global stability and resolvent methods were used to identify the aerofoil modes summarised in \S~\ref{sec:mode_classification}. In addition, the work discussed aeroelastic aspects from the interaction of dominant fluid modes with structural dynamics.

\begin{figure}%[]
  \centering
    \includegraphics[width=0.45\textwidth]{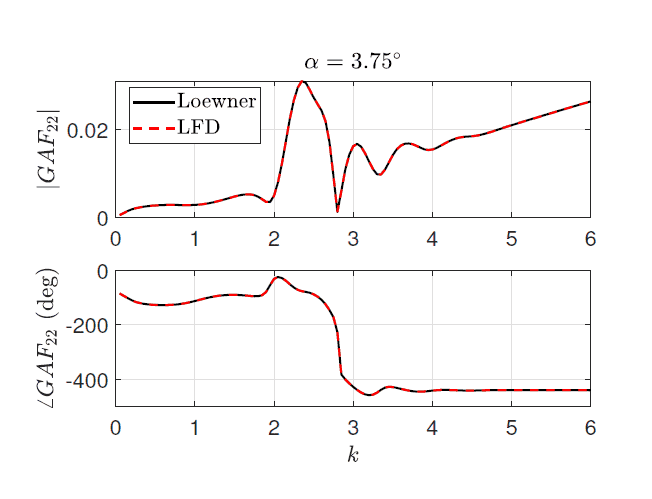}
    \includegraphics[width=0.40\textwidth]{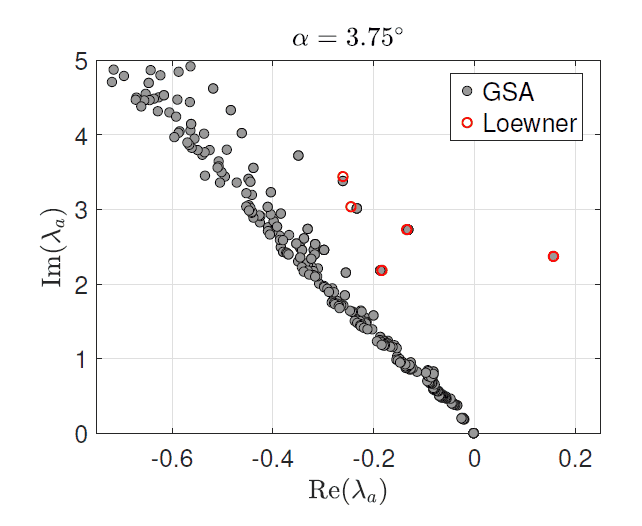}
    \caption{Eigenvalue computation through the Loewner state-space realisation, with reference to the GSA results by~\cite{Timme2020} \citep{Quero2026}.}
    \label{fig:Quero2026}
\end{figure}

It was pointed out earlier that \cite{Timme2016} inferred the emergence of weakly damped eigenmodes from LFD simulations, specifically forcing an aerodynamic response through some wing torsion mode. In essence this implies that the footprint of the global instability is contained in the LFD response. This is represented in Figure~\ref{fig:Timme2016} (left) showing the lift response as a function of Strouhal number for the RBC12 wing-body configuration in the vicinity of shock-buffet onset. The wiggles in the frequency response function emerging for angle of attack~$\alpha=3.0^\circ$ between Strouhal numbers $St=0.2$ and $0.8$ are characteristic of the wing buffet dynamics~\citep{Dandois2016}. 
\cite{Quero2026} made use of this observation to predict the global instability from a reduced-order representation through the Loewner realisation~\citep{Mayo2007,Quero2021}. The Loewner approach is more robust than classical rational-function approximations of aerodynamic transfer functions, as it does not require an \textit{a~priori} choice of pole locations. Particularly in the transonic regime, this makes it possible to represent aerodynamic instabilities through complex poles. Other methods, such as the autoregressive model with exogenous input~\citep{Zhang2007}, extensively applied in \S~\ref{subsec:aeroelasticity}, or the eigensystem realisation algorithm~\citep{Juang1985}, are similarly suitable albeit requiring data generation in the time domain. Studying the CRM test case, Figure~\ref{fig:Quero2026} (left) shows how the pitch-pitch generalised force (that is both excitation and force integration through the same pitch degree-of-freedom) can be accurately reproduced. The corresponding eigenspectrum presented in Figure~\ref{fig:Quero2026}~(right) is compared with the global stability results from \cite{Timme2020}. The leading modes are well captured. Once the Loewner state-space realisation of very small size compared with the full CFD problem is available, the cost of the eigenvalue extraction is insignificant. \cite{Quero2026} also demonstrated how the full spatial eigenvector can be recovered by employing a combined Loewner and POD procedure. Considering that computing each LFD sample that feeds the Loewner realisation costs approximately as much as computing an Arnoldi vector for the full-size GSA, little savings materialise. However, the real promise lies in the unified framework for flutter, gust and buffet analyses. LFD samples that are already routinely computed to generate the generalised aerodynamic forces required for flutter and gust analyses and certification~\citep{Weigold2017,Stanford2024} can be reused. It was further demonstrated that the method is robust with respect to both the choice of response signal used (varying inputs, varying outputs) and increment in frequency resolution.

Besides the inherent limitations of RANS-level turbulence modelling itself (further addressed in \S~\ref{subsec:RANS-level aerodynamics}), one caveat of GSA of transonic turbulent flow must be addressed: the existence of an unstable steady state as base flow about which linearisation is done which seems counter-intuitive. Various authors have discussed this concept in the past. \cite{Barkley2006} and \cite{Mittal2008} studied GSA for the wake dynamics of a 2D cylinder contrasting unstable steady-state base and time-averaged mean flows. In the vicinity of the critical condition for the onset of unsteadiness, the results agree. Beyond the onset condition, only the mean-flow GSA gives an eigenfrequency (with a marginal growth rate) that matches the shedding frequency of the non-linear limit cycle. \cite{Sipp2007} offered a counter-example, the open cavity, and criteria when GSA of the mean flow loses its physical meaning. Of course, strictly speaking the mean flow is not a solution of the instantaneous governing equations, and a suitably interpreted forcing term must be introduced to balance the equations. Indeed such forcing term naturally arises in the resolvent method~\citep{Trefethen1993,McKeon2010,Houtman2023a}.  A few numerical methods have been explored to converge to a steady-state solution. One of the most potent root-finding algorithms is the Newton-Raphson method, and strong implicit Newton-Krylov time-steppers employed in modern industrial CFD tools resemble an approximate Newton-Raphson method~\citep{Knoll2004}. \cite{Bagheri2009} employed the alternative selective frequency damping algorithm~\citep{Akervik2006} to converge their unstable jet in a cross flow to a steady state, for subsequent time-stepping triglobal stability investigation with their linearised Navier-Stokes operator. More relevant to our scope,~\cite{Crouch2007} showed that within a vicinity of the critical buffet condition, unstable steady states can be obtained. In fact, in their triglobal approach for finite wings, \cite{Timme2016} initially failed to show the migration of the leading wing buffet modes into the unstable half plane (see Figure~\ref{fig:Timme2016}~(right)), because convergence to such steady base flow was not achievable with the time-stepper available at the time, and \cite{Sartor2017} even used the non-convergence of the steady solution as an indicator of the presence of the shock-buffet instability. While the exact definition of vicinity to the critical condition remains vague~\citep{Mettot2014}, that is when the unstable steady base flow diverges too far from the time-averaged mean flow, the limitations of turbulence models for deeply separated unsteady flow requires caution, too.

The discrete direct/adjoint global linear stability and resolvent analyses share similarities with the adjoint formulation for gradient evaluation with respect to design parameters, specifically the essential access to the (transposed) Jacobian matrix or its multiplication with an arbitrary vector. The adjoint of the Jacobian matrix is derived from a suitable inner product and associated vector norm. Common choices for a fluid physical interpretation of the results are the volume-weighted, incompressible kinetic energy or Chu's compressible energy norms~\citep{Chu1965}. In its simplest form, the adjoint matrix is the transpose of the Jacobian matrix, equivalent to the Euclidean norm, often used in adjoint gradient-based design optimisation.
\cite{Petrocchi2022} explored the identification of the buffet boundary in the parameter space of Mach number and angle of attack on two aerofoil geometries (NACA~0012 and OAT15A) using the steady RANS equations with the $k-\omega$ shear-stress transport (SST) turbulence model~\citep{Menter1994}. The authors chose conventional buffet indicators based on integrated aerodynamic coefficients and computed their sensitivities (gradients) with respect to the same parameters through an adjoint formulation.  
Conventional buffet indicators~\citep{Lawson2016,Breitenstein2023}, such as the $\Delta \alpha=0.1^\circ$ method for the lift coefficient, the slope of the moment coefficient and trailing edge pressure divergence, for estimating the buffet boundary are, just like the separation based sensor by~\cite{Kenway2017}, of empirical/heuristic nature and lack first-principles rigour. Invoking the solution to the global stability eigenvalue problem and evaluating the eigenvalue sensitivity with respect to state and design variables offers a more rigorous route, initially to elucidating the underlying physics~\citep{Sartor2015,Paladini2019a} and ultimately to effect better aerodynamic design~\citep{Martinez-Cava2020,Kanchi2026}. \cite{Martinez-Cava2020} computed the sensitivity of the aerofoil buffet eigenvalue with respect to changes in the surface geometry. While the eigenvalue sensitivity, e.g.~effecting the growth rate and frequency of the mode, was not integrated into an automated optimisation process, hand-modifying the baseline geometries according to the sensitivities gave the expected alteration to the system dynamics. \cite{Kanchi2026} achieved such an integration into a shape optimisation process, utilising GSA as a buffet constraint, with a demonstration to optimise for a buffet-free OAT15A aerofoil. Using an unsteady adjoint formulation instead, \cite{Chen2022} performed aerofoil (NACA~0012 and OAT15A) shape optimisation to reduce lift fluctuations with constraints on average force coefficients and aerofoil thickness. Even though single-point optimisation was done, benefits over the wider buffet envelope were reported.

\begin{figure}%[]
  \centering
    \includegraphics[width=0.35\textwidth]{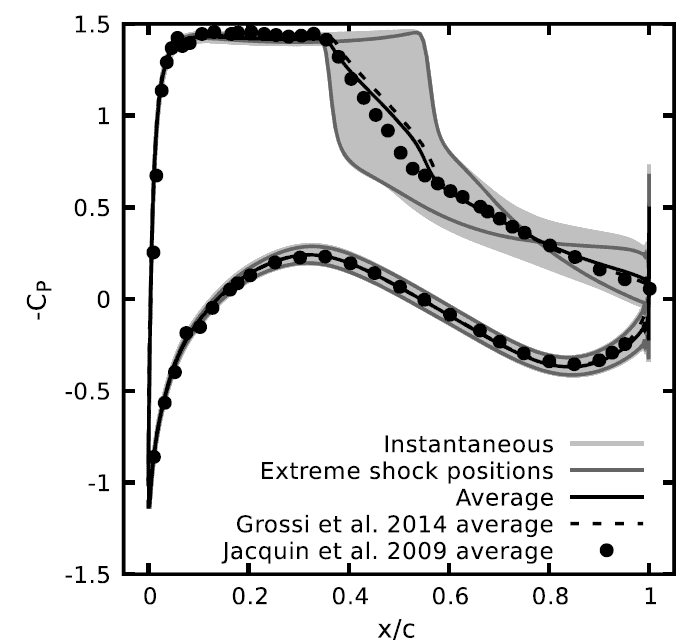}
    \includegraphics[width=0.355\textwidth]{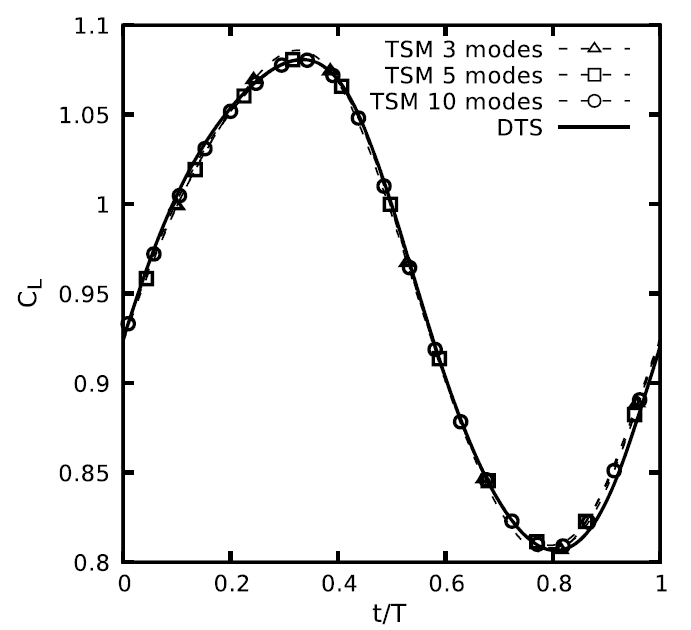}
    \caption{Time spectral method (TSM) and comparison with dual-time stepping (DTS) \citep{Plante2019}.}
    \label{fig:PlanteTSM}
\end{figure}

Methods based on a linearisation of the governing equations, normally through the first-discretise-then-linearise philosophy to ensure consistency between time-marching the non-linear discrete equations and the linearised results, when the amplitudes in the non-linear solution approach remain sufficiently small, are limited by exactly this amplitude restriction of infinitesimally small perturbations. When interest lies in the finite loads resulting from the buffet unsteadiness, the solution must be obtained from time-marching the non-linear governing equations through to the resulting limit cycle, which comes with a cost penalty. 
\citet{Plante2019} used a non-linear frequency domain method, alternately called the time spectral or harmonic balance method, to move beyond the dynamic amplitude limitation of the linearised tools, while reducing the computational burden of time-stepping methods. Investigating the 2D OAT15A aerofoil, the authors calculated the limit-cycle oscillation linked to the aerofoil buffet mode directly. %, with comparison to conventional time-marching. 
Figure~\ref{fig:PlanteTSM} demonstrates how a small number of harmonics can reproduce an integrated force coefficient very accurately, while accounting for the approximately 20\% chordwise shock excursions. Since the frequency of the fluid instability is not known \textit{a~priori}, a frequency update algorithm is required~\citep{McMullen2002,Gopinath2006,Ekici2011}. 
Similarly to \citet{Plante2019}, \cite{Petrocchi2023} used their harmonic balance solver to predict the non-linear buffet dynamics on two aerofoils (NACA~0012 and OAT15A), while identifying the buffet boundary, extending their earlier work on the adjoint sensitivity method~\citep{Petrocchi2022}. Rather than employing the RANS equations, the partially-averaged Navier-Stokes equations (combined with the $k-\omega$ SST model) were used. The results are similar, and the ability and accuracy in predicting the buffet boundary is decided by the intricacies of turbulence modelling. 

\begin{figure}%[]
  \centering
    \includegraphics[width=0.39\textwidth]{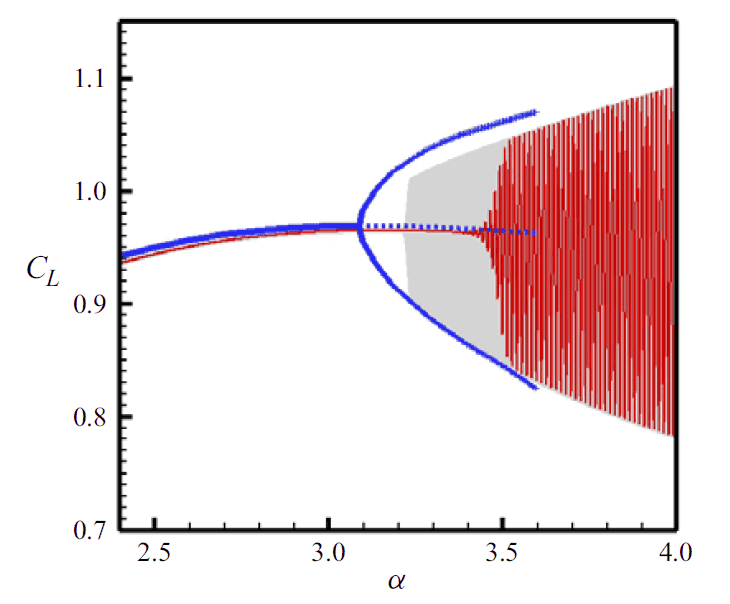}
    \caption{Lift coefficient for continuously pitched-up OAT15A aerofoil; grey signal has a ten times smaller pitch rate than red signal, and blue signal is from weakly non-linear analysis \citep[\textcopyright{} Boeing]{Crouch2024}.}
    \label{fig:CrouchLCO}
    \vspace{-0.3cm}
\end{figure}

Also seeking to extent earlier insights from GSA, \cite{Crouch2024} combined conventional URANS simulations, global stability results and weakly non-linear analysis (based on the Landau equation) to predict the amplitude envelope of the supercritical limit-cycle oscillations near the instability onset for two aerofoils (NACA~0012 and OAT15A). The Landau constant was found to be nearly invariant near onset for varying Mach numbers and angles of attack, and it can be obtained from a few URANS simulations or perturbation analysis. Figure~\ref{fig:CrouchLCO} shows the OAT15A aerofoil at Mach number $M=0.73$ undergoing a continuous pitch-up (e.g.~grey signal has a pitch rate of $0.0001^\circ$ per time unit). Instability onset is at angle of attack $\alpha\approx3.1^\circ$, beyond which the amplitude from weakly non-linear analysis agrees reasonably well with the reference URANS data. 

Looking ahead, while some of the research insights into shock buffet have already been tested within industrial simulation tools \citep{Timme2020,Sansica2023}, such industrial CFD solutions keep adopting the maturing academic simulation capability. For instance, the earlier mentioned LFD methods, a building block for global stability and resolvent analyses, are being applied to industrial use cases \citep{Weigold2017,Kumar2025}. Similarly, the adoption of discontinuous Galerkin methods (detailed in \S~\ref{sec:higherLESDNS}), besides finite-volume discretisation, combined with graphics processing units (GPU) computing power are being pursued by many organisations~\citep{Volpiani2024} to improve the fidelity and computational efficiency of industrial solvers. In essence, academic advancements in simulation capability and physical understanding continue to contribute to better aircraft design.

\subsubsection{Scale-resolving methods}
\label{sec:higherLESDNS}

\begin{figure}%[]
  \centering
    \includegraphics[width=0.4\textwidth]{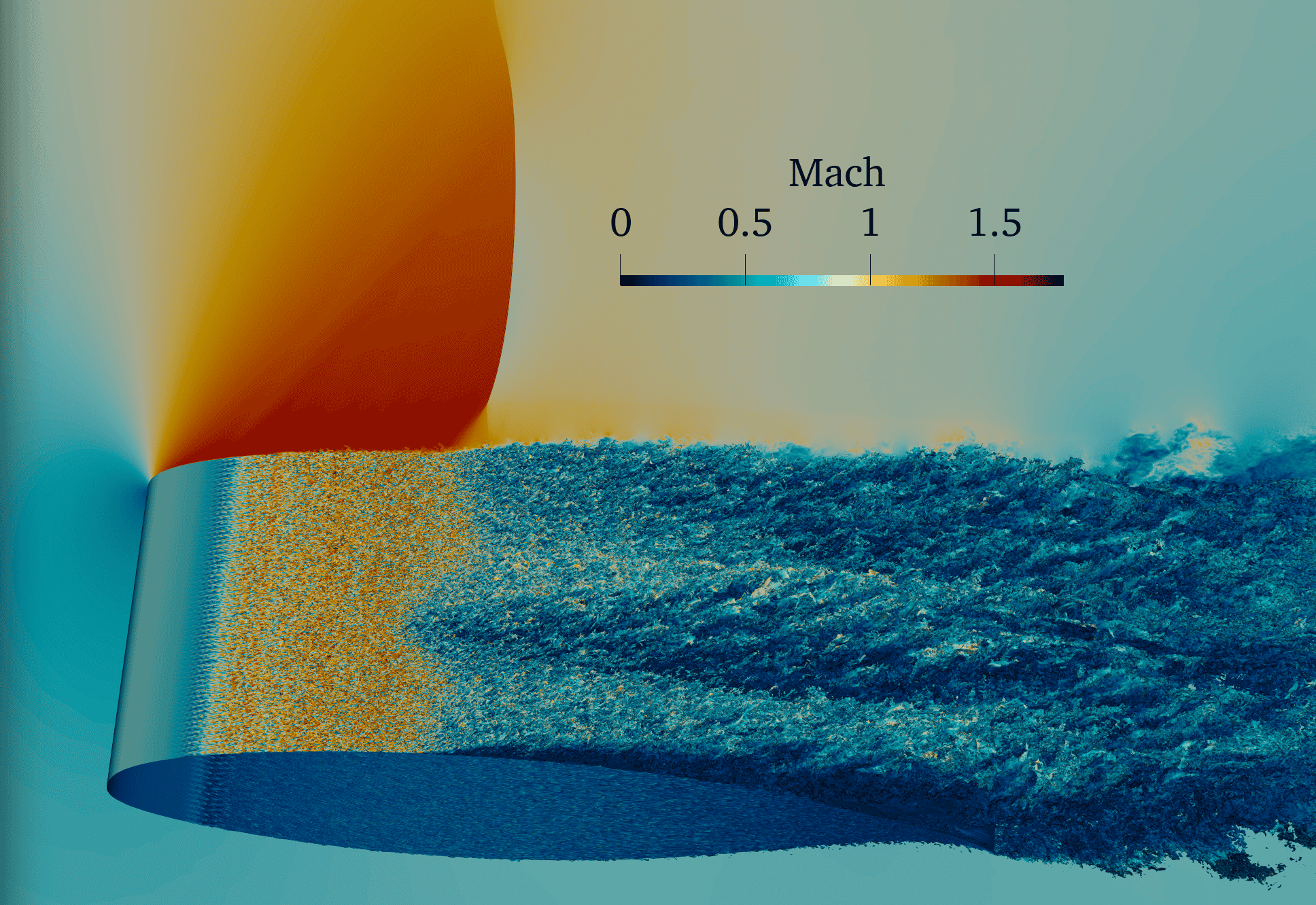}
    \hfill
    \includegraphics[width=0.495\textwidth]{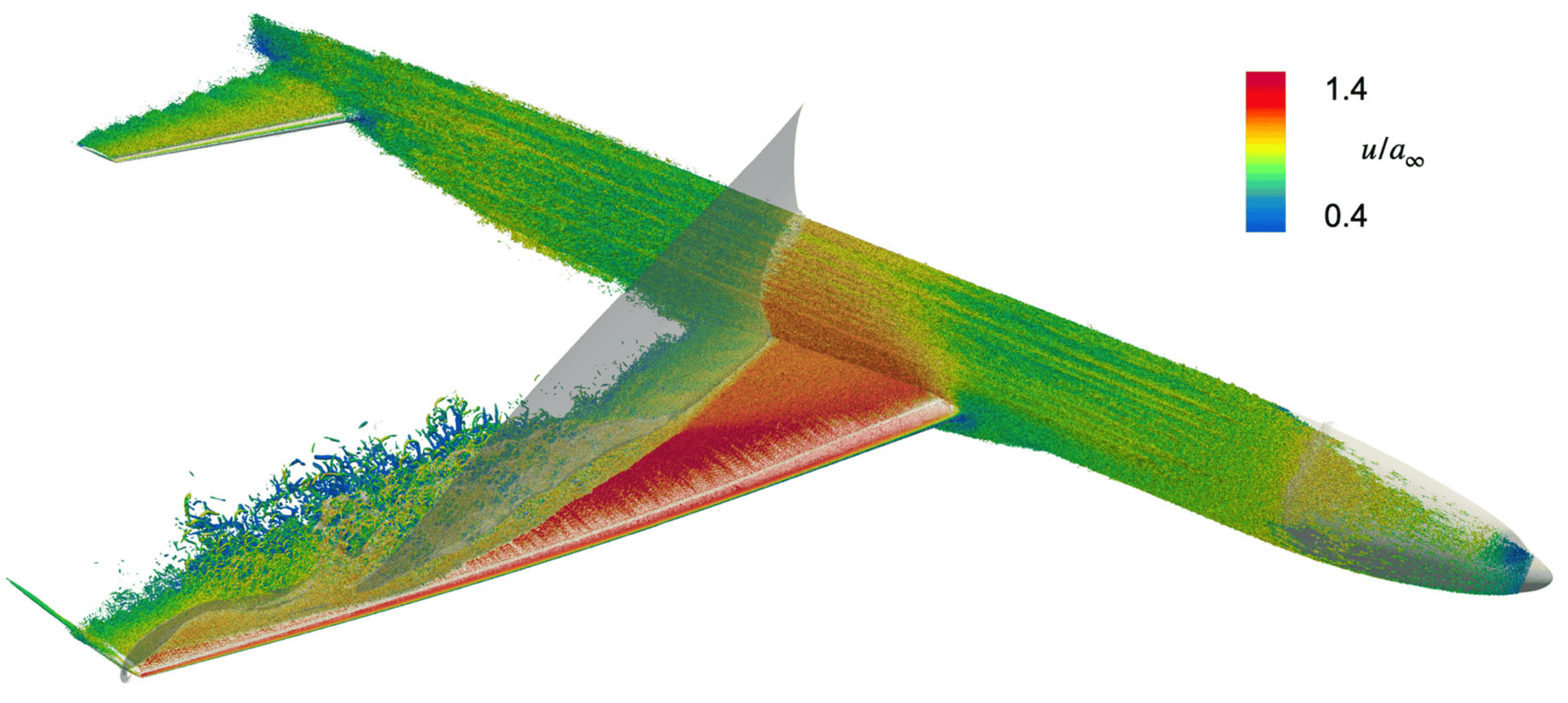}
    \caption{Examples of high-fidelity turbulence-resolving transonic buffet simulations: (left) implicit large-eddy wide-span aerofoil simulation on $8\times10^9$ cells with a 4th-order non-dissipative KEP scheme \citep{Lusher2026} and (right) wall-modelled large-eddy full aircraft simulation on $9\times10^9$ cells with a non-dissipative 2nd-order KEEP scheme \citep{Tamaki2024}. Hybrid upwind methods are used in both cases to capture shock waves.}
    \label{fig:ILES_WMLES}
\end{figure}

\begin{figure}%[]
   \centering
     \includegraphics[width=0.52\textwidth]{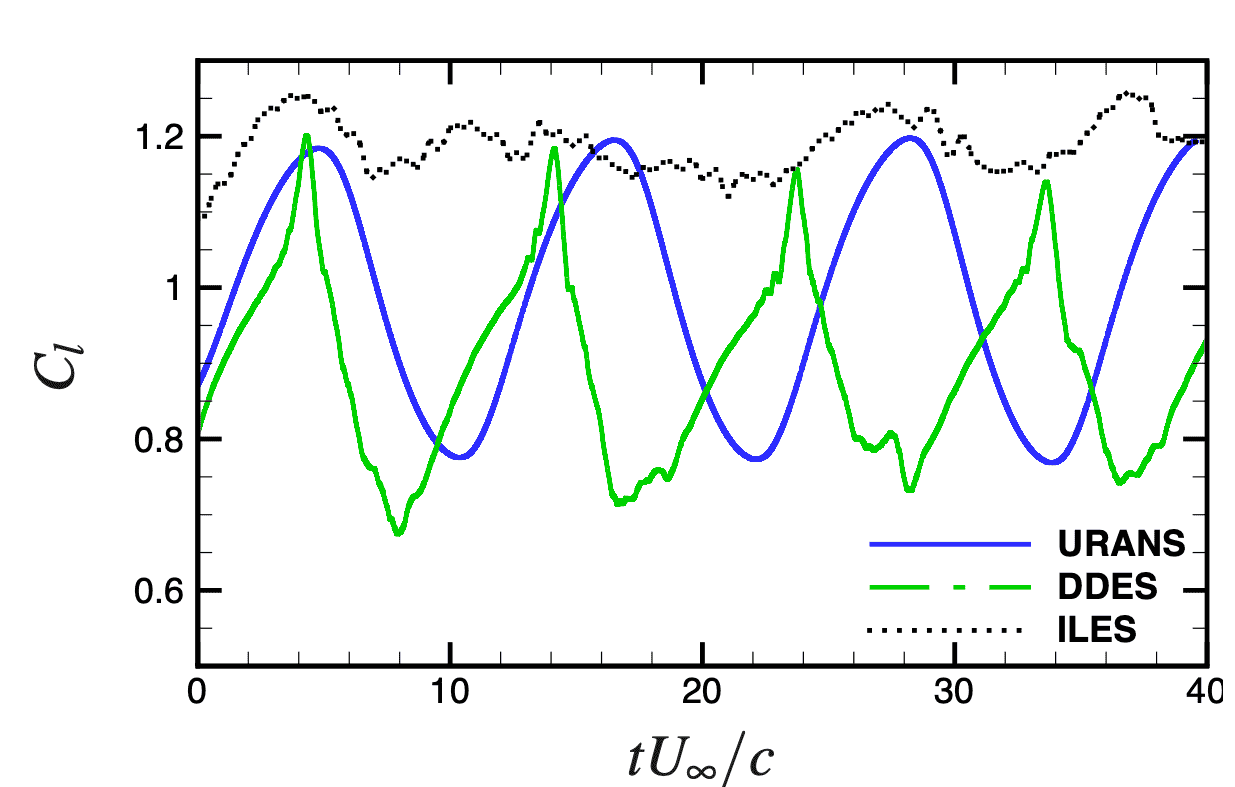}
     \includegraphics[width=0.42\textwidth]{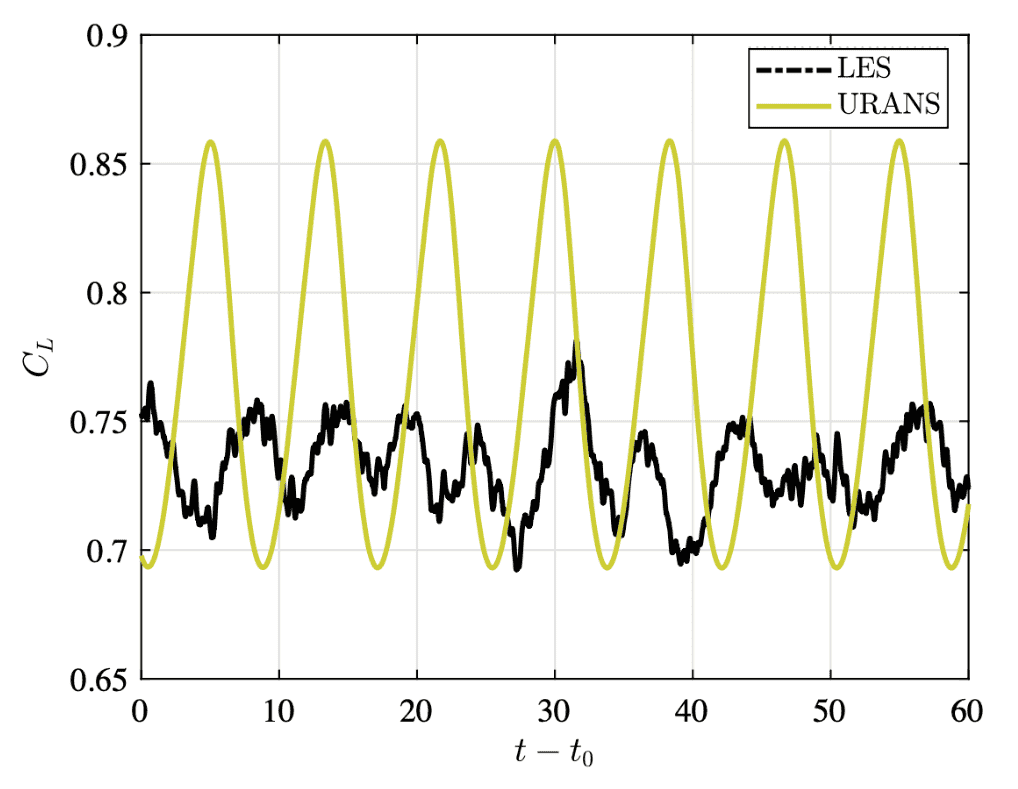}\\
     \caption{Comparison of numerical methodologies for 2D V2C aerofoil buffet, showing lift history predicted using different simulation fidelities: (left) URANS/DDES/ILES \citep{Memmolo2018}; (right) URANS/ILES \citep{Moise2023}.}\label{fig:URANS_vs_ILES}
     \vspace{-0.3cm}
\end{figure}

Over the past decade, computational aerodynamics has witnessed the widespread use of high-fidelity, scale-resolving simulations, particularly for aerofoils, corresponding to a progression up the hierarchy of aerodynamic models outlined by \citet{Sagaut2009}.
This trend has been made possible by improvements to the accuracy, resolution, and robustness of high-order numerical methods \citep{Johnsen2010}, including shock-capturing schemes \citep{Brehm2015, Lusher2021a,Hamzehloo2021}, low-dissipation kinetic energy and entropy preserving convective flux formulations \citep{Pirozzoli2010,Kuya2018,Coppola2019}, and discontinuous Galerkin (DG) and related flux-reconstruction methods \citep{Cockburn2000,Chapelier2024,Witherden2025}. Together, the maturation of these numerical approaches and the availability of GPU-accelerated CFD codes \citep{Bernardini2021,Lusher2021,Witherden2025} have enabled the application of scale-resolving simulations across a wide range of CFD problems \citep{Roccon2026}, including transonic buffet. Two prominent examples of such simulations at unprecedented scale (approximately $ 10^{10}$ cells) are shown in Figure~\ref{fig:ILES_WMLES}, illustrating applications to both aerofoil (left) and full-aircraft (right) configurations.
Further motivation for these advances is given in Figure~\ref{fig:URANS_vs_ILES}, which compares 2D aerofoil buffet results using URANS, hybrid RANS/LES and ILES methods~\citep{Memmolo2018,Moise2023}. The stark differences showcase the sensitivity of buffet predictions to the selected turbulence treatment, thereby motivating the continuing development of scale-resolving approaches.

Within the general class of scale-resolving methods, meanwhile, further distinction must be made between the different subclasses of methods available to CFD practitioners \citep{Sagaut2009} and their respective trade-offs in terms of solution accuracy and computational cost. \citet{Yang2021} showed that the overall cost of DNS, WRLES and WMLES for a spatially developing turbulent boundary layer scales with Reynolds number as approximately $Re^{2.91}$, $Re^{2.72}$ and $Re^{1.14}$, respectively. Although these estimates concern an idealised boundary layer, they demonstrate the substantial difference in Reynolds-number dependence between wall-resolved and wall-modelled approaches. In WMLES, the near-wall turbulent motions are represented through a wall model, while the computational mesh is intended to resolve the energetic motions in the outer boundary layer and separated flow. This substantially reduces the Reynolds-number dependence of the computational cost, but the accuracy remains sensitive to the wall treatment, near-wall grid resolution and exchange of information between the modelled and resolved regions \citep{Bose2018}. These issues are particularly important for transonic buffet, where shock-induced separation and intermittent reattachment directly influence the global unsteadiness.

Hybrid RANS/LES approaches restrict the use of RANS modelling to attached regions of the boundary layer and represent an effective and popular compromise with computational costs and grid requirements comparable to those of WMLES \citep{Bose2018,Salomone2022,Ren2022,Tullis2024}. As reviewed by \citet{Spalart2009}, widely used variants of the hybrid RANS/LES subclass, include detached-eddy simulation (DES) \citep{Spalart1997}, delayed DES (DDES) \citep{Spalart2006}, and improved DDES \citep{Shur2008}. More recent variants include zonal DES (ZDES) mode~2 \citep{Deck2012}, and the revised ZDES mode~2 formulation introduced by \citet{Deck2020}. For instance, DDES shields attached boundary layers from an unintended transition to LES mode, while ZDES mode~2 combines this protection with a zonal treatment of the RANS and LES regions. All of these variants have been applied to shock buffet. The revised ZDES mode~2 (2020) formulation has been applied to transonic buffet over both aerofoils~\citep{Renard2020} and finite wings \citep{Sartor2021}, improving agreement with experimental measurements relative to the corresponding URANS predictions.
At present, it remains unclear which scale-resolving approach will ultimately provide the most effective balance of accuracy, robustness and computational cost beyond the RANS capability for challenging industrial aircraft configurations. % with significant flow separation and geometrical complexity.

The increased efficiency of GPU-based hardware can help offset the substantially higher computational cost of scale-resolving methods over direct application of RANS models \citep{Wissink2026}. \citet{Roccon2026} reviewed the impact that GPUs have had across a wide range of CFD applications and flow regimes. In particular, attention was drawn to the large number of open-source GPU-compatible codes and libraries \citep{Bernardini2021, Lusher2021,Witherden2025} that had been released to the community to meet the challenges associated with new computational architectures and the need for hardware vendor agnostic implementations \citep{Reguly2020} and sustainable software practices to maximise scientific output. There exist various examples of buffet studies that utilised GPU-accelerated simulations \citep{CuongNguyen2022,Lusher2024,Lusher2025,Lusher2025a,Lusher2026a,Lusher2026,Goc2025,Feldner2026,Soranna2026}. The adoption of GPUs has also coincided with the development of reduced/mixed floating-point precision arithmetic techniques in scientific computing \citep{Kashi2026} that can further improve computational efficiency %for turbulence/CFD simulations
\citep{Siklosi2026,Karp2026, Lusher2026b}. The associated reductions in runtime and memory overhead have been identified %by the CFD Vision 2030 study 
as an important area to advance future research \citep{Wissink2026}, but to date have not yet been widely applied to buffet in the literature.

\begin{figure}%[]
  \centering
    \includegraphics[width=0.8\textwidth]{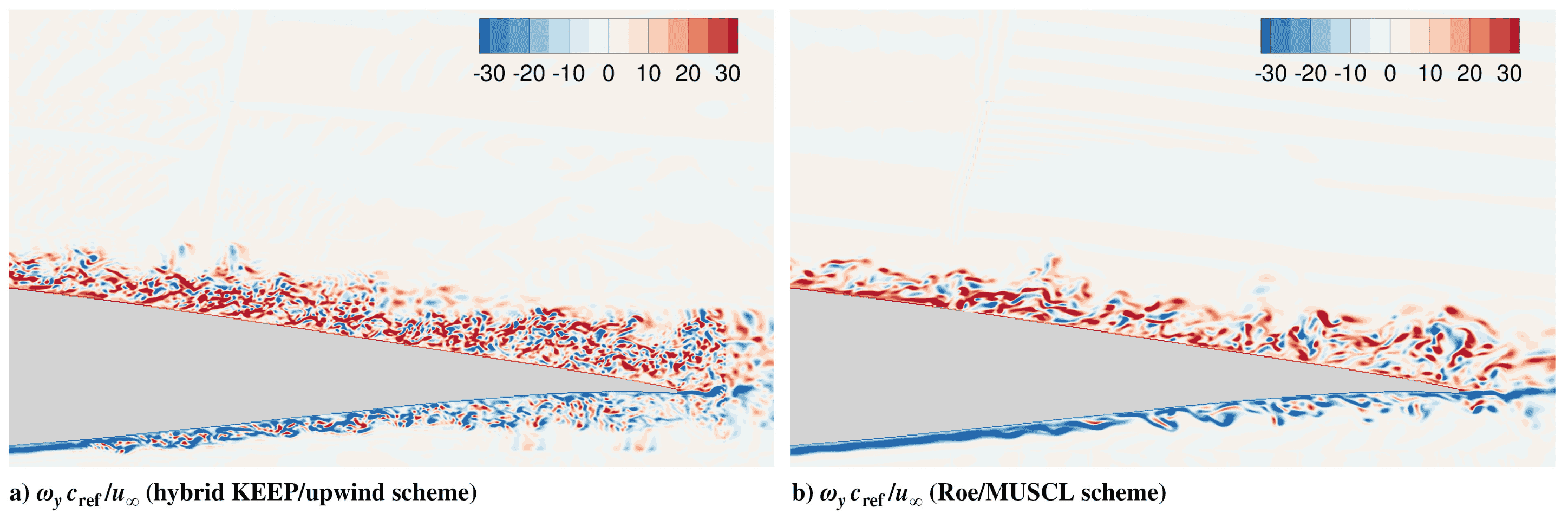}
    \caption{Improved spatial resolution of turbulence from low-dissipation schemes such as hybrid upwind/KEEP compared to conventional dissipative upwind schemes, showing CRM full-aircraft buffet WMLES of \cite{Tamaki2024}.}\label{fig:Tamaki2024_KEEP}
    \vspace{-0.3cm}
\end{figure}

Beyond advances in hardware and software architectures, there have also been clear improvements in the numerical methods used in high-fidelity simulations. 
A wide range of novel methods are now being applied to scale-resolving simulations featuring shock waves and turbulence, including high-order finite-differences, flux reconstruction, and modal and spectral-element DG schemes, paired with a variety of techniques used to suppress numerical oscillations around discontinuities \citep{Chapelier2024}. The use of kinetic-energy-preserving (KEP) \citep{Pirozzoli2010,Coppola2019} and kinetic-energy- and entropy-preserving (KEEP) split schemes \citep{Kuya2018} has become increasingly common in such compressible flow simulations because of their enhanced non-linear robustness and low numerical dissipation compared to conventional upwind methods. Figure~\ref{fig:Tamaki2024_KEEP} shows a scheme comparison of vorticity contours within the turbulent boundary layer from the full-aircraft WMLES buffet study of \citet{Tamaki2024}. The low-dissipation scheme shows improved resolution of small-scale turbulent structures and a considerably earlier transition of the boundary layer on the pressure side of the wing. The use of such low/non-dissipative convective operators has been shown to result in a reduction of up to an order of magnitude in the required mesh cell counts in aircraft applications compared to conventional upwind methods \citep{Fujii2025}. 

Turning to notable milestones of scale-resolving turbulent aerofoil buffet simulations, \citet{Fukushima2018} carried out one of the first WMLES studies using an equilibrium wall model. An OAT15A profile with narrow spanwise extent $(A\!R = 0.065)$ was considered at Reynolds number $Re=3\times10^6$, to match the experimental conditions of \citet{Jacquin2009} on the same profile. The study utilised $440\times10^6$ grid points with 24 points across the boundary layer. Results were shown for two Mach numbers (at fixed angle of attack $\alpha=3.5^\circ$) corresponding to both pre- and post-onset conditions. Based on LES cost estimates of \citet{Choi2012}, the WMLES approach was said to be $35$ times cheaper than a WRLES, but $10^4$ times more expensive than ZDES. As a result, the statistics collection time was limited to only two periods of the low-frequency buffet oscillation. The WMLES approach successfully matched the buffet frequency and Mach number onset criteria from the experiments. Average and root mean square (RMS) pressure coefficient distributions and streamwise boundary layer profiles were not well captured, citing differences due to the side-wall effect in the experiments. Follow-up studies by \citet{Iwatani2022,Iwatani2023} presented WRLES on the same profile and flow conditions, with better agreement observed with respect to experimental data than in the earlier WMLES. Although the $728\times10^6$ total cell count of the mesh was only $1.65$ times larger than in the WMLES case, the time-step required by the WRLES was an order of magnitude smaller, greatly increasing the computational cost.

% discussion of ILES/DNS
Despite the advances in simulation capability, DNS of the Navier-Stokes equations, explicitly resolving all time- and length-scales of turbulence on the computational mesh, is still prohibitively expensive on most configurations. The use of DNS has been limited to, for example, studies of 2D buffet on very narrow aspect ratio $(A\!R = 0.05)$ %, for aerofoil chord length $c$ and spanwise domain length $L_z$) 
span-periodic aerofoils under moderate Reynolds-number conditions \citep{Zauner2019}. Compared to strict DNS, wall-resolved implicit LES (ILES) \citep{Grinstein2007} (often referred to as quasi- or under-resolved-DNS (QDNS/UDNS)) has been applied much more widely in buffet on aerofoils \citep{Memmolo2018,Zauner2020,Zauner2020a,Zauner2023,Degregori2021,Moise2022,Moise2023,Moise2024,CuongNguyen2022,Lusher2023,Lusher2024,Lusher2025,Lusher2026,Lusher2026a}. In ILES, numerical dissipation from upwind numerical schemes and/or high-order spatial filters is used in place of an explicit sub-grid scale model to close the dissipation of the smallest eddies not explicitly resolved on the computational mesh \citep{Grinstein2007}. While the ILES grid requirements are slightly relaxed compared to DNS, they are still significantly higher in resolution than those used for WMLES or hybrid RANS/LES approaches. As an example, the $A\!R=3$ span-periodic aerofoil ILES ($8\times10^9$ cells, 4th-order KEP scheme \citep{Lusher2025,Lusher2026}) and full-aircraft WMLES ($9\times10^9$ cells, 2nd-order KEEP scheme \citep{Tamaki2024}) cases shown in Figure~\ref{fig:ILES_WMLES} have comparable cell counts, despite the much simpler geometric complexity and lower chord Reynolds number in the case of the aerofoil.

Techniques such as spectral error indicators \citep{Jacobs2018} have been used for ILES of buffet on aerofoils to identify under-resolved regions of the mesh that require a targeted application of dissipative filters \citep{Zauner2020a}. For the ILES studies of aerofoil buffet available in the literature, the main differentiators in terms of computational cost have been the Reynolds number (which largely dictates the required mesh resolution), and the selected spanwise width of the aerofoil. The latter of which determines whether only 2D buffet \citep{CuongNguyen2022,Moise2022,Moise2023,Zauner2023,Lusher2024} or 2D/3D buffet \citep{Lusher2025,Lusher2026} can be captured. The spanwise wavelength ($\lambda/c \sim 1$ to $1.5$) of the leading 3D buffet modes \citep{Paladini2019b,He2021} is more than an order of magnitude larger than the domain widths typically used in ILES studies on span-periodic aerofoils. The combination of large aspect ratios and the spanwise mesh resolution requirements of ILES make high-fidelity simulations of 3D buffet vastly more expensive than comparable fidelity 2D buffet studies on very narrow domains.

\begin{figure}%[]
  \centering
    \includegraphics[width=0.8\textwidth]{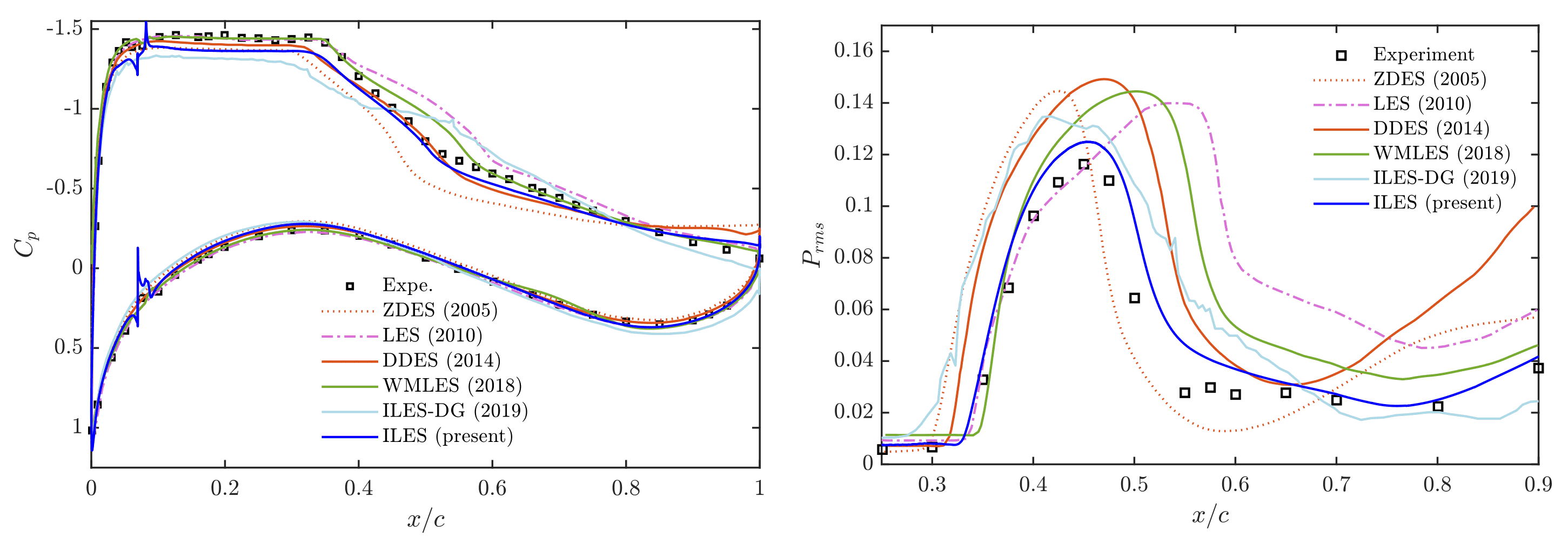}
    \caption{Numerical predictions from various methods on the OAT15A aerofoil, showing average pressure coefficient and RMS pressure, compared to experimental data of \citet{Jacquin2009}. The ILES (blue) is tripped to turbulence at $x/c = 0.07$ on both sides of the aerofoil \citep[reprinted by permission of the American Institute of Aeronautics and Astronautics, Inc.]{CuongNguyen2022}.}\label{fig:Nyugen2022_DG}
\end{figure}

While the majority of the aforementioned scale-resolving aerofoil simulations to date have utilised structured meshes due to their high accuracy and relatively simple mesh generation procedures, high-order DG and flux reconstruction methods on unstructured meshes have seen increasing use in the past few years~\citep{Fukushima2024}. \citet{CuongNguyen2022} demonstrated the ability of high-order DG to simulate buffet on a narrow OAT15A profile at $Re=3\times10^6$ using scale-resolving ILES on GPUs. %Other applications of high-order DG schemes include \cite{Blind2024} and \citet{Feldner2026}, for tandem and single aerofoil OAT15A configurations, respectively. 
The study employed approximately $30\times10^6$ nodes, although this count is not directly comparable with the finite-volume cell count of the WMLES performed by, for instance, \citet{Fukushima2018}, since each high-order DG element contains multiple solution points and therefore carries substantially more degrees-of-freedom. % than a single finite-volume cell. 
The study reproduced the 2D buffet mode and obtained improved agreement with experimental pressure distributions and boundary-layer profiles relative to the previously reported results (Figure~\ref{fig:Nyugen2022_DG}). The `LES' result in this figure refers to the earlier hybrid RANS/LES of \citet{Garnier2010}. It is clear from these results that even within the category of scale-resolving methods, there is a large spread of predictive capability, simulation fidelity, and cost across hybrid RANS/LES, WMLES, WRLES and under-resolved DNS approaches. A clear distinction must be made between them when considering the relative accuracy and efficacy of these methods in numerical studies of buffet.

%In addition to conventional scale-resolving Navier-Stokes solvers, 
Shock buffet has also been investigated using the lattice Boltzmann method~\citep{Aidun2010}, in which fluid motion is obtained from the evolution of particle distribution functions on a discrete lattice. Unlike Navier-Stokes methods, which discretise the governing equations for macroscopic flow variables, the lattice Boltzmann method recovers density, velocity, and pressure from these particle distributions. Its local formulation suits parallel computing and complex geometries. \citet{Ribeiro2017} simulated buffet on the OAT15A aerofoil and the CRM wing, obtaining good agreement with experiment. The method is not inherently more accurate than Navier-Stokes solvers; its potential advantages arise from low numerical dissipation and dispersion, which can preserve resolved unsteady turbulence and aeroacoustic fluctuations. These benefits depend on the lattice, collision model, grid resolution, and shock-capturing treatment, particularly for compressible transonic flows.

% outlook to full aircraft 
Looking ahead, one of the outstanding grand challenges in transonic aerodynamics is the reliable and routine application of scale-resolving simulations to full-aircraft configurations. An early example of progress towards this goal in the context of shock buffet \citep{Ghate2021} performed WMLES on both wing-only and full-aircraft CRM geometries, using structured overset curvilinear meshes. Experimental results were compared to numerical solutions from RANS, DDES, and WMLES.
Differences between RANS and WMLES were found to be of a similar order to differences between two RANS turbulence models, and it was concluded that higher WMLES grid resolution was needed to better resolve the SBLI (e.g.~$682\times10^6$ cells were used for the full aircraft). \cite{Goc2025} meanwhile presented a study scrutinising various simulation requirements %, such as meshing approach, geometric details, mounting systems, and laminar to turbulent transition forcing by cylindrical tripping dots
with the aim of achieving viable LES-based buffet predictions on the full-aircraft CRM case. % at Mach number $M=0.85$ and Reynolds number $Re=5\times 10^6$. 
Their spatially second-order explicit finite-volume GPU-accelerated %charLES 
code was applied on unstructured meshes with a physics-based turbulence modelling approach consisting of dynamic Smagorinsky sub-grid scale and equilibrium wall models. Issues included sensitivities in the tripping of the boundary layer and non-monotonic grid convergence strongly dependent on grid topology. Ultimately, the authors concluded that the observed intensity of unsteadiness in their simulations did not suggest buffet had been established. While not quite reaching the goal of reproducing active buffet on the wing, this valuable work presented a detailed account on what is required towards that target.
Another important technical milestone was the full-aircraft CRM demonstration by \citet{Tamaki2024} %in the FFVHC-ACE solver 
using WMLES on Cartesian-based meshes of up to $9\times10^9$ cells (Figure~\ref{fig:ILES_WMLES}). The validity of the method was demonstrated with reasonable agreement to experimental data provided by \citet{Sugioka2018} and the ability of WMLES to capture the 3D buffet-cell instability was confirmed. A follow-up study \citep{Maeyama2026} expanded on the initial demonstration to consider buffet-onset criteria across five angles of attack. Reasonable agreement with the experiments was obtained albeit significant grid dependence, especially at higher angles of attack. Qualitative agreement with experimental PSP data was similarly mixed, suggesting that more work is needed with WMLES before it is mature enough to provide accurate reproduction of the experimental flow fields. 

Although full-aircraft scale-resolving simulations are promising and technically impressive, most studies, especially those performing parameter sweeps, still rely on lower-fidelity RANS methods, and this will likely continue in the near future. Meanwhile, high-fidelity methods are routinely applied to aerofoil buffet and will continue to see increasing use across a wider range of Reynolds numbers and flow configurations. The large volumes of unsteady data from scale-resolving simulations motivate the need for effective data-driven tools to extract physical insight. 

\subsection{Data-driven analysis and modal decompositions}
\label{subsubsec:advances_analysis_tools}

In the terminology of~\cite{Taira2017}, the previous section relates to operator-based approaches. In contrast, data-driven techniques whereby insights are obtained directly from data generated either through experimental testing or numerical simulation (or both), have become ubiquitous. Such data-driven approaches generally do not assume prior knowledge of the governing equations. Instead, they operate directly on a series of time-evolving realisations (commonly referred to as `snapshots') of the system under consideration. These \textit{a~posteriori} realisations are processed to extract fundamental properties and insights about the underlying dynamical system. 
Depending on the primary objective, data-driven methods can be employed to characterise dominant modes, uncover coherent structures, construct low-dimensional representations, or build black-box predictive models. Consequently, strict boundaries between data-driven modal analysis tools, ROM techniques, and prediction frameworks are often blurred.

The most widely used modal decomposition techniques are arguably spectral POD (SPOD) \citep{Towne2018} and DMD \citep{Schmid2010}. Within the broader and rapidly evolving field of machine learning \citep{Brunton2020,Taira2025}, these methods may be viewed as forms of unsupervised learning. However, their widespread adoption and established role in data-driven analysis have elevated them beyond this classification, making them fundamental tools in modern fluid dynamics research. Similarly, although a comprehensive review of machine-learning methodologies lies beyond the scope of the present work, an overview of their application to shock buffet, prominently deep learning aspects, including their use for prediction, optimisation, and control, is provided in~\S~\ref{sec:machine_learning}. The aim of this section is instead the introduction of the underlying principles of SPOD and DMD, highlighting their principal characteristics while discussing key developments and applications in the context of shock buffet.

Originating from classical POD~\citep{Berkooz1993}, SPOD addresses one of its key limitations. Classical POD seeks an energy-optimal set of spatial modes, identifying the structures that contain the largest fraction of the energy. However, because classical POD is performed directly on time-domain data, individual modes may contain contributions from multiple frequencies and distinct physical mechanisms, which can hinder the interpretation of complex unsteady phenomena. Instead, SPOD formulates the decomposition in the frequency domain. The resulting modes remain optimal in an energetic sense, but are associated with a single frequency and represent structures that are coherent in both space and time. As a result, SPOD provides a frequency-resolved description of the flow and enables the direct identification of the dominant coherent structures responsible for specific spectral features.
In contrast, DMD adopts a dynamical perspective. Rather than identifying the most energetic flow structures, DMD approximates the underlying evolution operator and extracts modes associated with specific frequencies and growth (or decay) rates. The resulting modes provide direct insight into flow dynamics, allowing oscillatory mechanisms and instability processes to be isolated and characterised. Together, SPOD and DMD provide complementary descriptions of unsteady flows: SPOD identifies the energetically dominant coherent structures at individual frequencies, whereas DMD provides information about how those structures evolve in time.
Consequently, as in many other areas of fluid mechanics, both methods have become vital tools in shock-buffet research, where understanding dominant modes, characteristic frequencies, and associated flow dynamics is crucial for physical interpretation, data-driven prediction, ROM development, and ultimately, flow control.

Early shock-buffet applications of modal decomposition techniques focused on identifying the dominant coherent structures. A pioneering study of POD applied to numerical data was that of \citet{Szubert2015}. Their aerofoil analysis distinguished the energetic large-scale modes associated with the buffet dynamics and the formation of coherent vortical wake structures from lower-energy modes linked to smaller-scale shear-layer vortices that also influenced the shock-motion region. \cite{Ohmichi2018} performed one of the first POD and DMD analyses on finite-wing numerical data, introducing an incremental POD framework that enabled the treatment of the large datasets generated by scale-resolving simulations. Similar efforts to reduce the computational cost of modal decomposition methods have also led to streaming algorithm implementations of SPOD for large datasets \citep{Schmidt2019}. These techniques have also been increasingly applied to experimental buffet datasets. To the authors' best knowledge, the first application of POD and DMD to finite-wing uPSP data was provided by \cite{Masini2017,Masini2020}. \citet{Feldhusen-Hoffmann2021} first used DMD analysis on PIV measurements of transonic aerofoil buffet, successfully identifying both the buffet mode and the von K\'arm\'an vortex-shedding modes.

Within the transonic buffet literature, SPOD has generally been applied in its established formulation, whereas numerous DMD variants have been developed to address particular analysis objectives and practical limitations. The emphasis on DMD in the following discussion should not be interpreted as a preference for one technique over the other, but rather reflects the current state of buffet research, in which most methodological developments have centred on DMD, while SPOD has generally been used in its conventional form. Building on the high-order DMD (HODMD) framework introduced by \citet{LeClainche2017}, \citet{Kou2018} combined HODMD with an efficient mode-selection criterion~\citep{Kou2017} to construct a ROM of transonic buffet capable of predicting the fully developed limit-cycle oscillation of the NACA~0012 aerofoil from transient-flow data. The study of \citet{Das2023} systematically assessed the performance of several DMD variants under flow-field corruption by Gaussian and salt-and-pepper noise. Their results again highlighted the robustness of HODMD, although accurate identification of the dominant dynamics required careful selection of rank truncation parameters and algorithm tuning. Further practical aspects of the DMD implementation for buffet applications were examined by \citet{Weiner2023}, who investigated the influence of rank truncation, sampling frequency and aliasing, the use of extended state vectors combining velocity components and speed of sound, and spatial weighting based on the square root of cell volumes. The resulting study provided valuable guidelines for the reliable application of DMD to transonic buffet datasets. 

More recently, attention has turned towards analysing time-varying and intermittent/transient dynamics that are not readily captured by classical modal decomposition techniques. To address this challenge, \citet{Ohmichi2024} proposed the variational mode decomposition-based non-stationary coherent structure (VMD-NCS) framework, which decomposes high-dimensional spatio-temporal data into intrinsic structures exhibiting spatial and temporal coherence while allowing for non-stationary behaviour. Application of this methodology to uPSP measurements of transonic buffet \citep{Ohmichi2026} revealed that the amplitude modulation of buffet cells is not directly coupled to the low-frequency shock oscillation itself but instead correlates more strongly with the state of boundary-layer separation.

The developments described above illustrate how advances in data-driven analysis, particularly modal decomposition, have complemented the rapid progress in both experimental diagnostics and high-fidelity numerical simulations. Rather than replacing traditional approaches, these techniques provide a complementary framework for extracting the dominant physical mechanisms embedded within the increasingly vast datasets, thereby substantially aiding the interpretation of phenomena linked to transonic buffet. Consequently, many of the recent advances in understanding turbulent transonic buffet, discussed in the following section, have been enabled by these post-processing techniques. Moreover, the same tools now play an increasingly important role in areas such as data-driven prediction, ROM development, and flow control, topics that are revisited later in this review.
\section{On the progress in the understanding of turbulent transonic buffet}
\label{sec:turbudistinguishing}

With the experimental campaigns, simulation capabilities and post-processing techniques established in the preceding section, we now focus on the specific activities in the past decade (and beyond) to scrutinise and elucidate transonic buffet on 2D aerofoils, 2.5D infinite wings and complex 3D geometries.

\subsection{Quasi-2D buffet on aerofoils}
\label{subsec:2Dbuffet}

Investigations on quasi-2D aerofoils are a natural starting point in the discussion of buffet physics and when developing and exploring new experimental and numerical capabilities. Although scale-resolving simulations and new experimental test campaigns have received significant interest, progress has also continued with RANS-level aerodynamic modelling, predominantly through global stability approaches. Finally, the debate about the underlying and overarching fluid mechanical mechanisms governing aerofoil shock buffet continues.

\subsubsection{RANS-level aerodynamics}
\label{subsec:RANS-level aerodynamics}

\begin{figure}%[]
  \centering
    \includegraphics[width=0.4\textwidth]{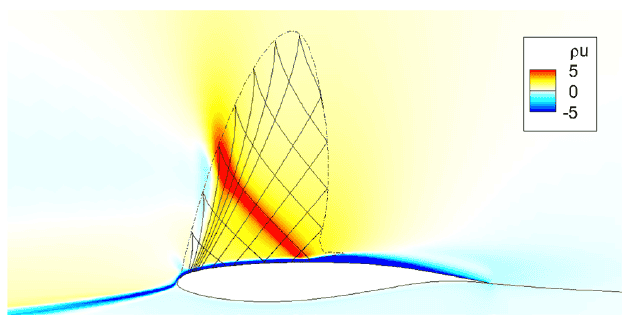}
    \caption{Sensitivity of growth rate with respect to a steady horizontal force \citep[reprinted by permission of the American Institute of Aeronautics and Astronautics, Inc.]{Sartor2015}}
    \label{fig:Sartor2015}
\end{figure}

The discussion of quasi-2D modes on aerofoils associated with turbulent transonic buffet, using RANS-based GSA, started with~\cite{Crouch2007,Crouch2009a,Crouch2009}, followed by~\cite{Iorio2014} and \cite{Sartor2015}, identifying the most prominent mode describing the low-frequency oscillator dynamics of shock-wave motion coupled with boundary-layer separation. The latter work by~\cite{Sartor2015} also introduced the amplifier-type wake mode, identified through resolvent analysis. Various other contributions with a focus on GSA have since emerged~\citep{Paladini2019b,Paladini2019a,Moise2023,Plath2024,Lusher2024,Nash2025}.
While the discussion in \citet{Paladini2019b} centred on moving from 2D aerofoils to 2.5D infinite wings, it established the tools of eigenvalue calculation and sensitivity used in \cite{Paladini2019a}. \citet{Sartor2015}, based on the discrete framework outlined in \cite{Mettot2014a}, already discussed the eigenvalue sensitivity with respect to steady forcing, highlighting possible routes to stabilising the instability, interpreted therein as energising or cooling the boundary layer or adding mechanical vortex generators. Figure~\ref{fig:Sartor2015} shows the sensitivity of the growth rate to a steady horizontal force. The eigenvalue sensitivity field is reminiscent of the adjoint eigenmode, also presented in \cite{Sartor2015}, with distinct spatial amplitudes centred around the right characteristic line that impinges exactly on the shock-induced separation location, central to the dynamics and control of the buffet instability. \cite{Paladini2019a} expanded on this discussion by presenting various approaches to assess the eigenvalue sensitivities with respect to local flow contributions. For instance, using local selective frequency damping \citep{Akervik2006}, the shock foot appeared as the core/origin of the instability, with the shock wave and downstream boundary layer found to be necessary zones for sustaining the unsteadiness. The term `shock foot' refers to the region directly adjacent to and between the front and rear legs of the lambda shock. While the shock wave itself was described as a stabilising stiffness in the flow, the changing behaviour of the detached boundary layer was suggested to be linked to the stable/unstable dynamics of buffet onset/offset. In contrast, the regions outside the boundary layer, whether between the shock and the trailing edge, above the supersonic zone or below the profile, did not suppress the shock oscillation, when locally applying the selective frequency damping. That the acoustic waves between trailing edge and shock wave were found not necessary to sustain the instability contradicts the often cited aerofoil buffet mechanisms by \citet{Lee1990} and \cite{Hartmann2013}; the acoustic waves seem to be superimposed but not responsible. Similarly, albeit at significantly lower Reynolds number $Re=2000$, \cite{Kojima2020} used resolvent analysis of the time-averaged flow field to study $M=0.85$ flow around a 2D NACA~0012 aerofoil. Instantaneous flow fields showed that a von K\'arm\'an vortex shedding mode is the primary unsteadiness (with likeness to laminar cylinder flow). Through windowed resolvent analysis, focusing on the shock location, the origin of buffet was found to lie at the shock foot. This important aspect on buffet mechanisms is revisited later in~\S~\ref{subsubsec:mechanism}.

Recent community efforts focused on RANS-level time-marching aerofoil simulations, specifically the OAT15A profile at a freestream Mach number $M=0.73$ and various angles of attack, to better understand the impact of turbulence model, meshing approach, simulation setup including boundary conditions and time-stepping choices~\citep{Sansica2025,Sansica2027}. Nevertheless, such conventional URANS studies with the main purpose of investigating the physics surrounding transonic buffet have gone out of fashion. Currently, when RANS-level simulations are applied to aerofoils, the focus is often on broader questions. In \S~\ref{sec:delay_suppression} we review contributions in the context of design optimisation and flow control for buffet suppression and delay, which are primarily performed using RANS methods. As demonstrated by the aforementioned recent community efforts, transonic buffet with its SBLI is very challenging to reproduce numerically and hence a natural choice for method development efforts. For instance, the aerofoil study by \citet{Han2025} applied low-dissipation, high-order weighted essentially non-oscillatory shock-capturing schemes. While the superiority of their scheme over other flux discretisations with respect to experimental data is difficult to ascertain (see the discussion below), the authors focused on what appears to be a weak wake instability captured with their highest-order scheme and the impact it may have on predicting the finer flow details (similarly see the discussion below). Other RANS-level contributions explored the application of data-driven modal methods, prominently variants of POD and DMD, on the unsteady flow fields~\citep{Poplingher2019,Zhao2020,Giannelis2020,Das2023,Shen2026}. These modal representations typically capture the low-frequency spatio-temporal information linked to the shock motion, and the corresponding dynamics downstream of the shock, with increasing accuracy as the number of modes is increased. It can be argued that data-driven modal analysis of URANS data provides little additional insight into the physics. Nevertheless, these studies can provide useful learning insights prior to applying the tools to richer (and oftentimes noisier) data sets such as those arising from scale-resolving simulations and experimental campaigns with advanced optical measurements (prominently PSP and PIV). For example, \cite{Das2023} investigated various approaches on how to make DMD-based modal identification more robust.

\begin{figure}%[]
  \centering
    \includegraphics[width=0.4\textwidth]{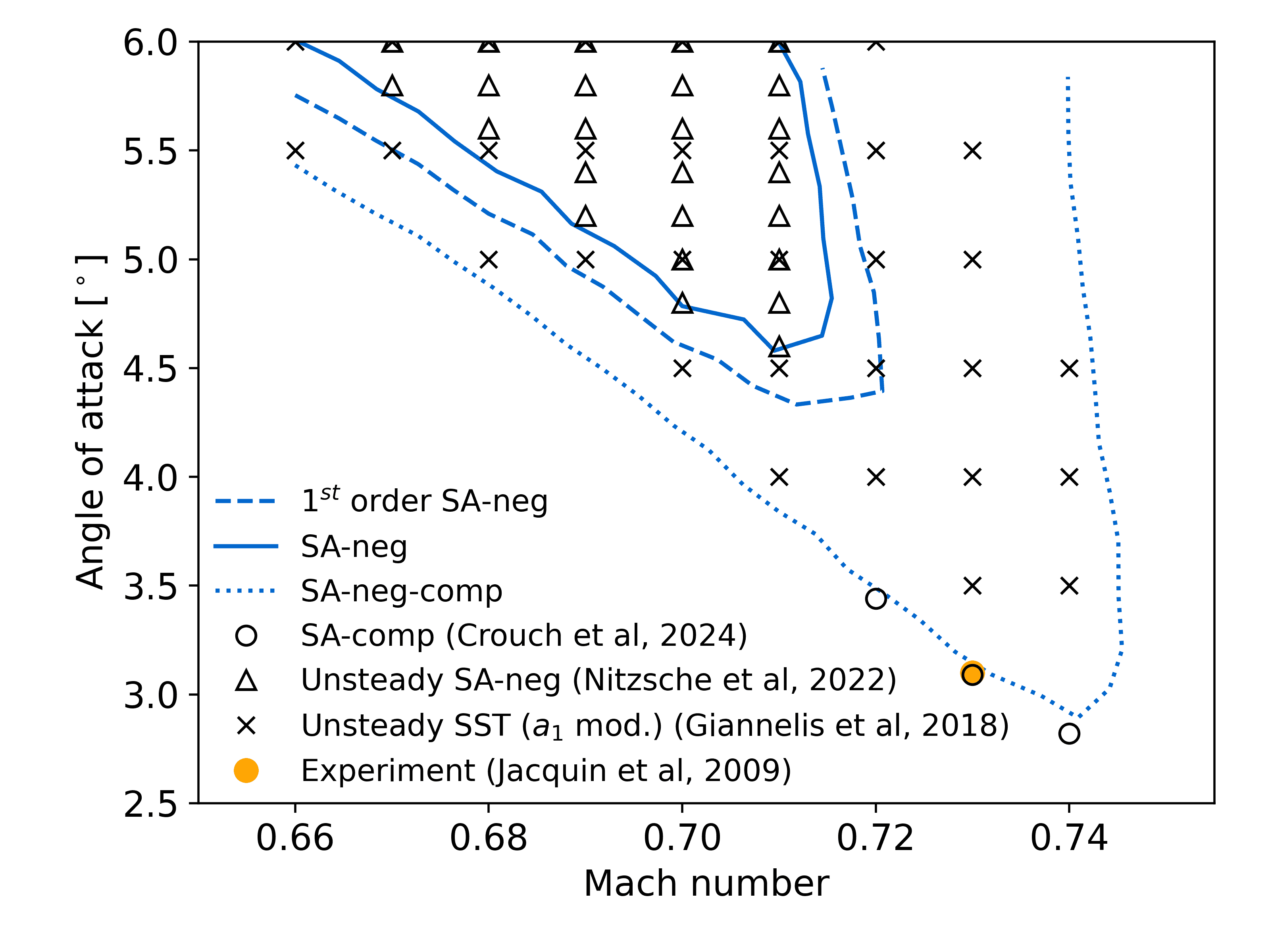}
    \caption{Buffet boundary on OAT15A aerofoil based on various experimental and numerical data (courtesy of Daniel Nash, based on \cite{Nash2025}).}
    \label{fig:NashBoundary}
\end{figure}

\begin{figure}%[]
  \centering
    \includegraphics[width=0.9\textwidth]{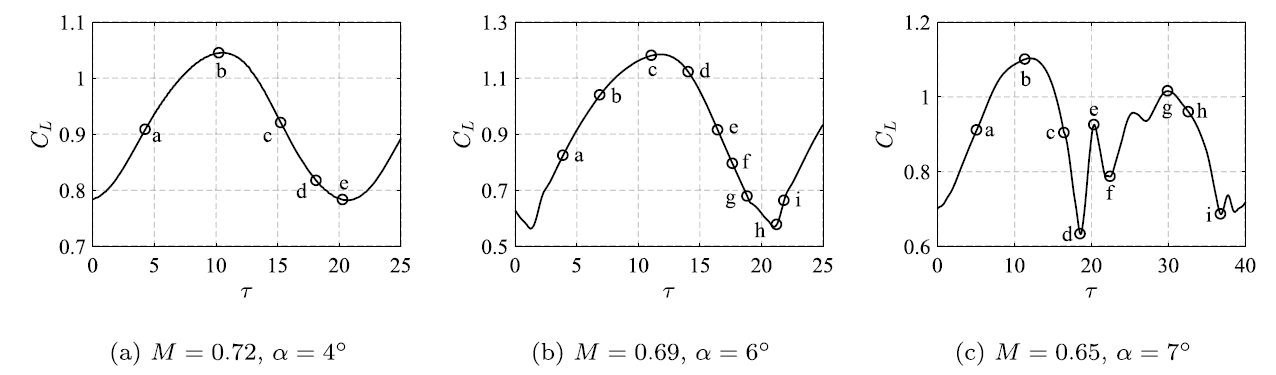}
    \caption{Time histories of lift coefficient across the buffet region, cf.~Figure~\ref{fig:NashBoundary} \citep[Reproduced from][Copyright \textcopyright{} 2018 Elsevier Masson SAS. All rights reserved.]{Giannelis2018}.}
    \label{fig:Giannelis}
\end{figure}

Another avenue in which such data-driven techniques become most useful was demonstrated by \citet{Giannelis2020}, using RANS-level aerodynamics with a modified $k-\omega$ SST turbulence model. Importantly, their work focused on flow states deeper into the buffet regime where non-standard `type A' shock motion \citep{Tijdeman1977} and richer frequency content are reported. 
Exploring such richer dynamics is inherently linked to the exploration of larger parameter spaces. Similar to~\cite{Poplingher2019} for the RA16SC1 supercritical aerofoil, \cite{Giannelis2018}, a precursor study to \cite{Giannelis2020}, investigated the whole buffet region in a parameter space spanned by Mach number and angle of attack for the OAT15A aerofoil (see Figure~\ref{fig:NashBoundary}). 
Analysing the unsteady signals, a clear variation in the leading frequency and lift fluctuations was observed, typically increasing with increased Mach number and angle of attack (up until the buffet offset). While near the onset of unsteadiness a regular periodic flow oscillation with type A shock motion was found (essentially implied through the single aerofoil buffet mode from GSA), moving deeper into the buffet region resulted in more complex shock dynamics (see Figure~\ref{fig:Giannelis}), e.g.~with an upstream propagation of the shock into the oncoming flow field. Non-linear time responses of the aerodynamic coefficients appearing at higher angles of attack were caused by downstream propagation of recirculation pockets generated aft of the shock when the upstream shock excursion approached the leading edge. Of course, the underlying limitations of the RANS modelling approach remain, to be addressed by scale-resolving~simulations.

\begin{figure}%[]
  \centering
    \includegraphics[width=0.4\textwidth]{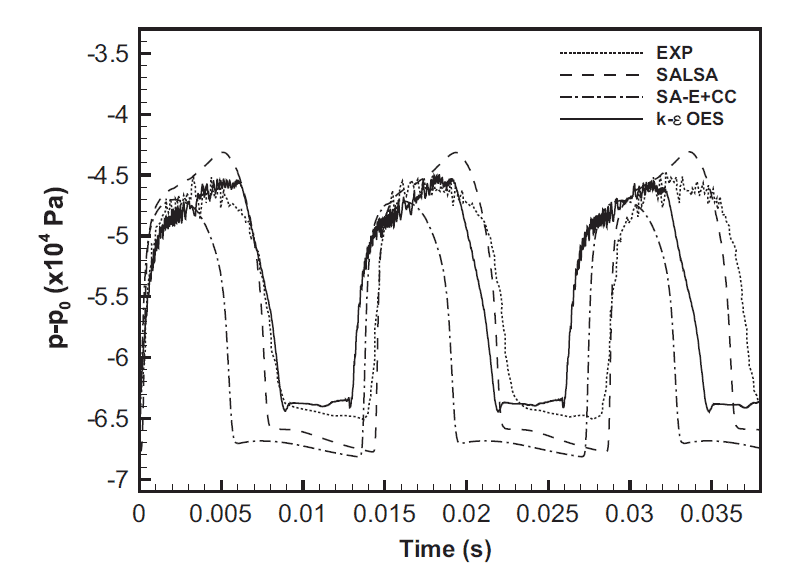}
    \caption{Comparison of time-dependent evolution of surface pressure at $x/c=0.45$ with experimental data from~\cite{Jacquin2009} \citep[Reprinted from][with permission from Elsevier]{Szubert2015}.}
    \label{fig:Szubert2015}
    \vspace{-0.3cm}
\end{figure}

Although the impact of turbulence modelling on the sustained unsteadiness has been investigated in several early works~\citep{Barakos2000,Goncalves2004,Thiery2005, Thiery2006}, no definitive conclusions have been reached on the suitability of a specific turbulence model (including variants of the same baseline model). To provide a concrete example, \cite{Giannelis2018} explored buffet on the OAT15A aerofoil at the standard flow conditions corresponding to the experiment by~\cite{Jacquin2009}, as well as certain ranges of Mach numbers and angles of attack to map out a buffet region using URANS simulations with various turbulence closure models. The authors highlighted the inability of the widely used Spalart-Allmaras (SA) model (including variants of rotation and curvature corrections) to capture unsteadiness at angles of attack reported as unsteady in the experimental study. At the same time, the $k-\omega$ SST model required modification of a model parameter that directly impacts the level of eddy viscosity to produce shock oscillations, or else, in its standard form, no unsteadiness was simulated. The lack of unsteadiness with the standard $k-\omega$ SST model was also previously observed by \cite{Grossi2014}, and the remedy was later reiterated by \cite{Zhang2022}, \cite{Deng2023} and \cite{Han2025}. Similarly, \cite{Nash2025}~used different variants of the SA turbulence model, mapping out the buffet region (appearing like a tongue). This work also discussed code-independent predictions by invoking a second industrial CFD solver \citep{Volpiani2024} and also moved towards a conclusion on the subtle question in some literature (e.g.~\cite{Sartor2017}) on whether a first- or second-order spatial discretisation of the turbulent convective fluxes should be used, erring on the side of second order. Some of the data by \cite{Giannelis2018} and \cite{Nash2025}, as well additional experimental~\citep{Jacquin2009} and numerical~\citep{Nitzsche2022,Crouch2024} data, are summarised in Figure~\ref{fig:NashBoundary}. Assuming a reasonably mesh-converged solution (including the alluded choice of first- vs second-order spatial discretisation of the turbulent convective fluxes), the impact of the specific variant of turbulence model can be stark. The figure specifically highlights the differences between the baseline SA model~\citep{Spalart1992}, or its nearly equivalent negative version~\citep{Allmaras2012}, and the variant that includes a mixing layer compressibility correction term~\citep{Spalart2000}. 

Interestingly, the earlier numerical 2D aerofoil study by~\cite{Thiery2005}, also investigating the OAT15A geometry at the wind-tunnel flow conditions, pointing out the perceived failure of the baseline SA model for unsteady flow, unless the upper and lower walls of the test section were modelled. The importance of modelling the side-wall effect, realised early on~\citep{Garbaruk2003,Thiery2006}, has since seen renewed interest~\citep{Sansica2022,Petrocchi2024,Petrocchi2025} with these studies demonstrating significant 3D effects. Overall, it may well be the case that the relative success of one turbulence model over the other, judged by comparison with a single experimental data point (see Figure~\ref{fig:NashBoundary}) and suffering from a mismatch in boundary conditions, is ill-fated. The discussion will return to this aspect shortly, when discussing recent experimental test campaigns using the same widely used OAT15A profile.

Another interesting aspect can be discussed concerning the (lack of) wake mode identification when using conventional unsteady RANS-based simulations. \cite{Moise2022} initially elaborated on this aspect, citing various sources without the wake mode. In contrast, in their work using scale-resolving LES, modal analysis revealed the sought wake mode. Similarly in~\cite{Moise2023}, using the RANS-level resolvent method alongside further LES cases, it was shown that, while the RANS governing equations contain the physics related to the shear layer instability when suitably forced in an optimal sense (just like \cite{Sartor2015}), conventional unsteady time-marching of the same equations showed no sign of the wake instability. This observation was already a focus point in~\cite{Szubert2015,Szubert2016} where it was referred to as secondary oscillations due to intermittent von K\'arm\'an vortex shedding (in addition to local Kelvin-Helmholtz instabilities at the edges of the boundary layer and wake). The approach taken by~\cite{Szubert2015} was the so-called organised eddy simulation for turbulence modelling. A detailed discussion of this approach is beyond the scope of the present contribution, but the interested reader is referred to \cite{Bourguet2008}. In essence, organised eddy simulation attempts to capture the non-equilibrium turbulence effects due to the non-linear interaction between the coherent structures and the random turbulence through an anisotropic constitutive law giving a tensorial eddy-viscosity relation that enables a selective reduction of the influence of elements of the strain-rate tensor. The formulation reverts to the classical Boussinesq scalar constitutive law for equilibrium turbulence. 
\cite{Szubert2015} succeeded in capturing the near wake instability in the separated flow due to shock excursions. The surface pressure at a location of $x/c=0.45$ (with $c$ as chord length), visualised in Figure~\ref{fig:Szubert2015}, shows the higher-frequency, secondary fluctuations during the high-pressure phase (shock is upstream of the sensor location) in better agreement with experiments. At the same time, the low-frequency coherent buffet dynamics were found to be insensitive to the stress-strain directional misalignment, addressed by the organised eddy simulation, supporting the underlying notion of the validity of the separation of scales for the RANS-level simulation of transonic buffet~\citep{Sipp2010}. 

\subsubsection{Scale-resolving simulations}
\label{subsub:2Dscale}

\begin{figure}%[]
  \centering
    \includegraphics[width=0.45\textwidth]{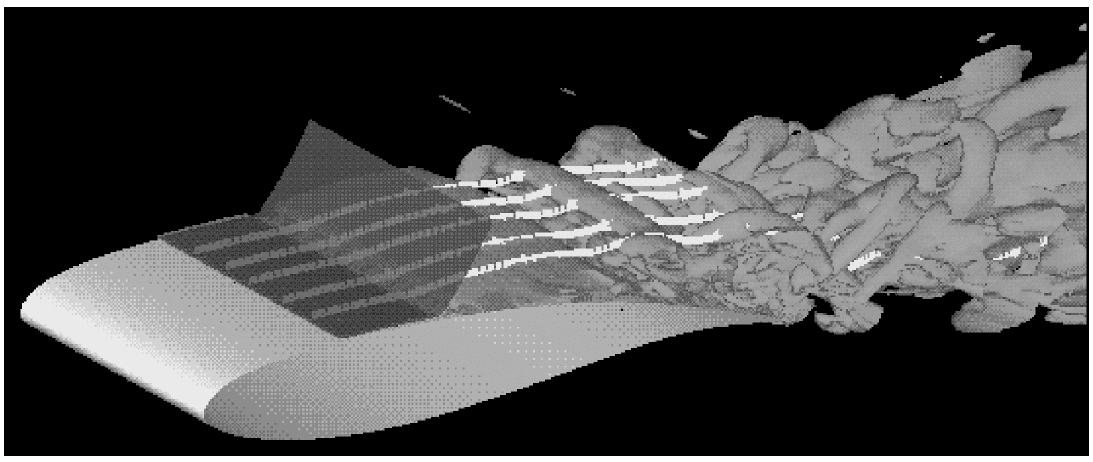}
    \caption{Relatively large-scale 2D vortices in the near-shock shear layer using hybrid RANS/LES \citep{Deck2005}.}
    \label{fig:Deck2005}
    \vspace{-0.3cm}    
\end{figure}

\begin{figure}%[]
  \centering
    \includegraphics[width=0.4\textwidth]{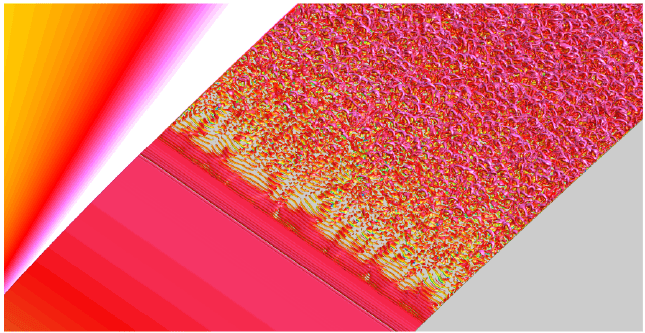}
    \includegraphics[width=0.4\textwidth]{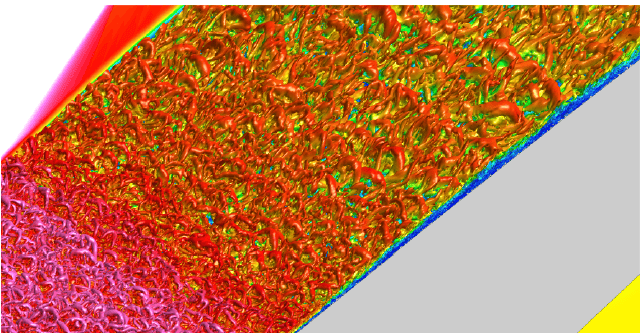}
    \includegraphics[width=0.3\textwidth]{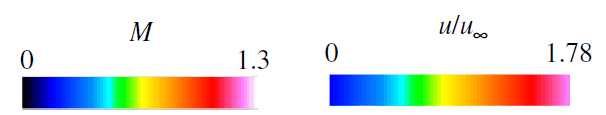}
    \caption{Instantaneous Mach number contours and isosurfaces of non-dimensional Q criterion coloured by streamwise velocity showing (left) near transition trip location at $x/c\approx0.07$ and (right) near most upstream shock location at $x/c\approx0.55$ \citep{Fukushima2018}.}
    \label{fig:Fukushima2018b}
    \vspace{-0.3cm}
\end{figure}

From the outset, when relying on turbulence modelling, the adequacy of the assumption of a decoupling of scales, between the large-scale coherent buffet (and wake) dynamics at lower frequency and the high-frequency scales of resolved turbulence, needed to be addressed~\citep{Crouch2009,Sipp2010}. Besides validation efforts of the RANS-level simulation studies with respect to experimental data, scale-resolving simulations have been pursued intensively, and indeed have become prevalent, ranging from hybrid RANS/LES to quasi-DNS studies. One of the first scale-resolving simulations of buffet was provided by~\cite{Deck2005} using ZDES on the OAT15A aerofoil according to the experiment by~\cite{Jacquin2009}, followed by hybrid RANS/LES studies on the same aerofoil by~\cite{Garnier2010} (hybrid because 2D RANS was applied on the aerofoil pressure side), \cite{Huang2012} and \cite{Grossi2014}, on a circular-arc aerofoil by \cite{Chen2010} and on the Dassault V2C aerofoil by \cite{Szubert2016}. All of these studies provided a successively better understanding of the application of these tools to transonic buffet. 
\cite{Fukushima2018} presented one of the first WMLES buffet studies simulating the OAT15A aerofoil at fixed Reynolds number $Re=3\times10^6$ and angle of attack $\alpha=3.5^\circ$ for two (pre- and post-onset) Mach numbers. Some details of this numerical milestone that kicked off a whole series of (wall-modelled, wall-resolved, implicit) LES-based buffet studies, addressing the hybrid RANS/LES limitations, specifically a suitable shielding of attached boundary layers from premature activation of LES and the grey area associated with the delayed growth of Kelvin–Helmholtz instabilities and subsequent development of fully 3D resolved turbulence, were already discussed in \S~\ref{sec:higherLESDNS}. Considering the relatively large-scale near-2D roll-up of vortices in the shear layer
seen with hybrid RANS/LES methods~\citep{Fukushima2018}, e.g.~in Figure~\ref{fig:Deck2005} with similar observations in \cite{Huang2012} and \cite{Grossi2014}, compared with the rich content of fine-grained 3D eddies from WMLES shown in Figure~\ref{fig:Fukushima2018b}, one might argue that the region most critical to transonic buffet, i.e.~the shock foot and SBLI \citep{Paladini2019a}, is still not well captured by hybrid RANS/LES.
Notwithstanding, \cite{Deck2020} later demonstrated that continued methodological development efforts, combined with the use of large computational grids, preserve hybrid RANS/LES as a suitable alternative.

\begin{figure}%[]
  \centering
\includegraphics[width=0.8\textwidth]{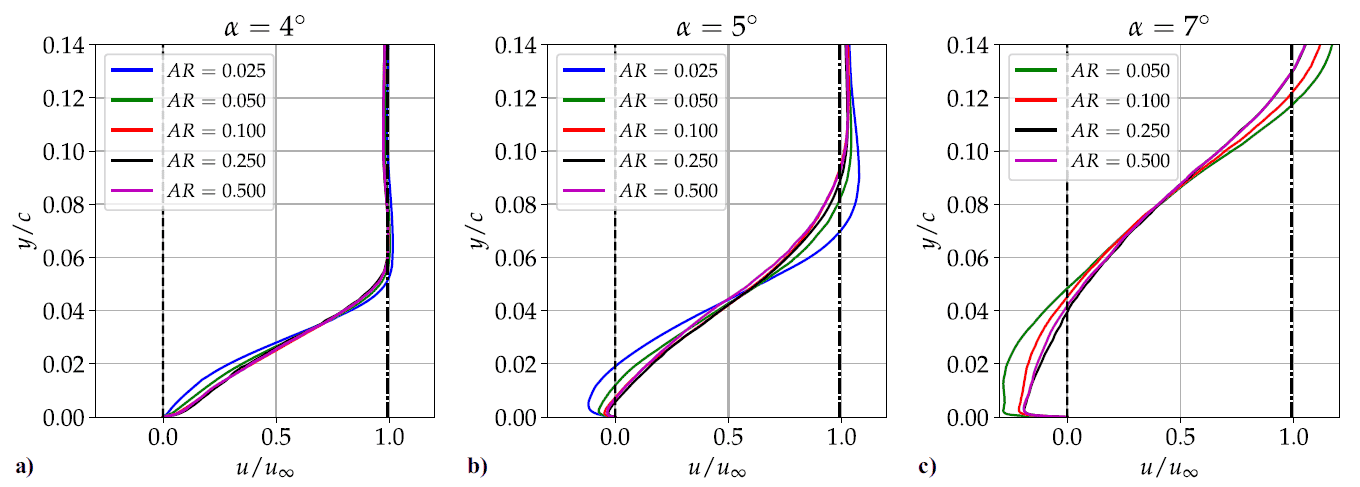}
    \caption{Spanwise width sensitivity of time-averaged (not span-averaged) streamwise velocity boundary layer profile near the trailing edge at $x/c=0.975$ \citep{Lusher2024}.}
    \label{fig:Lusher2024_Fig16}
\end{figure}

\begin{figure}%[]
  \centering
\includegraphics[width=0.8\textwidth]{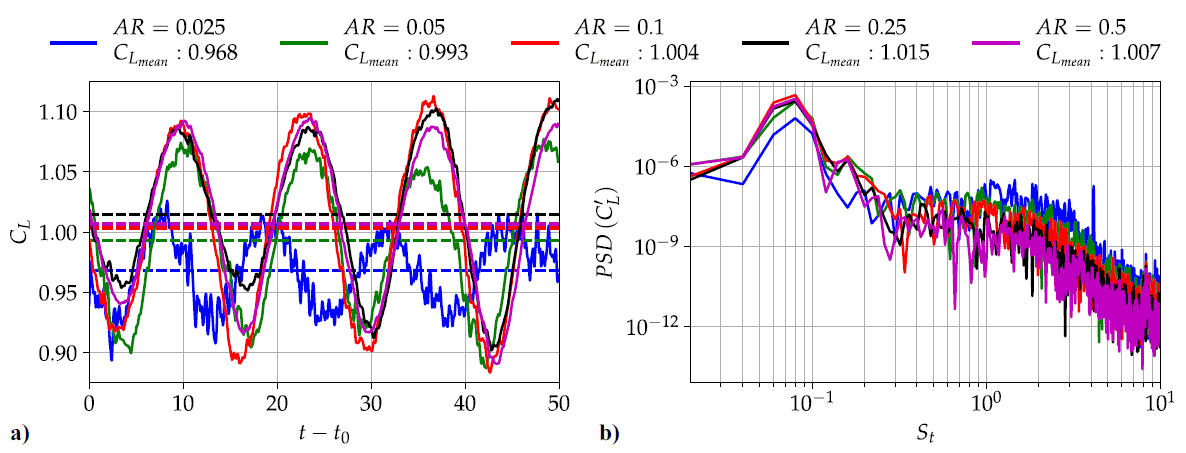}
    \caption{Spanwise domain width sensitivity for moderate buffet at angle of attack $\alpha=5^\circ$ close to onset %(top) and $7^\circ$ (bottom) 
    showing (left) history of lift coefficient and (right) power spectral density thereof \citep{Lusher2024}.}
    \label{fig:Lusher2024_Fig12_14}
    \vspace{-0.3cm}
\end{figure}

Although nominally 2D, aerofoil simulations require a suitable finite-span domain to resolve the 3D turbulent eddies. Different guidelines have been followed in hybrid RANS/LES and LES studies, often dictated more by computational cost than by the pertinent physics. Earlier hybrid RANS/LES work typically used a spanwise extent of about a quarter of the chord length, based on the argument (maximum thickness of the separation region) of~\cite{Deck2005}, and this argument continues in more recent work~\citep{Fu2023,Kleinert2024,Yan2026,Takuma2026}. \cite{Takuma2026} presented a pilot study of humidity effects, modelled through an appropriately augmented set of governing equations. On the other hand, \cite{Fukushima2018} used a narrower span of 6.5\% chord length, guided by the experimental time-averaged local boundary-layer thickness at $x/c=0.75$, with similar values chosen in other LES work, such as WRLES~\citep{Iwatani2022,Iwatani2023} and ILES~\citep{CuongNguyen2022,Moise2023}, all for turbulent aerofoil buffet.
In contrast, \cite{Lusher2024} explored the necessary spanwise extent systematically, using ILES for the CRM aerofoil (the $65\%$ semispan station of the wing) at different aspect ratios for a Reynolds number $Re=0.5\times 10^6$. For moderate buffet strength near onset, identified from a corresponding GSA of the RANS-level equations, a span-independent solution required $A\!R\gtrsim0.1$, approximately the boundary-layer thickness at the trailing edge. This value increased for predicting the 2D buffet mode with highly separated flow far from onset. %These aspect-ratio estimates only apply when no 3D buffet modes emerge.
Figure~\ref{fig:Lusher2024_Fig16} shows the time-averaged streamwise velocity profile (at a single spanwise plane, not span-averaged) for pre-buffet (angle of attack $\alpha=4^\circ$), moderate buffet ($\alpha=5^\circ$) and strong buffet ($\alpha=7^\circ$) conditions. While the velocity profile near the trailing edge appears to converge with increasing span, the corresponding lift-coefficient time histories at the highest angle of attack (not shown) do not, in contrast to the lower angle of attack in Figure~\ref{fig:Lusher2024_Fig12_14}, indicating the emergence of 3D effects along the span. These were later explored in the ILES of~\cite{Lusher2025}, where capturing the underlying 3D buffet dynamics required $A\!R\gtrsim1$ to $1.5$ (see \S~\ref{subsec:buffetcells}). 

In the same line of work, \cite{Lusher2025a} further increased the aspect ratio for the moderate quasi-2D buffet case ($\alpha=5^\circ$), finding that the wider $A\!R=1$ produced more regular low-frequency buffet oscillations than a narrow-span $A\!R=0.05$ simulation, with weaker high-frequency fluctuations present. Since lift was calculated at a single spanwise location, spanwise averaging cannot explain this. The wake-mode bump in the SPOD spectra was also stronger and more broadband on the narrow domain, even though both spectra came from a single spanwise plane. A possible explanation is that narrow spanwise domains artificially delay the breakdown of coherent spanwise wake vortices into 3D turbulence, consistent with the fundamental differences between vortex dynamics in 2D and 3D turbulence discussed by \citet{Boffetta2012}. Together with the over-prediction of trailing-edge separation height on narrow domains \citep{Lusher2024}, which may strengthen vortex shedding through enhanced wake flapping, this may explain the additional frequencies that depend on the selected domain width. A similarly strong sensitivity to the required axial domain extent was reported by \citet{Lusher2026c} in DNS of isolated turbulent vortices.

\begin{figure}%[]
  \centering
\includegraphics[width=0.8\textwidth]{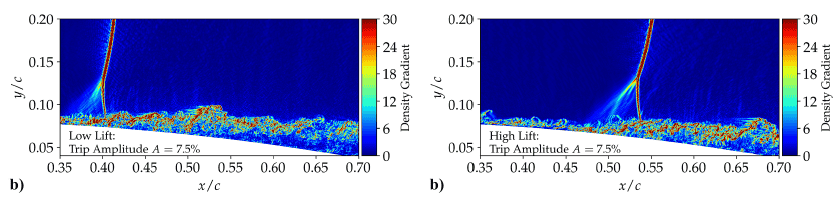}
\includegraphics[width=0.8\textwidth]{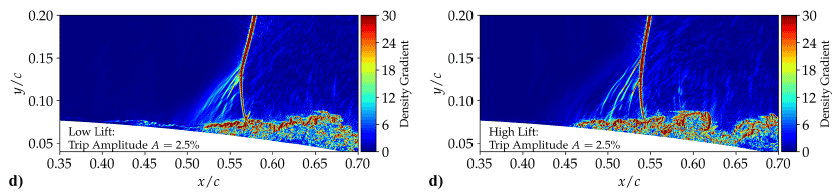}
\includegraphics[width=0.8\textwidth]{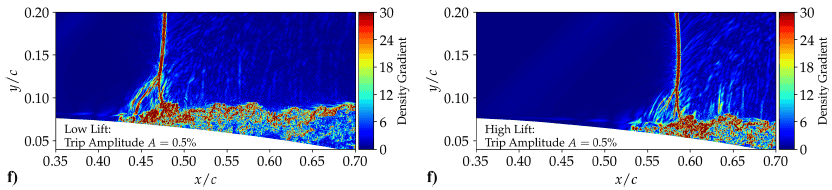}
    \caption{Streamwise density gradient showing boundary-layer state and shock-wave structure on the suction side at (left) low-lift and (right) high-lift phases for different tripping amplitudes, specifically (top) $A=7.5\%$ for turbulent buffet, (middle) $A=2.5\%$ for transitional buffet and (bottom) $A=0.5\%$ for laminar buffet \citep{Lusher2024}.}
    \label{fig:Lusher2024_Amp}
        \vspace{-0.3cm}
\end{figure}

In the work by \cite{Lusher2024}, tripping the boundary layer was applied through a time-dependent wall-normal momentum forcing component at $x/c=0.1$ on both pressure and suction sides. The results on domain width discussed so far were based on a tripping strength of $7.5\%$ of the freestream value. Figure~\ref{fig:Lusher2024_Amp} shows the instantaneous streamwise density gradient representative of low- and high-lift phases of a buffet cycle. The impact of tripping strength on the shock dynamics is remarkable. Fully turbulent interactions were reported for a tripping strength exceeding $5\%$, characterised by a shock excursion of approximately $13\%$ chord length during a buffet cycle with clearly visible lambda shock structure. Once a fully turbulent interaction was established, the interaction became nearly independent of tripping strength. The laminar interaction produced a similar level of shock excursion and dominant frequency $St\approx0.08$, even though the shock visibly straightened vertically to the aerofoil surface. In between, at $2.5\%$ forcing strength, the interaction was labelled as transitional, with a fivefold reduction in shock excursion, a reduced frequency linked to the buffet dynamics and with additional frequencies emerging at $St\approx 1$ to $5$ suggested to be linked to the response of the separation point to the incoming boundary-layer state. The discussion on the role of laminar and transitional boundary-layer states and the impact on the buffet phenomenon will continue in \S~\ref{sec:BLstate}.

\begin{figure}%[]
  \centering
    \includegraphics[width=1\textwidth]{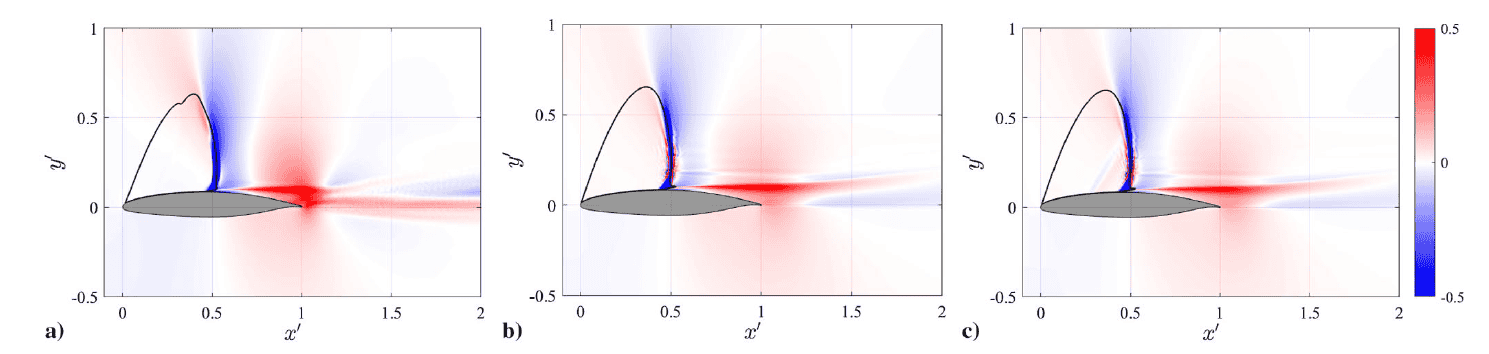}
    \includegraphics[width=0.8\textwidth]{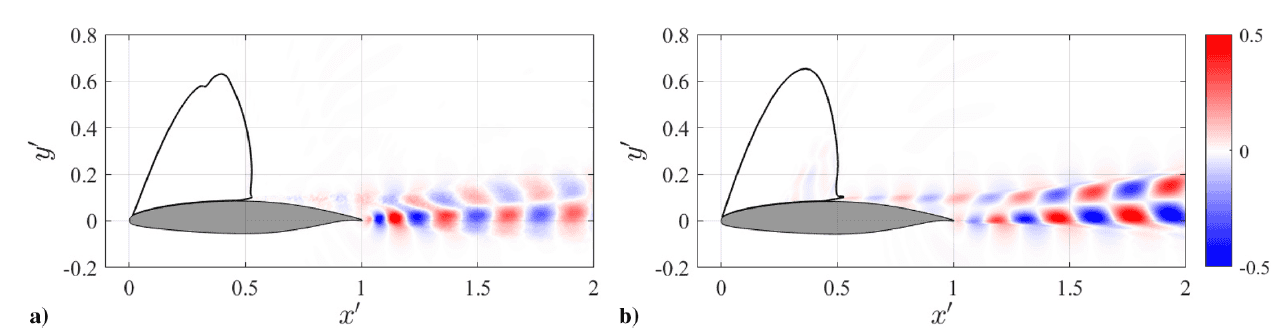}
    \caption{V2C aerofoil buffet mode (top row: ILES/SPOD, RANS-based GSA, resolvent analysis) and wake mode (bottom row: ILES/SPOD, RANS-based resolvent analysis)~\citep{Moise2023}.}
    \label{fig:MoiseLESvsRANS}
    %\vspace{-0.3cm}
\end{figure}

A final point on the study by \cite{Lusher2024} concerns multi-fidelity predictions, whereby strong agreement between RANS-level GSA results and ILES was identified. Despite the differences in the governing equations, tripping approach (fully turbulent vs tripped), trailing edge geometry (blunt vs sharp), farfield domain extent, wall boundary conditions (adiabatic vs isothermal), etc., the  buffet onset was consistently identified to be within an angle of attack difference of $\lesssim\!0.5^\circ$ (smaller increments in the ILES campaign would be required to pinpoint the exact onset). Similarly to \cite{Lusher2024}, \citet{Moise2023} also conducted a study comparing ILES with RANS-level aerodynamics. Therein, ILES was applied to the $5\%$ narrow-span laminar V2C aerofoil at Reynolds number $Re=0.5\times10^6$ in both free- and forced-transition scenarios, whereby the latter is compared to URANS as well as global stability and resolvent results. Modal identification of the ILES data used SPOD post-processing. One takeaway message was that RANS-level aerodynamics provide the 2D buffet and wake modes similar to ILES for the forced-transition case (see Figure~\ref{fig:MoiseLESvsRANS}). The second was that the lower-frequency buffet mode for laminar and turbulent interactions was conjectured to be of the same origin, arising as a global instability. This was later confirmed in the work by \cite{Plath2024} through a RANS-based formulation incorporating both turbulence and transition models. In hindsight, an interesting observation from \cite{Moise2023} is the presence of a medium-frequency peak in the power spectral density of lift fluctuations (between buffet and wake modes). While this was noted, a thorough investigation of this intermediate-frequency laminar bubble mode was left to \cite{Zauner2023} using the same ILES approach on the laminar OALT25 aerofoil and independently studied by \cite{Plath2024} through resolvent analysis. The discussion on this laminar feature will return in \S~\ref{sec:BLstate}.

\begin{figure}%[]
  \centering
    \includegraphics[width=0.3\textwidth]{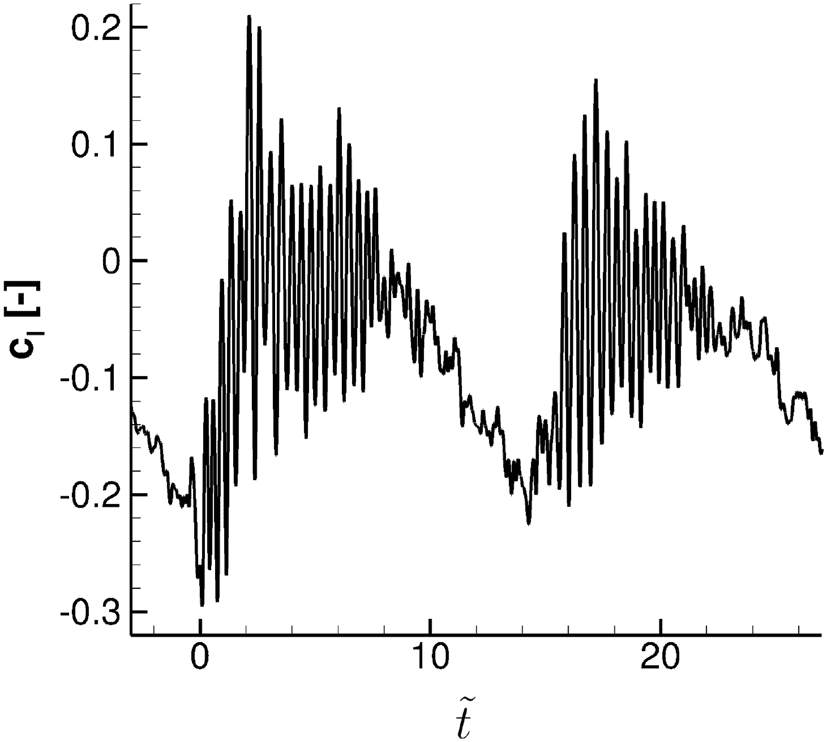}
    \caption{Lift fluctuations over tailplane due to wake from main wing undergoing transonic buffet \citep{Kleinert2024}.}
    \label{fig:Kleinert2024}
\end{figure}

In addition to different LES studies advancing the physical understanding of aerofoil buffet, hybrid RANS/LES methods continue to be used for more complex setups, such as nominally-2D tandem configurations consisting of an OAT15A aerofoil representing the main wing and a NACA aerofoil describing a horizontal tailplane~\citep{Kleinert2023,Kleinert2024,Blind2024,Nie2026a}. While \cite{Kleinert2023,Kleinert2024} and \cite{Nie2026a} used variants of DDES, \cite{Blind2024} used a hybrid approach of DDES for the modelling of the inflow (indeed the spatio-temporal data from \cite{Kleinert2023} were recycled for this purpose) to a zone around the tailplane where WMLES was applied through a high-order DG method. The focus of the numerical work was on studying the interaction between the wake of the main wing, experiencing shock buffet, and the tailplane, guiding corresponding experimental aerofoil work, and vice versa~\citep{Schauerte2025a}, complementary to full-aircraft studies~\citep{Waldmann2023}. 
Considering that the main wake is modulated by the shock oscillations, this signature is imprinted on the loading of the tailplane as well. The lower-frequency oscillation at the rear wing, caused by the time-varying downwash of the main wing and resulting effective angle of attack, is superimposed by higher-frequency oscillations due to the von K\'arm\'an vortex shedding of varying amplitude and frequency depending on the phase of the main buffet cycle (see Figure~\ref{fig:Kleinert2024}). Similarly, \cite{Lurkens2024} studied a nominally-2D combination of main wing OAT15A profile with a representation of a generic engine nacelle using WMLES. The significance of which should also be considered in relation to the wider picture of aircraft applications~\citep{Spinner2021, Spinner2024}.

Overall, scale-resolving simulations of aerofoil buffet have increasingly complemented, and in many cases replaced, time-domain RANS-level aerodynamic modelling. 
While much of the literature has focused either on establishing best practices, through ever more impressive simulation milestones, or on clarifying the physics observed with the lower-fidelity RANS-level tools, dedicated and detailed contributions of scale-resolving simulations to the decades-old key question of the origin and sustaining mechanism of aerofoil shock buffet have only recently started to emerge~\citep{Moise2023,Iwatani2023,Lusher2026a}.

\subsubsection{Experimental campaigns}

The OAT15A aerofoil is not only a popular test case for computational studies but also the subject of extensive experimental work. Following the seminal experiments by~\citet{Jacquin2009}, numerous further test campaigns have been conducted, as summarised in Table~\ref{tab:extruded_wing_exp}. The original campaign in ONERA's S3Ch transonic wind tunnel aimed to provide a comprehensive database for correlation with computational studies. For the target Mach number $M=0.73$, the buffet-onset angle was determined to be $\alpha\approx3.1^\circ$. \citet{Jacquin2009} attempted to corroborate the empirical buffet mechanism of~\citet{Lee1990}, but the buffet frequency was obtained by an approximate fitting procedure. The uncertainties and approximations of the model were already emphasised by~\citet{Lee1990}, with experimental and predicted buffet frequencies differing by up to $30\%$, and~\citet{Lee1994} later refined the model for upstream-travelling acoustic waves. In the experiment, buffet was characterised by an oscillating shock motion phase-locked with a downstream shear layer. \citet{Jacquin2009} further discussed the origin, nature and propagation speed of the downstream- and upstream-travelling disturbances, as well as the interaction between 2D and 3D effects in the nominally 2D experiment, and acknowledged the speculative nature of this discussion. Later experimental and numerical work, discussed below, attempted to refine and quantify the mechanism.

\begin{figure}%[]
  \centering
    \includegraphics[width=0.8\textwidth]{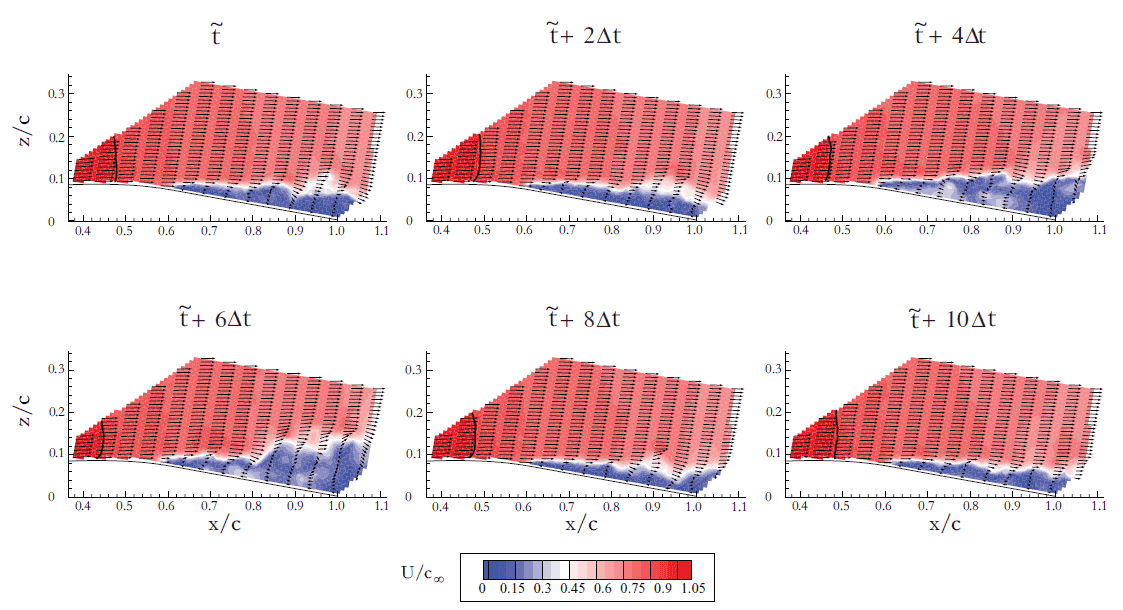}
    \caption{Time sequence of velocity field at $M = 0.73$ and $\alpha = 3.5^\circ$ for one buffet cycle \citep{Hartmann2013}.}
    \label{fig:Hartmann2013PIV}
        \vspace{-0.3cm}
\end{figure}

The first series of experiments was conducted in the Trisonic Wind Tunnel at RWTH Aachen University~\citep{Hartmann2012,Hartmann2013,Feldhusen-Hoffmann2018,Feldhusen-Hoffmann2021}, investigating the DRA 2303 aerofoil with a focus on refining and validating the acoustic feedback mechanism of~\citet{Lee1990}. The same aerofoil was also studied by~\citet{Hartmann2013a} as an aeroelastic heave-pitch case (\S~\ref{subsec:aeroelasticity}). Following initial work by~\citet{Hartmann2012} with less controlled acoustic sources, \citet{Hartmann2013} installed a dedicated artificial acoustic source (a mid-range driver with a horn). The base configuration (chord $c=0.2$~m, $M=0.73$, $\alpha=3.5^\circ$) exhibited transonic buffet at $f\approx129$~Hz ($St=0.11$). Figure~\ref{fig:Hartmann2013PIV} shows snapshots from TR-PIV measurements over a full buffet cycle. \citet{Hartmann2013} modified the mechanism of~\citet{Lee1990} so that the upstream-travelling waves emanate radially from the trailing edge, similar to~\citet{Lee1994}, which gave better agreement. Detailed analysis of the PIV data, however, revealed a distinct high frequency of $f\approx1033$~Hz ($St=0.86$), related to the vortical structures passing over the trailing edge. The authors argued that acoustic waves at a frequency almost an order of magnitude above the buffet frequency cannot sustain it, and proposed instead that the sound pressure level of the acoustic waves is modulated by the lower-frequency shock motion and the associated flapping of the wake (Figure~\ref{fig:Hartmann2013PIV}). The instantaneous size of the shear layer, and hence the strength of the vortical structures, influences the sound pressure level (not the frequency) generated at the trailing edge, which would reconcile the frequency discrepancy with the feedback mechanism. External forcing at $1030$~Hz through the acoustic source was then found to influence the underlying buffet dynamics.

\citet{Feldhusen-Hoffmann2018} refined the experimental setup by modulating the amplitude of the acoustic forcing at a frequency close to the buffet frequency. The forcing tone stayed at the frequency of the vortical structures passing over the trailing edge, but its amplitude rose and fell at the buffet frequency. They showed that external high-frequency acoustic forcing with such amplitude modulation, at a modulation frequency near the resonant frequency of the global system, can influence the buffet dynamics. The chord was reduced to $c=0.15$~m, which raised the buffet frequency to $f\approx170$~Hz, consistent with inverse scaling with chord length. The Strouhal number remained approximately constant at $St=0.11$~\citep{Feldhusen-Hoffmann2021}, indicating only a weak influence of the accompanying reduction in Reynolds number. Neither \cite{Hartmann2013} nor \cite{Feldhusen-Hoffmann2018}, however, established whether the acoustic waves sustain the buffet dynamics or are merely superimposed upon them. \citet{Paladini2019a}, in contrast, showed that locally damping the acoustic propagation path between the trailing edge and the shock, outside the boundary layer, did not suppress the buffet dynamics. Similarly, \cite{Houtman2023b} used windowed resolvent analysis to identify active regions for the NASA CRM case. Finally, without an acoustic source, \citet{Feldhusen-Hoffmann2021} applied DMD to TR-PIV data, identifying the buffet mode and the vortex-shedding mode, consistent with the buffet mechanism proposed by~\citet{Hartmann2013}.

A second series of experiments on the OAT15A aerofoil was conducted in the TST-27 transonic-supersonic blowdown wind tunnel at Delft University of Technology~\citep{DAguanno2021,DAguanno2021a,DAguanno2022,DAguanno2023,DAguanno2023a}. The initial study by~\citet{DAguanno2021} focused on a further refinement of the buffet mechanism proposed by~\citet{Hartmann2013}, exploring the origin of the downstream-propagating disturbances and the role of the vortical structures in the feedback process. The setup used $M=0.73$ (corrected for aerofoil blockage), $Re=2.6\times10^6$ and $\alpha=3.5^\circ$, with a chord of $c=0.1$~m, giving a dominant buffet frequency of $f\approx160$~Hz ($St=0.07$). Of note is the comparison between~\citet{Hartmann2013} and~\citet{Feldhusen-Hoffmann2018}. The reduction in chord changed the dimensional buffet frequency in inverse proportion, largely independent of the associated change in Reynolds number ($Re\approx2.6\times10^6$ and $Re\approx1.9\times10^6$, respectively). The frequency of the vortical structures, which both studies exploited for the acoustic forcing, did not follow this scaling: it was $f\approx1030$~Hz ($St=0.86$) and $f\approx1100$~Hz ($St=0.70$), respectively. This vortical mode was also identified through DMD by~\citet{Feldhusen-Hoffmann2021}, together with a higher-frequency vortical mode (`Mode 4' therein, $f\approx1511$~Hz, $St=0.96$). \citet{DAguanno2021} focused on two vortex-shedding modes with different frequency characteristics.

\begin{figure}%[]
  \centering
    \includegraphics[width=1\textwidth]{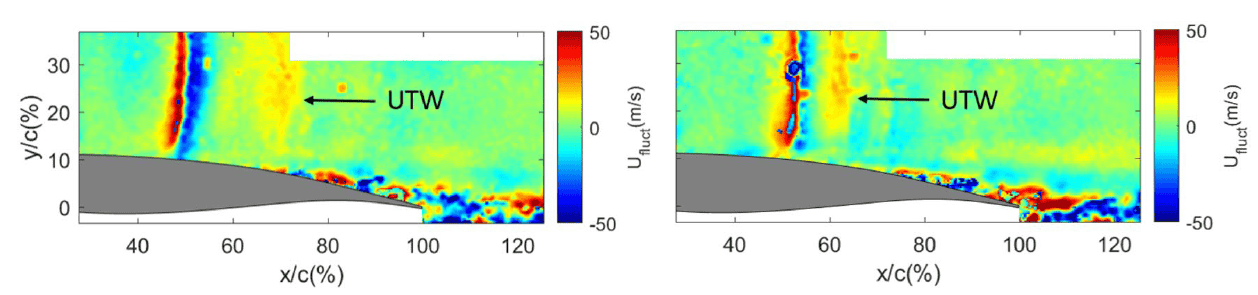}
    \caption{Horizontal velocity fluctuation for two consecutive time steps showing upstream travelling wave (UTW) \citep{DAguanno2021}.}
    \label{fig:Daguanno21}
    \vspace{-0.3cm}
\end{figure}

In~\citet{DAguanno2021}, the first vortex-shedding mode, at $f\approx2000$~Hz ($St\approx1.0$), was considered equivalent to the vortical structures that generate the upstream-travelling waves described by~\citet{Hartmann2013} and~\citet{Feldhusen-Hoffmann2018,Feldhusen-Hoffmann2021}. Its frequency is consistent with inverse scaling with chord length relative to~\citet{Hartmann2013}, which was conducted at the same Reynolds number, whereas the lower-$Re$ study of~\citet{Feldhusen-Hoffmann2018} deviates from this chord scaling. The authors identified these waves in the velocity field by subtracting a POD-derived ROM representation from the instantaneous snapshots (Figure~\ref{fig:Daguanno21}). Owing to PIV measurement limitations near the surface, however, the vortical structures were only speculated to originate in the persistently separated boundary layer near the trailing edge. \citet{Feldhusen-Hoffmann2021} did not report these waves, which are argued to propagate at the speed of sound relative to the local flow, in their DMD analysis. This is consistent with the argument of~\citet{DAguanno2021} that such weak features can be elusive and difficult to identify. By mounting the aerofoil vertically in the wind tunnel via pylons connected to a side wall, \citet{DAguanno2021a} gained visual access to the complete upper aerofoil surface and studied the spanwise behaviour of the upstream-travelling waves in detail.
The second vortical mode, originating in the intermittently separated region triggered at the shock foot, was considered unrelated to the upstream-travelling waves because of its much higher frequency, $f\approx5000$ to $8000$~Hz ($St\approx2.2$ to $3.5$). These frequencies are similar to those of the von K\'arm\'an vortex shedding reported in the numerical studies by~\citet{Szubert2015} and~\citet{Sartor2015}. The 3D effects reported in~\citet{DAguanno2021a,DAguanno2022} are discussed in \S~\ref{subsec:buffetcells}, and the flow-control studies of~\citet{DAguanno2023a,DAguanno2023} in \S~\ref{sec:delay_suppression}.

\begin{figure}%[]
  \centering
    \includegraphics[width=1\textwidth]{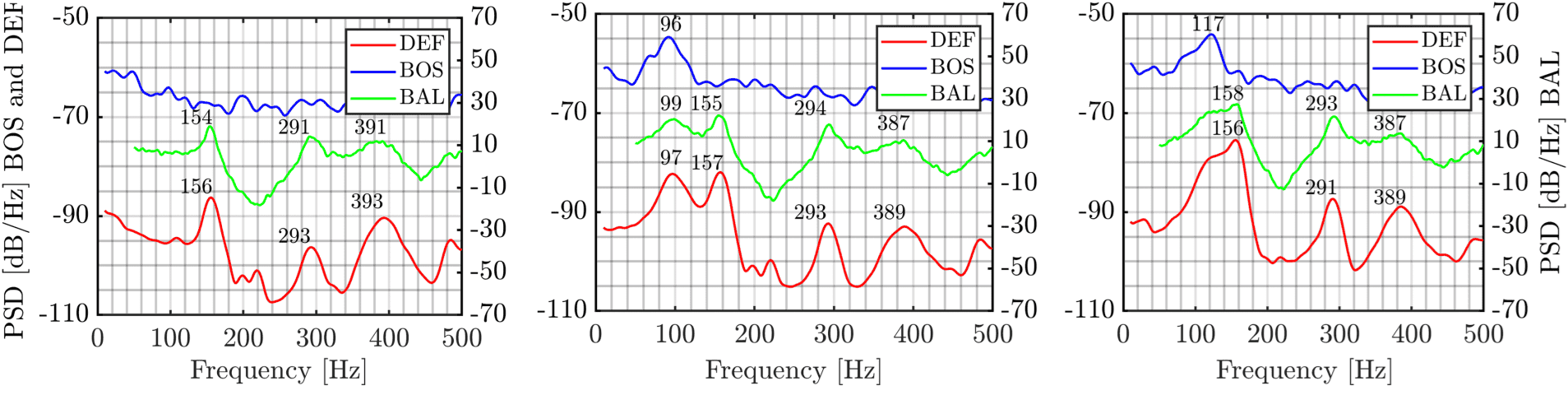}
    \caption{Frequency content of deformation near mid-span trailing edge (red), shock location from BOS (blue) and vertical force from balance (green) for set angles of attack (from left to right) $\alpha=5^\circ$, $6^\circ$ and $7^\circ$ at $M=0.74$ \citep{Accorinti2022}.}
    \label{fig:Accorinti2022_defo}
\end{figure}

\begin{figure}%[]
  \centering
    \includegraphics[width=0.66\textwidth]{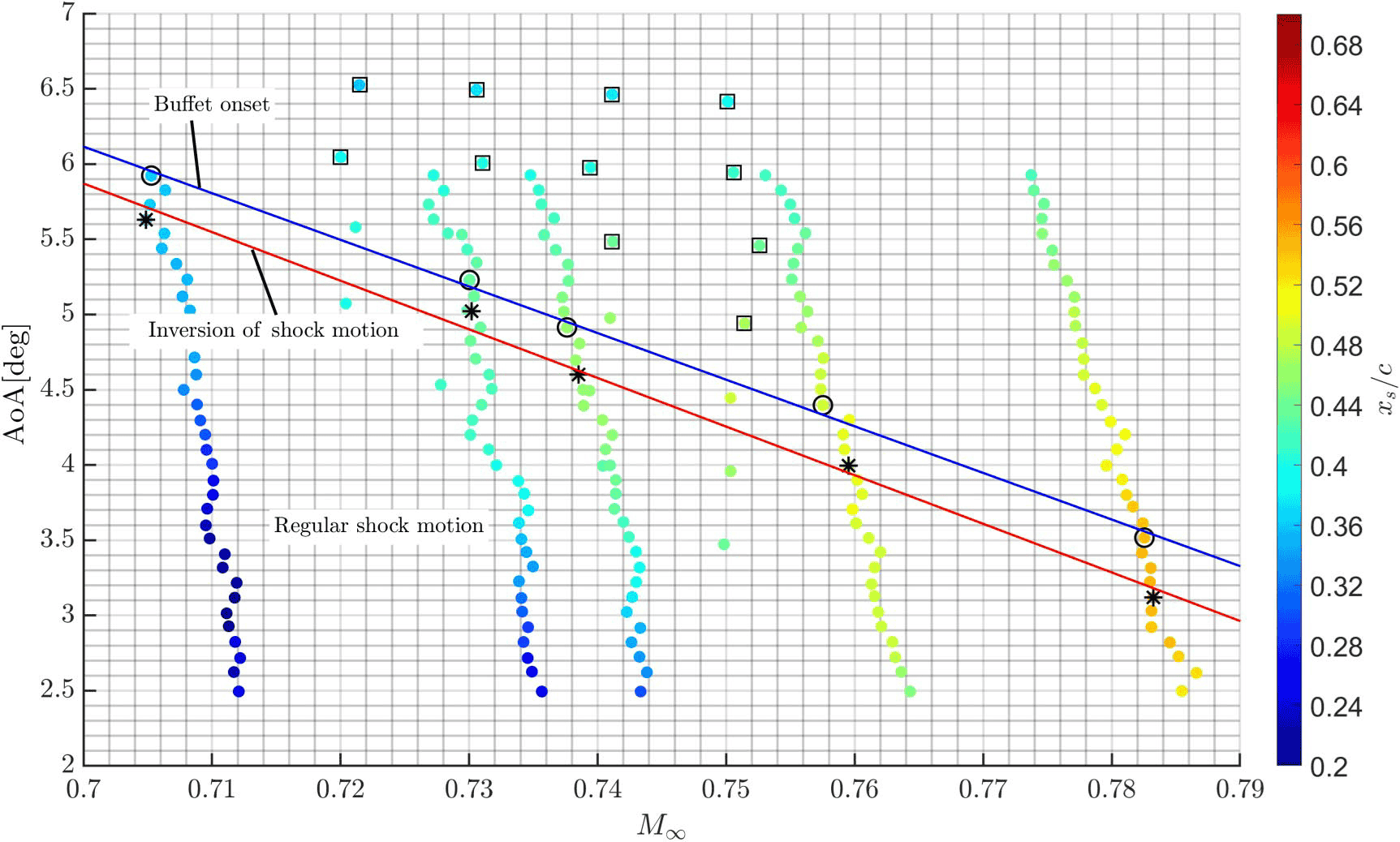}
\caption{Colour-coded time-averaged shock location in parameter space of Mach number and angle of attack. Shock motion inversion and buffet onset are represented by black stars and open black circles, respectively. Red and blue lines are corresponding linear fit functions. Black open squares highlight developed periodic buffet cases \citep{Accorinti2022}.}
    \label{fig:Accorinti2022_onset}
\end{figure}

The third series of experiments, overlapping with the Delft work and also studying the OAT15A aerofoil (chord length $c\approx0.15$~m), focused more on structural deformation and aeroelasticity~\citep{Accorinti2022,Accorinti2023,Kokmanian2022,Scharnowski2022,Scharnowski2024,Korthauer2023,Korthauer2023a}. It was conducted in the blowdown Trisonic Windtunnel Munich facility at the Bundeswehr University Munich. %One particular aspect of this test rig was 
The mounting apparatus allowed pitch rotation nearly independent of the heave deformation. More details of the wind-tunnel test rig were given in~\cite{Accorinti2021}. Besides BOS and PIV systems, the setup included a force balance, and structural deformations were measured by stereo digital image correlation. 
The influence of an elastic structural degree-of-freedom~\citep{Scharnowski2022,Scharnowski2024,Korthauer2023,Korthauer2023a} returns in \S~\ref{subsec:aeroelasticity}. The static aerofoil with a nominally rigidified apparatus was studied by \cite{Accorinti2022,Accorinti2023} and \cite{Kokmanian2022} to establish the reference characteristics of the shock-buffet dynamics. In contrast to previous OAT15A work, a larger parameter space of Mach number and angle of attack, at a nominal Reynolds number $Re\approx3\times10^6$, was systematically explored. 
Figure~\ref{fig:Accorinti2022_defo} shows the frequency content of different signals for three angles of attack. Even with rigid mounting, not all structural dynamics are eliminated, as distinct frequencies show. At the lowest angle of attack (set angle $\alpha=5^\circ$), the BOS signal for the shock location shows no distinct frequency, indicating a stable shock, whereas structural frequencies of the coupled aeroelastic system are discernable in the deformation and vertical-force measurements (wind-off frequencies of $158$~Hz for heave, $300$~Hz for coupled pitch-surge, and $389$~Hz for rigidified pitch). Beyond buffet onset, all three signals show additional frequency content for the shock-buffet dynamics at approximately $f=100$~Hz ($St=0.06$) near onset, increasing with angle of attack and Mach number. While pitch was rigid enough, the heave motion, close in frequency to the shock-buffet frequency, showed a strong increase in power spectral density. 
Besides unsteady content, \cite{Accorinti2022} observed a clear shift in onset angle of attack and smaller buffet amplitude. For instance, at Mach number $M=0.73$, the widely used onset angle of attack according to \cite{Jacquin2009} is $\alpha=3.1^\circ$ based on pressure fluctuations, whereas \cite{Accorinti2022} measured $\alpha=5.2^\circ$ based on the standard deviation of the shock location. This is a significant difference of $2^\circ$. Moreover, numerical work (see Figure~\ref{fig:NashBoundary}) suggests that shock buffet disappears above $M\approx 0.745$, whereas experiments detect shock oscillations beyond this. Figure~\ref{fig:Accorinti2022_onset} shows the measured angle of attack against Mach number. The static deformation due to the aerodynamic loading, defined as the difference between the measured and wind-off set angle of attack, was approximately $-0.6^\circ$ at $M=0.74$. The Mach number reduced slightly during an angle-of-attack sweep due to wind-tunnel effects. \cite{Accorinti2022} discussed when buffet is likely to occur and suggested the inversion of shock motion (included in the figure), in which the shock moves upstream with increasing angle of attack due to the extent of separation, as a necessary (but not sufficient) condition. 

\begin{figure}%[]
  \centering
    \includegraphics[width=0.8\textwidth]{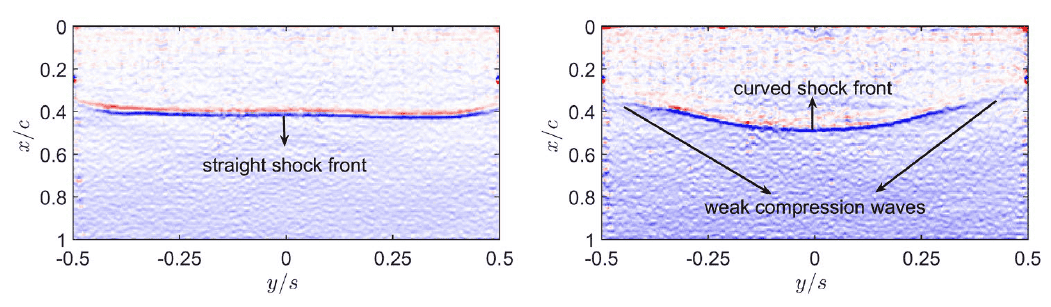}
    \caption{Instantaneous colour-coded gradient of BOS displacement field at Mach number $M=0.74$ and angles of attack $\alpha=6.5^\circ$ (left) and $5^\circ$ (right) \citep{Accorinti2023}.}
    \label{fig:Accorinti2023_side}
\end{figure}

Complementing the BOS data by \cite{Accorinti2022}, \citet{Kokmanian2022} focused on measurements using PIV that largely confirmed the companion study. Besides the dominant buffet frequency, peaks in the frequency spectrum from unsteady pressure sensors were speculated to be upstream travelling waves, although the difficulty in reliably identifying these weak flow features was reiterated, cf.~\cite{DAguanno2021,DAguanno2021a}. Similarly, \cite{Kokmanian2022} reflected on the vortical structures deemed responsible for the upstream travelling waves and the challenges in robustly estimating their convection velocity, cf.~\cite{Jacquin2009}. 
The third pitch-rigidified contribution of the third series by \cite{Accorinti2023} focused on exploring 3D features along the span, similar to the work by \cite{DAguanno2021a} using top-down BOS. Figure~\ref{fig:Accorinti2023_side} illustrates how the otherwise straight shock front is affected by the side walls. At the lower angle of attack, close to buffet onset, a significant shock curvature was present. In contrast, deeper into the buffet regime, the side-wall boundary-layer impact was found to be more limited. The authors also analysed the viewing perspective when using the BOS technique and its impact on measuring the shock position, noting that side and top views may yield different shock locations because the measurements are spatially integrated over a finite distance. Despite the presence of two very-low-frequency observations along the span, one hypothesised to result from side-wall effects and the other from the shock-vortex interaction near mid-span (cf.~\cite{Jacquin2009}), a high spanwise correlation of the shock movement and consequent dominant 2D dynamics were concluded.

Importantly, \cite{Accorinti2022} scrutinised their findings with respect to the available literature in great detail. While the big-picture trends of onset, frequency and shock motion with respect to changes in Mach number and angle of attack were found to agree reasonably well, the aforementioned significant differences in onset angle and buffet amplitude led the authors to contemplate five possible reasons for the discrepancies, including aeroelastic effects, 3D effects due to limited aspect ratio and side walls, gaps at side walls, wind-tunnel characteristics such as navigating test section blockage effects, and boundary-layer tripping. A possible sixth reason, also mentioned in \cite{Accorinti2022}, could be the chosen measure (integrated forces, local pressure, shock motion, and so on), and associated differences in experiments and simulations, to define buffet onset. They further assessed the impact of side-wall gap and boundary-layer suction on the tunnel walls, with neither found to significantly reduce the discrepancies.  
While the model deformations under load may be specific to the particular experimental setup in the third series of OAT15A tests, a similar influence in other measurement campaigns cannot be ruled out per se.

The sensitivity of experimental campaigns to the choice of facility is conceptually similar to the sensitivity of CFD results to modelling and numerical choices, such as the flow solver, meshing strategy, turbulence model and boundary conditions, although the magnitude of the variability may differ. Such sensitivities have long been recognised in computational studies of transonic buffet~\citep{Goncalves2004,Thiery2005} and remain under active investigation~\citep{Sansica2025,Sansica2027}.

Similarly to \cite{Accorinti2022}, \cite{Themiot2026} considered differences in their OAT15A experimental study compared to the original OAT15A results by \cite{Jacquin2009}. Specifically, \cite{Themiot2026} reported on the fourth series of experimental aerofoil campaigns, overlapping with the work in Delft and Munich. There were a few important changes to the aerofoil model and test rig. The aerofoil chord length was slightly increased from $c=0.23$~m in \cite{Jacquin2009} to $c=0.25$~m, corresponding to a reduction in aspect ratio from $A\!R\approx3.4$ to $A\!R\approx3$. More importantly, the wing was mounted on a heave-pitch apparatus with added splitter plates on both ends, with the wing itself experiencing significant bending deformation. To provide visual access for advanced optical measurements (specifically PIV), the model was also mounted upside-down. In this configuration, the bottom wall was replaced by a flat plate, and only the adaptive upper wall was used to account for necessary flow corrections. Overall, the rigidified (zero-degrees-of-freedom) aerofoil showed clear differences compared to the original S3Ch OAT15A test results. The discussion returns to the study of \cite{Themiot2026} in \S~\ref{subsec:aeroelasticity}.

Differing experimental findings in the literature was one aspect further elaborated on also in the fifth series of experimental campaigns that again was conducted in the facility at RWTH Aachen University now using the OAT15A profile~\citep{Schauerte2023,Schauerte2024,Schauerte2025,Schauerte2025a}. Initially, \cite{Schauerte2023} studied the aerofoil with a chord length of $c=0.15$~m in a parameter space of Mach number and angle of attack at approximately constant Reynolds number $Re=2\times10^6$. The experimental campaign paid special attention to repeatability by independently re-adjusting the wind-tunnel settings several times: smallest variations in buffet frequency and shock-motion statistics were reported for repeated data points. Similar to the numerical work by \cite{Giannelis2018}, it was shown that the shock-buffet characteristics (frequency, shock-motion amplitude, periodicity, and so on) can vary markedly over the parameter space. Hence, \cite{Schauerte2023} explored various buffet criteria and proposed a new buffet index that combines normalised shock-motion amplitude, its standard deviation, and distinctness of frequency peaks, %Figure~\ref{fig:schauerte2023} visualises this index 
revealing clear variation over the parameter space dependent on its components. Regardless of whether the buffet index will prove to be practical and reliable, it demonstrates that the convenient assumption of uniform buffet characteristics over a wider parameter space should be reconsidered. The study was expanded in \cite{Schauerte2025} to investigate three aerofoils of differing chord lengths, specifically $c=0.1$~m, $0.15$~m and $0.2$~m, proportionately impacting the Reynolds number between $Re=1.3\times10^6$ and $2.7\times10^6$, thereby further expanding the parameter space and exposing the upstream boundary-layer state as an additional factor. Despite the aspect ratio varying by a factor of two between $A\!R=4$ and $2$, the authors stated a substantially 2D buffet character in the centre planes. In addition, due to some qualitative difference in the shock-buffet characteristics for the case with lowest chord length (and hence Reynolds number), a strong influence of the (predominantly and assumed) turbulent upstream boundary-layer state and a practical lower limit on Reynolds number for wind-tunnel testing of turbulent buffet were suggested.

In a different line of work, \cite{Schauerte2024} focused on the near wake as a precursor study to the efforts in \cite{Schauerte2025a}, investigating the interaction of the wake with a tailplane. The experiments were largely in line with related numerical work~\citep{Kleinert2024} in that the low-frequency buffet unsteadiness modulates the vortex shedding, depending on the buffet phase, in the frequency band of $St=2$ to $3$. With an upstream travelling shock wave and resulting large wake, the vortical structures exhibited a characteristic lower-frequency (higher-wavelength) behaviour centred around the lower end of the frequency band near $St=2.1$. For phases of recovered flow on the main wing, higher-frequency vortex shedding at the upper end near $St = 2.7$ was observed. These fluctuations, differing by one order of magnitude, will be imprinted on the tailplane (see Figure~\ref{fig:Kleinert2024}).

The number of experimental campaigns on aerofoil shock buffet has been extraordinary. While the variety of selected aerofoil geometries was limited to a few, most prominently the OAT15A supercritical aerofoil, experimental techniques routinely featured, besides conventional data acquisition, a whole range of advanced optical diagnostics. The resulting vast volumes of data, intended to clarify the dynamics surrounding the unsteady phenomenon, have unfortunately not yet resulted in a consensus on the origin and mechanism of the unsteadiness.

\subsubsection{Aerofoil shock buffet mechanism}
\label{subsubsec:mechanism}

\begin{figure}%[]
  \centering
    \includegraphics[width=.7\textwidth]{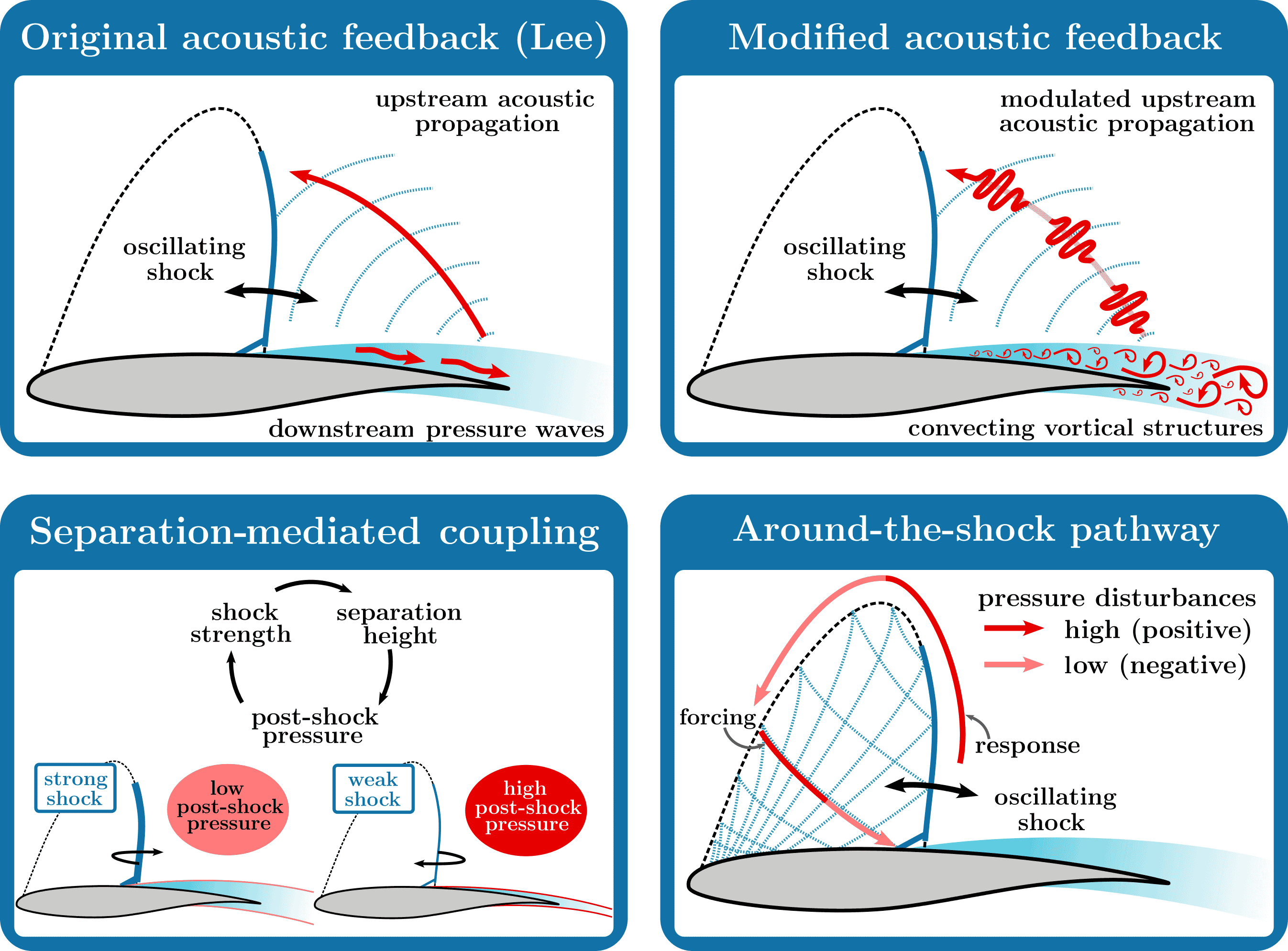}
    \caption{Schematic representations of candidate mechanisms sustaining aerofoil buffet: (top left) original trailing-edge acoustic-feedback mechanism; (top right) modified acoustic-feedback interpretation involving downstream-convecting vortical structures and amplitude-modulated acoustic waves; (bottom left) coupling between shock strength, separation height, and post-shock pressure; (bottom right) pressure-disturbance propagation around the shock.}    
    \label{fig:airfoil_mechanisms}
\end{figure}

A recurring theme in the aerofoil literature on transonic shock buffet is the acoustic feedback mechanism, initially proposed by \cite{Lee1990}, often framed as incompatible with the global instability viewpoint, first presented by \cite{Crouch2007,Crouch2009a,Crouch2009}, although some authors regard the feedback loop as the physical mechanism of the global mode~\citep{Jacquin2009,Hartmann2013}, and others attribute buffet to an unstable shock/separation interaction without acoustic feedback~\citep{Iovnovich2012}. In essence, the feedback mechanism considers perturbations, triggered at the shock location, convecting downstream in the separated boundary layer and, upon passing over the trailing edge, emitting acoustic waves which travel back upstream in the subsonic flow, eventually interacting with the shock to sustain the unsteadiness (Figure~\ref{fig:airfoil_mechanisms}, top left). The model provides a characteristic buffet frequency based on the upstream and downstream propagation velocities. The comparison in \cite{Lee1990} already showed deviations of up to about $30\%$ and relied on an empirically calibrated upstream wave speed, which was examined computationally by~\cite{Lee1994}. The first important numerical analysis supporting the mechanism was due to \cite{Deck2005}. The seminal experimental work by \cite{Jacquin2009} provided an intricate discussion of the aerofoil mechanism, essentially setting the wider research agenda since. In particular, the authors contemplated the origin, nature and propagation speed of downstream and upstream travelling disturbances and the interaction between 2D/3D effects in the nominally 2D experiment. While the whole discourse is not repeated here, quite different downstream propagation speeds were, for example, estimated from cross-correlation of unsteady pressure data (about $0.07V_\infty$) and from the viewpoint of a Kelvin-Helmholtz mechanism (about $0.5V_\infty$). \cite{Garnier2010} numerically expanded on the acoustic propagation path along the lower aerofoil surface, finding Lee's formula to overpredict the buffet frequency. \cite{Hartmann2013} refined the model by taking the upper end of the shock as the main interaction region, and explained the order-of-magnitude frequency gap between shock motion and vortical structures, with their passage over the trailing edge deemed responsible for the acoustic wave generation, via shock-driven modulation of the acoustic wave amplitude~(Figure~\ref{fig:airfoil_mechanisms}, top right).

%experiments since 2017, first block
The experiments of the last decade, while addressing the points raised by~\cite{Jacquin2009}, expressed differing viewpoints on the acoustic feedback mechanism, partly because frequency estimates are very sensitive to the assumed propagation velocities~\citep{Accorinti2023}. The upstream branch is the better established: \cite{Hartmann2013} and \cite{DAguanno2021a} both measured upstream travelling waves at about $80$~m/s ($0.35V_\infty$), i.e.~the speed of sound relative to the local flow velocity, at a Strouhal number $St\sim 1$. \cite{Feldhusen-Hoffmann2018} substantiated the idea of~\cite{Hartmann2013} by experimenting with amplitude modulation of artificially generated acoustic waves, argued to be otherwise driven naturally by the shock-motion frequency itself, and \cite{Feldhusen-Hoffmann2021} identified a buffet mode and a vortex mode at the trailing-edge noise frequency as the two branches of the loop. While the shock dynamics were forced successfully, cancelling the natural acoustic waves with an amplitude- and phase-modulated artificial source (though technically demanding), which would test whether the unsteadiness depends on them, was not considered. \cite{DAguanno2021a} found the upstream waves throughout the buffet cycle with modulated strength, in line with~\cite{Hartmann2013}, yet \cite{DAguanno2021} estimated the shedding frequency of the vortices from the shock-induced separation, using an assumed convection velocity of $100$ to $140$~m/s ($0.4$ to $0.6V_\infty$), at $5000$ to $8000$~Hz ($St\sim2.2$ to $3.5$), roughly three times too high to be responsible for the upstream waves. Instead, vortices from the persistently separated trailing-edge region, with strength modulated by the pulsating shock-foot separation, were speculated (due to a lack of spatial resolution near the wall) to be the key. \cite{Kokmanian2022} measured convection velocities of $50$ to $150$~m/s ($0.2$ to $0.6V_\infty$), increasing with chordwise position and far above the $0.05$ to $0.12V_\infty$ of earlier studies, and concluded that the velocity of the vortices must be measured directly.

%second block
The order of events has become the chicken-and-egg dilemma of shock-buffet aerodynamics (and, in aeroelastic studies, of the aerofoil motion too, cf.~\S~\ref{subsec:aeroelasticity}). \cite{Hartmann2012} regarded the pulsation of the separation as a reaction to the shock motion, \cite{DAguanno2021} found the trailing-edge separated area to lag the shock by about a tenth of the cycle, and \cite{Feldhusen-Hoffmann2021} likewise found the shock movement to precede the pulsation of the recirculation region. Based on the pressure-recovery argument of~\cite{Pearcey1958}, a quasi-steady viewpoint instead has the extent of separation and the shock position jointly determined through the equality and compatibility conditions at the trailing edge and along the wake, and \cite{Accorinti2022} argued that, since the inversion of shock motion and its rate do not change after onset, buffet may be an unsteady way of satisfying these conditions, leaving open what turns the solution from steady to unsteady. Differently again, \cite{Scharnowski2024} concluded that the shock motion is led by events at the shock foot, with the aerofoil pitching lagging behind. These statements concern different quantities, and the phase between shock and aerofoil motion changes with height above the surface~\citep{Scharnowski2024,Korthauer2023a}, which is critical given the limited optical access in the immediate vicinity of the wall in experimental studies. The finding of \cite{Scharnowski2024} is at odds with the upper-shock interaction region assumed by~\cite{Hartmann2013}, but not necessarily with feedback as such: \cite{Scharnowski2022} could not detect upstream travelling waves, yet considered the feedback neither verified nor disproved, and \cite{Klinner2021} found no trailing-edge acoustic waves in a compressor cascade but feedback between the shock-foot region and a plane upstream of the shock, in line with the numerical evidence discussed below. \cite{Ibarra2027} concluded in turn that within and just downstream of the shock-foot region, it is the separation that leads the events. Part of the disagreement may also reflect facility and model differences, as buffet onset and frequency vary markedly between experiments~\citep{Accorinti2022,Scharnowski2024}.

%scale-resolving simulations
Scale-resolving simulations, as the name suggests, resolve, rather than model, most of the turbulent scales in the flow, and are free of the optical-access and sensor-placement limitations of experiments. This should make them well suited to settling the dilemmas discussed above. The findings from early studies were mixed, however, with a Lee-type frequency estimate supported by~\cite{Deck2005} but overpredicted by~\cite{Garnier2010}, who also pointed to a lower-surface path. RANS-based sensitivity analyses had meanwhile questioned the acoustic path, as damping the fluctuations outside the boundary layer between shock and trailing edge was found not to suppress the oscillation, instead pointing to the shock foot as essential and the post-shock separation~\citep{Paladini2019a} (cf.~\S~\ref{subsec:RANS-level aerodynamics}). Relative to the volume of scale-resolving buffet work in the literature, few studies have made the mechanism their direct priority, and those that did reached different conclusions. \cite{Moise2022,Moise2023} found that the wake mode of vortex shedding, and with it the acoustic field, contrary to their ILES data, is absent from URANS solutions that nonetheless reproduce buffet, and concluded that wave-propagation feedback models lack convincing support and may be incorrect. \cite{Iwatani2023}, building on the WMLES of \cite{Fukushima2018}, used resolvent analysis of WRLES to identify two mechanisms said to be jointly responsible for sustaining buffet: the periodic variation of the separation height near the trailing edge, modulating the pressure behind the shock (Figure~\ref{fig:airfoil_mechanisms}, bottom left), and pressure disturbances travelling around the shock to the pre-shock region (Figure~\ref{fig:airfoil_mechanisms}, bottom right). Adopting this pressure probe analysis, \cite{Lusher2026a} found the trailing-edge separation height to lag the shock strength by about an eighth of a cycle in turbulent buffet, and demonstrated this phase-coherent coupling to be lost for certain cases with transitional upstream boundary layers that exhibited reduced low-frequency shock motion, while cautioning that a single causal mechanism is hard to assert. \citet{Yan2026} proposed a complementary, qualitative explanation from DDES data based on dilatation, shear and thermodynamic effects, in which trailing-edge acoustic waves remain one component of a multimodal wave system, while conceding that the correlation between shock strength and these waves cannot be quantified. These studies differ in aerofoil, Reynolds number, transition treatment, spanwise extent and analysis tool, and rarely apply the diagnostics on which the experimental disagreements hinge. Applying experimental post-processing (e.g.~space-time correlations and band-pass filtering for convection velocities, shedding frequencies, and phase relations as a function of height above the surface) to scale-resolved data, with the experimental resolution and wall-distance limits imposed, would show whether contested quantities depend on the method rather than the flow, for instance whether the spread in reported convection velocities (about $0.05$ to $0.5V_\infty$) reflects the frequency band and height analysed. Simulations also permit interventions that experiments cannot realise, such as damping of the acoustic waves in certain regions of the flow.

%closing
A definitive consensus on the aerofoil buffet mechanism therefore remains elusive. Experiments and simulations differ not only in configuration but also in which quantity is measured, at what height above the surface, and how the data are processed, so that seemingly conflicting findings may describe different, not mutually exclusive, pathways, and the available data are too incomplete to show a clear picture. Progress will therefore depend less on forced reconciliation than on coordinated effort: shared benchmark cases, open experimental and scale-resolved datasets including near-wall data, common analysis pipelines applied to both, and targeted tests designed to discriminate between candidate mechanisms, such as suppressing the acoustic path. These efforts should also be closely connected to active research on flow control devices, as described in \S~\ref{sec:delay_suppression}, which aim to manipulate and disrupt the underlying physical mechanisms in order to delay and suppress buffet.

\subsection{On the coexistence of 2D and 3D buffet modes}
\label{subsec:buffetcells}

Despite the large body of work devoted to the 2D aerofoil chordwise unsteadiness, transonic buffet is an intrinsically 3D phenomenon. Accordingly, both purely 2D and 3D studies performed on narrow spanwise domains provide fundamentally incomplete representations of the flow physics. This section therefore considers buffet dynamics on unswept and swept wings when a sufficiently large spanwise direction is introduced, or equivalently when spanwise perturbations are admitted in biglobal analysis, thereby bridging the quasi-2D mode discussed in \S~\ref{subsec:2Dbuffet} and the fully 3D behaviour observed on finite wing and full aircraft in \S~\ref{subsec:complexgeometries}.

\subsubsection{RANS and stability-based studies}

\begin{figure}%[]
  \centering
    \includegraphics[width=0.63\textwidth]{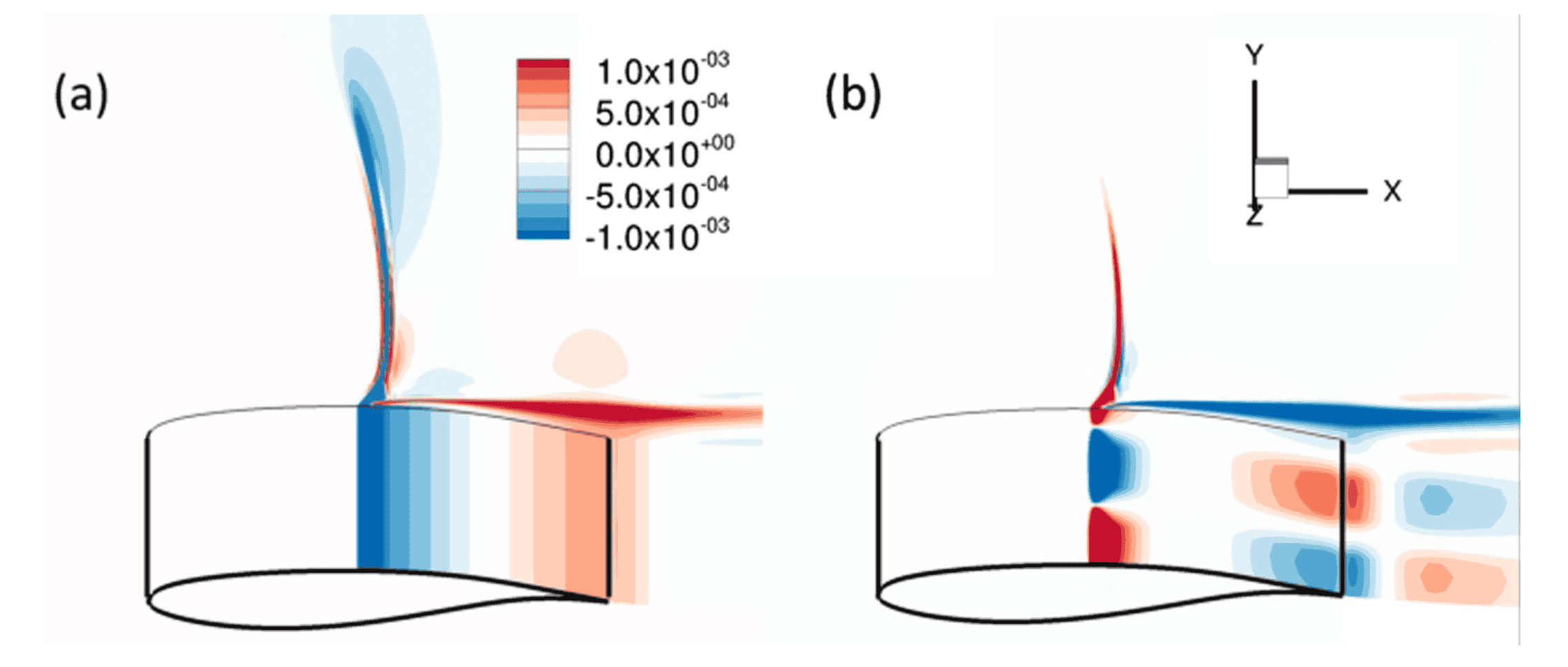}
    \caption{Mode shapes for real part of total energy component of (a) 2D buffet shock-oscillation mode ($\omega = 0.45, \beta=0$) and (b) 3D buffet-cell mode ($\omega = 0, \beta=2\pi$) from 2.5D GSA \citep{Paladini2019b}.}
    \label{fig:Paladini2019b}
    \vspace{-0.3cm}
\end{figure}

Focusing first on computational studies, one of the first attempts to extend the literature beyond the 2D mode was provided by \cite{Iorio2014}, using direct and adjoint GSA of a NACA~0012 aerofoil at $Re=10\times10^6$ and considering both 2D proper (note that this is the limiting case of 2.5D biglobal stability with the spanwise wavenumber $\beta$ going to infinity) and 3D extruded aerofoil (triglobal) analyses. The span-homogeneous unstable mode from the triglobal analysis was the same as the 2D aerofoil mode, whereas 3D buffet-cell modes were not found, possibly due to the use of spanwise/lateral symmetry boundary conditions that might have prevented the correct forming of spanwise structures. 
This picture was later clarified on unswept and swept infinite wings by~\citet{Crouch2019,Crouch2020} with the OAT15A aerofoil using a 2.5D biglobal stability approach. For the unswept wing, they recovered the familiar nominally-2D oscillatory buffet mode, with a spanwise wavelength exceeding ten chords, but also identified additional stationary span-periodic modes over two distinct wavelength bands, centred approximately around one chord and one-tenth of a chord. The associated mode shapes showed that the intermediate-wavelength branch retained the shock/shear-layer structure characteristic of the aerofoil buffet mode, whereas the short-wavelength branch was strongly confined to the post-shock separated shear layer.  
The introduction of sweep had different effects on these modal families. At very long wavelengths, the aerofoil mode split into inboard- and outboard-propagating branches, with the inboard-running branch exhibiting the larger growth rate and therefore expected to dominate. By contrast, the stationary intermediate- and short-wavelength branches became outboard-travelling modes, producing a broad-band response at frequencies substantially higher than those of the long-wavelength aerofoil mode.
Time-marching URANS simulations on span-periodic unswept wings broadly confirmed this modal picture, despite some quantitative differences in the growth rates. Related work of \cite{Garbaruk2021} investigated differences in onset conditions between fully-turbulent boundary layers and those with transition fixed at various chordwise positions on both sides of the wing, mimicking the effect of an experimental trip strip. The extended laminar flow regions had a destabilising effect compared to fully turbulent cases, slightly reducing the critical angle of attack (Figure~\ref{fig:Garbaruk2021}, discussed further in \S~\ref{sec:BLstate}).

Also using biglobal stability analysis, \citet{Paladini2019b} explicitly traced the evolution of transonic buffet from the 2D aerofoil problem to the 2.5D infinite-swept-wing case. For an unswept infinite wing, similar to \cite{Crouch2019}, they identified two distinct unstable branches, shown in Figure~\ref{fig:Paladini2019b}: the oscillatory aerofoil buffet mode and a strongly-amplified, span-periodic, zero-frequency mode associated with regular patterns in the separated boundary layer, interpreted as buffet cells. Introducing sweep weakly damped the aerofoil mode, while the second branch remained unstable and acquired a non-zero frequency as the cells were convected outboard. The study provided a direct modal juxtaposition, between the classical aerofoil buffet instability and the travelling buffet-cell dynamics observed on swept wings. The authors also introduced an empirical relation between sweep angle $\Lambda$ and frequency/convection velocity of the span-periodic buffet cells (e.g.~$V_c/V_{\infty} \approx 0.7\tan\Lambda$). Compared to the low-frequency 2D mode, the frequency of the span-periodic mode increases monotonically with sweep and is found around $St\approx 0.3$ for sweep angles typically found on commercial aircraft ($\Lambda \sim 25^{\circ}$ to $35^{\circ}$). Adjoint and wavemaker analyses further showed that the core of the span-periodic mode is concentrated almost entirely within the separated region, with a maximum near the shock foot, whereas the 2D buffet mode retains a much stronger sensitivity distributed along the shock.

\begin{figure}%[]
  \centering
    \includegraphics[width=0.485\textwidth]{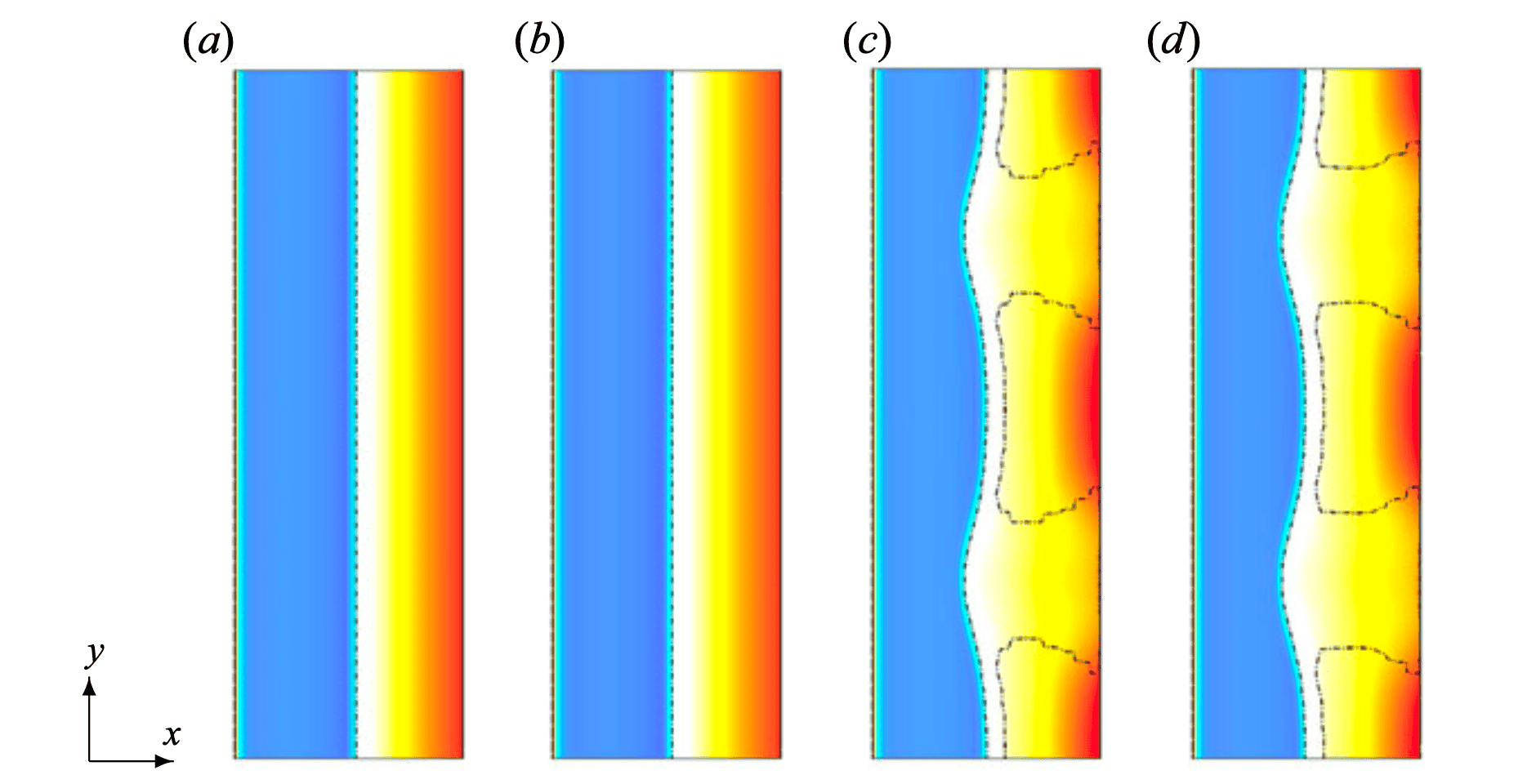}
    \includegraphics[width=0.485\textwidth]{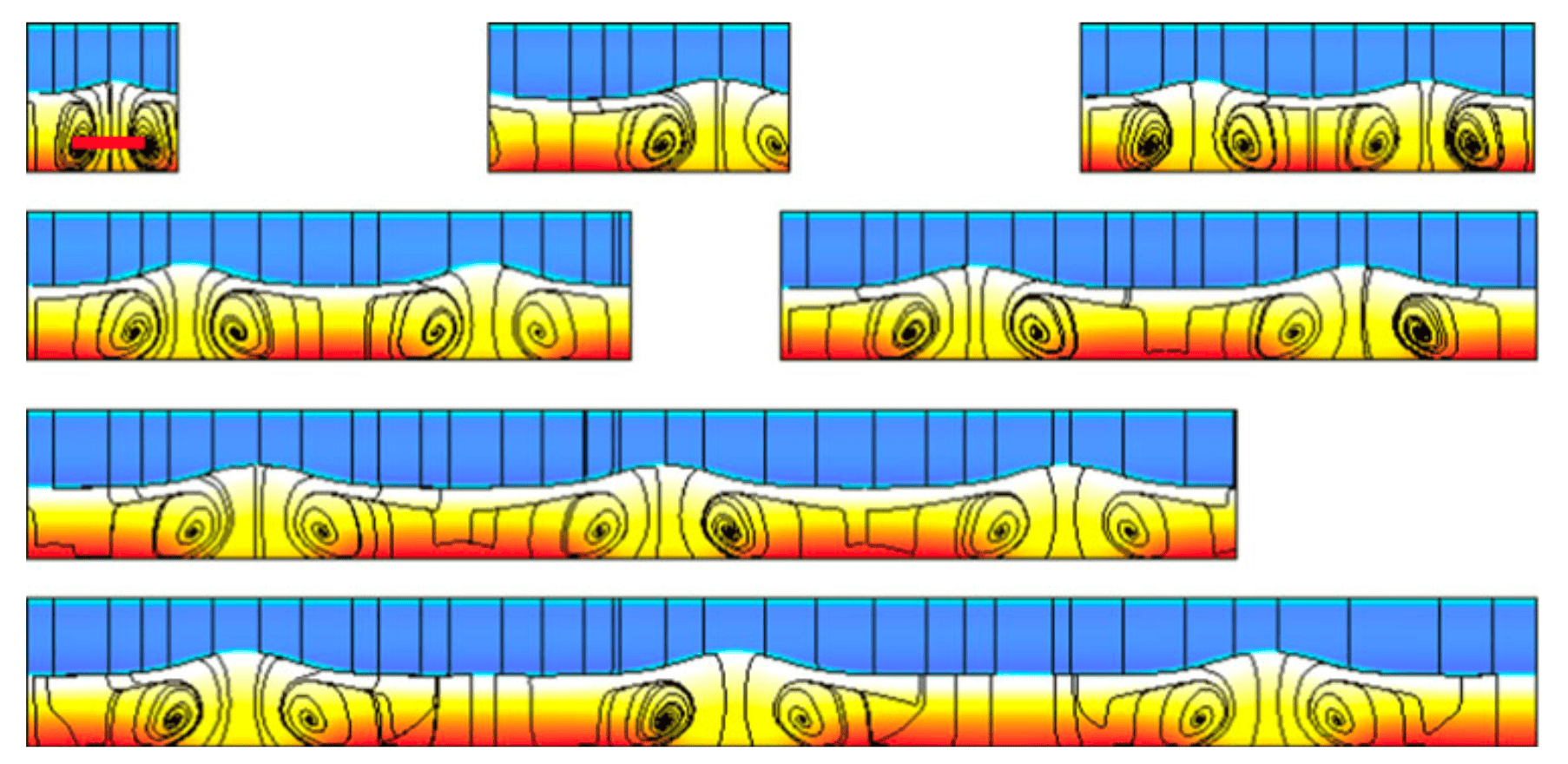}
    \caption{(left) Development of spanwise shock-distortion mode at an aspect ratio $A\!R=3$ with increasing angle of attack $\alpha=3.2^\circ$ to $3.5^\circ$ and (right) its aspect-ratio dependence at $\alpha=3.5^\circ$ between $A\!R=1$ and $10$ \citep{He2021}.}\label{fig:He2021}
\end{figure}

\begin{figure}%[]
  \centering
    \includegraphics[width=0.8\textwidth]{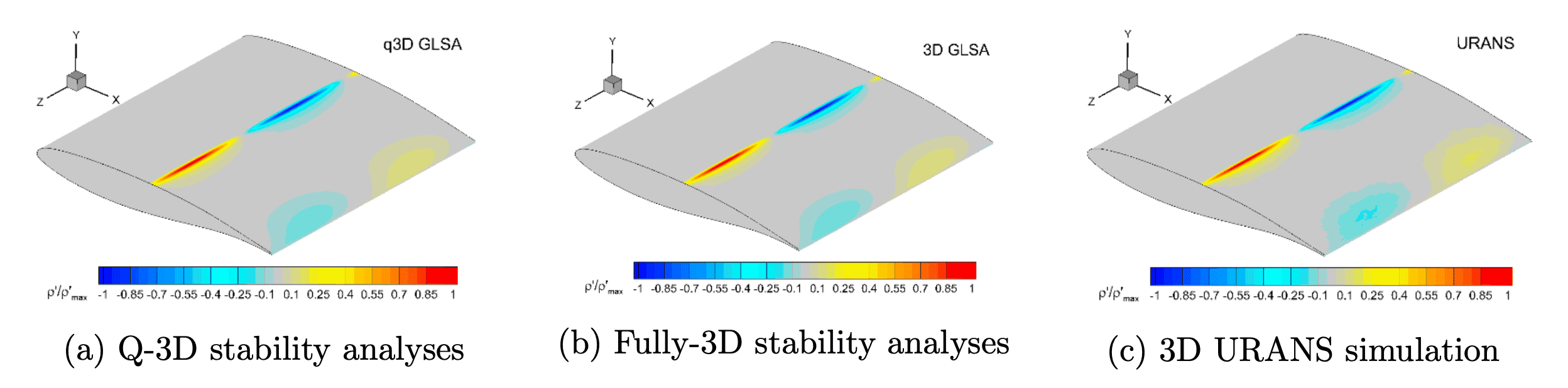}
    \caption{Consistency in span-periodic buffet mode shape prediction for quasi-3D (2.5D) GSA, 3D GSA and URANS approaches \citep{Belyaev2022}.}\label{fig:Belyaev2022}
    \vspace{-0.3cm}
\end{figure}

\citet{He2021} later extended this to fully 3D, applying their triglobal stability method to span-periodic infinite wings of finite aspect ratio. For spanwise-uniform base flows, their results agreed with the earlier quasi-3D studies \citep{Crouch2019,Paladini2019b}, recovering the oscillatory aerofoil-like buffet mode and several monotone shock-distortion modes on unswept wings.
With sweep, the shock-distortion modes became outboard-travelling disturbances, while the long-wavelength continuation of the aerofoil mode separated into inboard- and outboard-running branches. The inboard-running branch exhibited the larger growth rate, as in the earlier biglobal results.
Consistent with the quasi-3D studies, the wavelength of the leading span-periodic buffet-cell mode was approximately $\lambda/c = 1$, selected by the imposed spanwise width of the aerofoil. They further considered genuinely-3D, spanwise non-uniform base flows for the unswept case, for which cellular base states (resulting from the growth of the unstable shock-distortion modes) and spanwise-irregular modes were obtained, with the dynamics showing sensitivity to the imposed aspect ratio (Figure~\ref{fig:He2021}). Non-linear time-marching simulations initiated from both spanwise-uniform and spanwise-non-uniform base flows broadly confirmed these stability characteristics.

In a similar vein to \cite{Crouch2019,Crouch2020}, \cite{Paladini2019b} and \cite{He2021}, \cite{Belyaev2022} performed comparisons between quasi- and fully-3D GSA and 3D URANS on the OAT15A aerofoil. Good agreement was observed, demonstrating consistency for the span-periodic mode between the three approaches (Figure~\ref{fig:Belyaev2022}). Stability predictions for the onset angle of attack were found to be within $0.03^{\circ}$ of the 3D URANS data, with the quasi-3D GSA, unsurprisingly, shown to be the most computationally efficient approach.

A complementary line of work, developed by \citet{Plante2020,Plante2021}, examined buffet-cell dynamics on infinite unswept and swept wings using a combination of non-linear URANS and GSA. By comparing transonic buffet on the OALT25 wing section with subsonic stall on a NACA~4412 wing, they argued that buffet cells are closely related to the stall-cell structures observed at low speed and may share a common physical origin. Their results further showed that these cellular patterns coexist with the underlying 2D buffet dynamics in transonic conditions, while their number and characteristics depend on the spanwise period, imposed by the aspect ratio, and sweep angle. For instance, the $\tan\Lambda$ relation between sweep angle and convection velocity for the spanwise-travelling modes was found to be similar with that of \citet{Paladini2019b}, albeit with a slight variation of the reported scaling factor.

Collectively, quasi- and fully-3D GSA, together with 3D URANS computations, have played a central role in identifying and characterising the quasi-3D component of transonic buffet on unswept and swept infinite wings and form the core of the current understanding of this phenomenon. 
At the same time, however, these approaches remain rooted in RANS-modelling assumptions, whether through turbulence closures or through linearisation about a base flow obtained in the same manner. Their predictions must therefore be interpreted in light of the inherent simplifications, which are especially prone to error for the type of massively separated flows found in buffet. Nevertheless, taken together, these studies established the now-standard modal picture for infinite-wing buffet, specifically a low-frequency, nominally-2D oscillatory mode coexisting with additional span-periodic modes, initially monotone for unswept wings, that become travelling disturbances under the influence of sweep.

\subsubsection{High-fidelity scale-resolving simulations}

To assess how the nominally-2D and quasi-3D flow components manifest in fully non-linear scale-resolving simulations, early attempts to move beyond quasi-2D buffet physics include the studies of \cite{Zauner2020a} and \cite{Moise2022}. Both employed ILES to study \emph{laminar buffet} on the V2C aerofoil with an aspect ratio up to $A\!R=1$ at a moderate Reynolds number $Re=0.5\times10^6$, approximately six times lower than in the preceding lower-fidelity RANS-level aerodynamics. Neither study identified a 3D buffet-cell mode, despite the spanwise extent being of the same order as the characteristic spanwise wavelength reported previously~\citep{He2021} and both unswept and swept configurations being tested. This absence may reflect the narrow parameter range considered, the marginal spanwise extent of the computational domain, or, alternatively, the lack of turbulence in the upstream boundary layer. Further discussion of the differences between laminar and turbulent buffet is deferred to \S~\ref{sec:BLstate}.

\begin{figure}
    \centering

    % Left column
    \begin{minipage}[t]{0.5\textwidth}
        \vspace{0pt}
        \centering
        \includegraphics[width=\linewidth]{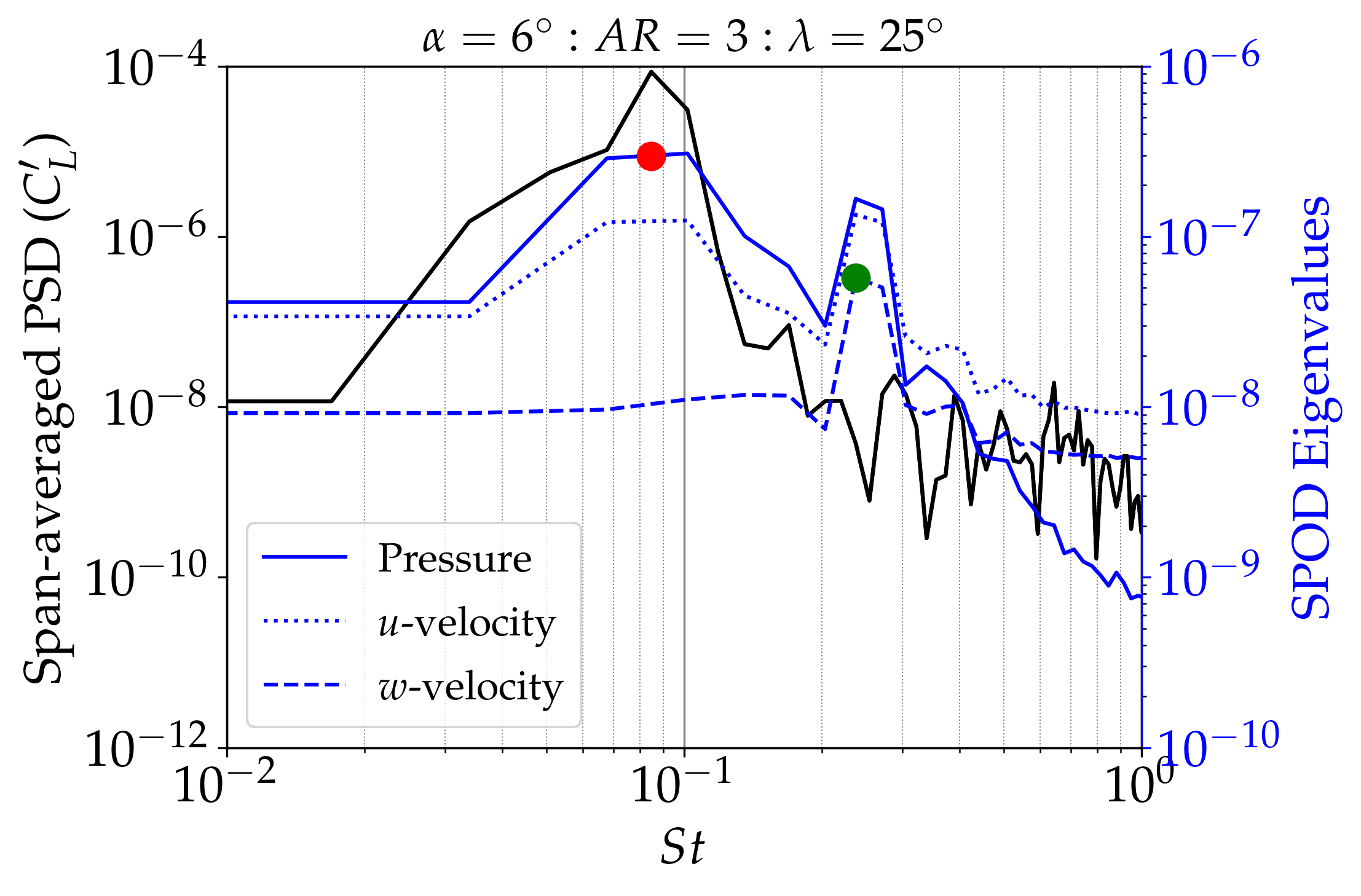}
    \end{minipage}
    \hfill
    % Right column
    \begin{minipage}[t]{0.45\textwidth}
        \vspace{0pt}
        \centering
        \includegraphics[width=\linewidth]{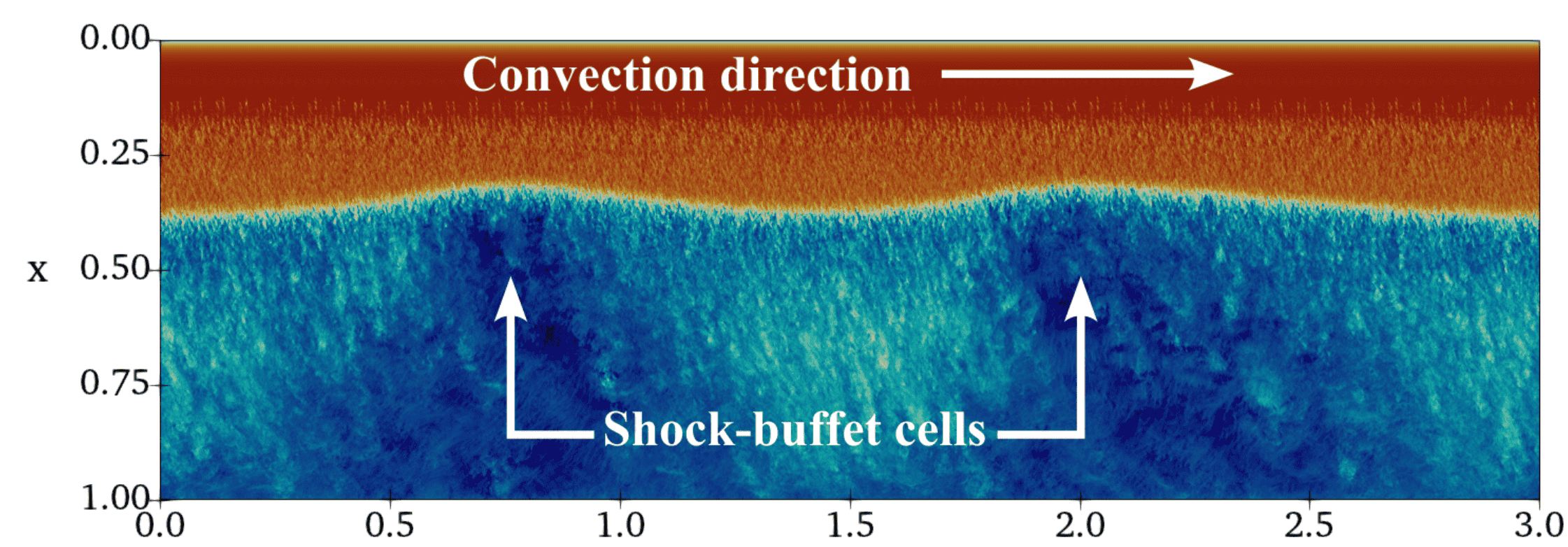}

        % \vspace{0.5cm}

        \includegraphics[width=0.97\linewidth]{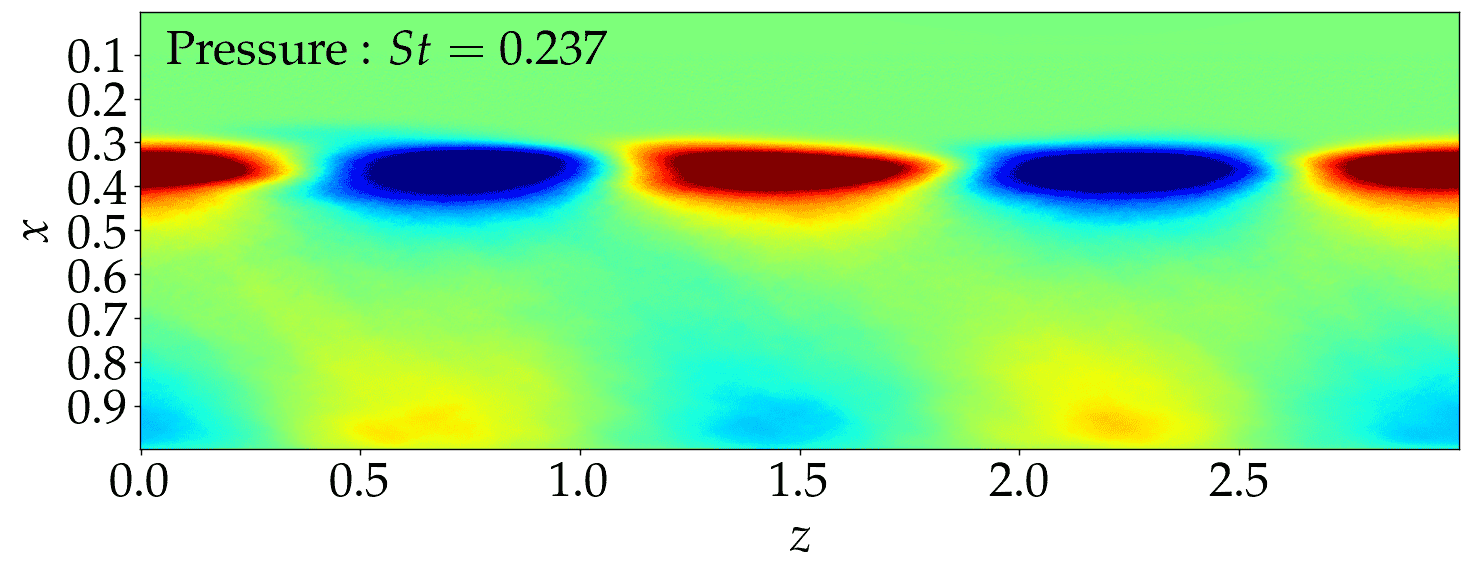}
    \end{minipage}
    \caption{Swept infinite CRM wing at $A\!R=3$ showing (left) power spectral density (PSD) and SPOD spectra identifying the coexisting (red) 2D and (green) 3D buffet modes, and (right) top-down streamwise velocity visualisation of 3D buffet cells over the aerofoil suction side and corresponding SPOD pressure mode at $\Lambda=25^{\circ}$ \citep{Lusher2026}.}
    \label{fig:Lusher2026}
    \vspace{-0.3cm}
\end{figure}

The first scale-resolving identification of the 3D buffet mode on unswept wings was provided by \cite{Lusher2025}. Turbulent buffet on an extruded CRM aerofoil with aspect ratios between $A\!R=1$ and $3$ was simulated with ILES, requiring up to $8\times10^9$ mesh points. As in other high-fidelity studies, the Reynolds number was limited to $Re=0.5\times10^6$ in order to make the computational cost tractable on available hardware, while still simulating fully turbulent upstream conditions. After first identifying the onset angle of attack of the 2D aerofoil mode, $\alpha \approx 4.5^{\circ}$, through a combined GSA/URANS/ILES cross-comparison \citep{Lusher2024,Lusher2025a}, the authors examined the $A\!R=2$ case at three angles of attack $\alpha=5^{\circ}$, $6^{\circ}$ and $7^{\circ}$. In contrast to earlier GSA literature~\citep{Crouch2019,Paladini2019a,Plante2020,Plante2021,He2021}, predicting near-simultaneous onset of the 2D and quasi-3D buffet modes, only the instantaneous flow fields at $\alpha=6^{\circ}$ and $7^{\circ}$ revealed a pronounced 3D shock-distortion mode with spanwise wavelength $\lambda/c \sim 1$ to $1.5$, whereas the $\alpha=5^{\circ}$ case remained spanwise uniform and quasi-2D at all times. % despite the presence of the 2D shock-oscillation mode. 
The instantaneous flow fields for $\alpha = 5^{\circ}$ showed no clear macroscopic three-dimensionality, although SPOD analysis based on the spanwise velocity component did reveal a very weak spanwise perturbation at the comparable wavelength. This suggests that, even if the 2D and 3D branches become unstable at similar onset conditions, as indicated by GSA studies, the 3D component may still remain too weak to produce an appreciable shock distortion in the instantaneous flow field in some cases. The 3D mode at the higher angles of attack was further shown to be intermittent in time and strongest during low-lift phases of the low-frequency buffet cycle, with the number of separation cells depending on both the angle of attack and the spanwise domain width. In these unswept cases, the 3D mode was quasi-stationary, with no preferred spanwise convection direction.

A follow-up ILES study by \cite{Lusher2026} extended these results to examine the role of sweep on the same CRM aerofoil configuration with $A\!R=3$. Two cases were considered over a range of sweep angles, specifically a quasi-2D buffet case at $\alpha=5^{\circ}$ and a 3D buffet case at $\alpha=6^{\circ}$. The unswept quasi-2D case remained essentially 2D even when sweep was increased to $\Lambda=25^{\circ}$: although intermittent patches of separation appeared near the trailing edge, the shock front remained spanwise uniform at all times. By contrast, the $\alpha=6^{\circ}$ case exhibited strong three-dimensionality (Figure~\ref{fig:Lusher2026}) at all sweep angles, leading the authors to conclude that significant mean-flow separation at the shock is a necessary condition for 3D buffet dynamics to become dominant, even when the spanwise extent is sufficient to accommodate at least two spanwise wavelengths of the buffet-cell mode. The quasi-stationary (near-zero-frequency) mode at unswept conditions \citep{Lusher2025} shifted to higher frequencies ($St = 0.06$ to $0.33$) commensurate with the sweep angle (Figure~\ref{fig:Lusher2026}), in good agreement with the convection-velocity scaling proposed in earlier lower-fidelity URANS/GSA studies \citep{Paladini2019a,Plante2020}.

Taken as a whole, the literature on numerical studies confirms that buffet on unswept infinite wings is not governed by a single instability mechanism. Rather, the familiar low-frequency 2D shock-oscillation mode persists as the backbone of the dynamics, while additional span-periodic (quasi-) 3D buffet-cell modes become admissible once a spanwise direction (of length equal to or exceeding the aerofoil chord length) is introduced. In unswept configurations, these (quasi-) 3D structures are found to be quasi-stationary, whereas sweep converts them into travelling buffet-cell modes with substantially higher frequencies. High-fidelity simulations further suggest that, although the onset of the 2D and 3D branches may be closely related, the latter does not necessarily produce an immediately visible macroscopic shock distortion unless the mean-flow separation is sufficiently developed.

\begin{figure}%[]
  \centering
    \includegraphics[width=0.26\textwidth]{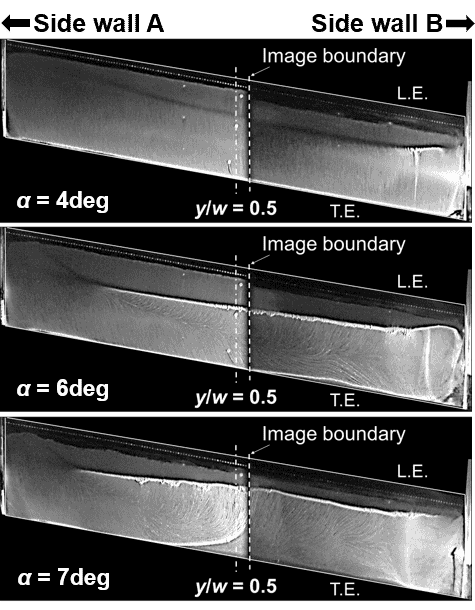}
    \includegraphics[width=0.33\textwidth]{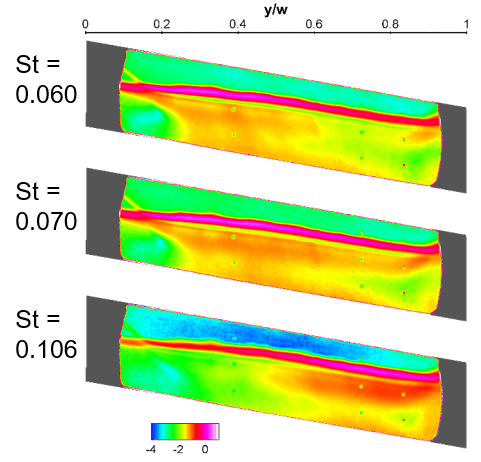}
    \includegraphics[width=0.33\textwidth]{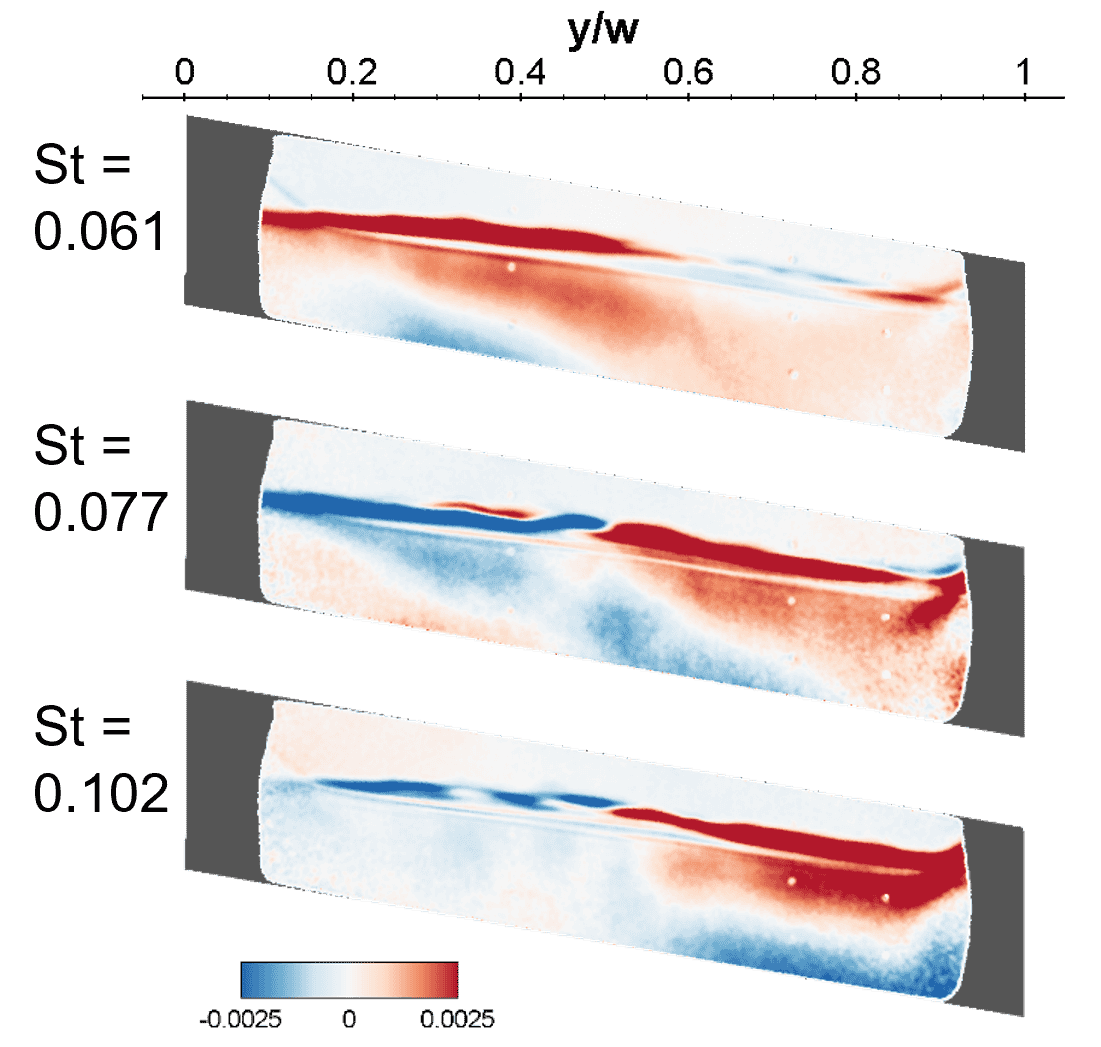}
    \caption{Experimental buffet study on $\Lambda=10^{\circ}$ swept wings at Reynolds number $Re = 2.5\times 10^6$, showing (left) oil-flow visualisations at increasing angle of attack, (middle) PSD distributions and (right) real part of the corresponding DMD modes and selected frequencies \citep[Reproduced with permission from Springer Nature]{Sugioka2022}.}\label{fig:Sugioka2022_aerofoil}
    \vspace{-0.35cm}
\end{figure}

\subsubsection{Experimental observations}

Experimental investigations of the (quasi-) 3D buffet mode on extruded aerofoils are inherently more challenging (and limited) than the corresponding numerical studies, since the ideal span-periodic configuration cannot be realised in a wind tunnel due to side-wall confinement and other facility-induced 3D effects. In side-wall-clamped experiments, corner separations are coupled with the shock, creating a more complex interaction (see e.g.~Figure~\ref{fig:Sugioka2022_aerofoil}) than on the infinite wing. Cases with a gap between the extruded aerofoil and wind-tunnel walls similarly have finite-wing effects that also interact with the shock. Nevertheless, in addition to the aforementioned buffet experiments focusing on the chordwise shock oscillation, some studies have examined the 3D transonic buffet mode on clamped wing segments in both unswept and swept configurations, providing valuable evidence of how the underlying 2D and 3D dynamics manifest in practice despite these unavoidable experimental constraints.

\citet{DAguanno2021a} conducted an experiment on an unswept extruded OAT15A aerofoil with an aspect ratio $A\!R=2$ to investigate the spanwise organisation of upstream travelling waves via the BOS and PIV techniques, through a novel top-down view. This approach was in contrast to most experimental aerofoil studies typically focusing only on the side-view plane. Although the authors found shock buffet to be strongly coherent across the span, instantaneous BOS and PIV visualisations showed certain 3D oblique upstream travelling waves, which were said to be generated by 3D structures present at the trailing edge of the aerofoil. While not representative of the conventional 3D buffet-cell mode, these results showed that 3D structures may exist even when the quasi-2D shock-oscillation mode dominates.

\citet{Sugioka2022} meanwhile conducted experiments on both unswept and swept wings based on the extruded CRM profile, utilising high-speed schlieren imaging, oil flow and uPSP techniques (Figure~\ref{fig:Sugioka2022_aerofoil}). %DMD analysis was applied to the uPSP data to examine the spectral content. 
The coexistence of quasi-2D ($St=0.074$) and 3D buffet-cell ($St=0.105$) modes was confirmed on the $\Lambda=10^{\circ}$ swept wing case. DMD analysis of the uPSP data showed that the lower frequency was associated with inboard-travelling perturbations localised to the inboard and central regions of the wing, whereas the higher-frequency 3D mode was identified as outboard-travelling perturbations dominant in the outboard region of the wing. The Strouhal number of the 3D mode at this sweep angle was consistent with numerical studies of varying fidelity in the literature \citep{Iovnovich2015,Plante2020,Lusher2026} despite the lack of idealised periodicity in the experimental setup. While the lower-frequency 2D buffet mode has been found to be insensitive to sweep \citep{Plante2020,He2021,Lusher2026}, the frequency of the spanwise-travelling 3D mode increases monotonically with imposed sweep angle. This finding has been confirmed on experiments and (span-periodic) simulations of swept extruded aerofoils and both experiments and simulations of finite-wing configurations.

Finally, naturally leading into the discussion in \S~\ref{subsec:complexgeometries}, in an attempt to scrutinise 3D buffet behaviour on wings of increasing geometric complexity and to assess the effects of sweep and a finite span, \citet{DAguanno2022} performed experiments using BOS and PIV techniques. Comparisons were made between an unswept OAT15A aerofoil (clamped to the side walls of the tunnel) and finite-wing versions (clamped only on one side, with a free wing tip) with sweep angles $\Lambda= 0^{\circ}, 15^{\circ}$ and $30^{\circ}$. The results showed that the 2D buffet mode was significantly attenuated on the finite wings relative to the aerofoil. The buffet oscillations were also found to be less periodic on the unswept finite wing than on the aerofoil. In addition to the attenuation of the 2D buffet mode on swept wings, additional higher frequency energy content was observed in the range expected for 3D buffet. This study showed that the effects of a finite wing tip on buffet can be substantial, and the idealised 2D aerofoil mode is no longer dominant once 3D geometric features and sweep effects are included.

\subsection{Buffet on complex finite-wing geometries}
\label{subsec:complexgeometries}

The preceding discussion demonstrated that shock-oscillation and buffet-cell instabilities can coexist on idealised wings. The significance of the 2D (or quasi-2D) shock-oscillation mode is however questioned when the assumption of span-periodicity is removed and complex finite swept wings and full-aircraft configurations are considered.

\subsubsection{From 2D shock oscillation to 3D buffet cells: experimental evidence}

Although experimental evidence is the focus here, an important precursor was the URANS study of \cite{Iovnovich2015}, that described shock-buffet characteristics on unswept and swept 
wings. With symmetry at the wing root, they used boundary conditions to exclude wingtip effects and also considered finite wings with varying sweep angle and span. At low sweep angles ($\Lambda < 20^\circ$), the instability was driven by chordwise shock oscillations resembling the 2D aerofoil mechanism. At moderate sweep angles ($20^\circ \le \Lambda \le 40^\circ$), however, a distinct flow mechanism emerged: lateral pressure disturbances travelled outboard along the span in cellular separation structures coined `buffet cells'. While fundamentally different from the 2D process, this spanwise propagation still drove fluctuations in the sectional aerodynamic coefficients. In contrast to infinite-swept wings with more regular and periodic dynamics, the outboard-travelling fluctuations on finite wings were notably less regular due to the interactions with the wing-tip vortex. Although the authors indicated a transition from 2D to 3D buffet mechanisms, their results did not fully clarify why the 2D shock-oscillation mechanism disappeared. Providing insight into this matter, the experimental campaign of \citet{DAguanno2022} mirrored the numerical findings of \cite{Iovnovich2015}, demonstrating that finite-wing tip effects weaken the 2D aerofoil buffet mode. Once 3D geometric features and sweep effects were introduced, the 2D mode was no longer dominant, the resulting buffet oscillations became less periodic, and additional high-frequency energy content appeared. Despite these studies being fundamental to characterising buffet on proper 3D configurations, the investigated geometries remained simplified, not fully representative of realistic aircraft.

\begin{figure}%[]
  \centering
    \includegraphics[width=0.73\textwidth]{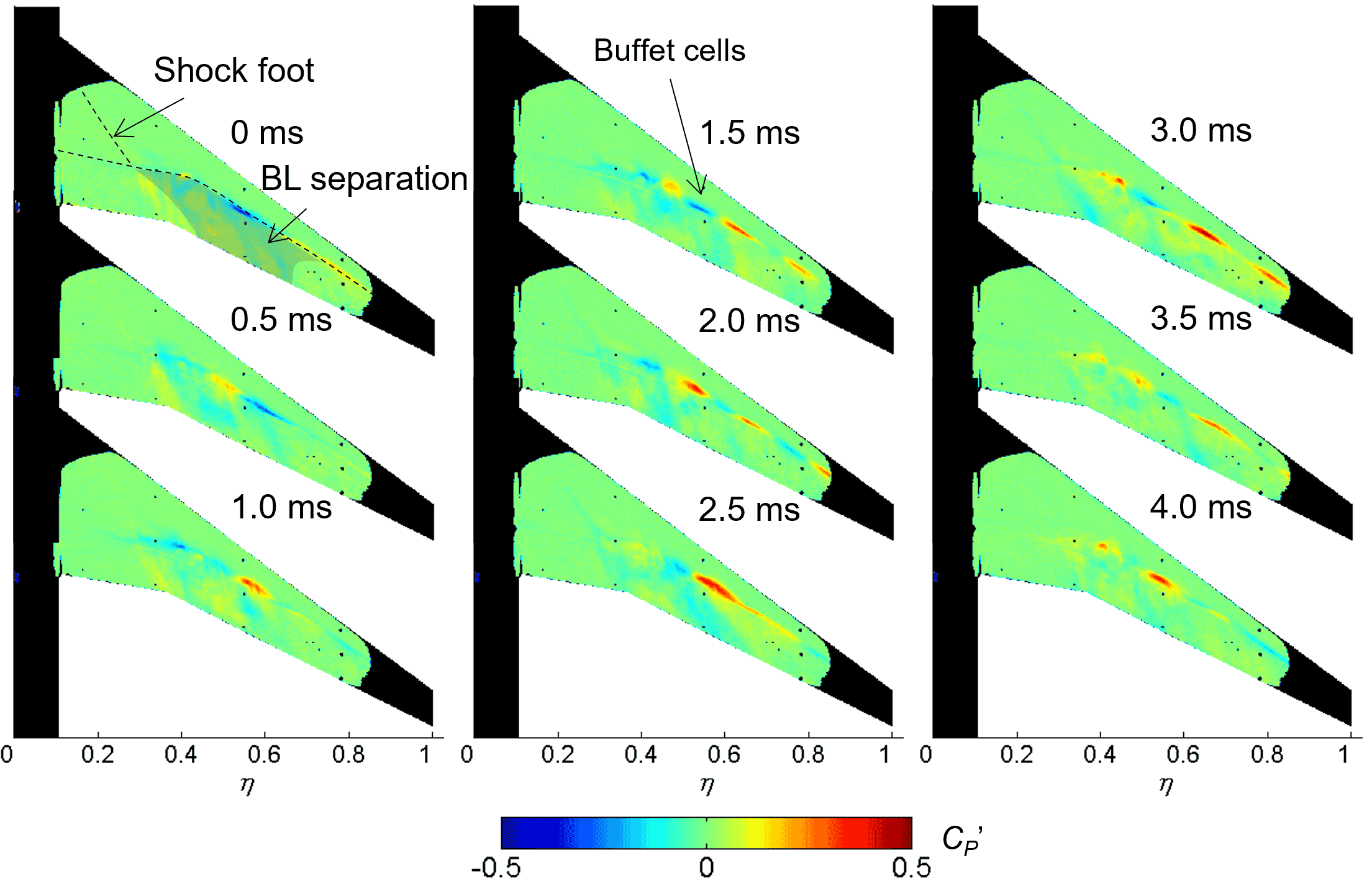}
    \caption{Temporal evolution of pressure-coefficient fluctuation, $C'_p$, obtained from fast-response PSP measurements at $M = 0.85$, $Re = 2.23 \times 10^6$ and $\alpha = 6.0^\circ$. \citep[Reproduced with permission from Springer Nature]{Sugioka2018}.}\label{fig:Sugioka2018_buffet-cells}
    \vspace{-0.35cm}
\end{figure}

The first documented analysis of buffet cells on the NASA CRM aircraft was provided by \cite{Koike2016} at $M=0.85$. Although conducted at a relatively low Reynolds number ($Re=1.51\times 10^6$) and examining limited spanwise wing sections, the authors used cross-correlation, coherence and phase analyses to evaluate the post-onset flow. For moderate angles of attack, $\alpha=3^\circ$ to $5.5^\circ$, %, with onset occurring at $\alpha\approx3.1^\circ$, 
they identified slight shock-wave oscillations at frequencies corresponding to a spectral bump near $St=0.3$. These oscillations were driven by buffet cells travelling outboard at a convective speed of approximately $0.35 V_\infty$. However, as the angle of attack was further increased to $\alpha > 5.5^\circ$, the shock exhibited low-frequency, large-amplitude spatial oscillations that continued to propagate outboard, albeit at a slightly reduced convection speed. Extending this work to higher Reynolds numbers ($Re=2.23\times 10^6$), \cite{Sugioka2018,Sugioka2021} used uPSP to characterise the flow field across the entire wing surface rather than relying on discrete sectional cuts. With the buffet onset reported at $\alpha \approx 3.5^\circ$ to $3.7^\circ$, the flow was still dominated by 3D buffet cells at frequencies $St = 0.3$ to $0.5$, as shown in Figure~\ref{fig:Sugioka2018_buffet-cells}. These structures convected outboard at speeds of $0.39$ to $0.53 V_\infty$ and exhibited spanwise wavelengths ranging from $0.15$ to $0.20$ semi-span lengths (or $\lambda/c_{\text{MAC}}=1.2$ to $1.4$ with $c_{\text{MAC}}$ as mean aerodynamic chord). Further beyond the onset condition, the buffet cells at $St = 0.4$ persisted but were confined to the outboard region of the wing. The inboard wing sections instead became characterised by long-wavelength ($\lambda/c_{\text{MAC}}\sim2.5$ to $4.0$) oscillations at $St = 0.05$ to $0.09$ convecting outboard with $0.26 V_\infty$. The authors also noted outboard-travelling pressure fluctuations near the trailing edge with a convective velocity of $0.37 V_\infty$. These CRM investigations established a consistent picture of post-onset buffet dynamics. Across different Reynolds numbers and measurement techniques, the dominant unsteadiness is associated with outboard-travelling buffet cells characterised by frequencies of approximately $St=0.3$ to $0.5$, convection velocities between $0.35$ and $0.53 V_\infty$, and spanwise wavelengths of the order of the mean aerodynamic chord. A secondary low-frequency mode can appear at higher incidences, although its spatial characteristics and physical interpretation remain less clear.

\begin{figure}%[]
  \centering
    \includegraphics[width=0.85\textwidth]{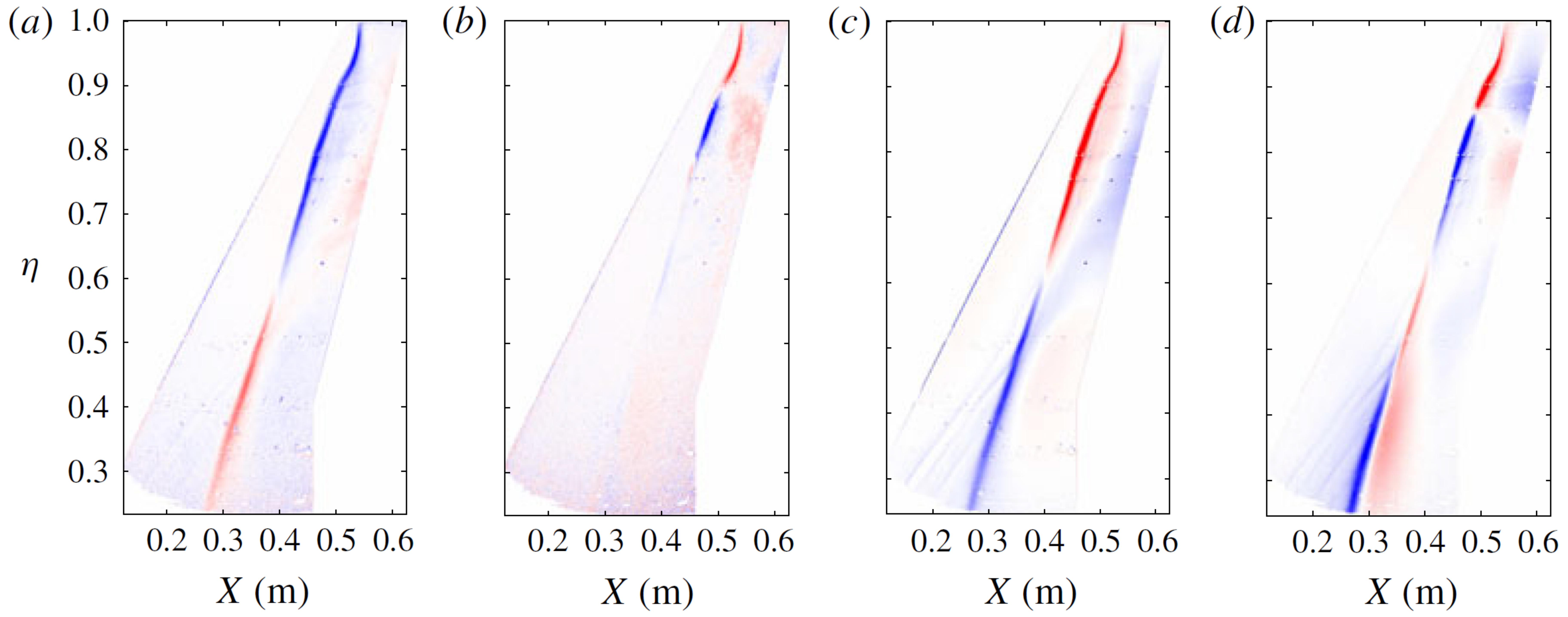}
    \caption{Spatial components of the real part of the DMD (a, b) and dominant POD (c, d) modes associated with low-frequency shock unsteadiness and buffet cells. Amplitudes range from blue to red ($\pm0.01$) \citep{Masini2020}.}\label{fig:masini2020_exp}
    \vspace{-0.3cm}
\end{figure}

Analyses of RBC12 experimental data by \cite{Masini2017,Masini2020}, primarily at $M=0.80$, revealed the flow dynamics to be governed by broadband spectral content in the range $St = 0.2$ to $0.5$. These features exhibited spanwise wavelengths of $0.2$ to $0.3$ semi-span lengths ($\lambda/c_{\text{MAC}}=0.6$ to $1.2$), propagating outboard at $0.26 V_\infty$, characteristic of buffet cells. Highlighting geometry dependence (that is wing-design methodology), the buffet-cell modes detected by DMD and POD analyses were concentrated in the outboard wing region (Figure~\ref{fig:masini2020_exp}), contrasting with the mid-span buffet activity on the CRM wing. Furthermore, \cite{Masini2017,Masini2020} identified a low-frequency ($St = 0.07$ to $0.15$, also shown in Figure~\ref{fig:masini2020_exp}), long-wavelength ($0.8$ semi-spans) mode that propagated inboard at $0.26 V_\infty$ and even appeared in mostly attached flow at low incidences under pre-buffet conditions.  
With increasing angle of attack towards structural buffeting onset, the propagation direction reversed near the outboard zone of localised flow separation near the wing tip. Vortex generators suppressed the higher-frequency fluctuations and delayed buffet onset~\citep{Masini2017} but did not eliminate the inboard-running modes; instead, they doubled the convection velocity of these modes relative to the clean wing. Unlike the CRM investigations, the RBC12 studies reported these large-scale low-frequency disturbances to exist well before the appearance of buffet cells. %, even in attached flow. 
It may therefore not be a consequence of shock-induced separation and may instead originate from a distinct mechanism.%, potentially involving structural interactions.% or otherwise naturally occurring pressure-wave propagation along the shock system.

The 3D buffet mechanisms have also been studied on the Airbus XRF-1 aircraft~\citep{Lutz2023,Waldmann2023}, covering $M = 0.84$ to $0.90$ and up to flight Reynolds numbers, by leveraging the cryogenic and pressurised environment in ETW to isolate the individual effects of Mach number, Reynolds number and dynamic pressure. Spectral analyses of the acquired buffet data revealed broadband fluctuations at Strouhal numbers $St = 0.2$ to $0.6$, consistent with literature on buffet cells. Independent measurements combining uPSP and fast-response pressure transducers determined the spanwise shock-propagation velocities to be $0.24$ to $0.32 V_\infty$, in close agreement with datasets from other swept wings such as the NASA CRM and RBC12 geometries. At $St = 0.1$, the spanwise phase angle remained nearly constant, indicating a global bulk shock motion in the chordwise direction throughout the observed domain. Moreover, a slightly negative phase slope at $M = 0.84$ hinted at a possible inboard propagation. 

\begin{figure}%[]
  \centering
    \includegraphics[width=.8\textwidth]{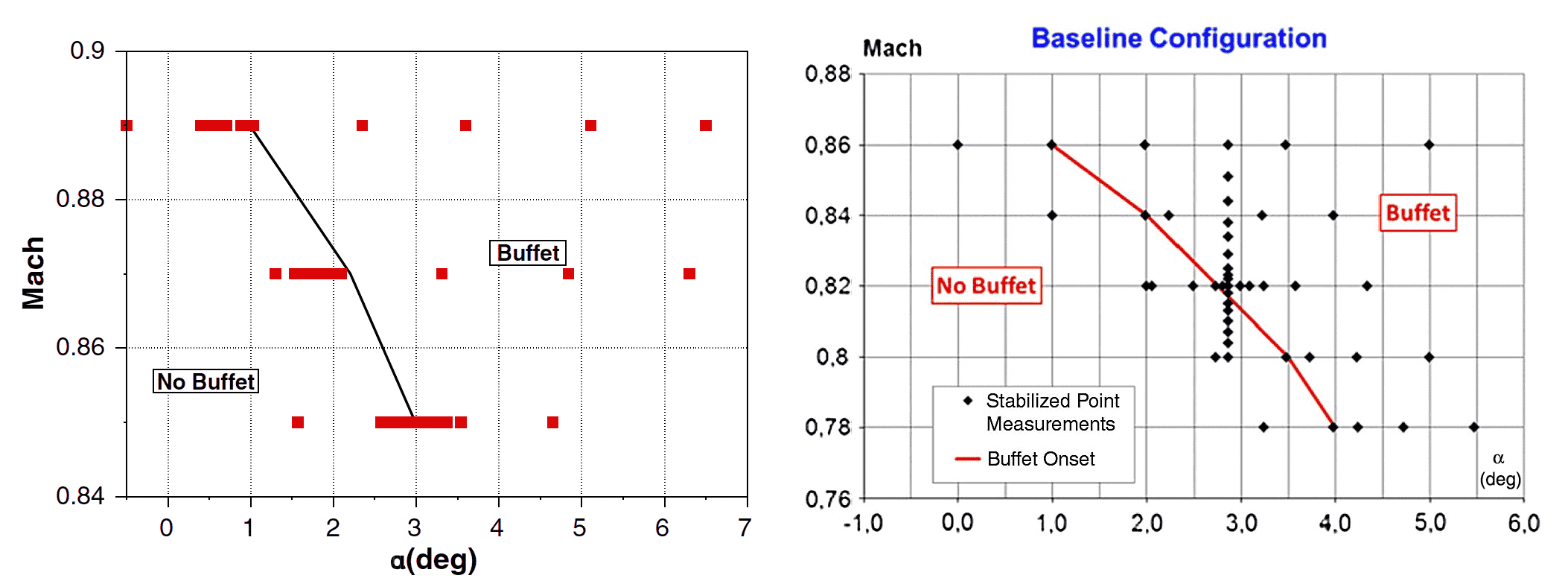}
    \caption{Buffet onset boundaries in the $M$-$\alpha$ plane for (left) FLIRET and (right) AVERT models \citep{Paladini2019}.}\label{fig:Paladini2019_onset}
\end{figure}

Earlier tests dedicated to 3D buffet dynamics were reviewed by \cite{Paladini2019}, broadening the study by \cite{Dandois2016} and considering the AVERT, FLIRET, DTP Tremblement and BUFET'N Co experimental data. Their analysis generalised the characteristic Strouhal numbers and convection speeds of buffet cells across four wings of varying geometric complexity, tested under diverse wind-tunnel conditions. Specifically, 3D buffet was shown to be characterised by a Strouhal number in the range $St=0.2$ to $0.3$, a spanwise convection velocity of
$0.23$ to $0.26V_\infty$, and a spanwise wavelength between $\lambda/c_{\text{MAC}}=0.55$ and $1.6$. Because the characteristic frequencies were higher than those observed for 2D buffet, the authors concluded that 3D buffet is governed by a distinct physical mechanism. The same experimental database also illustrates the difficulty of defining buffet onset consistently on complex swept wings. Using indicators based on the lift-curve slope, wing-root strain-gauge measurements and trailing-edge pressure divergence, \cite{Paladini2019} showed that the onset angle decreases by approximately $0.5^\circ$ to $1^\circ$ for every $0.02$ increase in Mach number over the conditions considered (Figure~\ref{fig:Paladini2019_onset}). \cite{Masini2020} similarly examined the Mach-number dependence of buffet onset on the RBC12 using multiple experimental indicators.

Although \cite{Paladini2019} focused on the broadband frequency signature typical of swept-wing shock buffet, the experimental analysis of the AVERT half-model by \cite{Dandois2016} noted both inboard- and outboard-running pressure propagation along the shock foot within specific frequency bands. Furthermore, URANS and DMD analyses by \cite{Poplingher2023} on the AVERT wing-only (excluding the fuselage) demonstrated that, near numerical buffet onset, the flow is dominated by 3D buffet cells propagating outboard at $0.26V_\infty$. This behaviour was attributed to spanwise perturbations originating near the inboard merging point of the $\lambda$-shock branches. Notably, while the average chordwise shock-wave velocities were comparable to their 2D counterparts, the shorter travel distances in 3D inherently yield a higher characteristic frequency.

Collectively, observations on various swept-wing configurations reinforce the buffet-cell dynamics as the primary manifestation of transonic buffet. 
Notwithstanding the emerging consensus on the buffet cells, a comparison across these studies reveals considerable scatter, underscoring the difficulty of isolating spanwise convection on swept wings to a single flow parameter or geometric feature. %Complex geometric characteristics, such as wing taper and twist, can strongly influence buffet dynamics. 
Unlike the CRM wing, where flow separation and buffet activity are concentrated near mid-span, separation on the ONERA M4 initiates near the wing tip \citep{Uchida2021}, more closely resembling the outboard-localised separation observed on the RBC12. Nevertheless, unlike the RBC12, the ONERA M4 showed no evidence of buffet cells. These conflicting observations are attributed to the differences in wing design, notably the aerofoil profile and spanwise loading distribution, which governs where the wing carries higher loads and is more prone to flow separation.
%twist distribution.
In contrast, the available experimental evidence suggests that the buffet-cell mechanism remains robust across a wide range of Reynolds numbers. Similar frequencies, convection velocities and spanwise wavelengths have been reported from low-Reynolds-number wind-tunnel experiments through to near-flight conditions, indicating that Reynolds number primarily modifies the operating point at which buffet occurs rather than the fundamental instability itself.

Observations of the low-frequency, long-wavelength mode, to some extent reminiscent of classical quasi-2D aerofoil buffet, exhibit considerably greater variability, suggesting a stronger sensitivity to configuration-specific geometric, structural dynamics or boundary condition effects. Studies support two competing viewpoints on its physical origin: (i) the mode represents a distinct aerodynamic instability related to the long-wavelength disturbances identified on idealised swept wings that becomes relevant sufficiently far beyond onset, or (ii) it reflects a highly amplified response associated with structural dynamics effects or non-modal forcing mechanisms. 
Another key open question remains regarding its convection direction, which has been reported as both inboard- and outboard-running across various studies; both experimental (e.g.~\cite{Dandois2016,Masini2020}) and numerical (e.g.~\cite{Crouch2019,Volkl2026a}) investigations support both possibilities.

\subsubsection{Modal interpretation and instability mechanisms}

While buffet cells are widely accepted as the dominant buffet dynamics of finite swept wings, the physical nature of the low-frequency mode remains less clear. Modal analyses, both data-driven and operator-based, are well suited to studying the full set of buffet modes, including the low-frequency one, and have played a key role in identifying their dominant coherent structures, clarifying their propagation characteristics and connecting experimentally observed dynamics to the underlying instability mechanisms.

\begin{figure}%[]
  \centering
    \includegraphics[width=.9\textwidth]{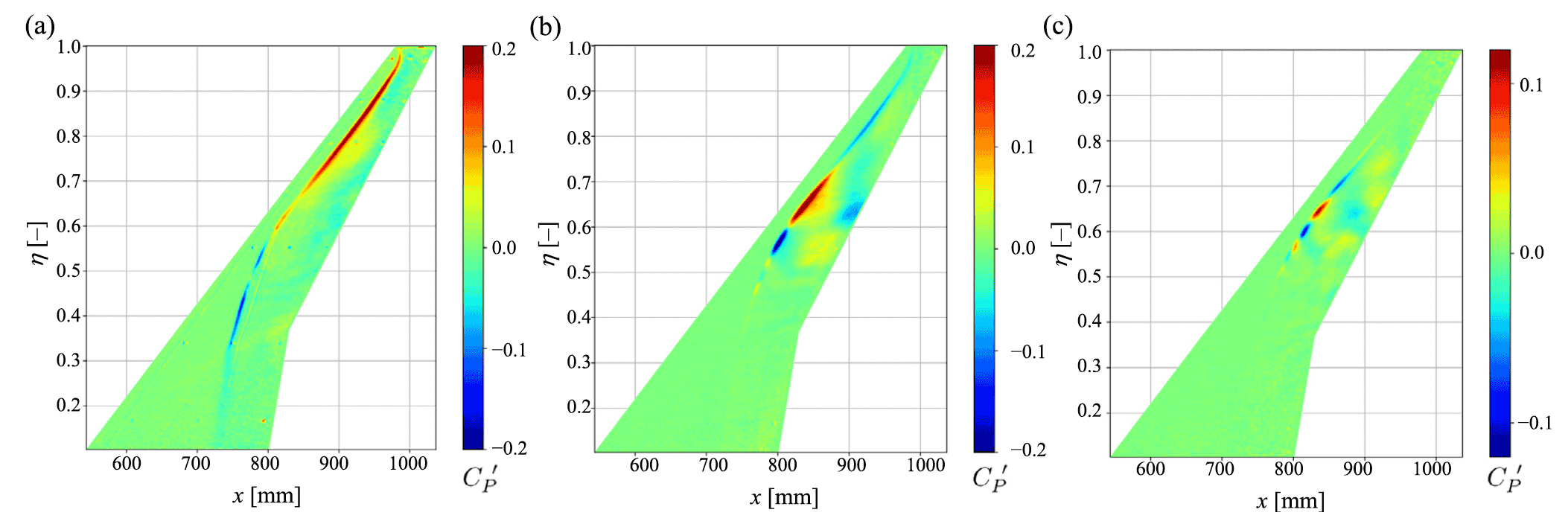}
    \caption{Unsteady PSP based VMD-NCS modes revealing (left) low-frequency shock oscillation at $St=0.106$ and (middle, right) buffet-cell modes at $St=0.375, 0.795$ \citep{Ohmichi2026}.}\label{fig:ohmichi2026_dmd}
\end{figure}

Using DMD on data from ZDES applied to the wing-only NASA CRM, \cite{Ohmichi2018} demonstrated that the dominant fluid structures exhibit frequencies in the range $St = 0.2$ to $0.6$ and are organised as outboard-travelling spanwise buffet cells. A secondary oscillating mode was identified at $St \sim 0.06$, associated with quasi-2D disturbances that propagate from the mid-wing towards both the root and the tip while modulating the shock position. \cite{Ohmichi2026} later applied VMD-NCS analysis to the uPSP data from \cite{Sugioka2021}. They found that strong buffet-cell fluctuations persist in regions of sustained separation (mid-span), whereas their amplitude modulates with local separation and reattachment dynamics in regions of intermittent separation (outboard). Although not their main focus, inspecting their supplementary material suggests that the low-frequency mode indeed shows an inboard-travelling quasi-2D behaviour, see Figure~\ref{fig:ohmichi2026_dmd} (left). Not all numerical studies on the NASA CRM at high angles of attack support the existence of quasi-2D modes. Both \cite{Apetrei2020} and \cite{Ehrle2020} used URANS and hybrid RANS/LES at higher Reynolds numbers successfully reproducing the buffet-cell mechanism. For instance, \cite{Ehrle2020} demonstrated that buffet cells in the range $St = 0.2$ to $0.65$ propagate outboard at velocities $0.24$ to $0.28V_\infty$; however, the low-frequency dynamics identified by \cite{Ohmichi2018} were not further considered.

\begin{figure}%[]
  \centering
    \includegraphics[width=.65\textwidth]{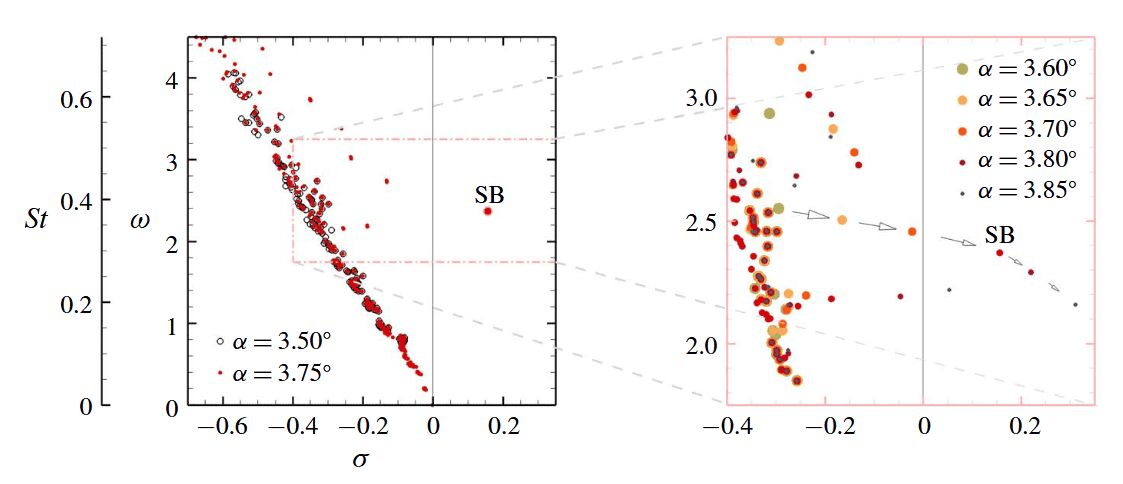}
    \raisebox{0.675cm}{\includegraphics[width=0.29\textwidth]{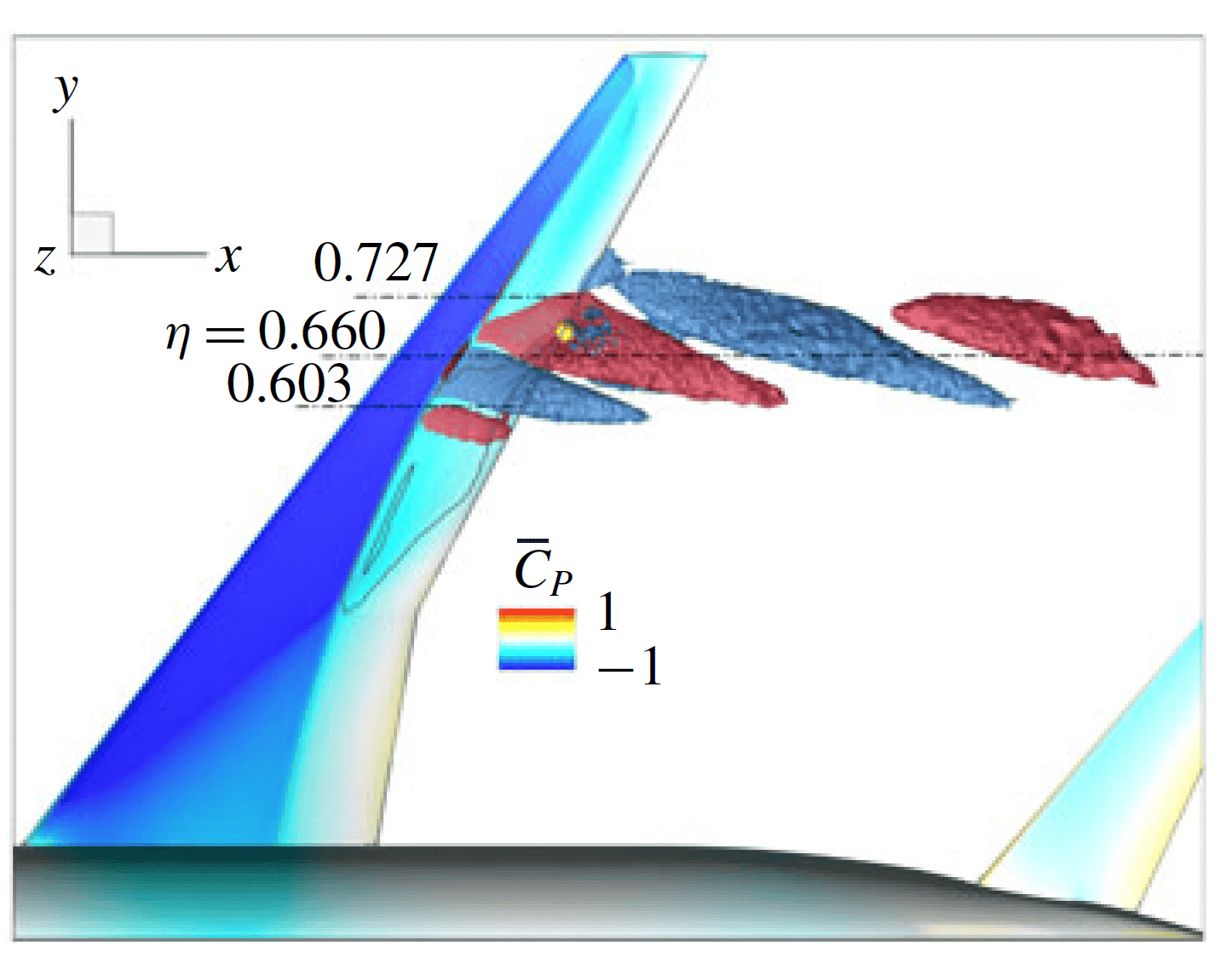}}
    \caption{Migration of eigenvalues with increasing angle of attack and spatial structure of the unstable shock-buffet mode. Volumetric iso-surfaces correspond to the real part of the streamwise momentum component, while contours show the surface pressure coefficient, $\bar{C}_p$. The base-flow zero-skin-friction line is indicated by a dark grey line \citep{Timme2020}.}
    \label{fig:Timme2020gsa}
\end{figure}

Critical to this analysis, the first triglobal stability modes were initially computed for the RBC12 aircraft case by \cite{Timme2016} (see Figure~\ref{fig:Timme2016}). With hindsight, while the authors did not present the spatial amplitudes of the identified modes, this was later rectified by~\cite{Timme2019} revealing all the characteristic features of shock buffet on a wing. \cite{Timme2020} performed GSA on the full-aircraft NASA CRM, using ETW flow conditions at $M=0.85$ and $Re = 5 \times 10^6$. A single buffet-cell mode at $St = 0.39$ with a spanwise wavelength of approximately $\lambda/c_{\text{MAC}}=1$ was found to be responsible for buffet onset (with the onset angle approximately agreeing with \cite{Sugioka2021} albeit the differences in Reynolds number), establishing a global instability as the driving mechanism for finite wings. The evolution of this leading mode with increasing angle of attack is shown in Figure~\ref{fig:Timme2020gsa} (left). 
The corresponding eigenfunction, illustrated in Figure~\ref{fig:Timme2020gsa} (right), shows the spatial structures convecting outboard (at $0.28 V_\infty$) and extending into the wake perpendicular to the trailing edge. An important detail, linking the findings on the finite wing to infinite-wing studies, was the identification of additional weakly-damped modes (also seen in the figure for Strouhal numbers $St\approx0.3$ to $0.7$) that discretise the continuous band of buffet-cell modes from biglobal analysis. No evidence of quasi-2D unstable modes was reported. The stability approach was validated through non-linear URANS simulations, showing excellent agreement during the linear transient phase and demonstrating a lift reduction and drag increase at non-linear saturation (limit cycle). \cite{Timme2020} further showed that removing the mid-plane symmetry boundary leaves the primary driving mechanism unaffected. However, when incorporating structural dynamics through a fluid-structure coupled stability framework based on the (wind-tunnel-scale) finite-element model~\citep{Houtman2023}, asymmetric deformations break the symmetry/anti-symmetry of full-span mode pairs. %, ultimately promoting a slightly earlier onset of shock buffet.

\begin{figure}%[]
  \centering
    \includegraphics[width=1.\textwidth]{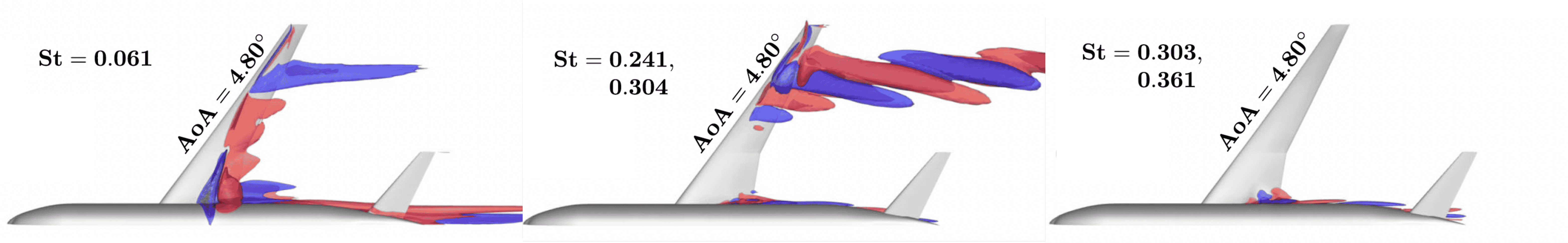}
    \caption{Spatial structures of unstable global modes beyond onset. Volumetric iso-surfaces correspond to streamwise velocity component and highlight quasi-2D, buffet-cell, and side-of-body-separation modes \citep{Sansica2023}.}\label{fig:sansica2023_GSA}
    \vspace{-0.3cm}
\end{figure}

A follow-up study by \cite{Sansica2023} confirmed that, near onset, only a buffet-cell mode at $St = 0.33$ exists. The responsible eigenmode gave very good agreement with the one reported by \cite{Timme2020} in both spatial and temporal characteristics. However, as the angle of attack was increased further, three modes were simultaneously unstable: the dominant 3D buffet-cell mode was accompanied by a quasi-2D mode at $St = 0.061$ and a side-of-body separation mode at $St = 0.30$ to $0.36$. Figure~\ref{fig:sansica2023_GSA} shows these unstable modes (quasi-2D, buffet cells, and side-of-body separation) at approximately $1^\circ$ above onset. Notably, all modes were found to propagate outboard. Apart from the activity in the side-of-body separation region, it is worth noting that the quasi-2D mode not only differs from the buffet-cells mode in terms of wavelength but shows different behaviour in the downstream convection within the wake. The quasi-2D mode no longer extends perpendicular to the trailing edge, but rather aligns with the incoming flow direction. It is also important to state that both quasi-2D and side-of-body separation modes convect perturbations alongside the fuselage and impinge on the horizontal tailplane, potentially contributing to additional loads. However, although the side-of-body mode may influence the tailplane environment through this mechanism, its relationship to shock buffet remains uncertain, and it should not necessarily be regarded as a buffet-related phenomenon.

\begin{figure}%[]
  \centering
    \includegraphics[width=0.9\textwidth]{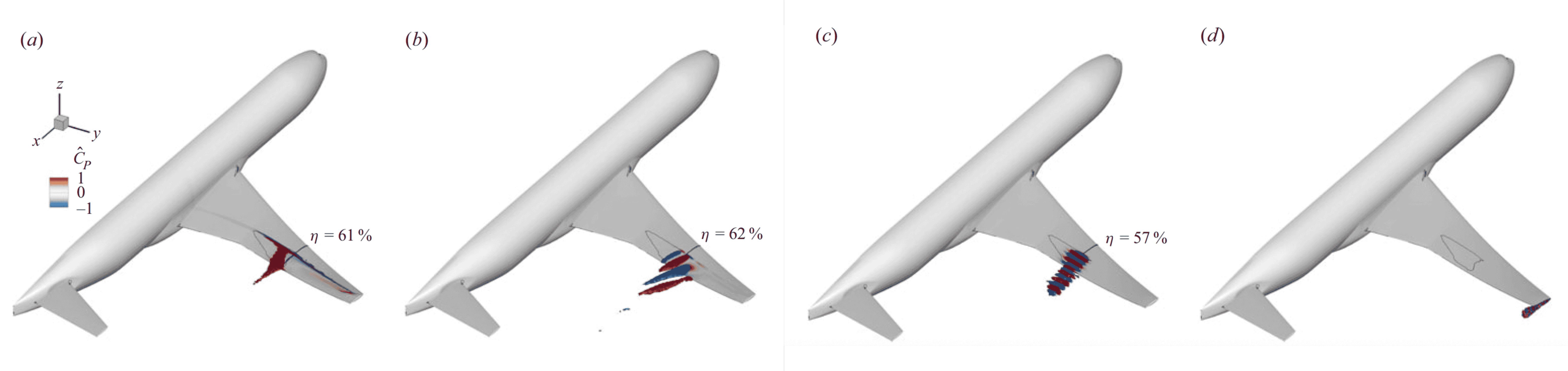}
    \caption{Real part of optimal responses for (a) long-wavelength mode, (b) buffet-cell mode, (c) wake mode and (d) wing-tip mode, obtained with resolvent analysis \citep{Houtman2023a}.}\label{fig:houtmann2023a}
\vspace{-0.3cm}
\end{figure}

Numerical RBC12 studies by \cite{Sartor2015a,Sartor2017} using URANS and hybrid RANS/LES (DDES) captured pronounced pressure fluctuations on the outboard wing. While not discussing directly the buffet-cell mechanism, the authors suggested differing physics from aerofoil buffet. A similar DDES by \cite{Masini2020a} gave close agreement with experimental data, with surface-pressure dynamic modes demonstrating outboard propagation across a broadband frequency range centred at $St = 0.27$. However, their data analysis did not detect low-frequency, inboard-propagating shock oscillations, suggesting these modes were exclusive to wind-tunnel data~\citep{Masini2020}. This assessment was challenged by \cite{Houtman2023a} through resolvent analysis based on the GSA tools of \cite{Timme2020}. As shown in Figure~\ref{fig:houtmann2023a} for the NASA CRM, they identified a faint modal response reminiscent of the span-uniform mode observed on infinite wings, which eludes GSA of finite wings near buffet onset. In addition to highlighting a wing-tip vortex mode (also analysed by \cite{DAguanno2022} for simplified finite wings), their analysis revealed wake modes that are generally not captured through conventional URANS analyses.

The combined evidence from infinite-wing, finite-wing and full-aircraft studies establishes buffet cells as the dominant instability governing buffet onset on swept wings. A secondary low-frequency, long-wavelength disturbance is also reported in both experiments and simulations, but its physical interpretation remains unresolved. Some stability analyses identify a quasi-2D unstable mode resembling the span-uniform disturbances of idealised swept wings, whereas other studies attribute the response to non-modal amplification or to interaction with the structural dynamics. Its recurrence across configurations suggests some continuity between the instability mechanisms of idealised and realistic wings. Its behaviour is not universal, however: some studies report an increasing prominence of quasi-2D disturbances with distance from onset, whereas others observe low-frequency responses close to onset and over extended incidence ranges.  
Whether the disturbances reported across configurations share a common origin therefore remains open. The disagreement may reflect differences in operating conditions as well as the coexistence of distinct aerodynamic, non-modal and aeroelastic mechanisms that produce superficially similar low-frequency responses.

\subsubsection{Time-domain prediction of 3D buffet}

Although transonic buffet is an unsteady phenomenon, steady RANS calculations have provided valuable physical insights, including the buffet-onset estimation. \cite{Breitenstein2023} evaluated various RANS-based onset criteria using the LEISA full-aircraft configuration, concluding that the metric proposed by \cite{Kenway2017}, which defines onset as the point where flow separation covers $4\%$ of the reference wing area, shows strong performance across a wider range of Mach numbers. 
The AIAA DPW series has been pivotal in assessing RANS capability at off-design conditions and establishing best practices \citep{Tinoco2018}%\citep{Tinoco2017, Tinoco2018}
, such as the quadratic constitutive relation (QCR) correction to prevent premature side-of-body separation. The 6th and 7th DPW editions highlighted key limitations of steady methods, including excessive aft loading (manifested as underpredicted pressure on the upper wing surface near the trailing edge) and clear shock-location sensitivity at high angles of attack on the outboard wing. In separated and post-onset regimes, steady RANS typically overpredicts lift and yields a more negative (nose-down) pitching moment relative to experimental data. The RANS contributions from several solvers `fan out', underscoring their fundamental limitations. Building on this framework, the DPW-8/AePW-4 Buffet Working Group \citep{Sansica2025,Sansica2027} examined unsteady buffet prediction and identified several areas in which corresponding best practices remain to be established. The resulting ensemble showed substantial scatter in onset and pressure-fluctuation predictions for the OAT15A aerofoil and even greater variability for the CRM under developed buffet conditions; limited overlap among grids, turbulence models and numerical schemes prevented unique attribution of the discrepancies.

Early URANS simulations of aircraft configurations include the NASA CRM study of \cite{Illi2013}, which reproduced unsteady motion of the wing shock system and its downstream influence on the horizontal tail. \cite{Sartor2015a} conducted one of the earliest systematic URANS investigations of shock-buffet onset. By assessing linear eddy-viscosity models (SA and SST, without compressibility corrections) alongside explicit algebraic and realizable quadratic stress models, the authors captured flow unsteadiness in the $St = 0.1$ to $0.3$ regime localised over the outboard wing of the RBC12 geometry. Notably, their work addressed the critical, yet frequently overlooked, sensitivity of implicit dual time-stepping schemes to physical time-step size and sub-iteration counts, while explicitly reporting transient-phase durations and statistical averaging windows. Although their URANS results overpredicted the onset angle of attack and initially attributed the dynamics to quasi-2D mechanisms, later DDES investigations \citep{Sartor2017} identified clear 3D flow physics. While URANS and associated stability tools have proven capable of capturing finite-wing buffet structures \citep{Ishida2017,Apetrei2020,Ehrle2020,Timme2020,Poplingher2023,Sansica2023}, they consistently face challenges in accurately predicting the onset conditions and separation extent across the main wing and side-of-body junction. In fact, URANS models occasionally converge to steady post-onset solutions altogether \citep{Sartor2017,Ehrle2020}. Ultimately, the high sensitivity of URANS methods to mesh topology and resolution, turbulence closure, numerical discretisation, and temporal integration limits their reliability for quantitative prediction of buffet.

\begin{figure}%[]
  \centering
    \includegraphics[width=.9\textwidth]{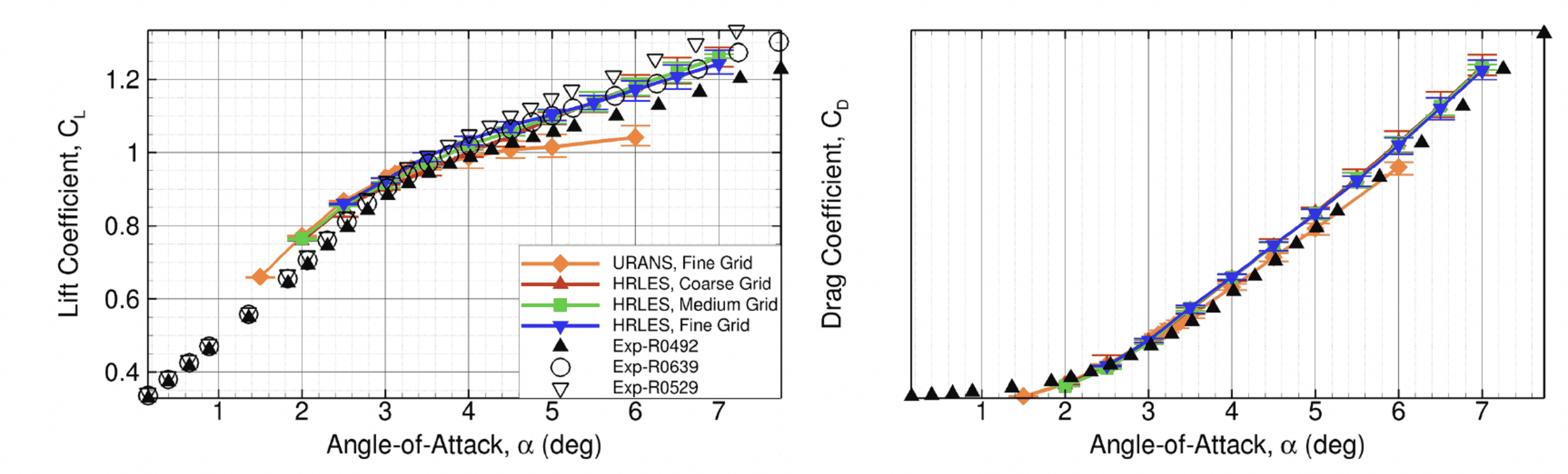}
    \caption{Lift and drag coefficients for the TTBW model at $M=0.8$ as functions of angle of attack, comparing URANS and hybrid RANS/LES predictions on three grid with measurements from three experimental runs \citep{Browne2025}.}\label{fig:Browne2025_F&M}
\end{figure}

\begin{figure}%[]
  \centering
    \includegraphics[width=0.45\textwidth]{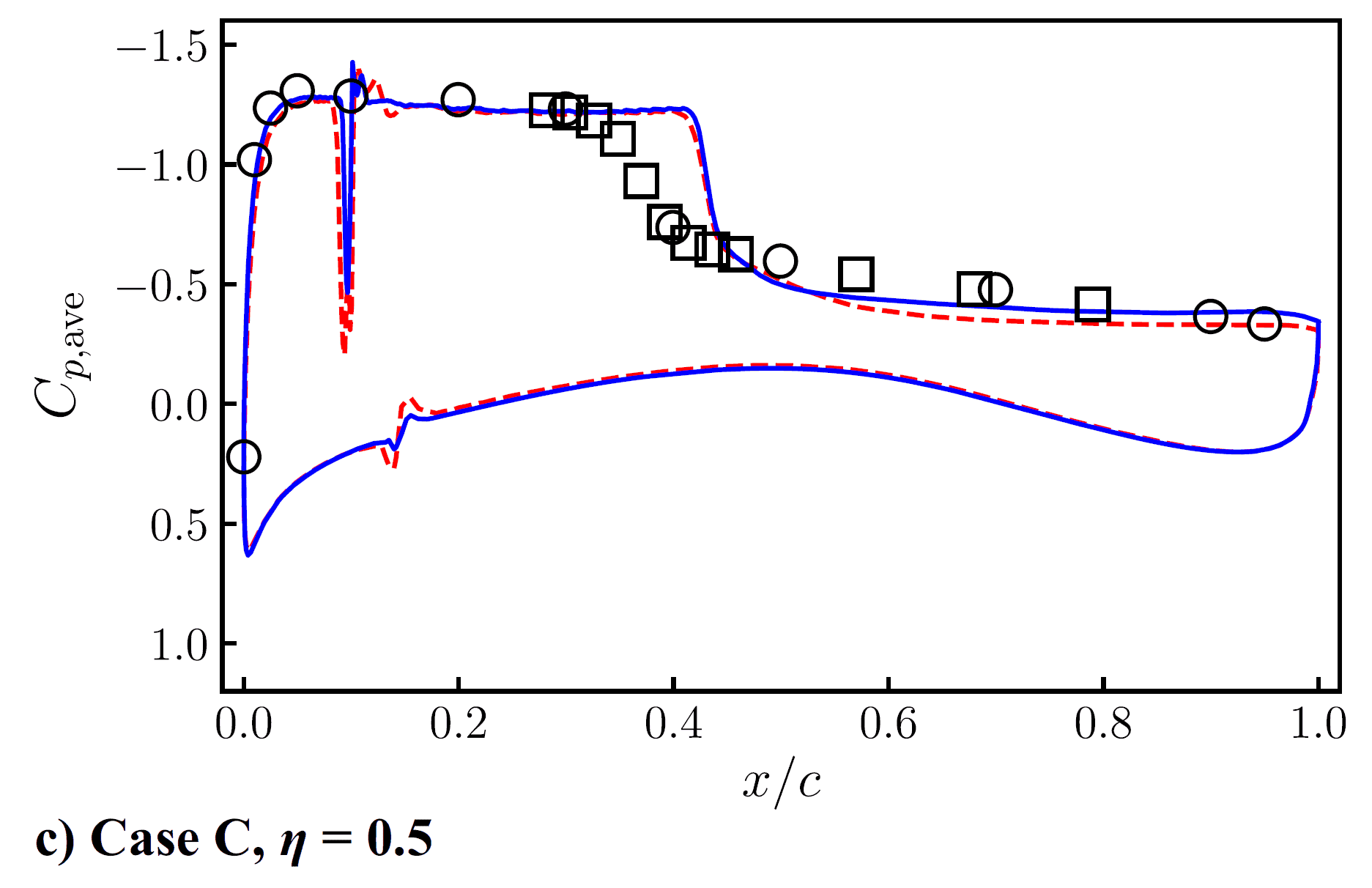}
    \includegraphics[width=0.45\textwidth]{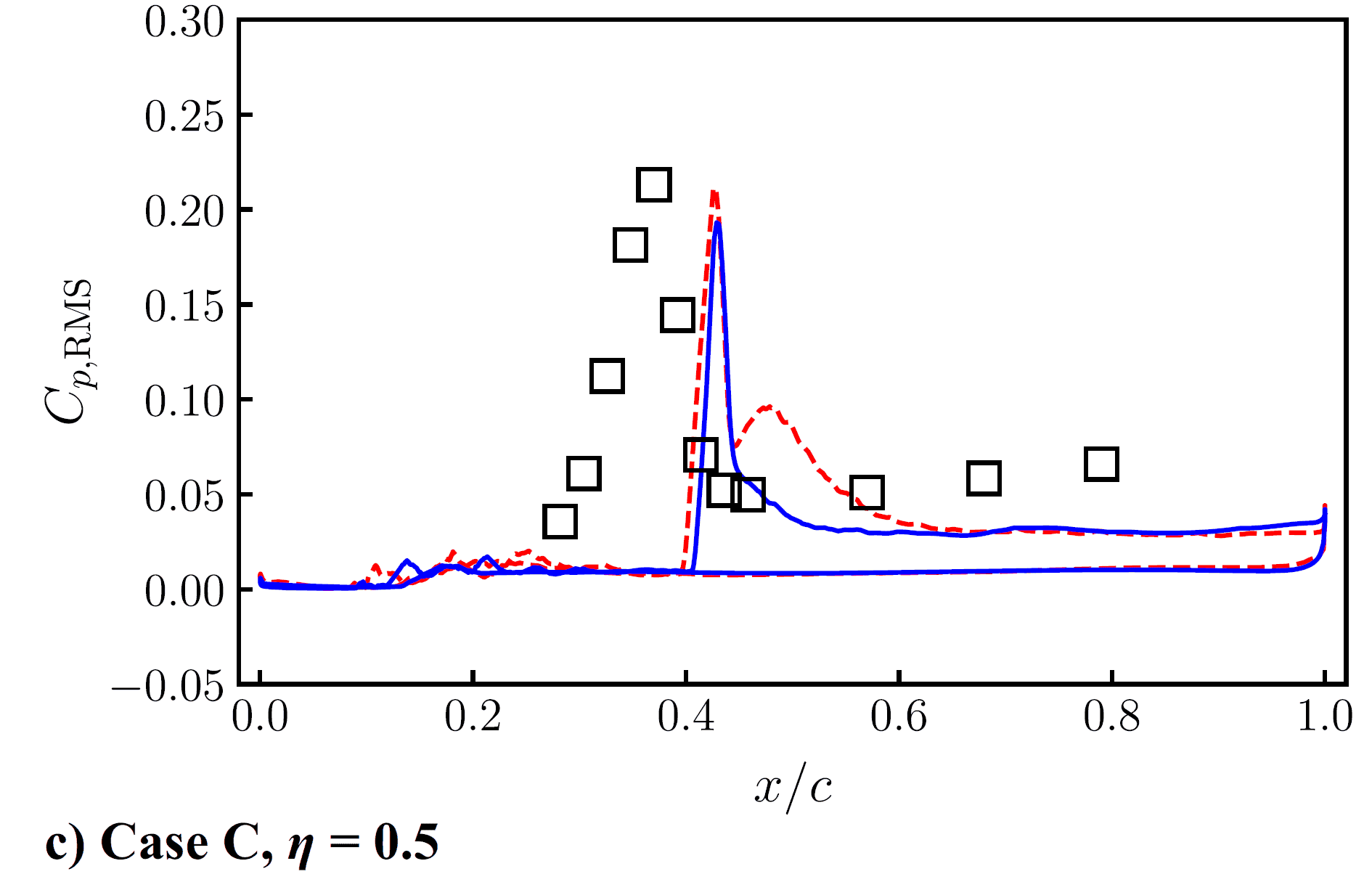}
    \caption{Pressure-coefficient distributions showing the (left) mean pressure coefficient $C_{p,\mathrm{ave}}$ and (right) RMS-pressure coefficient $C_{p,\mathrm{rms}}$ at mid-span ($\eta = 0.5$) \citep{Tamaki2024}. Comparing simulations on grids of $2.20\times10^9$ cells (red dashed line) and $9.36\times10^9$ cells (blue solid line). Symbols denote experimental measurements from \citet{Koike2016}.}\label{fig:Tamaki2024}
\end{figure}

A critical open question is the readiness of scale-resolving methods for predicting and characterising transonic buffet on industrial applications. Despite their higher computational cost relative to URANS studies, hybrid RANS/LES approaches have become increasingly viable on modern high performance computing platforms, leading to a substantial body of numerical work \citep{Brunet2008,Sartor2017, Ishida2017, Hashimoto2018, Ohmichi2018, Ehrle2020, Masini2020, Herr2024,Herr2026, Browne2025}. 

Pre-dating the adoption of the `buffet cell' terminology, the ZDES investigation of \cite{Brunet2008} had already reproduced broadband shock motion and spanwise-propagating disturbances on the CAT3D wing-body configuration. The DDES study of \cite{Sartor2017} showed improved agreement with experimental pressure unsteadiness relative to URANS data and better resolved the 3D spanwise-varying separated flow. The experimental data of \cite{Koike2016} and \cite{Sugioka2018,Sugioka2021} served as a benchmark dataset to validate the development of hybrid RANS/LES capabilities; %wall-modelled 
ZDES successfully confirmed the presence of buffet cells near the onset condition \citep{Ishida2017,Hashimoto2018}. Based on the same experimental campaigns, \cite{Ohmichi2018} performed ZDES on the wing-only NASA CRM at an angle of attack approximately $1^\circ$ above onset. The simulation showed reasonable agreement with experiments, though the shock was located too far upstream with an accentuated curvature terminating too close to the leading edge. A notable recent investigation was conducted by \cite{Browne2025}, applying ZDES to the TTBW configuration. Their in-depth evaluation, encompassing grid convergence, shielding functions, and direct comparisons with URANS and experimental data, demonstrated significant improvements over URANS in predicting global aerodynamic forces (Figure~\ref{fig:Browne2025_F&M}). Although the ZDES results captured buffet cells and spectral energy content consistent with literature findings on other geometries, the onset angle of attack was underpredicted by approximately $0.5^\circ$, and spanwise sectional pressure coefficient distributions placed the shock further downstream under both pre- and post-onset conditions.

Fewer investigations have leveraged WMLES for buffet prediction. \cite{Tamaki2024} performed WMLES on the NASA CRM near cruise conditions at Reynolds number $Re = 1.5 \times 10^6$, corresponding to the experiments of \cite{Koike2016}. The authors employed two %ultra-fine 
grids containing roughly $2.20\times10^9$ and $9.36\times10^9$ cells. Their calculations successfully captured buffet cells propagating outboard at convection speeds of $0.17$ to $0.36V_\infty$, demonstrating reasonable agreement with experimental data. Discrepancies in the mean and fluctuating flow properties (Figure~\ref{fig:Tamaki2024}) were attributed to geometric approximations: the absence of the support sting, which was compensated by corrections, and differences in the boundary-layer trip geometry. \citet{Goc2025} performed WMLES for the NASA CRM experiments at $Re=5\times10^6$~\citep{Rivers2014}, investigating the effect of laminar-to-turbulent transition (untripped conditions, cylindrical roughness elements and numerical trip forcing by blowing and suction), the sting-mounting support, and the sensitivity to grids exceeding $10^9$ points. Their findings demonstrated strong sensitivity in predicted global aerodynamic forces to both boundary-layer tripping and the inclusion of the sting assembly. Although the authors highlighted the potential of WMLES as a practical industrial tool, the simulations showed no force oscillations representative of buffet. Sensitivity to the boundary-layer state is not exclusive to high-fidelity simulations. Experimentally, \citet{Koike2016} noted that replacing the boundary-layer trip dots for a final test run, with nominally identical geometry, altered the measured global aerodynamic forces. Likewise, \citet{Sugioka2018} found that, although simultaneous unsteady pressure transducer and uPSP measurements agreed well, removing the paint layer shifted the shock position significantly downstream under off-design conditions.

Collectively, these studies show that modern CFD methods can reproduce the principal features of swept-wing shock buffet, including buffet-cell frequencies, wavelengths and spanwise convection characteristics. However, predicting buffet onset and the extent of shock-induced separation accurately remains challenging. URANS and stability-based approaches have been highly valuable for identifying instability mechanisms, but their quantitative predictions are often sensitive to turbulence modelling and numerical discretisation. Hybrid RANS/LES methods generally agree better with experiments than URANS, and WMLES offers greater physical fidelity at higher computational cost, although its predictions depend strongly on the boundary-layer state and on the representation of the experimental setup. Current numerical approaches are therefore mature tools for buffet characterisation, but not yet universally reliable predictors of buffet onset and post-onset dynamics for arbitrary full-aircraft configurations.

%\subsubsection{Buffet interactions with engine nacelles, wakes and empennage}
\subsubsection{Interactions with empennage and engine nacelles} % and wakes}

In contrast to the largely mechanism-oriented studies, \citet{Cartieri2018} took a more application-oriented approach, examining the LRM test case under transonic conditions in a combined wind-tunnel and CFD investigation, later complemented by \citet{Cartieri2020} and documented further in \citet{Cartieri2025}. Measured and computed tailplane aerodynamic increments agreed well. % and %indicated drag increments due to the empennage of about 30 counts up to a lift coefficient $C_L=0.6$. 
Surface-flow visualisations revealed a pronounced side-of-body separation near the wing-body junction, whose numerical extent was highly sensitive to turbulence modelling and grid topology. Contrary to expectation, the QCR variant of the SA model degraded the prediction of the corner separation relative to both the experimental data and the standard SA model, at least in the cruise regime studied, where the side-of-body separation is limited. \citet{Cartieri2020} extended the experimental database with the smaller $1/50$-scale LRM model in the S2MA, examining the coupled effects of Reynolds number and aeroelastic deformation on the aerodynamic loads. The results agreed well with those from the S1MA, which in turn compared well with data from several major transonic wind tunnels, indicating consistent aerodynamic trends. Together, these studies showed that drag and pitching moment are sensitive to Reynolds number, model deformation, support-system interference and wind-tunnel corrections, all of which must be considered when comparing measurements across facilities or with CFD.

\begin{figure}%[]
  \centering
    \includegraphics[width=0.8\textwidth]{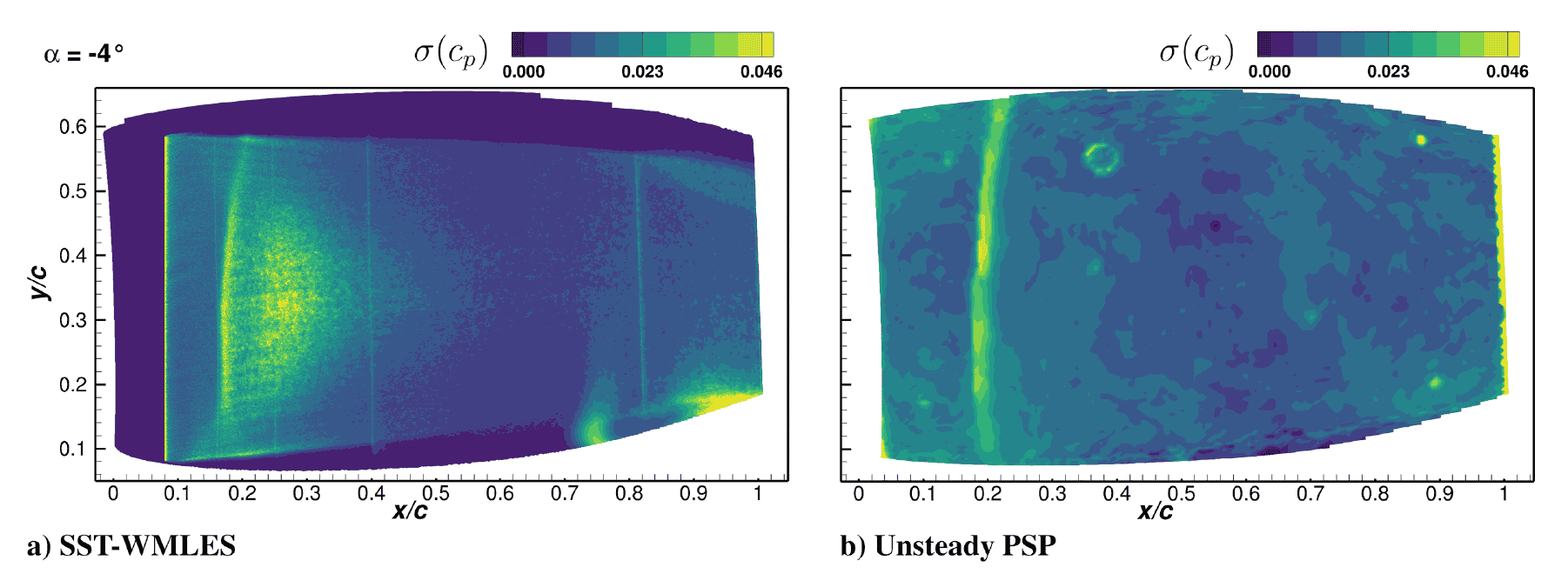}
    \caption{Pressure-fluctuation levels on the nacelle lower surface, represented by the standard deviation of the pressure coefficient, comparing numerical and experimental results at $Re = 3.3 \times 10^6$, $M = 0.84$, and $\alpha = -4^\circ$ \citep{Herr2026}.} \label{fig:Herr2025_nacelle-buffet}
\end{figure}

Building on similar observations, investigations on the XRF-1 geometry assessed Mach and Reynolds number effects, the impact of UHBR nacelle integration, and the resulting wake topologies interacting with the empennage \citep{Lutz2023, Waldmann2023}. Qualitatively resembling features of the side-of-body separation mode identified by the GSA \citep{Sansica2023}, \cite{Lutz2023} demonstrated that inboard flow separation at high angles of attack evolves into streamwise vortical wake structures. These structures can impinge on the horizontal tailplane, inducing significant unsteady loads. 
At positive incidence, the data of \citet{Waldmann2023} confirmed broadband fluctuations at flight-relevant conditions and showed that increasing Mach number progressively distorts the lift curve, blurring the distinction between its linear and non-linear regimes, while degrading trailing-edge pressure recovery and flattening the post-shock pressure distribution. Although the shock moved downstream with increasing Mach number, the lift coefficient decreased, unsteadiness intensified and buffet onset occurred earlier, from approximately $\alpha=2.5^\circ$ at $M=0.84$ to $\alpha=0^\circ$ at $M=0.90$. Varying the Reynolds number by almost an order of magnitude showed that lower Reynolds numbers shifted the shock upstream, whereas the higher dynamic pressure at higher Reynolds numbers produced pronounced aeroelastic deformation near the wing tip. At negative incidence, a significant upstream displacement of the shock on the lower wing surface was also observed.
Extending the negative-incidence studies, \citet{Spinner2024} and \citet{Spinner2025} identified buffet-like unsteadiness on the lower surface using uPSP measurements and improved DDES, respectively. \citet{Spinner2026} then applied SPOD to combined CFD volume data and experimental surface data and identified modes at $St\approx0.1$ to $0.3$, in which shock oscillations originating at the pylon-wing junction propagated inboard and correlated with downstream vortex shedding. URANS and WMLES studies by \citet{Herr2024,Herr2026} addressed the outer surface of the UHBR nacelle at negative incidence (Figure~\ref{fig:Herr2025_nacelle-buffet}) and found no buffet in that localised region under the conditions evaluated.

Taken together, these studies show that nacelle integration, support-system effects and wake interactions with the empennage can substantially influence the onset and manifestation of buffet on complex aircraft configurations. Ultimately, trying to resolve the remaining discrepancies in onset prediction, numerical sensitivity, and complex interactions across these configurations highlights the importance of synergistic experimental and numerical studies together with a multidisciplinary approach integrating the structural dynamics, giving possible links between the structural response and the fluid-only shock-buffet instability, a core topic explored next in \S~\ref{subsec:aeroelasticity}.

\subsection{Dynamic aeroelastic phenomena under transonic buffet conditions}
\label{subsec:aeroelasticity}

Certification requirements specify the avoidance of structural vibrations and buffeting~\citep{CS25}, so the interaction between the airframe and the unsteady aerodynamic loads from shock buffet is of direct practical importance. 
Because static aeroelastic deformation is now routinely incorporated into analyses of finite wings, enabling investigations and design studies based on representative deformed geometries, the present discussion focuses on dynamic aeroelastic phenomena rather than static ones. 
Historically, shock buffet was regarded as a self-sustained aerodynamic unsteadiness on a static wing. Although the associated unsteady loads could excite structural vibrations (buffeting), these responses were assumed not to influence the shock-buffet dynamics~\citep{Mabey1989}.
Treating buffeting purely as an aeroelastic response problem has been challenged. While the mutual interaction on finite wings remains largely unexplored, aerofoils have been studied extensively. Three main topics have been addressed numerically and experimentally: shock buffet on an elastic aerofoil, the reduction in buffet-onset incidence due to elasticity, and frequency lock-in (synchronisation).
Three types of modes and their frequencies must be distinguished~\citep{Dowell2001}: shock-buffet modes; wind-off (natural) structural modes; and wind-on coupled aeroelastic modes (with fluid and structural contributions, including those originating from the shock-buffet mode without elasticity). Frequencies can be made non-dimensional with reference velocity and length to give reduced frequencies. 

Some overlap with the review by~\cite{Giannelis2017} is retained in the first part of the aerofoil discussion to keep the section self-contained. Summaries are brief, and the illustrations complement rather than duplicate the earlier review. With the exception of~\citet{Steimle2012}, the dynamic aeroelastic studies on finite wings appeared later.

\subsubsection{Numerical discovery of aerofoil aeroelastic phenomena}
\label{subsec:aeroelasticity_num2d}

While the study of vortex-induced vibrations on bluff bodies has a long history~\citep{Williamson2004}, investigations on aerofoils subjected to shock buffet started to gain pace with the original contributions by \cite{Raveh2009} and \cite{Raveh2011,Raveh2014}. Initially, \cite{Raveh2009} and \cite{Raveh2011} studied the NACA~0012 aerofoil, using RANS-level aerodynamics, under forced heave motion of varying frequency (near the buffet frequency) and amplitude. Their main observation was that, within a certain forcing frequency range and with sufficient forcing amplitude, the shock-buffet unsteadiness locked onto (synchronised with) the forcing, meaning that the shock-buffet frequency vanished. Eventually becoming a central aspect in subsequent studies, \cite{Raveh2011} stated that for forcing frequencies lower than the shock-buffet frequency, the resulting large shock excursions and large variation of shock strength resemble that of shock buffet. In contrast, at forcing frequencies higher than the shock-buffet frequency, the shock motion was quasi-harmonic, with smaller excursions and smaller variation of shock strength. Finally, inspecting the frequency response functions, the aerodynamic coefficients lead the motion for certain forcing frequencies, offering a route to single degree-of-freedom aeroelastic instability (flutter), similarly observed in~\cite{Nitzsche2009}. % In contrast, below the buffet frequency, the pitching moment lagged behind the motion.
\cite{Raveh2014} expanded the investigation to elastically mounted aerofoils, both single degree-of-freedom pitch and heave-pitch configurations. For the spring-suspended system only in pitch and structural frequencies lower than the shock-buffet frequency, the fully developed system response revealed a dominant shock-buffet oscillation with low-amplitude pitch vibrations. For a spring stiffness giving a higher structural frequency than the unsteady aerodynamics, the pitch vibrations eventually experienced an order-of-magnitude amplitude increase at the structural frequency (with a vanishing shock-buffet frequency). This lock-in behaviour was reported to develop gradually and fully materialised as the pitch oscillations grew beyond a threshold. For the two degree-of-freedom heave-pitch model, the heave response appeared subordinate to the pitch motion. Similarly, swapping heave and pitch frequencies, giving a pitch frequency below the  buffet frequency, small-amplitude aerofoil motion near the shock-buffet frequency resulted, in agreement with the phase relation of the pitching moment derivative.

Continuing and refining the early ideas presented by \cite{Raveh2014}, a large body of work followed.
\cite{Zhang2015} investigated a nodal-type oscillation behaviour, with competing flutter and shock-buffet responses, for a NACA~0012 aerofoil heave-pitch aeroelastic system, based on the benchmark models programme~\citep{Rivera1992,Scott2000}, using RANS-level aerodynamics. The flow conditions were Mach number $M=0.71$, Reynolds number $Re=3\times10^6$ and mean angle of attack $\alpha=0^\circ$. The reduced velocity of the aeroelastic system was deliberately set approximately $10\%$ above the flutter onset point, which encourages a relatively large limit-cycle response, giving pitch amplitudes that temporarily exceed the onset angle of attack for the aerodynamic instability. The characteristic time scale of the flutter response was an order of magnitude slower than the shock-buffet dynamics. As the pitch angle grew and exceeded the buffet onset angle, the higher-frequency buffet instability developed and suppressed the flutter instability, leading to decaying pitch oscillations, as substantiated through assessing the frequency content, phase relations and mechanical energy balances. Once the instantaneous pitch angles fell below the buffet onset angle, the flutter instability reignited, and the cycle repeated. 

While the work by \cite{Zhang2015}, and also \cite{Quan2016}, used full-order fluid-structure coupled time-marching simulations, like \cite{Raveh2014} and \cite{Giannelis2016}, subsequent work instead made extensive use of a linear reduced aerodynamic representation~\citep{Zhang2007}, to gain access to the eigenmodes of the coupled aeroelastic system aiding a better understanding of the interactions. This approach is in contrast to a full-order eigenanalysis done by e.g.~\cite{Houtman2023}.
The work on non-classical transonic aeroelasticity at the Northwestern Polytechnical University was summarised comprehensively in \cite{Gao2020}. The principal flow parameters across several publications were a Mach number $M=0.7$ and a Reynolds number $Re=3\times10^6$, with RANS-level aerodynamics used throughout. While classical flutter problems are the result of the interaction of two (or more) structural modes, such as the prototypical bending-torsion (heave-pitch) flutter, central to their discussion was the emphasis on the fluid mode as an actor in the mode coupling, hence the accurate prediction of aerodynamic damping was essential. The significance of the aerodynamic damping in the reliable prediction of the flutter boundary for the AGARD 445.6 wing~\citep{Yates1987} near (but below the onset of) self-sustained unsteadiness was explored by~\cite{Gao2021}. Related to their aerofoil studies, four scenarios were distinguished in~\cite{Gao2020}. In the pre-buffet (yet sufficiently close to the onset of aerodynamic instability) parameter space, the aeroelastic system can either destabilise through a structural mode, typically referred to as single-degree-of-freedom flutter~\citep{Gao2016}, or through the fluid mode, whereby the activated elasticity can reduce the shock-buffet onset on the otherwise stationary aerofoil, essentially giving transonic buffeting \citep{Gao2018}. In the post-onset shock-buffet regime, the system can encounter a forced structural buffeting response under the unsteady aerodynamic loads, similar to the fluid-mode dominated pre-buffet scenario, or the frequency lock-in phenomenon introduced earlier. 

\begin{figure}%[]
  \centering
    \includegraphics[width=0.45\textwidth]{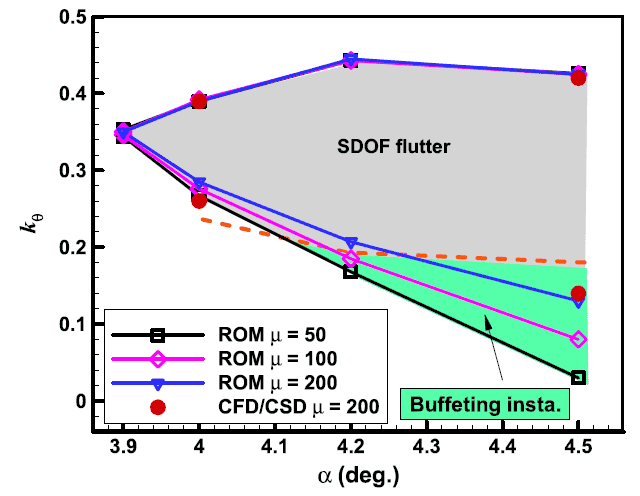}
    \caption{Fluid-mode and structure dominated instability in pre-buffet conditions (relative to stationary aerofoil with onset at $\alpha\approx4.7^\circ$) with $k_\theta$ as natural pitch frequency and $\mu$ as mass ratio \citep[Reproduced from][Copyright \textcopyright{} 2018 Elsevier Masson SAS. All rights reserved.]{Gao2018}.} 
    \label{fig:Gao2018}
\end{figure}

The pre-buffet single-degree-of-freedom aeroelastic behaviour was explored by \cite{Gao2016}, studying the NACA~0012 aerofoil either with a single pitch or heave degree-of-freedom. Two conditions for instability to occur were specified, specifically a dominant fluid mode with low damping and sufficiently close frequencies between this fluid mode and the structure's natural frequency. In their single pitch degree-of-freedom test case, two coupled eigenmode branches were identified. For wind-off structural frequencies below the shock-buffet frequency, the dominating branch followed the fluid-mode properties and the second branch followed the wind-off structural mode. It was argued that the branches, instead of intersecting, veer away from each other while exchanging properties, referred to as mode veering or transition, when the structure-to-fluid frequency ratio was about one. For structural frequencies higher than the shock-buffet frequency, the system became dominated by the branch following the structural frequencies. In the former case, the aerofoil exhibited relatively small motion amplitudes, whereas the latter gave large deflections due to single-degree-of-freedom flutter (the word single referring to the one structural mode involved). Studying the additional impact of aerofoil mass (so-called structure-to-fluid mass ratio), it was concluded by \cite{Gao2016} that parameter combinations of lower structural mass and frequency were prone to mode veering and consequent fluid-mode dominated instability. In contrast, for higher structural frequencies, up until a maximum relative to the shock-buffet frequency beyond which the system returns to be stable, the structure-dominated instability region was shown to be insensitive to the mass ratio. Mode veering did not happen at all for very high mass ratios. 
A shrinking of the instability region with reduced angle of attack suggested that the occurrence of transonic buzz (single-degree-of-freedom flutter) is closely related to shock buffet (see Figure~\ref{fig:Gao2018}). Activating the heave degree-of-freedom, instead of pitch, not only was the instability region in terms of critical angle of attack significantly attenuated, but also the behaviour reversed entirely with natural structural frequencies only below the shock-buffet frequency showing %(fluid-mode dominated) 
instability, which is in line with the phase lead of the lift derivative with respect to heave motion, previously shown in~\cite{Raveh2011}. The reduction of fluid-mode dominated buffeting onset (due to a single pitch degree-of-freedom) was revisited by \cite{Gao2018} stating a change of onset angle of attack by $-0.7^\circ$ for mass ratio $\mu=50$. Reversing the line of argument on activated elasticity with a view on exploiting the fluid-mode coupling for delaying buffet onset, \cite{Gao2019} investigated the strongest shock-buffet state at angle of attack $\alpha=5.5^\circ$. They demonstrated that certain combinations of structural parameters (including structural damping) have the potential to stabilise the fluid-mode dominated buffeting, albeit conceding the challenges of realising such a design change in practice.

Similarly, \cite{Nitzsche2019,Nitzsche2022} studied the OAT15A aerofoil in pre-buffet conditions combined with a heave-pitch structural model. The wind-off structural dynamics model was decoupled in the structural degrees-of-freedom, hence coupling in the aeroelastic system was due to the aerodynamics loads. Both the heave and pitch frequencies were below (or in the vicinity of) the shock-buffet frequency. Using the standard $M=0.73$ and $Re=3\times10^6$ for this profile in \cite{Nitzsche2019}, none of the four employed eddy-viscosity turbulence models gave shock-buffet unsteadiness on the stationary aerofoil. Only beyond an angle of attack of $\alpha=4.5^\circ$ (well above the reported experimental onset, cf. \S~\ref{subsec:2Dbuffet}), a Reynolds stress model showed unsteadiness. Nevertheless, frequency response functions (e.g.~pitching moment due to pitch motion) revealed a characteristic peak near the eventual shock-buffet frequency, suggesting the presence of a dominant fluid mode~\citep{Nash2025}, and a phase lead for a certain frequency range indicative of the possibility of single-degree-of-freedom flutter~\citep{Raveh2014}. In the aeroelastic system, an unstable fluid mode was reported at angle of attack $\alpha=3.5^\circ$ for the baseline SA turbulence model that previously gave no shock buffet at all. Like previous studies, the heave mode in this fluid-mode coupling with the pitch degree-of-freedom was non-essential. Using the same structural parameters  and aerodynamic modelling approach but with an additional lower Mach number $M=0.68$, \cite{Nitzsche2022} stated a reduction due to activated elasticity by $-0.1^\circ$ to $-0.2^\circ$, considered marginal in light of increments brought about by turbulence modelling. The work also conceptualised the various instability types in the parameter space of dynamic pressure (the defining parameter in classical flutter problems) and angle of attack (a driving factor, together with the Mach number, in non-classical fluid-mode-coupled instabilities). Similarly, \cite{Dou2024} provided a comprehensive study in pre-buffet conditions on the NACA~0012 profile with a two-degrees-of-freedom structural model. Depending on the combination of heave and pitch natural structural frequencies, and their relation to the pre-onset shock-buffet frequency, various instability types emerged, including classical flutter through coupling between heave and pitch, single-degree-of-freedom flutter either in heave or pitch through coupling with the fluid-mode, forced vibrations due to shock buffet, and no instability. These different mechanisms result from various complex mode veering processes between the three modes branches at play.

\begin{figure}%[]
  \centering
    \includegraphics[width=0.4\textwidth]{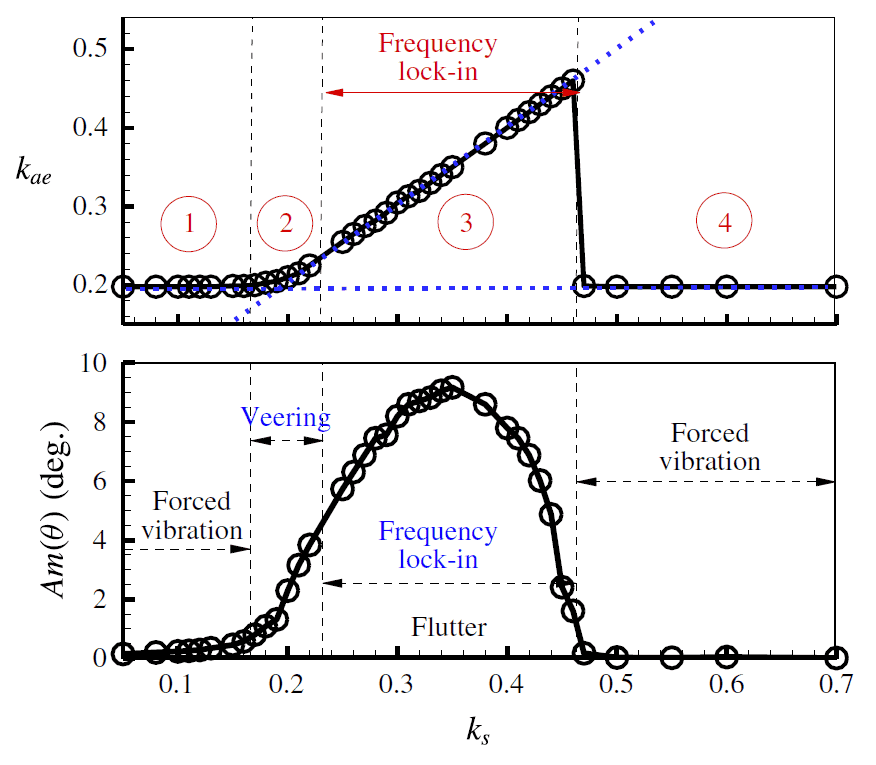}
    \caption{Aeroelastic coupling frequency $k_{ae}$ and pitch amplitude $Am(\theta)$ as function of natural pitch frequency $k_s$ \citep[reproduced with permission]{Gao2017a}.} 
    \label{fig:Gao_JFM}
\end{figure}

Forced vibration and frequency lock-in under shock-buffet conditions for the same NACA~0012 aerofoil with a single pitch degree-of-freedom at angle of attack $\alpha=5.5^\circ$ was detailed in the important contribution by \cite{Gao2017a}, following the work by \cite{Quan2016}. The mechanism on fluid-mode coupling under shock-buffet conditions is not unlike that in pre-buffet, as detailed above in the summary of their work by \cite{Gao2016}. The essence of the physics is captured in Figure~\ref{fig:Gao_JFM}. For wind-off structural frequencies approximately below the shock-buffet frequency and above a parameter-dependent maximum, the system encounters forced vibration, buffeting, due to the aerodynamic instability. For structural frequencies near the shock-buffet frequency, the phenomenon of mode veering takes place when the modes exchange properties. Above the mode veering range and below the aforementioned maximum structural frequency, a single-degree-of-freedom flutter instability, initially dominated by linear dynamics, is encountered leading to lock-in, with the system response experiencing significant motion amplitudes while following the structural frequency, in line with \cite{Raveh2014}. This lock-in range extends asymmetrically around the shock-buffet frequency. Interestingly, for the structural frequency regions below and above the lock-in region, the symmetric NACA~0012 profile gave approximately the same dominant system frequency corresponding to the fluid-dominated mode, which is in contrast to the findings for the supercritical OAT15A profile by \cite{Giannelis2019}. While this aspect was also observed in \cite{Gao2018} (see the figure~A.3 therein), no explanation has been provided. Additional (sometimes inconsistent) results in the literature~\citep{Quan2016,Gao2017a,Giannelis2016,Giannelis2019,Plath2024} relate to the impact of structural parameters on the lock-in phenomenon. Even though the overall trends with respect to e.g.~mass ratio and structural damping are similar, different aerofoils (NACA~0012, OAT15A, OALT25), flow conditions and baseline structural parameters complicate establishing firm like-for-like conclusions. 

\begin{figure}%[]
  \centering
    \includegraphics[width=0.7\textwidth]{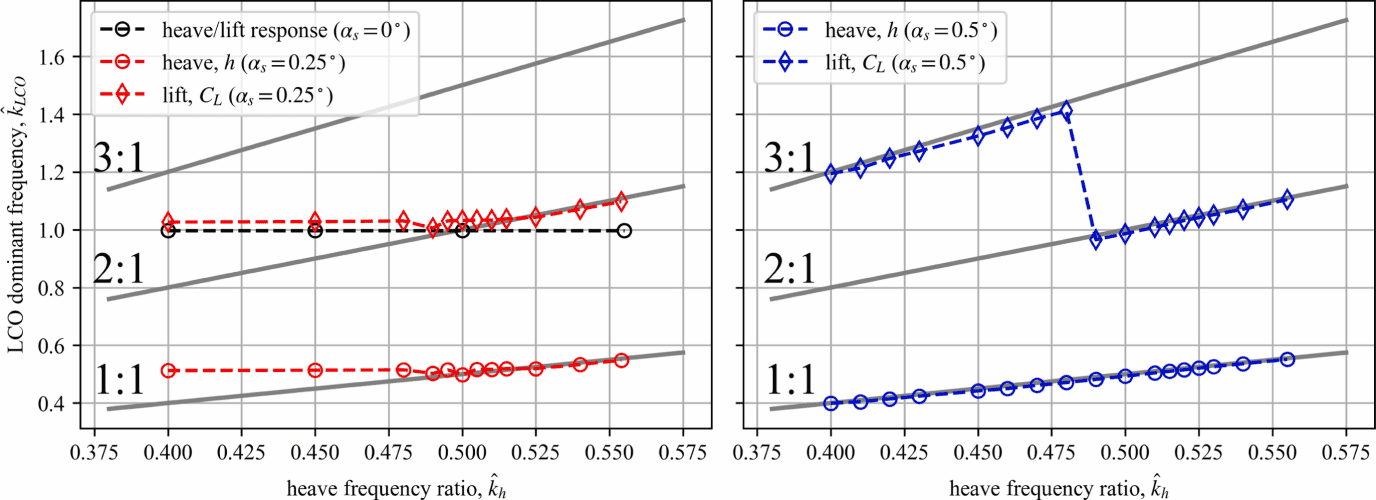}
    \caption{Dominant response frequencies during lock-in with superharmonics of heave natural frequency (frequencies relative to shock-buffet frequency) \citep{Candon2026}.} 
    \label{fig:Candon2026}
\end{figure}

Beyond isolated aerofoils, later work has considered an elastic skin reminiscent of an adaptive bump~\citep{Nie2024}, elastic tailplanes under the influence of the shock-buffet wake~\citep{Nie2026}, which extends the tandem aerofoil study of~\citet{Kleinert2024}, and non-linear springs with freeplay~\citep{Candon2026}. The freeplay case illustrates the range of physics that aeroelastic interactions can produce: \citet{Candon2026} coupled a standard heave-pitch structural model to RANS-based aerodynamics on the NACA~0012 aerofoil, with a non-linear freeplay term added in pitch. Freeplay is the free movement in a mechanical joint, often resulting from wear or loosening, and is commonly modelled as a zero-stiffness deadzone. \citet{Candon2026} noted that structural nonlinearity of this kind redistributes vibrational energy from the fundamental modes to integer multiples (superharmonics) and integer fractions (subharmonics) of their frequencies. Superharmonic or subharmonic lock-in can therefore arise as an undesirable consequence, as illustrated in Figure~\ref{fig:Candon2026}. The wind-off structural frequencies in heave (variable in the figure) and pitch (fixed) were both well below the shock-buffet frequency. Lock-in was therefore not observed without freeplay, and the system was dominated by the shock-buffet dynamics. Two freeplay angles were then considered. For the smaller angle, lock-in occurred when the heave frequency was half the shock-buffet frequency: the unsteady aerodynamics locked onto the first heave superharmonic $2k_h$, where $k_h$ is the wind-off heave frequency, while the structural motion remained at the heave natural frequency. For the larger angle, aerodynamic lock-in was observed throughout the range of heave frequencies considered, initially onto the second superharmonic $3k_h$ and, beyond half the shock-buffet frequency, onto the first superharmonic $2k_h$. In both cases the structural motion remained at the heave frequency, and the motion amplitudes increased once lock-in occurred. No lock-in was observed for freeplay angles below a threshold. How these findings relate to the freeplay tolerances for control surfaces mandated by certification specifications~\citep{CS25,MIL-A-8870C} remains to be explored for lock-in under shock-buffet conditions.

\subsubsection{Aerofoil aeroelastic experimental validation}

Early on, \cite{Raveh2011} pointed out the purely numerical nature of their work and advocated experimental testing. \citet{Hartmann2013a} provided the first such experimental study. As in their previous work~\citep{Hartmann2012,Hartmann2013}, they studied the DRA 2303 aerofoil, now on a heave-pitch apparatus permitting both free response and forced motion. The heave (approximately $68$~Hz) and pitch ($47$~Hz) frequencies were well below the shock-buffet frequency of $f\approx130$~Hz~\citep{Hartmann2013}. Under shock-buffet loads, the elastically suspended aerofoil experienced small-amplitude structural vibrations predominantly at the unsteady aerodynamic frequency, with no notable changes to the flow field reported.
Evaluating the mean work coefficient from unsteady pressure data~\citep{Dietz2006}, they observed that net energy was transferred from the fluid to the structure near the shock location, somewhat reducing the shock-buffet intensity, while the remaining surface sections provided some damping. In addition, the phase between pressure fluctuation and aerofoil motion showed the shock motion leading the aerofoil motion, which was therefore interpreted as the shock driving it. \citet{Raveh2014} also reported that the shock led the pitch motion.
\citet{Hartmann2013a} further forced the aerofoil in coupled heave and pitch at three frequencies (below, nearly equal to and above the shock-buffet frequency), with amplitudes distinctly higher than those of the natural shock-buffet response (e.g.~a tenfold increase in pitch). A clear change in the work coefficient near the shock was observed: only forcing near or above the shock-buffet frequency caused energy transfer into the structure. Lock-in, at least partial, was also reported, constituting the first experimental evidence of the phenomenon.

Beyond the influential but limited experimental work by~\citet{Hartmann2013a}, systematic experiments on elastically mounted aerofoils under shock-buffet loads remained lacking. The third series of aerofoil experiments in the Trisonic Windtunnel Munich facility, introduced in \S~\ref{subsec:2Dbuffet}, addressed this gap. \citet{Scharnowski2022} studied the OAT15A aerofoil at $M=0.74$ and $Re\approx3\times10^6$. The model was spring suspended in pitch about approximately the quarter chord, with the pitch motion decoupled from the heave motion that the rig design inevitably permitted. Its natural frequency was adjusted to match the shock-buffet frequency of the rigidified model ($f=105$~Hz, $St=0.066$). The time-averaged angle of attack $\alpha=5.8^\circ$, including quasi-static model deformation under aerodynamic loads, lay beyond the rigidified shock-buffet onset~\citep{Accorinti2022,Kokmanian2022}. The dominant system frequency was found at $f\approx115$~Hz ($St=0.072$), i.e.~the coupled aeroelastic frequency was shifted upwards by about $10\%$ relative to the rigidified model. The authors also reported enhanced shock dynamics due to the rotational degree of freedom, compared with their previous setup with zero degrees of freedom.

In a follow-on work, \citet{Scharnowski2024} expanded the parameter space in Mach number and angle of attack. The rig was similarly configured, with decoupled heave and pitch motions and pitch frequencies near the shock-buffet frequency. Elasticity was suggested both to bring forward shock-buffet onset, with more regular and intense shock motion, and to promote a transition towards lock-in. Detailed PIV data analysis led to the conclusion that the shock motion is controlled by events at the shock foot (i.e.~the shock foot leads the shock motion). This corroborates the insight from~\citet{Paladini2019a} of the shock foot as the core of the instability, with the shock itself acting as a stiffness. In addition, the shock foot was found to lead the aerofoil motion, in agreement with \citet{Hartmann2013a} and \citet{Raveh2014}. The upper parts of the shock lag behind the aerofoil motion and the shock foot, so the measurement height above the surface matters when establishing phase relations. A further analysis concerned the angle between the lower part of the shock wave and the aerofoil surface during upstream and downstream shock motion. Starting near the downstream position, a near-normal shock moving upstream was found to produce the strongest pressure changes and the resulting extensive boundary-layer separation. The now-oblique, weakened shock at its upstream position started moving downstream as the separation retreated. The phase relation between shock foot and separation was not detailed, but \citet{DAguanno2021} reported that the upstream shock motion led the increase in separation extent.

\begin{figure}%[]
  \centering
    \includegraphics[width=0.78\textwidth]{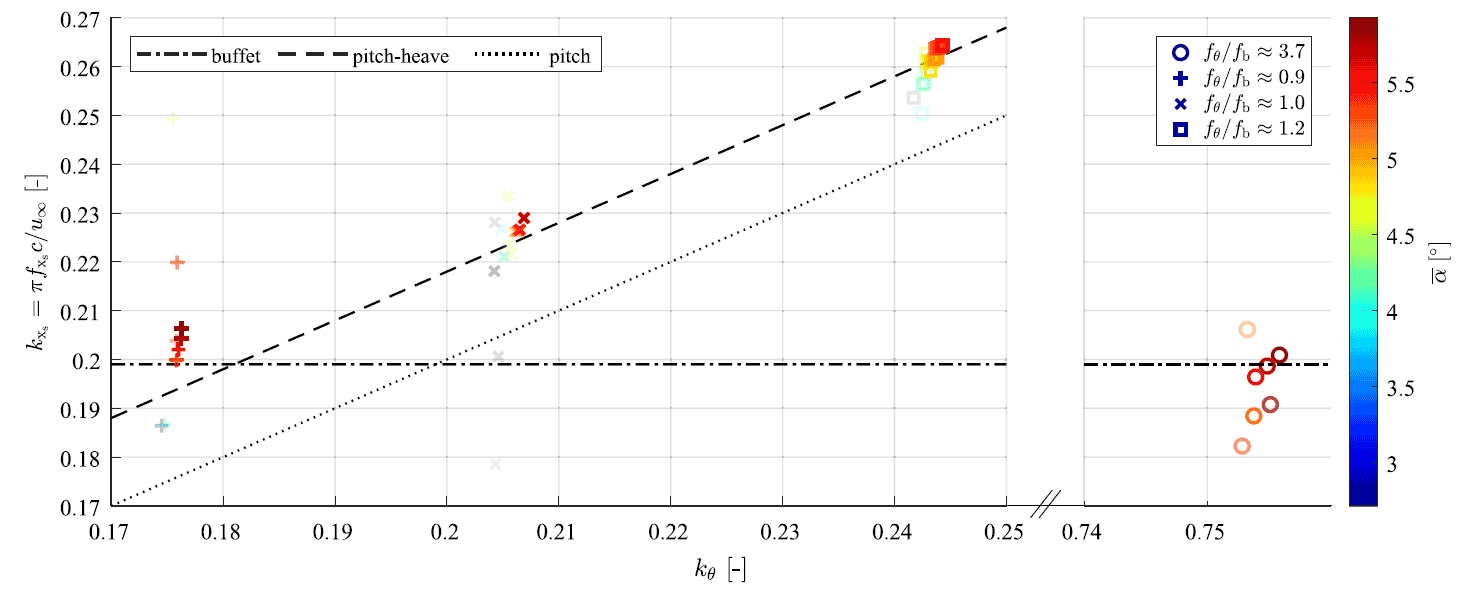}
    \caption{Dominant frequencies in shock-position signal $k_{x_s}$ over wind-off pitch frequency $k_\theta$ for four ratios of pitch-to-buffet frequency $f_\theta/f_{b}$ (pitch-rigidified case is $f_\theta/f_b=3.7$), colour-coded by angle of attack \citep{Korthauer2023}.} 
    \label{fig:Korthauer2023}
    \vspace{-0.3cm}
\end{figure}

In a complementary study, \citet{Korthauer2023,Korthauer2023a} used the same rig to systematically investigate premature shock-buffet onset and frequency lock-in. \citet{Korthauer2023} examined four structural setups: a rigidified pitch degree of freedom and three cases with wind-off pitch frequencies near the shock-buffet frequency (below, nearly equal and above). As in previous work in the same facility, further wind-off structural modes were identified~\citep{Accorinti2022}. Figure~\ref{fig:Korthauer2023} summarises the findings, showing the dominant frequency in the shock-motion signal as a function of the natural pitch frequency for the four cases. In two of the cases, the shock motion remained aligned with the shock-buffet frequency, whereas in the other two it followed the structural frequency. This lock-in did not follow the natural pitch frequency; the authors proposed instead that the heave mode participates in the coupled mode, shifting the lock-in line. Besides confirming the general trend of lock-in established in previous numerical work~\citep{Gao2017a}, \citet{Korthauer2023} demonstrated a strong impact of the pitch natural frequency on premature buffet onset under certain conditions. \citet{Korthauer2023a} subsequently expanded the structural parameter space and refined this insight.
Nonetheless, their experimental findings seem to challenge two aspects from numerical conclusions. First, frequency synchronisation was already observed below buffet onset and consequent small motion amplitudes, partly contradicting~\cite{Raveh2014}, even though the required amplitude threshold may be case dependent. The pre-buffet work by \cite{Gao2016} must also be taken into account here. Second, a strong impact of mass ratio on the pitch amplitude was reported, contradicting~\cite{Giannelis2016}, even though their seems to be parameter-dependent variation in the numerical literature~\citep{Giannelis2019}. This shows that a more coordinated experimental and numerical approach is required, in combination with independent realisation of the physical test. 

Another series of tests was conducted in the ONERA Meudon S3Ch wind tunnel facility, using the OAT15A aerofoil with up to two degrees-of-freedom heave and pitch elasticity, summarised in \cite{Themiot2026}. The overall findings therein are consistent with the wider recent literature, such as the high sensitivity of the shock-buffet instability in relation to test facility characteristics (described above in \S~\ref{subsec:2Dbuffet}) and the experimental realisation of lock-in driven by the pitch degree-of-freedom. A particular aspect of this test campaign was a dominant wing-bending mode, that already interacted with the shock-buffet dynamics in the rigidified configuration. Once the pitch degree-of-freedom was activated, violent lock-in dynamics pushed the test rig to its limits, destroying components in the process, which re-emphasises the importance of studying the phenomenon. 

\subsubsection{The expanding topic of finite-wing aeroelasticity}

%------------------------large aircraft wing--------------------
The importance of dynamic aeroelastic effects under shock-buffet conditions is yet to be established for finite wings. Although static (and increasingly dynamic) deformation and accelerometer measurements are routine in large-scale wind tunnel testing~\citep{Rivers2014,Rivers2018,Koike2016,Lutz2016,Lutz2023,Cartieri2018,Cartieri2020,Sugioka2018,Sugioka2021}, 
few experimental studies have addressed the interaction between the buffet aerodynamics and the wing structure. Similarly, numerical work routinely includes the static aeroelastic deformation, either by coupling with a structural dynamics model (often a modal form of the finite-element model) or by imposing deformations based on wind-tunnel test data~\citep{Tinoco2018,Keye2014,Keye2018}. Dedicated dynamic aeroelastic simulations for these flow conditions remain rare.

\cite{Steimle2012} experimentally studied a generic transport-type swept wing based on a supercritical aerofoil in the Trisonic Wind Tunnel of RWTH Aachen University. Besides conventional techniques, the test employed, as an early adopter, fast-responding PSP and time-resolved optical pattern tracking for deformation measurements. The primary focus was on two transonic Mach numbers exhibiting either incipient or large-scale separation. Following an initial aerodynamic characterisation, the lower Mach number condition, with only mild trailing-edge separation, was found to have minor impact on the wing structure, whereas the higher showed strong coupling. The authors concluded that the wing vibrations are a response to the distinct oscillation of the flow field, the shock wave in particular.

Although not an aeroelastic study, \cite{Belesiotis2020}, continuing the work of~\cite{Timme2016} and \cite{Thormann2017}, numerically investigated the RBC12 case under forced harmonic excitation, using an elastic mode resembling wing torsion. Forcing frequency and amplitude were both varied, with frequencies chosen around the pronounced peaks of the shock-buffet spectrum ($St=0.4$ to $0.6$). Angles of attack just below and above the shock-buffet onset identified in earlier work~\citep{Sartor2016,Sartor2017,Masini2020} were simulated at $M=0.8$ and $Re=3.75\times10^6$ (RANS aerodynamics). Before buffet ($\alpha=3.0^\circ$), time-domain results reproduced the LFD data but also revealed higher-harmonic content when forced near the shock-buffet frequency range. Above onset, at $\alpha=3.1^\circ$, low-amplitude forcing left the shock-buffet dynamics essentially unaffected at any frequency. When the amplitude was increased by more than an order of magnitude, the lift coefficient followed the excitation. Analysis is complicated because, unlike aerofoils with a single frequency peak, finite wings show a broader frequency range linked to multiple global stability modes~\citep{Timme2016,Timme2020,Sansica2023}. Firmer conclusions require larger, costlier simulation campaigns. \cite{Volkl2026} and \cite{Volkl2026a} explored forced excitation in a natural structural mode (symmetric wing bending) for the XRF-1 configuration. As in~\cite{Belesiotis2020} and earlier aerofoil studies, only higher forcing amplitudes modify the flow, with higher harmonics of the forcing frequency coming into play.

\cite{Belesiotis2021} investigated the CRM configuration, studied through GSA by \cite{Timme2020}, as a full-span aeroelastic problem at $M=0.85$, $Re=5\times10^6$, $\alpha=3.75^\circ$ and loading factor $q/E=0.33\times 10^{-6}$ (dynamic pressure over Young's modulus), using coupled fluid-structure time-domain simulations. The structural model used $30$~modes obtained from the finite-element model of the wind-tunnel-scale structure~\citep{Tinoco2018}. The highest modal frequencies (just below $700$~Hz) exceeded the shock-buffet frequency range (the leading shock-buffet mode had $f\approx550$~Hz, or $St\approx0.37$). Time-marching started from a static aeroelastic solution, which also gave the leading shock-buffet eigenmode from a GSA on the statically deformed geometry (similar to the imposed wing shape from the ETW measurements used in \cite{Timme2020}). The unsteady shock-buffet loads initially excited structural vibrations at a distinct frequency. Once established, the generalised-coordinate signals showed peaks at the shock-buffet frequency and near the structural natural frequency. The results were inconclusive on whether frequency lock-in occurred for modes near the shock-buffet frequency. Longer time integration was needed to obtain limit-cycle dynamics free of start-up transients from the static aeroelastic initial condition. For instance, the first wing bending mode, with a natural frequency an order of magnitude lower (approximately $40$~Hz), showed start-up transients as the flow adjusted from the base flow to the mean flow. As in the forced-motion case, fluid-structure time-domain simulation needs more work.

\begin{figure}%[]
  \centering
    \includegraphics[width=0.8\textwidth]{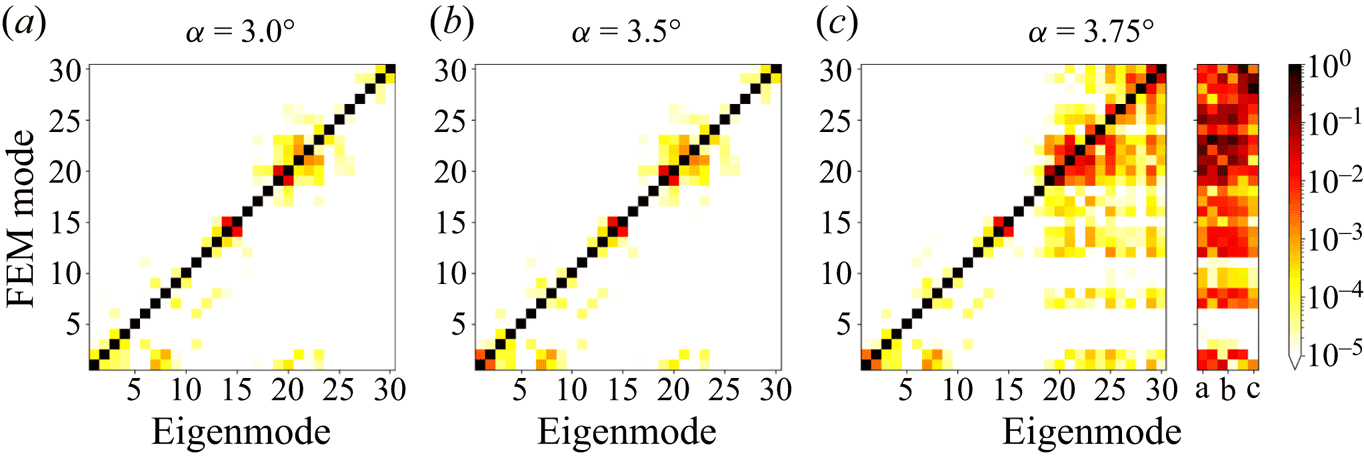}
    \caption{Modal assurance criterion between structural part of aeroelastic eigenmodes and amplitude of wind-off structural modes \citep{Houtman2023}.}\label{fig:houtmann2023fig6}
    \vspace{-0.3cm}
\end{figure}

Using the same configuration as~\cite{Belesiotis2021}, \cite{Houtman2023} expanded their GSA tools to include aeroelastic effects. They observed that strong modal interaction between aeroelastic modes, originating from the fluid and structure, can cause standard flutter eigenvalue methods to fail, requiring the developed global coupled approach. In Figure~\ref{fig:houtmann2023fig6}, the aeroelastic (structural) modes within the shock-buffet frequency range had contributions from most wind-off structural modes, similar to the fluid-dominated modes. In contrast, at lower angles of attack the dominant contribution to an aeroelastic (structural) mode came from its wind-off equivalent. Accordingly, an instability in an aeroelastic (fluid) mode projects onto the structural degrees-of-freedom, providing a way to excite the wing structure. The study also investigated the wavemaker concept as the origin of the global instability, computing direct and adjoint eigenmodes and their vector product, and found the wavemaker centred, chordwise, near the shock foot and the immediate downstream separated region, with a span extent where the coherent structures form (see Figure~\ref{fig:Timme2020gsa}). No clear shift in the shock-buffet onset angle of attack was observed.

The discussion on aeroelastic phenomena under shock-buffet influence concludes with the Benchmark Supercritical Wing (BSCW), which has attracted strong interest, not least through the Aeroelastic Prediction Workshop (AePW) series \citep{Heeg2013,Heeg2016,Chwalowski2024,Chwalowski2024a}. The challenge was predicting flutter onset under suspected shock-buffet conditions. This wing is an atypical finite-wing shock-buffet problem, less immediately relevant to industrial applications but a very challenging research configuration for numerical analysis, tested in the NASA Langley Transonic Dynamics Tunnel in the 1990s~\citep{Dansberry1993} and again in the early 2000s~\citep{Piatak2003}. At the time of writing, it was being tested again, using advanced optical measurement techniques (to overcome the limited data points at $60\%$ and $95\%$ span in the earlier tests). The wing has a rectangular planform of aspect ratio $A\!R=2$ and a constant supercritical NASA~SC(2)-0414 profile. The nominally rigid wing was mounted on a splitter plate to position the model at the centre of the test section and mitigate wind-tunnel side-wall boundary-layer effects~\citep{Schuster2001}. While the splitter plate develops its own boundary layer, this is typically neglected in numerical work. The original test rig~\citep{Dansberry1993} allowed rigid-body motion in heave and pitch (with axis of rotation at the mid-chord) with natural frequencies of $3.33$~Hz and $5.20$~Hz, respectively. Elastic modes (e.g.~first wing bending at $24$~Hz) are typically excluded from computational studies. The follow-on experimental investigation~\citep{Piatak2003} conducted forced pitching motion around the $30\%$ chord line. A rigidified setup provided data for transonic buffet investigations. The summary papers highlight the challenges faced by the workshop participants, pushing state-of-the-art numerical tools and physical understanding to their limits. For instance, the case features 2D buffet characteristics (e.g.~dominant frequencies) yet strong wing-tip effects (due to the low aspect ratio), and the unswept rectangular planform does not strictly dictate the propagation direction of buffet cells.
  
\citet{Poplingher2023a} extensively studied the BSCW case, using RANS-level aerodynamics, as a rigid/static wing, a forced wing-pitching setup and an aeroelastic configuration initially driven by the unsteady flow. The structural model used a modal formulation for the heave and pitch degrees-of-freedom. The unsteady flow region expands, with increasing angle of attack at fixed $M=0.8$, from the symmetry plane to near the tip, with dominant frequencies and overall shock-wave structure suggesting quasi-2D buffet dynamics (albeit with smaller chordwise shock excursions and lift fluctuations than comparable aerofoil simulations). The forced pitching motion can show the energy transfer between fluid and structure, revealing whether shock buffet drives the structural motion or vice versa. Compared to a benign buffet-free reference condition, where the pitching moment coefficient lagged the pitch motion, the shock-buffet condition showed a phase lead, with the system excited at the natural pitch frequency, indicating negative aerodynamic damping and potential aeroelastic instability. This was subsequently demonstrated in the pitch-only aeroelastic setup, giving diverging pitch oscillations (single-degree-of-freedom flutter). The heave-pitch system behaved similarly to the pitch-only setup, with heave playing a minor role. It was also argued that the shock-buffet instability played a secondary role in driving the aeroelastic instability, albeit with the same flow conditions leading to negative aerodynamic damping. Shock buffet might drive the initial pitch motion, but once the pitch amplitudes grew sufficiently, the shock-buffet signal faded from the unsteady signals.

While the BSCW is widely investigated, \cite{Stanford2021} explored the less utilised test entry from the same facility with nominally the same properties (mass, stiffness, planform) but a NACA~0012 aerofoil section~\citep{Rivera1992}. Linearised RANS-level aerodynamics was used to predict aeroelastic instabilities across the Mach number regime (at fixed $\alpha=0^\circ$), addressing conventional flutter (heave-pitch coupling) and single-degree-of-freedom heave/plunge instability, and with increasing angle of attack (at fixed $M=0.78$) the stall-flutter phenomenon. The conventional flutter mechanism gave good agreement with wind-tunnel data. The prediction of the latter two was poor. The authors assessed the impact of structural damping to improve the prediction for the plunge instability and contemplated the extent of flow separation for the stall-flutter case. The discussion above on the fluid mode applies here too~\citep{Gao2020,Gao2021}. Besides modelling the wind-tunnel splitter plate (similar to the BSCW case) as a symmetry plane, as is often done for these tests, which would otherwise have an impact on the wing-root junction flow and corner separation (see~\cite{Stanford2024a} for such a study), the application of linearised RANS-level aerodynamics well beyond onset conditions and its mild separation is questionable. This is in line with the discussion on the BSCW in~\cite{Nash2025a} where a failure of a similar aerodynamic modelling approach in the flutter prediction beyond the predicted onset of shock buffet was reported. In addition, \cite{Nash2025a} predicted the global instability mode linked to shock buffet to be located near the wing root (similar to~\cite{Poplingher2023a} near onset angles of attack), where excluding the splitter plate, and hence corner flow, makes the numerical results alien to the experiment. Taking an alternative viewpoint,~\cite{Singh2026} applied critical point theory to scrutinise the shock-buffet dynamics, similarly based on RANS-level aerodynamics. 

The collaborative work using the BSCW test case presents a good example of exercising solver-to-solver and method-to-method (including experimental data) comparisons. Similar efforts for more representative, higher-aspect ratio swept wings, such as the NASA CRM~\citep{Sansica2027}, would be desirable to understand if the insights gained from quasi-2D aeroelastic aerofoil investigations translate to industrially relevant configurations.

\section{The impact of upstream boundary-layer state: laminar and transitional interactions}
\label{sec:BLstate}

%%% laminar introduction %%%
The preceding sections focused on buffet with fully turbulent boundary layers, which is the most commonly encountered scenario and has the most relevance to the high Reynolds numbers and complex geometries of practical aeronautical interest. However, the effect of laminar to turbulent transition near the leading edge of aerodynamic surfaces is often poorly understood and difficult to predict, and it is therefore a key area of uncertainty that can have a strong influence on buffet characteristics. Computationally, the validity of RANS turbulence models that assume the flow to be fully turbulent along the entire aerofoil surface is often questioned \citep{Garbaruk2021}, given the presence of significant regions of laminar/transitional flow in real applications that need to be accurately captured \citep{Wissink2026}. This has prompted some authors to use RANS models with fixed chordwise transition locations \citep{Szubert2016,Garbaruk2021,Moise2023} to account for and investigate this effect. Meanwhile, laminar flow wing designs have been identified as a possible key technology to reduce skin-friction drag, thereby helping to achieve net zero carbon emissions \citep{Schrauf2005}. 
As such, laminar/transitional buffet has only recently emerged as a major research focus, absent entirely from the previous buffet review \citep{Giannelis2017}, yet the subject of numerous experimental and computational studies over the past decade~\citep{Brion2017,Brion2020,Dandois2018,Memmolo2018,Zauner2019,Zauner2023,Zauner2020,Zauner2020a,Degregori2021,Moise2022,Moise2024,Barnes2022,Barnes2023,Lusher2023,Lusher2024,Lusher2026a,Song2024,Plath2024,Plath2024a,Polivanov2026}.

\subsection{Definition and scope of non-turbulent interactions}
%%% description of laminar buffet and motivation %%%
Laminar buffet is defined when ``\textit{the boundary layer remains laminar from the leading edge to approximately the shock foot location}'' \citep{Moise2022}. In the vicinity of the SBLI, weak disturbances present in the laminar boundary layer are amplified within the shock-induced separated shear layer and rapidly transition to turbulence inside and downstream of the SBLI. Regardless of the upstream boundary-layer state, all have turbulent boundary layers downstream of the SBLI in the aft portion of the aerofoil/wing and in the wake. %(see, for instance, Figure~\ref{fig:Zauner2020}). 
Hence, the focus of the laminar/transitional studies is to determine the effect of the \emph{upstream} boundary-layer state on buffet behaviour. It is well known that the boundary-layer state is critical in determining the characteristics of the SBLI and the extent of the shock-induced flow separation that develops \citep{Babinsky2011}. Such buffet studies are typically grouped into either free/natural or forced/fixed transition. For forced/fixed transition, in the context of scale-resolving LES/DNS studies, boundary-layer tripping is usually implemented as either physical roughness elements added to the surface or as time-dependent jet-like perturbations added via blowing/suction injection at the wall. In the context of RANS-level turbulence modelling, on the other hand, unless a specific transition model is incorporated~\citep{Plath2024}, laminar flow upstream of the fixed transition location is typically achieved by deactivating the source term.

\begin{figure}%[]
  \centering
      \includegraphics[width=0.55\textwidth]{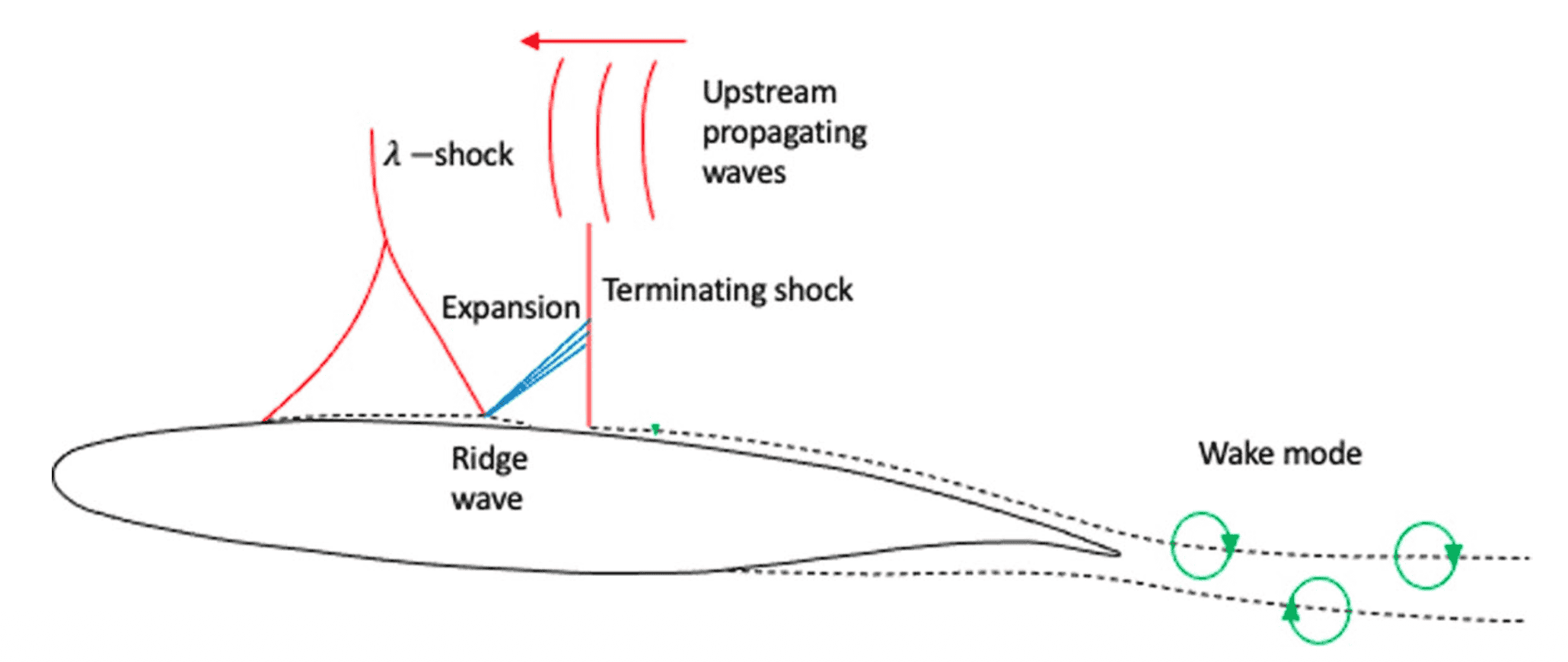}\\
    \includegraphics[width=0.4\textwidth]{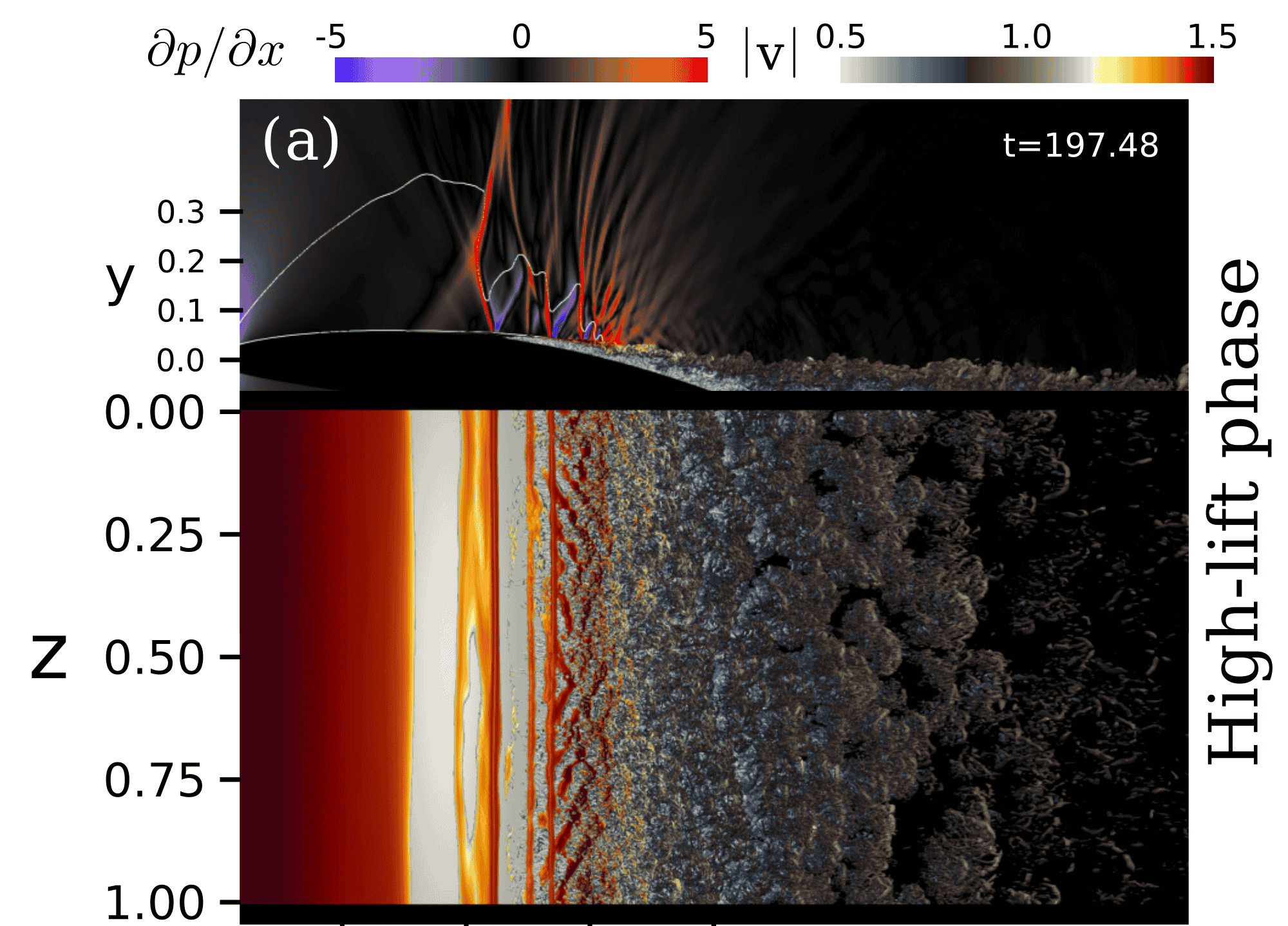}
    \includegraphics[width=0.4\textwidth]{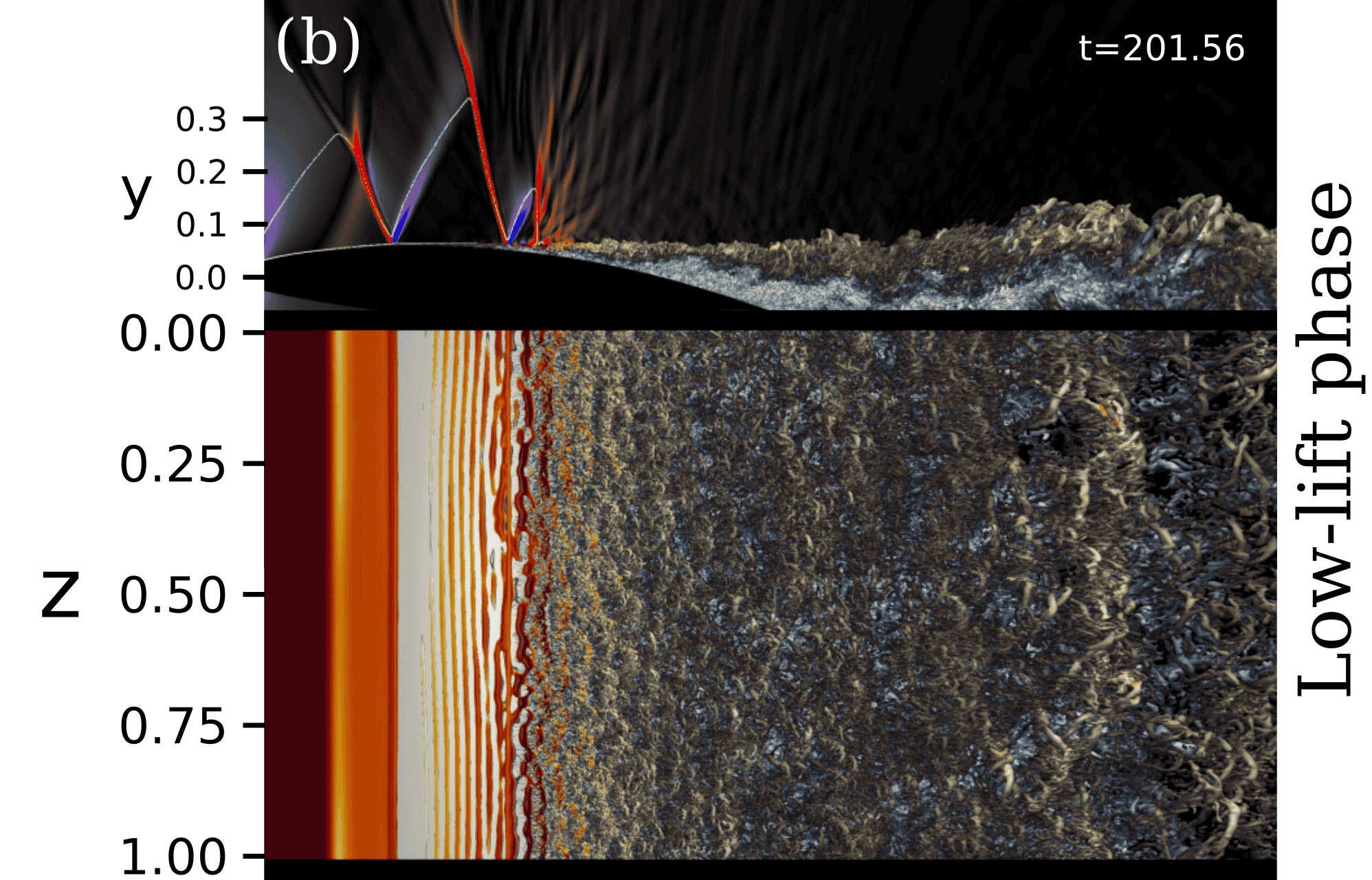}
    \caption{(top) Schematic of a moderate Reynolds number laminar SBLI from \cite{Zauner2023} and (bottom) instantaneous density gradient and top-down q-criterion from the laminar aerofoil buffet study on the V2C aerofoil profile, detailing the multi-shock/expansion configuration observed under certain laminar buffet configurations \citep[Reprinted with permission from][Copyright \textcopyright{} 2020 by the American Physical Society]{Zauner2020a}.}\label{fig:Zauner2020}
    \vspace{-0.3cm}
\end{figure}

To date, investigations on the effect of upstream boundary-layer state on transonic buffet have been limited to 2D aerofoils and infinite wings, usually of small aspect ratio, due to the large computational cost of scale-resolving methods and the limitations/complexities of transition specification in wall-modelled LES \citep{Fujii2025} and RANS approaches \citep{Tabatabaei2022}. As a consequence, work on laminar/transitional buffet has focused primarily on the 2D chordwise aerofoil shock-oscillation mode and the appearance of additional higher-frequency modes not present in turbulent interactions (e.g.~laminar separation bubble dynamics). Despite a couple of attempts to extend such analysis to quasi-3D buffet on wide-span periodic aerofoils \citep{Zauner2020a,Moise2022}, the spanwise buffet-cell mode (\S~\ref{subsec:buffetcells}) has not yet been observed under non-turbulent flow conditions.

\begin{figure}%[]
  \centering
    \includegraphics[width=.77\textwidth]{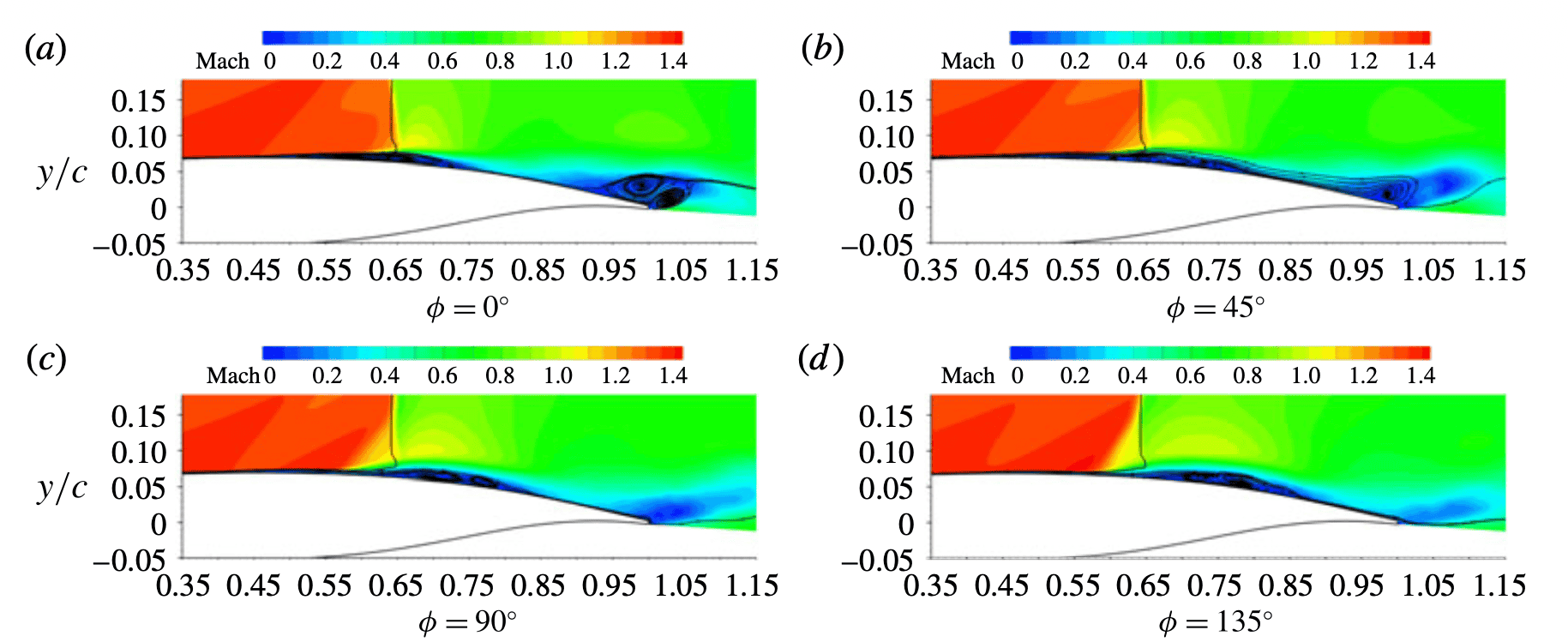}
    \caption{Vortex shedding downstream of the SBLI in the laminar buffet LES, showing the phase-averaged Mach number field on the OALT25 aerofoil at $Re=3\times 10^6$ \citep{Dandois2018}. \label{fig:Dandois2018}}
    \vspace{-0.3cm}
\end{figure}

We review the progress made in laminar (and transitional) buffet to highlight similarities and differences with conventional turbulent buffet, as, in some laminar cases, additional modes and unsteady SBLI characteristics are observed compared to fully-turbulent interactions. In particular, some laminar cases at moderate Reynolds numbers have shown multi-shock/expansion topologies (Figure~\ref{fig:Zauner2020}), while others revert to the conventional single shock dynamics (Figure~\ref{fig:Dandois2018}), as seen in turbulent interactions. 
Some authors have proposed that the physical mechanisms that govern laminar buffet are distinct from those of turbulent buffet \citep{Dandois2018}, whereas more recent work has argued that they share a common origin \citep{Garbaruk2021,Moise2023,Plath2024,Lusher2024,Lusher2026a}. Due to significant differences in the behaviour of laminar and turbulent SBLIs \citep{Babinsky2011}, the discussion of boundary-layer state is closely related to open questions about whether the shock or separation is ultimately responsible for sustaining buffet oscillations \citep{Plante2020,Plante2021,Moise2024}.

\subsection{Early laminar experiments and scale-resolving simulations}
%%% Brion/Dandois experiments and LES at Re=3mil on OALT25 %%%
Among the first laminar buffet studies were the experiments on the OALT25 supercritical laminar-flow aerofoil by \citet{Brion2017} in ONERA's S3Ch wind tunnel. A range of Mach number and angle of attack combinations were considered at a Reynolds number $Re=3\times10^6$. To examine the influence of boundary-layer state on buffet, three flow configurations were considered on the aerofoil suction side. Comparison was made between untripped natural transition and forced transition induced by tripping tape applied at either $7\%$ or $40\%$ chord length. Throughout, the aerofoil pressure side was tripped at $7\%$ chord length to generate fully-turbulent conditions on the lower surface. Compared to turbulent cases that exhibited the expected low-frequency buffet oscillation at $St=0.07$, laminar buffet showed strong oscillations one order %two orders 
of magnitude higher in Strouhal number ($St=1$), localised to the foot of the shock wave. Only minimal movement of the main shock wave was observed, with no low-frequency response reported. Similar findings were reported in the complementary LES study of \cite{Dandois2018}, investigating laminar buffet at the same experimental flow conditions. The wall pressure spectra in the laminar cases contained strong peaks associated with separation-bubble dynamics and vortex shedding at a high frequency ($St=1.2$), compared to the usual low-frequency response ($St=0.06$ to $0.07$) under turbulent conditions. The vortex shedding is shown in the phase-averaged Mach number contours in Figure~\ref{fig:Dandois2018}. 
This led \citet{Dandois2018} to propose a laminar-buffet mechanism distinct from the turbulent regime, driven by a bubble-breathing mode and vortex shedding downstream of the SBLI rather than by a global instability.
However, numerous subsequent studies \citep{Zauner2019,Zauner2023,Zauner2020,Zauner2020a,Moise2022,Moise2023,Song2024,Plath2024,Plath2024a,Lusher2024,Lusher2026a,Polivanov2026} have since observed the low-frequency shock-oscillation mode in laminar buffet, analogous to the turbulent one. \citet{Zauner2023} commented that the observed $St=0.08$ laminar buffet mode at the same Reynolds number and aerofoil profile was below the cut-off frequency of the spectra presented in \citet{Dandois2018}. Rather than a replacement of the accepted aerofoil mode, the higher-frequency mode in laminar buffet coexists with the shock-oscillation mode \citep{Zauner2023}.

\begin{figure}%[]
  \centering
    \includegraphics[width=0.8\textwidth]{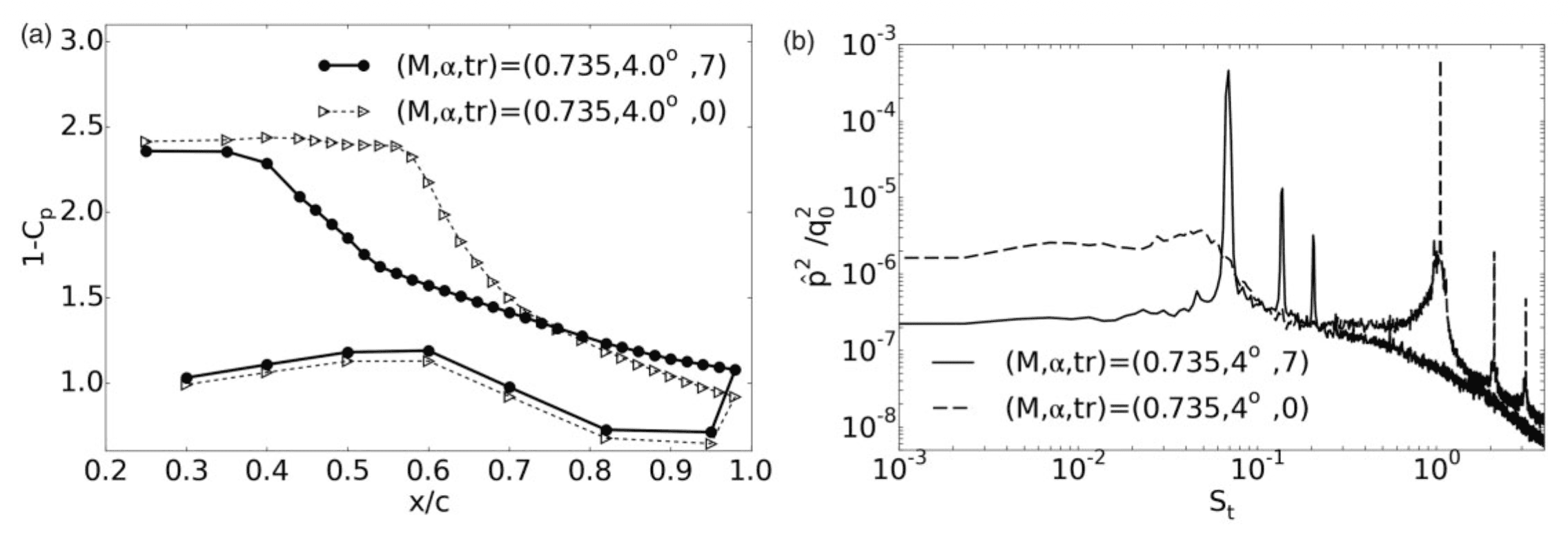}
    \caption{Comparison of laminar (untripped, $tr=0$) and fully-turbulent (tripped, $tr=7$) aerofoil buffet experiments on the OALT25 supercritical laminar-flow aerofoil, showing (a) time-averaged pressure coefficient across the profile and (b) PSD of pressure signals at $x/c = 75\%$ chord \citep{Brion2020}. \label{fig:Brion2020}}
\end{figure}

Follow-up experiments \citep{Brion2020}, also revising some of the original findings~\citep{Brion2017}, confirm that laminar cases show the coexistence of both low- and high-frequency buffet modes. As shown in Figure~\ref{fig:Brion2020}(a), modification of the upstream boundary-layer state leads to large differences in the pressure coefficient distribution along the aerofoil. A reduction in shock movement can be inferred in the laminar case from the steeper gradient in the time-averaged wall pressure. There is also a downstream shift of the mean shock position compared to the turbulent interaction (consistent with steady RANS calculations of \citet{Garbaruk2021}). Comparison between tripped turbulent ($tr = 7$) and untripped laminar ($tr=0$) cases in the PSD in Figure~\ref{fig:Brion2020}(b) shows the low-frequency buffet mode under both laminar ($St=0.05$) and turbulent ($St=0.07$) conditions. In contrast, only the laminar cases show the high-frequency ($St\approx 1$) mode attributed to shock-foot oscillations and laminar separation bubble dynamics, leading to vortex shedding downstream of the SBLI.

A separate line of work \citep{Zauner2019,Zauner2020,Zauner2020a,Moise2022,Moise2023} performed ILES/DNS to study laminar buffet on the V2C aerofoil at a moderate Reynolds number $Re=0.5\times10^6$. \citet{Zauner2019} presented the first DNS of laminar buffet, showing a clear low-frequency buffet mode in the lift history at Strouhal number $St=0.12$. Despite the moderate Reynolds number and extremely narrow periodic spanwise domain ($A\!R = 0.025$ to $0.05$), up to $5\times10^9$ mesh points were required by the DNS. A companion study \citep{Zauner2020} applied local and global linear stability and DMD analyses to the DNS database. DMD was able to visualise the low-frequency buffet mode $(St=0.12)$ plus additional higher-frequency modes related to vortex shedding from the SBLI ($St=1.87$) and structures in the downstream wake ($St=6.39$). Subsequent simulations were performed using a computationally cheaper ILES approach~\citep{Zauner2020a}, reducing the required cell count by a factor of 13 relative to the DNS \citep{Zauner2019}. Excellent agreement was demonstrated between the two methods in terms of the unsteady lift history, wall pressure, and flow structures. The ILES method was then used in an attempt to find the quasi-3D buffet mode (\S~\ref{subsec:buffetcells}) under laminar conditions by extending the aspect ratio of the unswept wing from $A\!R=0.05$ to $1$. Instantaneous side and top-down views are shown in Figure~\ref{fig:Zauner2020} for the $A\!R=1$ aerofoil at the low- and high-lift phases of the buffet cycle ($St=0.12$). The flow at the front of the aerofoil is laminar, with span-uniform Kelvin-Helmholtz rolls-ups observed within the SBLI which break down to 3D turbulence in the rear half of the wing. A buffet-cell mode was not identified. For the quasi-2D buffet mode, the quantitative effects of the wider domain included a higher period-to-period regularity of the low-frequency lift oscillations (consistent with the same $A\!R=0.05$ to $1$ comparison for turbulent buffet on a different aerofoil in \citet{Lusher2025a}) and higher lift amplitudes. The averaged lift-to-drag ratios showed an error of $3\%$ between the narrow and wide computational domains, with the narrow domain non-physically constraining turbulent structures near the trailing edge. 

Reverting back to narrow domains ($A\!R=0.05$), \citet{Moise2022} undertook ILES parametric studies and SPOD analyses of laminar buffet to assess sensitivities to factors such as Mach and Reynolds number and incidence and sweep angles. Throughout, the flow was laminar from the leading edge to the SBLI, with multiple shock/expansion waves observed throughout. The frequency of the quasi-2D buffet mode was shown to be largely insensitive to angle of attack and Reynolds number, but increased monotonically with freestream Mach number between $M=0.7$ and~$0.9$. At higher Mach numbers ($M \gtrsim 0.8$), shock waves were present on both upper and lower surfaces of the aerofoil. After reaching buffet onset, the amplitude of the quasi-2D laminar buffet mode was shown to increase significantly as the angle of attack increased. The frequency of the laminar buffet mode ($St=0.1$ to $0.15$), meanwhile, was an order of magnitude lower than that of \citet{Dandois2018} ($St=1.2$), suggesting that the earlier study is reporting a different physical phenomenon and may have been at pre-onset conditions. As mentioned, more recent laminar buffet investigations have all reported a low-frequency laminar buffet mode, matching the same frequency range observed under turbulent conditions.
\citet{Moise2022} also performed laminar buffet simulations at $A\!R=1$ in both unswept and swept conditions, without reproducing the quasi-3D buffet-cell mode seen in turbulent cases (e.g.~\S~\ref{subsec:buffetcells}). 

\subsection{Variations in observed shock topology}

\begin{figure}%[]
  \centering
    \includegraphics[width=0.7\textwidth]{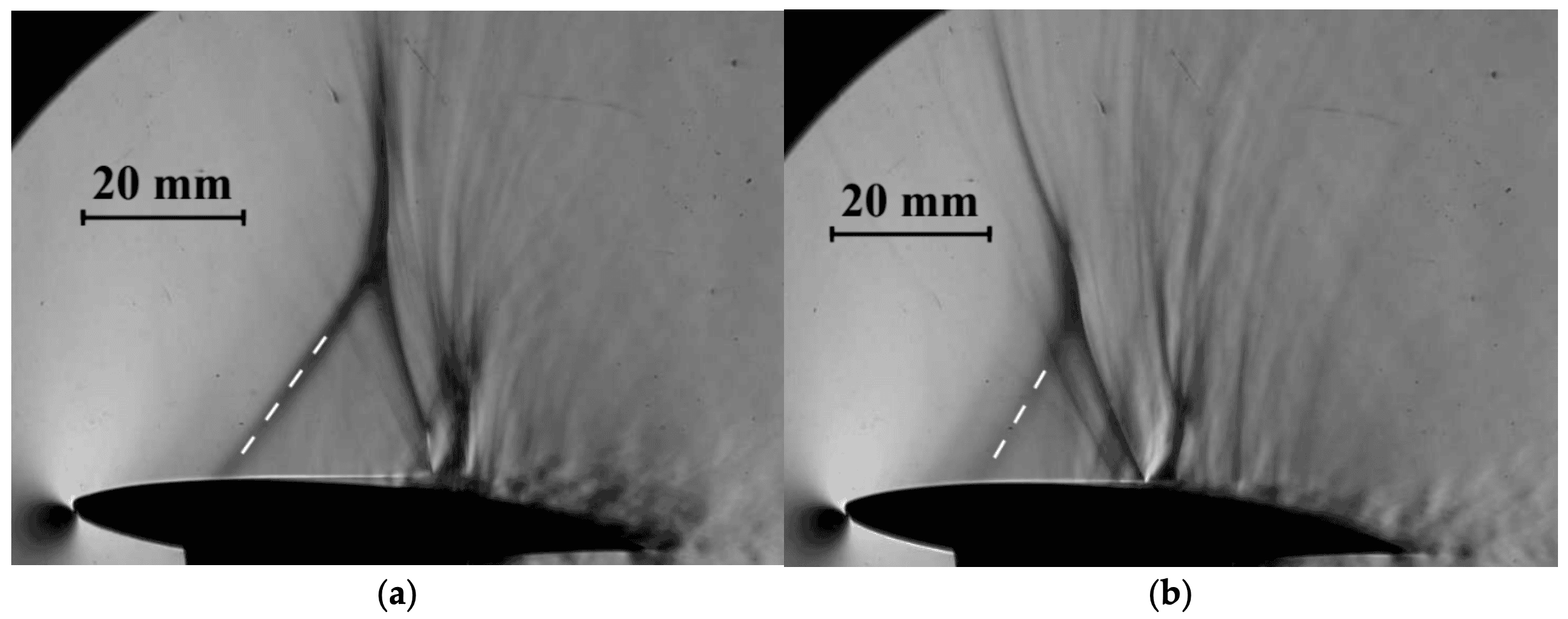}
    \caption{Schlieren visualisation of laminar aerofoil buffet experiments, showing the multi-shock/expansion topology observed at certain laminar flow conditions and moderate Reynolds number $Re= 0.4\times 10^6$ at (a) high- and (b) low-lift phases \citep{Polivanov2026}. \label{fig:Polivanov2026}}
\end{figure}

An important topic in the laminar buffet literature is differences in the observed shock topology between flow conditions, in contrast to the conventional single $\lambda$-shock seen in turbulent interactions. Compared to the high Reynolds number ($Re=3\times10^6$) laminar simulations in \cite{Dandois2018} that did contain a conventional single shock wave on the aerofoil suction side (Figure~\ref{fig:Dandois2018}), some moderate Reynolds number ($Re=0.5\times10^6$) laminar cases \citep{Zauner2019,Zauner2020,Zauner2020a,Moise2022,Moise2023} exhibit a system of multi-shock/expansion waves (Figure~\ref{fig:Zauner2020}) that change form at different phases of the buffet cycle and across flow conditions. As shown in Figure~\ref{fig:Polivanov2026}, these complex wave structures have also been observed in moderate Reynolds number laminar aerofoil experiments \citep{Polivanov2026}. \citet{Moise2022} further noted that the number of shock waves decreased with increasing Reynolds number, later corroborated by \citet{Zauner2023} on a different aerofoil profile.

\begin{figure}%[]
  \centering
    \includegraphics[width=0.28\textwidth]{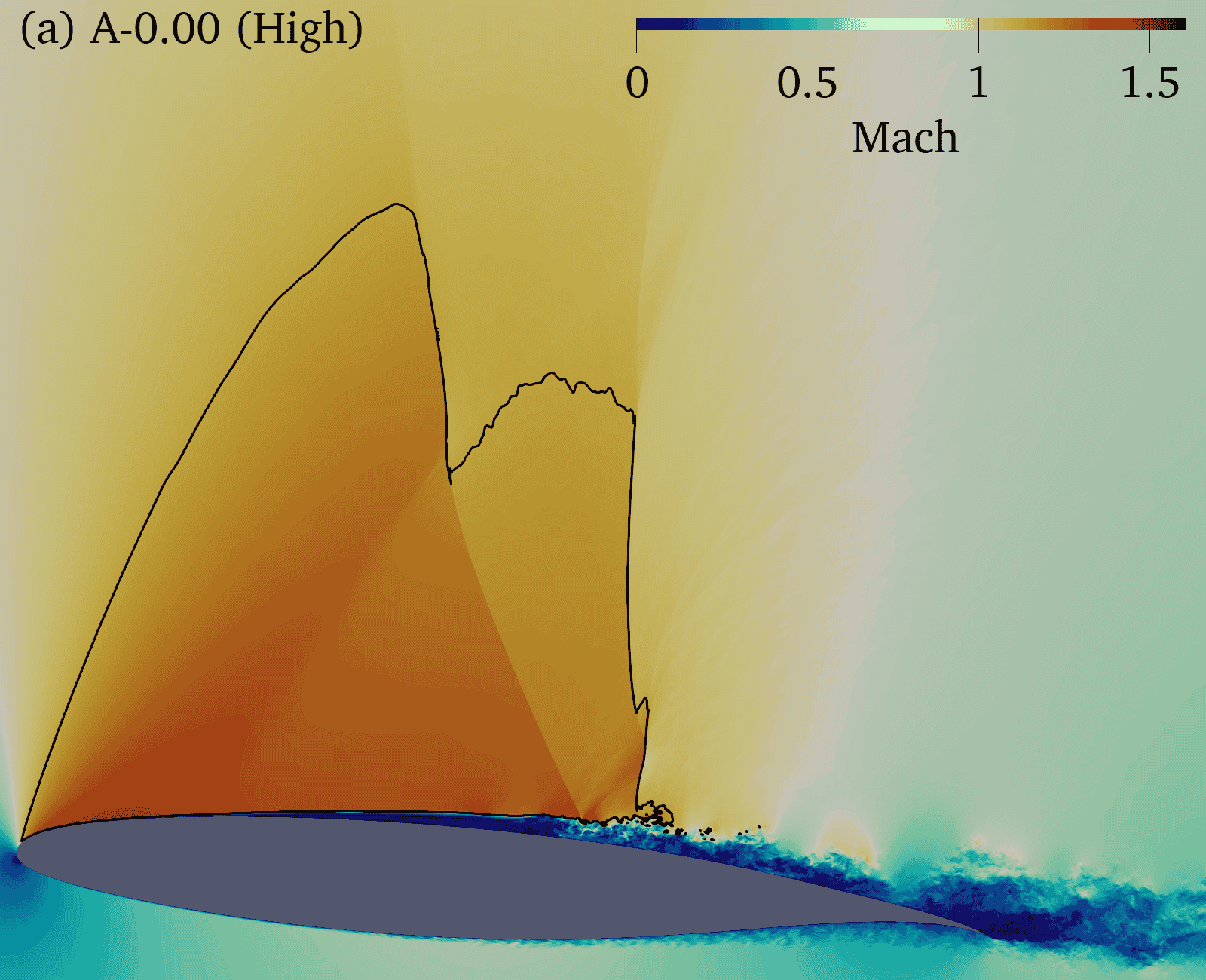}
    \includegraphics[width=0.28\textwidth]{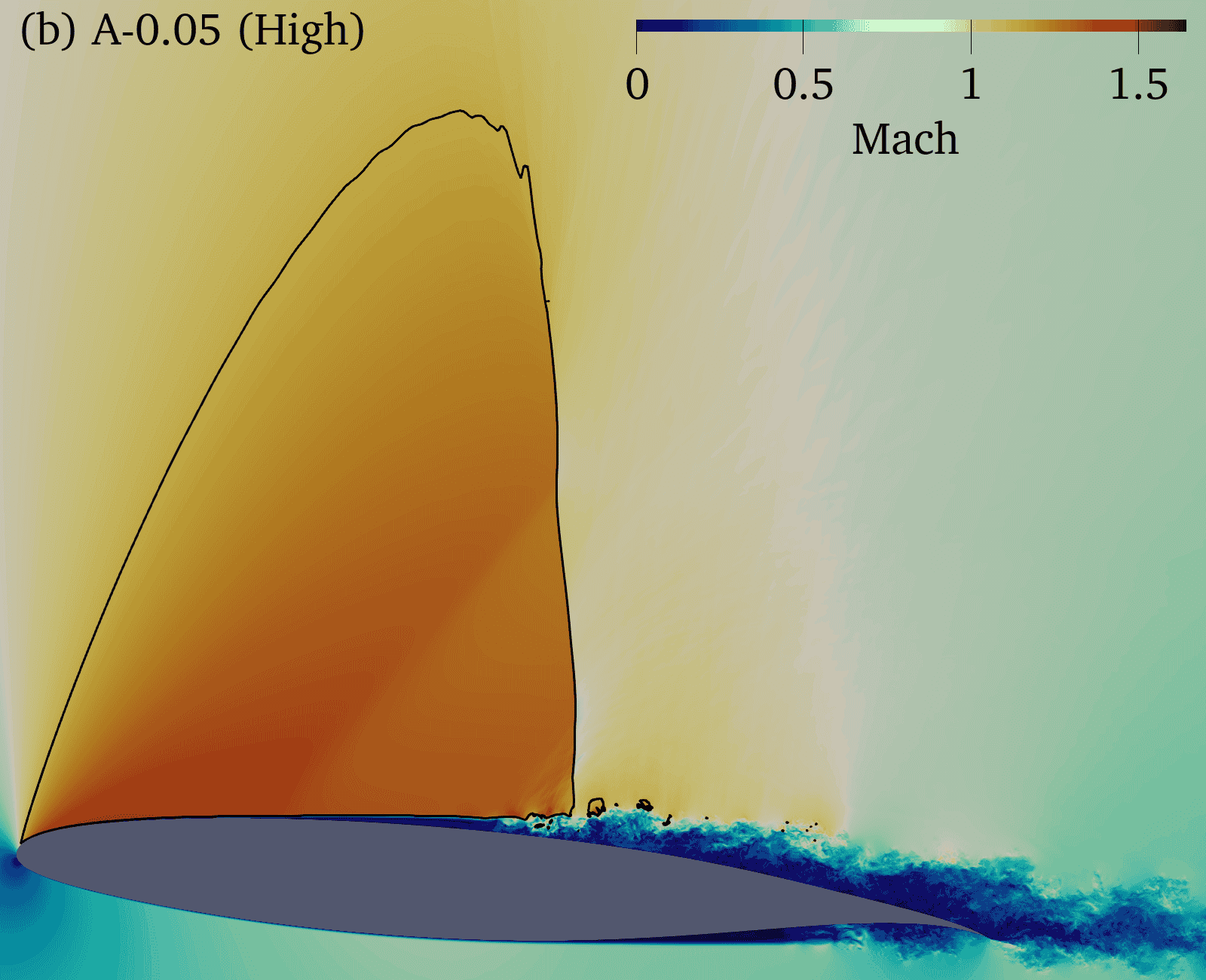}
    \includegraphics[width=0.28\textwidth]{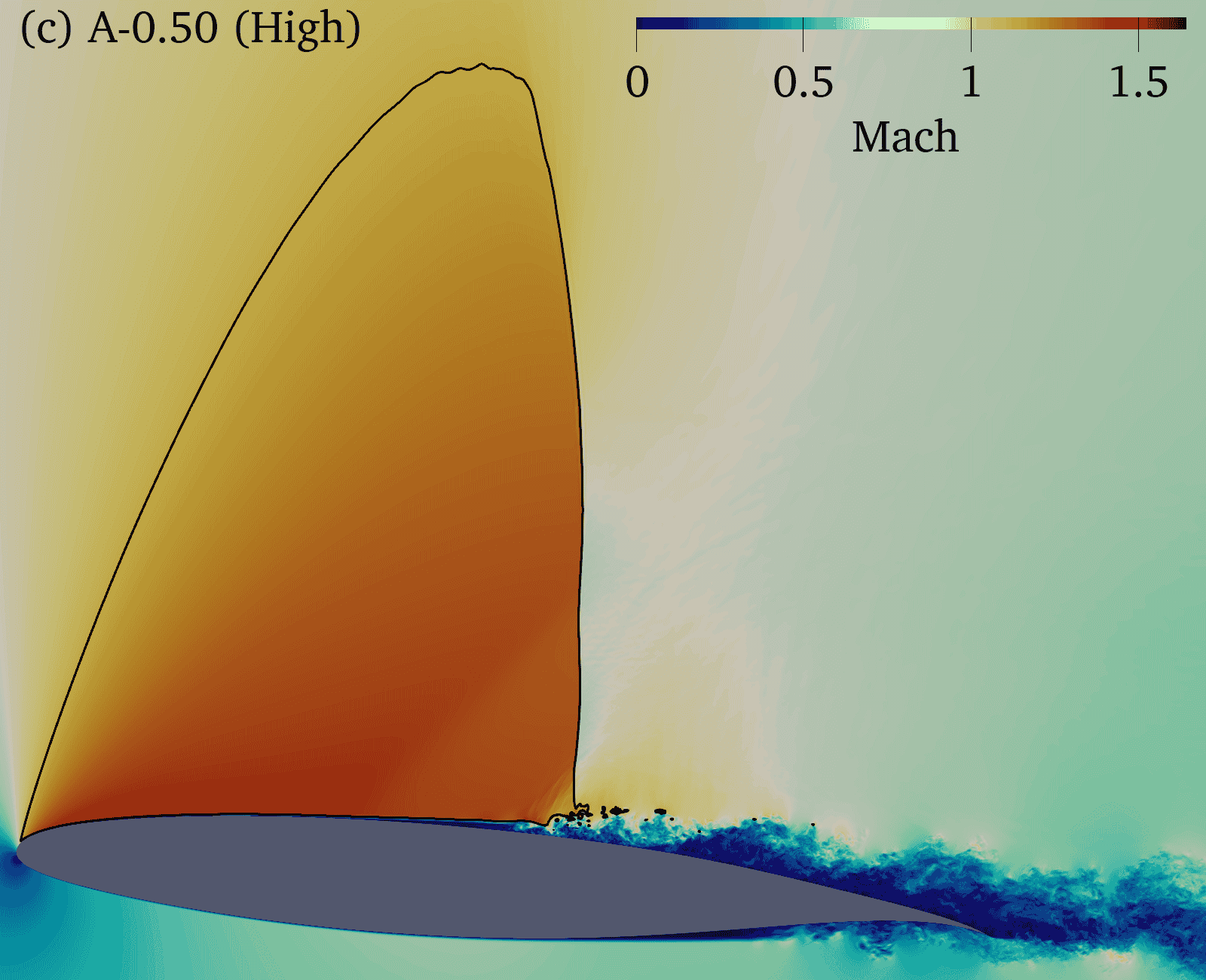}
    \caption{Sensitivity of the laminar single/multi-shock topology to upstream boundary layer disturbance amplitude at moderate Reynolds number ($Re=0.5\times10^6$) and angle of attack $\alpha=5^{\circ}$, showing instantaneous Mach contours on the NASA-CRM aerofoil at $A\!R=0.1$ for the high-lift phase for three forcing amplitudes: $A=0\%, 0.05\%$ and $0.5\%$ of the freestream velocity \citep{Lusher2026a}. The $M=1$ sonic line is displayed in black. \label{fig:Lusher2026a_laminar_shock}}
\end{figure}

Meanwhile, at moderate Reynolds number ($Re=0.5\times10^6$), \citet{Lusher2026a} studied the effect of upstream boundary-layer state on NASA-CRM aerofoil buffet by incrementally increasing the upstream tripping amplitude. Figure~\ref{fig:Lusher2026a_laminar_shock} shows instantaneous Mach contours for tripping amplitudes equal to $A=0\%, 0.05\%$ and $0.5\%$ of the freestream velocity $V_\infty$. Analogously to the shift from multi- to single-shock due to increases in Reynolds number~\citep{Moise2022,Zauner2023}, \citet{Lusher2026a} showed the same behaviour can be reproduced in laminar buffet by adding very weak upstream disturbances to the boundary layer. In all three cases in Figure~\ref{fig:Lusher2026a_laminar_shock}, the boundary layer remained laminar upstream of the main shock, with skin-friction levels below analytical laminar relations and the transitional and turbulent cases, also considered in the same study. At the most upstream part of the laminar separation bubble, a series of compression waves form due to the thickening of the separated boundary layer, which coalesce into an oblique `separation shock' \citep{Babinsky2011, Sabnis2023}, shown as the front leg of the $\lambda$-shock in the schematic in Figure~\ref{fig:Zauner2020}. A triple point forms at the location where the three shock branches of the $\lambda$-shock structure meet: the upstream separation shock, the downstream rear shock leg, and the main connecting shock in the freestream. A slip line typically originates from this triple point because the flow passing through the different shock branches has different velocities and thermodynamic properties. As observed in the contours in Figure~\ref{fig:Lusher2026a_laminar_shock}, the separation shock at the front of the laminar separation bubble retracts progressively downstream as weak perturbations are added. This also leads to the disappearance of the ridge-wave/expansion fans (Figure~\ref{fig:Zauner2020}) at the base of the SBLI and reversion to the regular single-shock topology (as in \citet{Dandois2018}). The same behaviour is obtained by increasing the Reynolds number in fully untripped conditions \citep{Zauner2023}. In both scenarios, the laminar separation bubble becomes less stable and shrinks, the front leg of the $\lambda$-shock shifts downstream, and a shock-topology change is observed. Geometric variations between turbulent (e.g.~OAT15A, NASA-CRM) and laminar (e.g.~V2C, OALT25) flow aerofoils may also contribute to differences in shock topology \citep{Zauner2024}, as variations in aerofoil thickness and camber modify the extent of flow separation and the subsequent position of the laminar separation shock. Finally, at lower angles of attack ($\alpha = 0^{\circ}$ to $1.5^{\circ}$), \citet{Barnes2022,Barnes2023} also showed multi-shock topologies under laminar conditions on the CAST10-2 aerofoil at $Re=2\times10^6$. The number of oblique shock/expansion waves was seen to decrease as the angle of attack was increased.

These studies have demonstrated that the observed multi-shock/expansion system seen under certain laminar conditions is highly sensitive to factors such as: weak upstream perturbations/noise \citep{Lusher2026a}, Reynolds number \citep{Moise2022,Zauner2023}, geometric variations \citep{Zauner2024}, and angle of attack~\citep{Barnes2022}. All of these factors can modify the relative laminar/transitional state of the boundary layer, chordwise transition location, and subsequent extent of flow separation upstream of the SBLI. Currently, there is no single study that has unified all these factors to produce a general criterion explaining the shift between single- and multi-shock behaviour. However, as shown in Figure~\ref{fig:Lusher2026a_laminar_shock}, larger separation bubbles lead to an upstream shift of the separation-shock position and a corresponding vertical shift of the triple point away from the aerofoil~\citep{Lusher2026a}. A terminating shock (shown schematically in Figure~\ref{fig:Zauner2020}) is necessary to recover subsonic conditions downstream of the supersonic region. Once there is sufficient distance between the separation and terminating shocks, multiple oblique ridge/expansion waves emerge and a smaller terminating normal shock develops downstream close to the profile (as in Figures~\ref{fig:Zauner2020},~\ref{fig:Polivanov2026}, and~\ref{fig:Lusher2026a_laminar_shock} (a)). The interplay between these factors and how they modify the size, growth, and collapse of the laminar separation bubble is the leading explanation for the differences observed across laminar buffet studies. Similar conclusions have been drawn in other SBLI scenarios, such as PIV and LES of oblique shock reflections on transonic fan blades \citep{Nel2025a}. In that case, the growth and subsequent collapse of the laminar separation bubble were strongly influenced by upstream conditions, and variations in shock oscillation frequencies were reported. Instabilities in the separated shear layer led to a collapse of the laminar bubble, resulting in the disappearance of the upstream separation shock and a momentary shift to turbulent SBLI dynamics. Different shock topologies and an increase in shock motion were observed during different phases of the growth and collapse of the separation bubble, further highlighting the increased complexity relative to fully turbulent interactions.

\subsection{Higher frequency modes and sensitivity to boundary layer tripping}

Another common theme in the laminar/transitional buffet literature is the presence of additional intermediate- and higher-frequency modes (relative to the low frequency $St\approx 0.1$). For instance, \citet{Zauner2023} investigated the coexistence of the 2D buffet mode and a laminar separation bubble mode identified at $St \approx 0.4$ to $1$ on a narrow  ($A\!R=0.05$) span-periodic OALT25 aerofoil via ILES and SPOD analyses. For a fixed angle attack $\alpha=4^{\circ}$ and untripped laminar conditions, a range of Mach %($0.67 < M < 0.8$) 
and Reynolds numbers were considered. At the lower Reynolds number $Re=0.5\times 10^6$, a clear low-frequency ($St\approx 0.08$) buffet mode was identified in the PSD data and mode shapes. While the frequency of the quasi-2D mode was insensitive to Reynolds number, it was strongly attenuated in amplitude at higher Reynolds numbers, indicative of the flow heading towards pre-onset conditions at the fixed angle of attack and freestream Mach number. A laminar bubble mode with $St\approx 0.4$ was observed at $Re=0.5\times 10^6$, shifting to $St\approx 1$ at $Re=3\times10^6$, suggesting that it is potentially the same physical phenomenon previously reported at $St \approx 1.2$ by \citet{Dandois2018} for the same aerofoil and flow conditions. A Strouhal number scaling of the intermediate bubble-mode frequency was proposed based on the length of the interaction zone ($L_{\rm{sep}}$) and reverse flow strength ($V_{\!R}$) such that $St_{\!R} = f L_{\rm{sep}} |V_{\!R}| / V_{\infty}^{2} \approx 0.02$. Although this laminar separation bubble mode has not since been studied extensively by other authors, it has also been reported at $St = 0.5$ in the laminar aerofoil experiments of \cite{Polivanov2026} at a moderate Reynolds number $Re=0.4\times 10^6$.

\begin{figure}%[]
  \centering
    \includegraphics[width=0.8\textwidth]{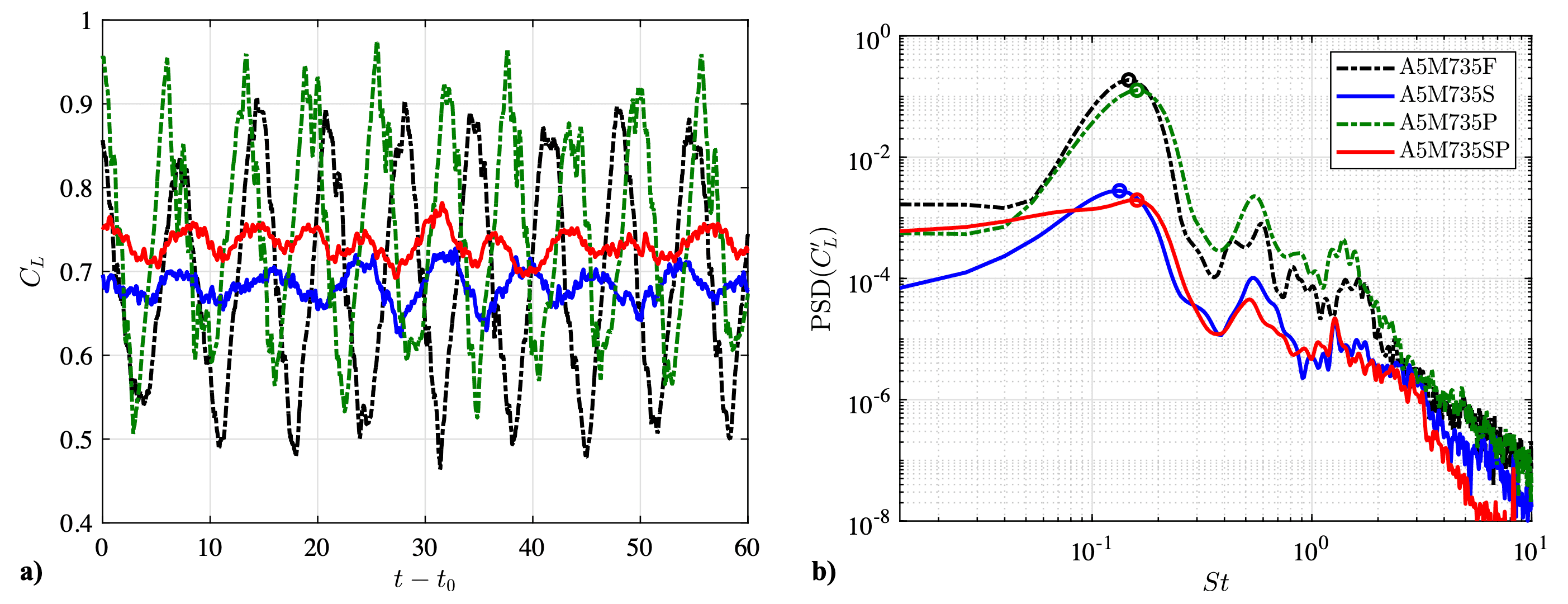}
    \caption{Differences between untripped laminar and tripped fully-turbulent aerofoil buffet, showing lift coefficient and PSD of lift fluctuations \citep{Moise2023}. The cases refer to: (F) free transition, and tripping applied to (P) only pressure side, (S) only suction side, and (SP) both pressure and suction sides.\label{fig:Moise2023}}
\end{figure}

Aside from the experimental work of \cite{Brion2017,Brion2020}, direct comparisons of buffet with varying upstream boundary-layer state within the same study are relatively sparse in the literature. One notable exception is the numerical tripping study of \citet{Moise2023} who compared aerofoil buffet under untripped laminar (free transition) and tripped fully-turbulent (forced transition) upstream conditions. A multi-fidelity and multi-method ILES/URANS/SPOD/GSA/resolvent analysis approach was applied to a narrow ($A\!R=0.05$) span-periodic laminar-flow V2C aerofoil. Figure~\ref{fig:Moise2023} shows a comparison of the lift histories and PSD of lift fluctuations for cases corresponding to: free transition (F) and tripping applied to the suction side (S), pressure side (P), and both suction/pressure sides (SP). In all cases, a low-frequency quasi-2D buffet mode ($St \approx 0.15$) was present, regardless of whether the upstream flow was laminar or turbulent. Similar findings were also reported in the tripping sensitivity by \citet{Lusher2024} on the NASA-CRM aerofoil. \citet{Moise2023} concluded that laminar and turbulent buffet share the same common origin. However, for fixed freestream Mach number and angle of attack, the cases with laminar flow on the suction side (F, P) showed much larger amplitudes in the lift oscillations compared to the turbulent case. Furthermore, the effect of the boundary-layer state on the pressure side of the aerofoil was shown to be minimal in the instance where shocks are isolated to the suction side only. Wake modes ($St\approx 1.5-3$) were also identified in the ILES cases but not in time-marching URANS simulations (yet present through resolvent analysis, cf.~\S~\ref{subsub:2Dscale}).

\begin{figure}%[]
  \centering
    \includegraphics[width=0.75\textwidth]{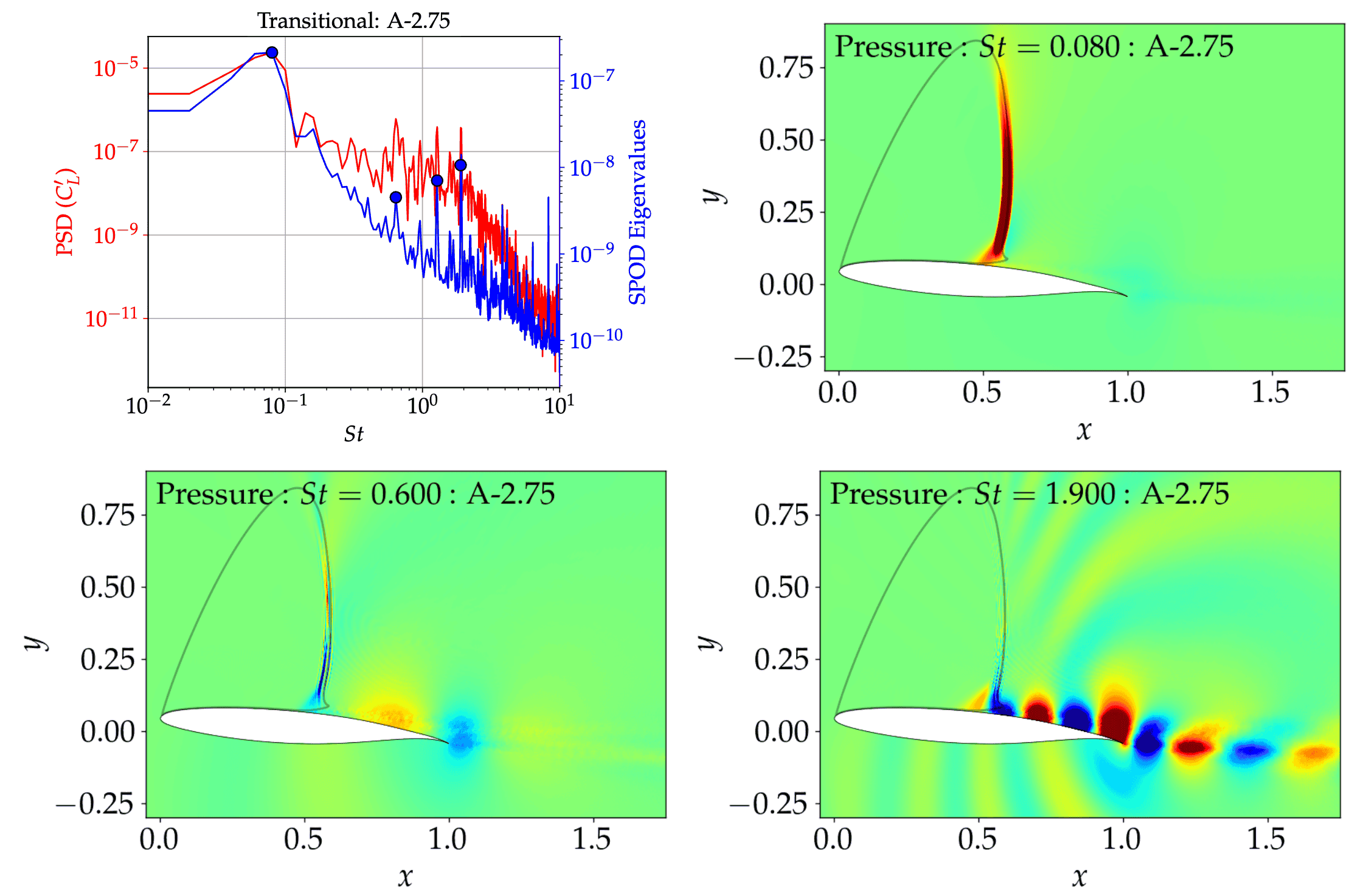}
    \caption{Lift-based PSD and SPOD eigenvalue spectrum on a NASA-CRM aerofoil at $Re=5\times 10^6$ for a transitional buffet interaction exhibiting additional high frequency modes ($St=0.6$ to $1.9$) present only in cases with transitional boundary-layer streaks upstream of the SBLI \citep{Lusher2026a}. \label{fig:Lusher2026a_modes}}
    \vspace{-0.3cm}
\end{figure}

Whereas \citet{Moise2023} considered binary upstream states of untripped laminar and tripped fully-turbulent boundary layers, \citet{Lusher2026a} extended this by simulating fourteen incrementally increasing forcing amplitudes to obtain an entire range of laminar, transitional and turbulent buffet interactions on the span-periodic NASA-CRM aerofoil with $A\!R=0.1$. The freestream flow conditions ($M= 0.72$, $Re=0.5\times10^6$, $\alpha = 5^{\circ}$) were kept constant within an active buffet regime, based on previously identified onset conditions \citep{Lusher2024}. The tripping amplitude $A$ was varied between 0\% and 10\% of the freestream velocity. Distinct boundary-layer states were obtained upstream of the SBLI, including cases with laminar flow, transitional streamwise streaks and fully-developed 3D turbulence, as categorised by skin-friction, velocity and shape-factor profiles and RMS of velocity fluctuations. Despite the aforementioned variations in shock topology (Figure~\ref{fig:Lusher2026a_laminar_shock}), a low-frequency buffet mode ($St\approx 0.08$) was present throughout. 
Furthermore, it was shown that, while the laminar and turbulent buffet had similar amplitudes in lift oscillations, a narrow band of transitional interactions displayed significantly reduced low-frequency chordwise shock motion (as visible in the flow visualisations in Figure~\ref{fig:Lusher2024_Amp}), with lift oscillations attenuated by a factor $4$ to $6$ compared to laminar/turbulent cases. The transitional cases also exhibited additional higher-frequency modes, as indicated in the SPOD spectrum in Figure~\ref{fig:Lusher2026a_modes}. These modes were not present in the laminar/turbulent interactions. The intermediate- ($St=0.6$) and high-frequency ($St=1.3$ to $1.9$) modes were shown to be associated with shock-foot oscillations and strong vortex shedding downstream of the SBLI (Figure~\ref{fig:Lusher2026a_modes}). They were qualitatively very similar to the modes in the supplementary material of untripped laminar buffet by \citet{Dandois2018} at a higher Reynolds number, which also exhibited shock-foot oscillations and reduced movement of the main shock wave. In the forced transitional case, SPOD of the near-wall flow showed an interaction between coherent streamwise-oriented boundary-layer streaks and the shock-foot region of the SBLI. Based on prior insights from resolvent analysis of aerofoil buffet \citep{Sartor2015,Kojima2020,Iwatani2023}, it was argued that the interaction of upstream boundary-layer streaks with the receptive shock foot causes a potential disruption of the global feedback loop that sustains buffet, leading to attenuated buffet oscillations and a redistribution of energy through higher-frequency modes.

\subsection{Laminar buffet in RANS/stability-based frameworks}

\begin{figure}%[]
  \centering
    \raisebox{0.07cm}{\includegraphics[width=0.32\textwidth]{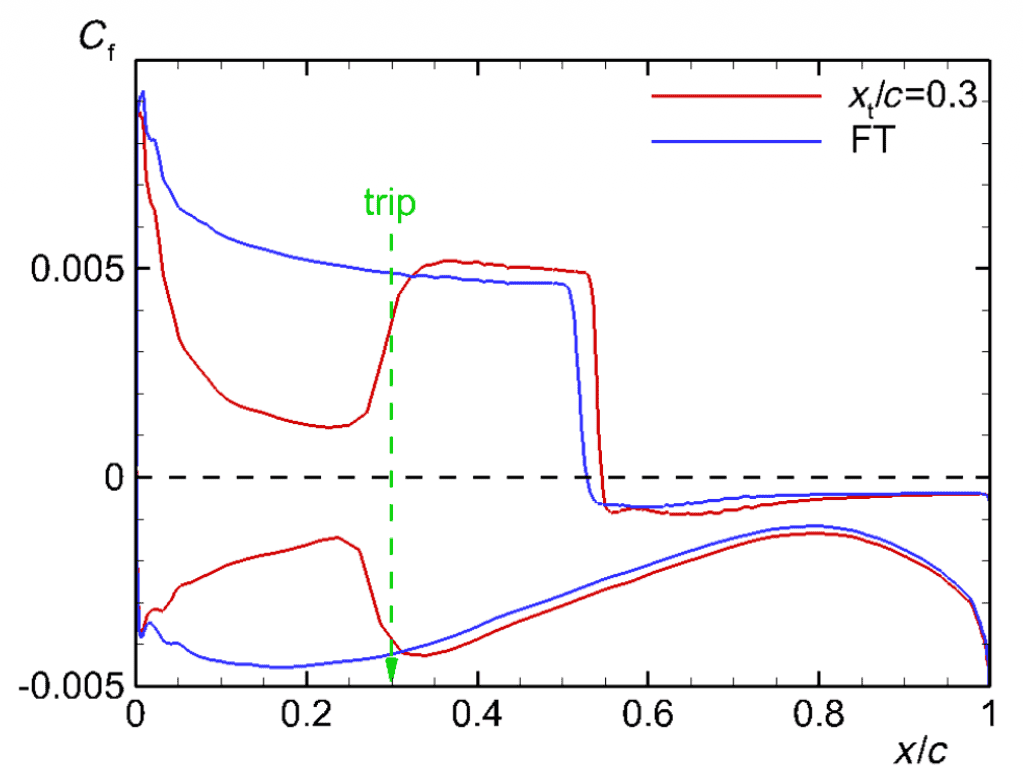}}
    \includegraphics[width=0.65\textwidth]{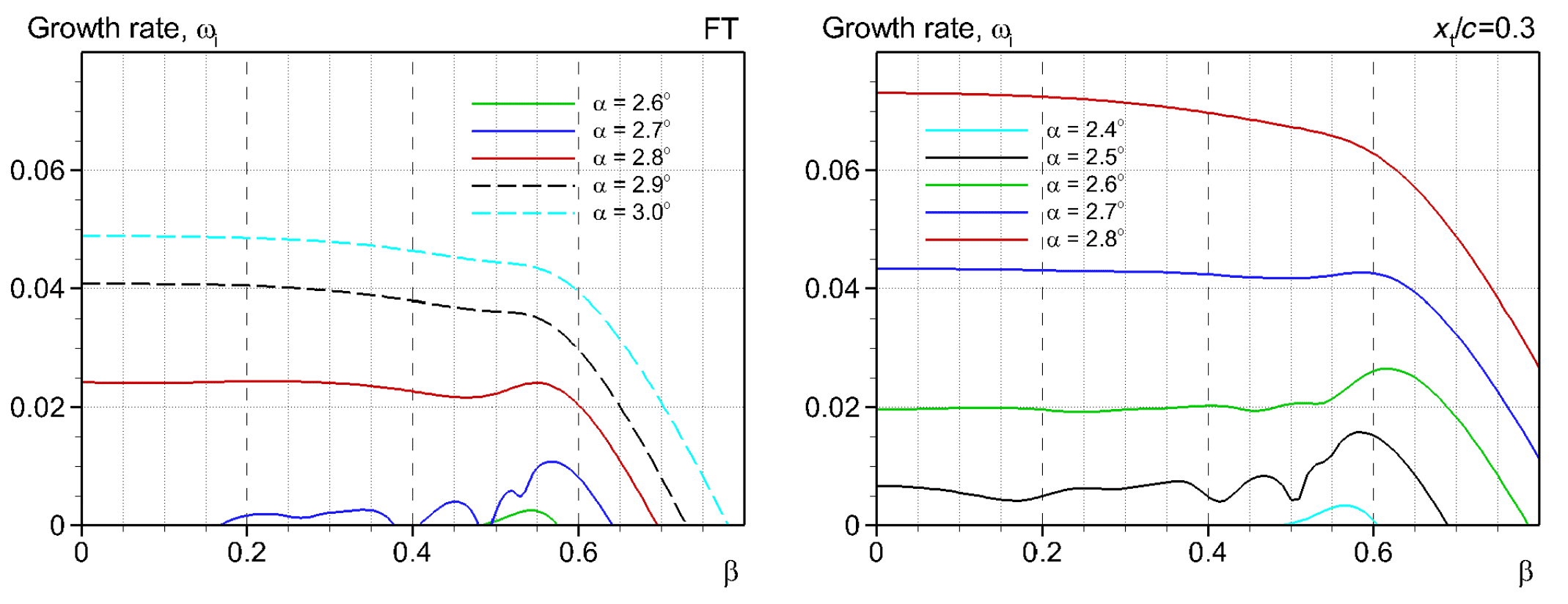}
    \caption{RANS-based comparisons of buffet on OAT15A aerofoil with and without a numerical trip for laminar flow tripped at $x_t/c=0.3$ and fully turbulent (FT) conditions, showing (left) skin-friction distribution and (middle, right) growth rate as a function of wavenumber $\beta$ of aerofoil mode at varied $\alpha$ \citep[\textcopyright{} Boeing]{Garbaruk2021}. \label{fig:Garbaruk2021}}
    \vspace{-0.3cm}
\end{figure}

Besides the scale-resolving simulations and experimental data, a few RANS-based studies of laminar/transitional buffet have also emerged~\citep{Szubert2016,Garbaruk2021,Plath2024}. The effect of extended laminar flow regions using unswept and swept OAT15A aerofoils within a biglobal stability framework was investigated by \citet{Garbaruk2021}. Using the additional trip term in the standard SA turbulence model, comparison was made between fully-turbulent conditions and forced transition at up to $30\%$ chord length. The $30\%$-chord trip is visible in the skin-friction and pressure-coefficient distributions in Figure~\ref{fig:Garbaruk2021} (top). For these steady RANS calculations, laminar flow upstream of the SBLI was shown to cause a slight downstream shift of the mean shock position. More interestingly, as shown in the growth-rate plots in Figure~\ref{fig:Garbaruk2021} (bottom), the extended laminar flow regions led to a $0.2^{\circ}$ decrease in the critical angle of attack for buffet onset under both unswept and swept conditions. A negligible influence of the boundary-layer state on the pressure side was reported, in agreement with scale-resolving studies by other authors \citep{Moise2023}. The effect of transition location on buffet was previously investigated by \citet{Szubert2016} using URANS/DDES computations on the laminar-flow V2C aerofoil. The authors assessed different fixed transition locations with the aim of optimising lift-to-drag ratios. Optimal trip locations for their specific flow conditions and geometry were reported to differ between steady and unsteady flow states. 
Significant sensitivity to the simulation choices was shown, further highlighting the limitations of these methods and the %questionable 
low reliability of the results.

\citet{Plath2024} and \cite{Plath2024a}, meanwhile, expanded a RANS-level DG solver framework for studying laminar/transitional flow using an SA turbulence model coupled with a modified $\gamma$ (intermittency) transition model. The method was successfully applied to laminar buffet on the OALT25 aerofoil, with good agreement to the ILES results of \citet{Zauner2023} in several aspects. GSA was applied to the free-transitional regime for the first time, demonstrating that laminar buffet is also initiated through a Hopf bifurcation. \citet{Plath2024} concluded that laminar and turbulent buffet are essentially the same physical phenomenon sharing a common origin, consistent with scale-resolving studies \citep{Moise2023,Lusher2024,Lusher2026a}. The numerical tools developed, including an intermittency transport model, are an important step towards RANS/stability-based capability for laminar/transitional buffet.

Taken as a whole, these findings highlight the importance of accurately capturing the boundary-layer state in numerical buffet studies, which is especially pertinent when comparing with experimental data, where detailed transition information is often unavailable. The reviewed studies indicate that additional modes are not in themselves a defining feature of laminar buffet; rather, boundary-layer transition plays a critical role in transonic buffet, although its effects remain insufficiently understood. Accounting for transition is fundamental to reliably predicting buffet across flow regimes and geometries. Despite the progress in this area over the last decade, further studies are required on a wider range of aerofoil profiles, flow conditions and, above all, finite-wing geometries before general conclusions can be drawn. Although the picture of the upstream boundary-layer state is incomplete, the next section turns to the delay and suppression of transonic buffet, which primarily involves modifying boundary-layer properties and flow separation through profile shape optimisation or flow control devices.

\section{Control of transonic buffet: delay and suppression}
\label{sec:delay_suppression}

Having established how transonic buffet depends on factors such as geometry, three-dimensionality, shock-induced separation, and the upstream boundary-layer state, attention now turns to efforts to modify the aerodynamic system so that buffet onset is delayed or its post-onset unsteadiness is alleviated. The previous review by \citet{Giannelis2017} summarised studies using trailing-edge devices, mechanical and fluidic vortex generators, and shock-control bumps. Such techniques have a much longer history, however, with early buffet-control investigations going back to the mid-to-late 1950s \citep{Wood1960,Holder1964}. Considerable progress has since been made in both the range of control concepts and the physical understanding of their operation. The following discussion is organised into shape optimisation of the underlying clean aerofoil, or wing, and dedicated control methods. 
Alongside the classical approaches noted above, the strategies considered here encompass leading-edge modifications, porous surfaces, prescribed open-loop plasma actuation, and active feedback-based systems. 
Here, externally-powered active actuation is classified as open-loop when prescribed independently of the instantaneous flow, while closed-loop control refers specifically to responsive, feedback-based, or adaptive systems.

\subsection{Aerofoil and wing shape optimisation} \label{subsec:shape_optimisation} 

Shape optimisation seeks to extend the buffet-free operating envelope by modifying the underlying aerofoil or wing geometry, rather than adding a discrete control device to an existing geometry. In addition to delaying onset, such optimisation must preserve aerodynamic efficiency and satisfy practical geometric and loading (multidisciplinary) constraints, often across multiple operating conditions. 

A notable example of work in this area was provided by \citet{Kenway2017}, who established a separation-based buffet-onset constraint suitable for aerodynamic shape and, more generally, multidisciplinary optimisation. The indicator is obtained by integrating a smooth measure of reversed surface flow over the wing using a steady RANS solution. For the CRM configuration considered, the predicted buffet boundary compared favourably with the conventional $\Delta\alpha=0.1^\circ$ method and available wind-tunnel measurements. Application to several single- and multi-point optimisations showed that unconstrained drag minimisation could place the highest-performance conditions beyond the permissible buffet envelope. By explicitly imposing the separation constraint in a multi-point design, an average $2\%$ performance increase over the adjusted operating region was obtained while simultaneously improving the buffet boundary. Building on this approach, \citet{Brooks2018} addressed the lack of publicly available benchmark aerostructural models for aircraft analysis and design by developing the undeflected CRM (uCRM) family. The baseline uCRM-9 corresponds to the standard wing with an aspect ratio of 9, while the higher-aspect-ratio uCRM-13.5 increases it to 13.5. Both models define the undeflected wing geometry and corresponding internal wingbox structure, with the uCRM-9 obtained through an inverse-design procedure such that it deforms to the nominal CRM shape under cruise loading. The uCRM-13.5 was subsequently developed through buffet-constrained multi-point aerostructural optimisation, demonstrating the importance of accounting for multiple operating conditions, aeroelastic deformation and buffet onset when designing higher-aspect-ratio transonic wings. The resulting optimisation reduced average fuel burn by $20\%$ relative to the unoptimised uCRM-13.5 baseline while extending the usable flight envelope.

Whereas these studies employed engineering measures of separated flow to constrain buffet onset, \citet{Martinez-Cava2020} instead considered the instability more directly through a RANS-based shape-sensitivity study. Investigations of the sensitivity of the eigenvalue, corresponding to the aerofoil buffet mode, to local surface deformations of the NACA~0012 aerofoil showed that the shock-foot region exerted the strongest influence on the growth rate and frequency of the unstable mode. A small bump-like surface deformation distributed the pressure rise over a broader chordwise region and weakened the shock. Deformations as little as $0.03\%$ chord length stabilised the buffet mode, while increasing the deformation to $0.1\%$ chord length delayed buffet onset by approximately $0.5^\circ$. Notably, stabilisation occurred despite the boundary-layer detachment point moving upstream and the separated region increasing in size, indicating that shock weakening was more important than minimising the extent of separation under the conditions considered on this simple aerofoil geometry. Extending this stability-based concept to an automated optimisation approach, \citet{Kanchi2026} used the growth rate of the dominant global mode as a buffet constraint and obtained an optimised OAT15A aerofoil shape for which the buffet instability was suppressed, while reducing drag by $22\%$ at approximately constant lift. Small changes to the aft thickness distribution weakened and displaced the shock, reduced the supersonic region and contracted the post-shock separated flow, with URANS data confirming the suppression of the limit-cycle oscillation. Initial URANS calculations were also performed for the wing-only CRM, although the stability-constraint optimisation was not yet extended to this configuration at the time of writing. In contrast to these linear stability constraints, \citet{Chen2022} minimised finite-amplitude lift fluctuations through an unsteady adjoint approach based on URANS simulations. Single-point optimisations suppressed buffet at the design conditions and delayed onset by approximately $0.9^\circ$ for the NACA~0012 and $1.7^\circ$ for the OAT15A. The authors found that increasing the upper-surface thickness near the trailing edge and moving the position of maximum thickness downstream reduced the interaction between the shock and separated flow. For the OAT15A, these changes narrowed the angle-of-attack range over which buffet was active from $\alpha=3.1^\circ$--$5.3^\circ$ to $4.8^\circ$--$5.2^\circ$ and reduced drag by $15\%$. 

High-fidelity scale-resolving simulations have also been used to guide the manual exploration of aerofoil profile variations and their effects on buffet characteristics. \citet{Zauner2024} considered geometries representative of the V2C and OAT15A aerofoils under free-transitional and tripped turbulent conditions, respectively. Moving the suction-side crest point downstream was found to reduce buffet amplitude, whereas reducing its vertical height decreased both buffet amplitude and frequency while also improving aerodynamic efficiency. Excessive downstream movement, however, caused extensive separation over the rear of the aerofoil and reduced the mean lift, such that the suppression of the buffet oscillation did not represent a useful design improvement. Pressure-side changes had comparatively little influence on buffet characteristics. A related geometric treatment, although not the result of a formal optimisation procedure, was investigated by \citet{Degregori2021}, who applied a wavy leading edge to the V2C aerofoil under free-transitional conditions at moderate Reynolds number. The modification weakened the low-frequency buffet oscillation and improved aerodynamic efficiency, but strengthened intermediate-frequency unsteadiness associated with laminar-separation-bubble modes, as discussed in Section~\ref{sec:BLstate}.

Overall, these studies showcase the various shape optimisation ideas explored for the delay and suppression of buffet, from basic onset metrics to stability- and unsteady-adjoint optimisation, emphasising how targeted geometric changes can weaken the shock, reduce its interaction with separated flow and substantially attenuate transonic buffet. 
Control, by contrast, pursue similar aims using local devices, added to the clean aerofoil or wing.

\subsection{Shock-control bumps and mechanical vortex generators}

Various studies have investigated the effect of passive shock-control bumps on aerofoils \citep{Tian2017, Mayer2018, Brion2020, Geoghegan2020, Fu2023, DAguanno2023a}. Among the more systematic contributions, \citet{Mayer2018} explored both 2D and 3D bumps on the OAT15A aerofoil via URANS simulations. While 3D bumps were generally less effective, their 2D bumps were shown to delay buffet onset and reduce post-onset lift oscillations through shock weakening and separation control, with the best configuration increasing the onset lift coefficient by approximately $7\%$ and reducing RMS lift fluctuations by $23\%$. The optimal position depended on whether drag reduction, onset delay or post-onset alleviation was targeted. Similarly, \citet{Tian2017} compared two bump positions on the RAE~2822 aerofoil and found that a downstream bump provided more robust control by reducing the adverse pressure gradient and effectively forming a barrier between the shock-foot separation bubble and trailing-edge separation, preventing them from merging. This physical mechanism was examined more systematically in the URANS study of \citet{Geoghegan2020}, who found that effective bumps weakened the rear leg of the lambda shock and divided the separated shear layer into two distinct recirculation cells. Buffet re-emerged when these cells merged into a single separated region. For a bump height of $0.5\%$ chord length, \citet{Geoghegan2020} obtained complete suppression over a broad range of positions extending to approximately $10\%$ chord length downstream of the mean shock, whereas buffet re-emerged when the crest was moved to $11\%$ chord length downstream and intensified with further displacement. Using higher-fidelity DDES, \citet{Fu2023} similarly achieved complete suppression by positioning the bump so that the shock-induced separation remained distinct from the trailing-edge separated region, reinforcing the importance of controlling separation topology rather than simply reducing its extent.

\begin{figure}
  \centering
    \raisebox{0.1\height}{%
      \includegraphics[width=0.34\textwidth]{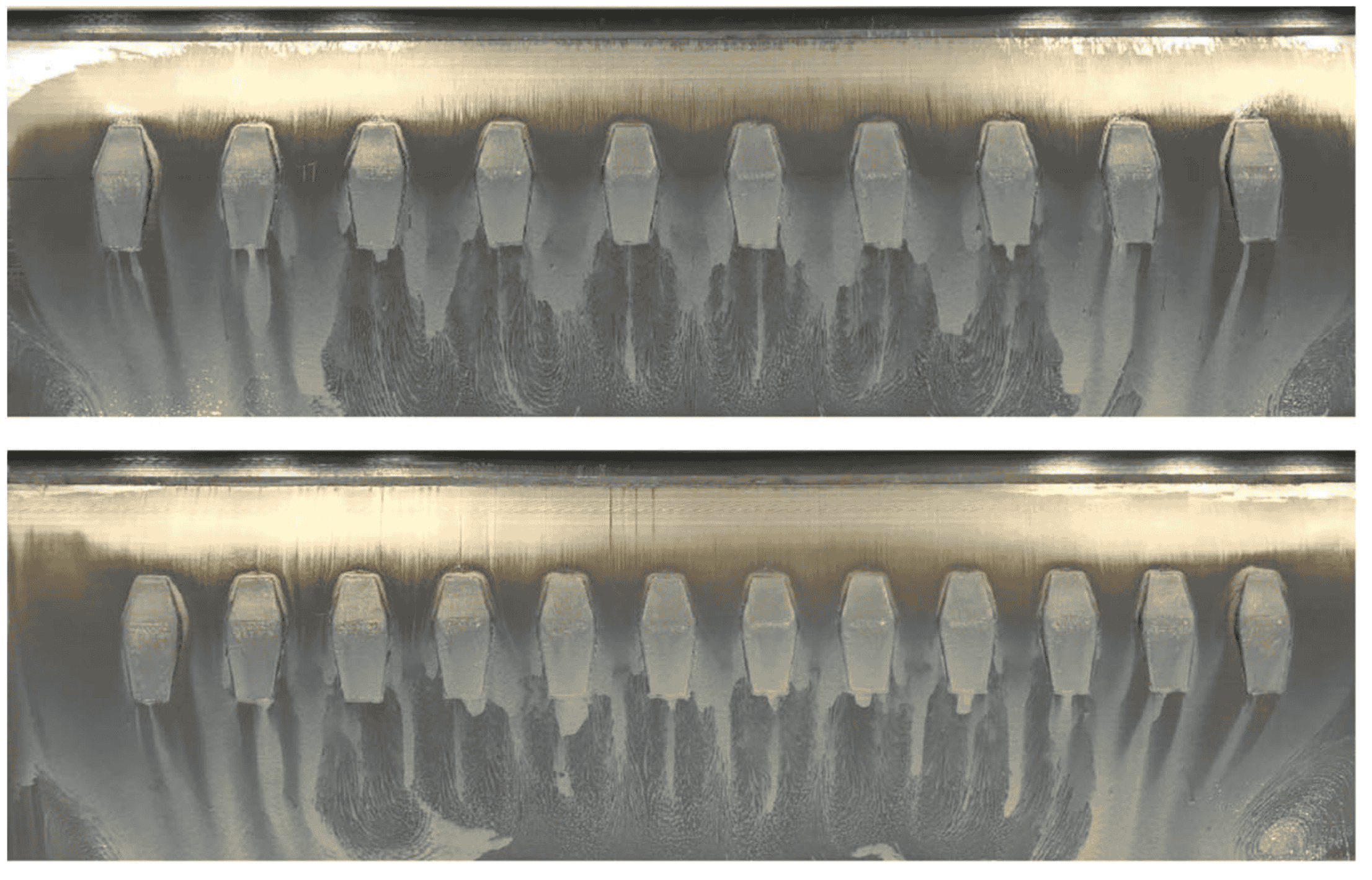}%
    }
    \includegraphics[width=0.644\textwidth]{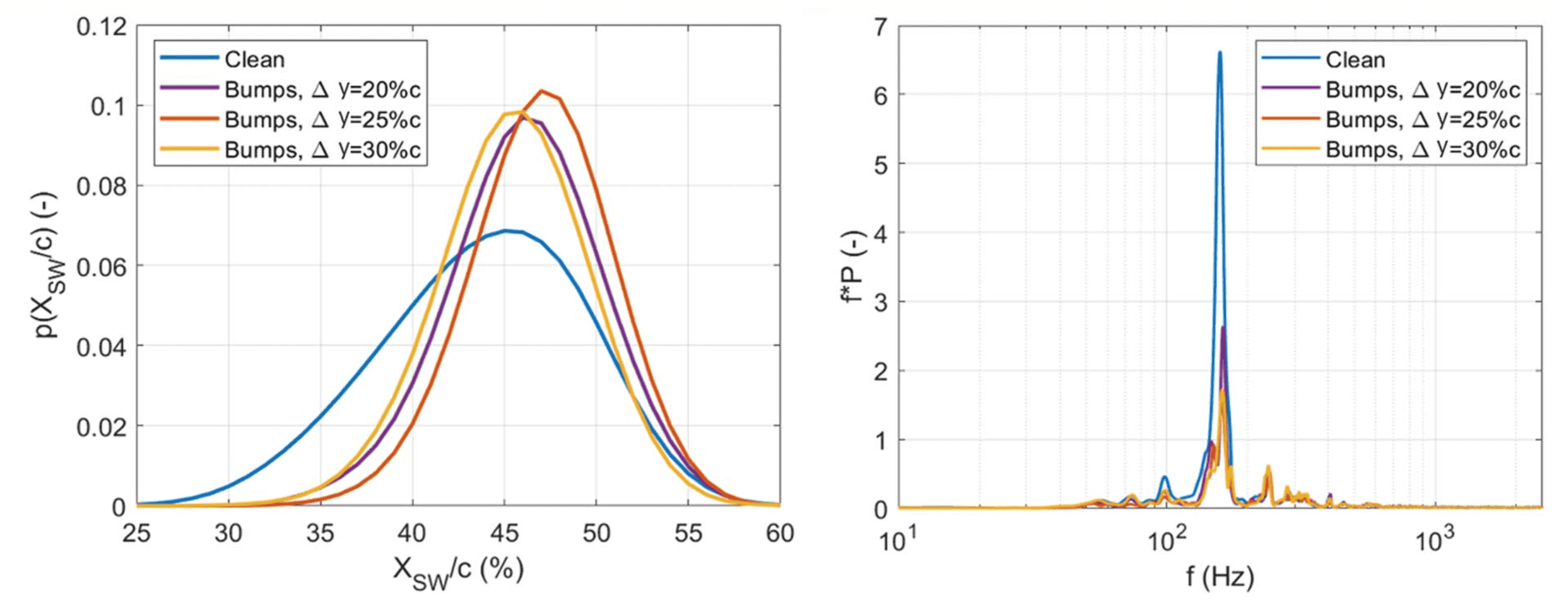}
    \caption{3D shock control bumps at different spanwise spacings on the OAT15A aerofoil, showing reducted shock motion through buffet alleviation compared to clean configurations \citep{DAguanno2023a}.}
    \label{fig:DAguanno2023a}
\end{figure}

As shown in Figure~\ref{fig:DAguanno2023a}, experimental support for the efficacy of shock-control bumps for buffet alleviation was provided by \citet{DAguanno2023a}, who tested 3D bump arrays of varying spanwise spacing on the extruded OAT15A aerofoil using schlieren and PIV. The shock and separated-flow structures varied strongly with the spanwise bump spacing. A spacing of $25\%$ chord length achieved the best performance, reducing the standard deviation of the shock position by up to $37\%$ and the mean reverse-flow area by $14\%$. This improvement was associated with the formation of a $\lambda$-shock structure and counter-rotating streamwise vortices downstream of the bumps, which reduced both shock motion and pulsation of the separated region. Further experimental evidence was provided by \citet{Brion2020}, who compared 3D shock-control bumps and steady streamwise-vortex-generating jets on the OALT25 aerofoil under free-transitional and tripped turbulent conditions. The bumps attenuated, but did not eliminate, the dominant unsteadiness, whereas sufficiently strong steady blowing provided more effective control under both boundary-layer states while also increasing lift. Extending the assessment of shock-control bumps beyond rigid aerodynamic configurations, \citet{Nitzsche2022} further found that bumps designed for buffet suppression could also improve fluid-mode flutter characteristics and potentially alleviate the transonic flutter dip.

While the preceding studies focused on 2D or 3D-extruded aerofoils, it is important to establish whether the same control mechanisms remain effective on finite swept wings, where spanwise flow and 3D separation may alter their behaviour. Following their aerofoil investigation \citep{Mayer2018}, \citet{Mayer2019} applied shock-control bumps to the AVERT wing-body configuration. A 2D bump was shown to weaken the shock across the span and delayed buffet onset by up to $6\%$ in lift coefficient. In contrast, an array of 3D bumps was less effective, causing extensive crest-flow separation. The generated streamwise vortices were too weak to sufficiently alleviate the downstream separation, resulting in a smaller improvement in the buffet boundary. More recently, \citet{Zhang2026} used RANS-level aerodynamics to assess 3D contour bumps on the swept CRM wing. Contrary to the weaker vortical effects reported by \citet{Mayer2019}, the bump-induced streamwise vortices energised the boundary layer and restricted the spanwise growth of shock-induced separation, increasing the buffet-boundary lift coefficient by approximately $4\%$ to $6\%$, depending on the design condition. Collectively, these studies show that shock-control bumps act through both shock weakening and separation-topology control, but their effectiveness on finite wings appears to depend on whether the induced streamwise vortices alleviate or exacerbate separation.

\begin{figure} 
\centering 
\includegraphics[width=0.74\textwidth]{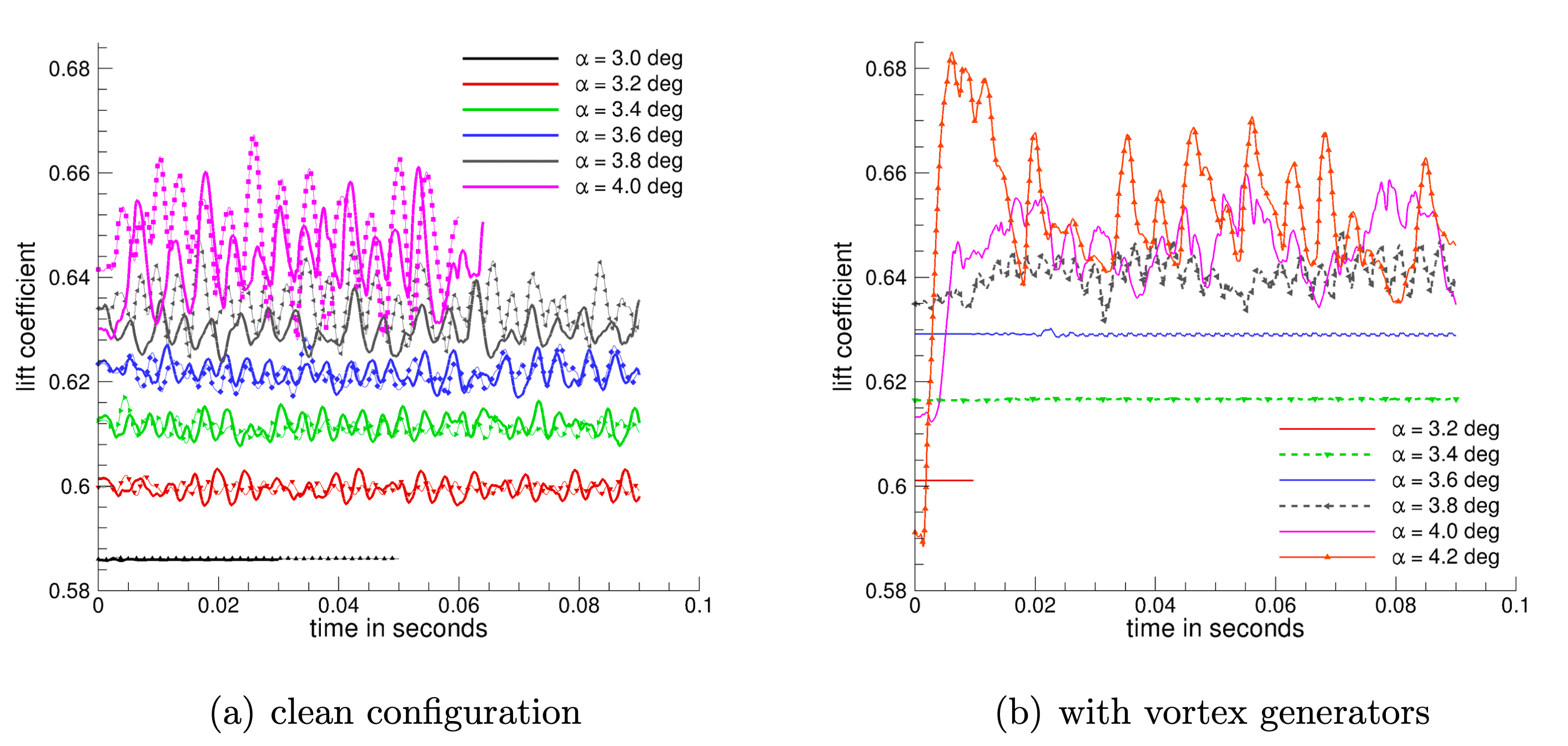} \caption{Lift-coefficient histories for the clean and VG-equipped RBC12 half-wing-body configurations, showing delayed buffet onset~\citep{Timme2015}. Line styles on the clean configuration denote two mesh resolutions.} \label{fig:Timme2015_VGs}
\vspace{-0.3cm}
\end{figure}

%\subsection{Mechanical vortex generators}
As an alternative to modifying the shock structure directly with shock-control bumps, mechanical vortex generators (VGs) can energise the boundary layer upstream of the shock, limiting shock-induced separation and potentially weakening the feedback processes that sustain buffet. For the NASA~SC(2)-0518 aerofoil, \citet{Kouchi2016} used fast-framing focusing schlieren and wavelet analysis to characterise buffet with and without VGs installed. The VGs introduced strongly 3D and non-periodic shock motion and substantially reduced the occurrence of the low-frequency buffet oscillation, without eliminating it. The remaining intermittent buffet component became more prevalent with increasing VG spacing and angle of attack. For the same profile, URANS calculations by \citet{Kuya2020} showed that counter-rotating VGs achieved stronger buffet suppression despite producing a larger separated region. The authors interpreted this as buffet control depending less on eliminating separation than on limiting its effect on the effective aerofoil camber and unsteady loading. \citet{Tsukamoto2024} used ZDES to assess VGs placed at $10\%$ and $20\%$ chord on the NASA~SC(2)-0518 and OAT15A aerofoils, in order to examine the influence of profile geometry. Both placements strongly attenuated the large-scale buffet oscillations by disrupting the coherent shock-separation interaction. However, the aerodynamic penalty differed between the profiles, with reduced mean drag on the NASA~SC(2)-0518 but a substantial drag increase on the OAT15A, showing that VG effectiveness depends on the aerofoil geometry and cannot be assumed to transfer between profiles.

Similarly, VGs have also been assessed for finite swept wings \citep{Ito2016,Namura2019}, where spanwise flow introduces more complex shock and separation dynamics. For the RBC12 geometry, \citet{Timme2015} applied arrays of mechanical VGs over the outer wing, immediately upstream of the shock region. The effect of these VGs on buffet was simulated using RANS-level aerodynamics. The VGs energised the boundary layer, reduced post-shock separation and moved the mean shock downstream, delaying buffet onset by approximately $0.5^\circ$. As shown in Figure~\ref{fig:Timme2015_VGs}, the controlled configuration maintained nearly steady lift at incidences for which the clean wing exhibited appreciable fluctuations, although buffet still re-emerged at higher angles of incidence. Analysis of experimental data for the same RBC12 case by \citet{Masini2017} confirmed onset delays of $0.2^\circ$ and $0.4^\circ$ for sparse and full VG arrays, respectively. The devices moved the mean shock downstream and reduced its chordwise motion and higher-frequency unsteadiness. Spanwise-travelling pressure disturbances nevertheless remained in all configurations, although the VGs modified their propagation speed and spanwise development, indicating that buffet was delayed rather than its underlying dynamics eliminated. The VG studies show that boundary-layer energisation can delay buffet, but it does not necessarily eliminate the underlying disturbances and may incur strongly geometry-dependent aerodynamic penalties.

\subsection{Mechanical trailing-edge devices and porous surfaces}
Beyond shock-control bumps and VGs, trailing-edge devices and pressure-communicating or porous surfaces offer further promising avenues for buffet control by modifying the aerodynamic loading, separated flow and pressure disturbances downstream of the shock. Using RANS calculations on the RAE~2822 aerofoil, \citet{Tian2018} investigated a small upward-deflected upper trailing-edge flap. By increasing the trailing-edge pressure and reducing the effective camber, the flap weakened and displaced the shock upstream while suppressing downstream separation. A flap height of $1.5\%$ chord length delayed buffet onset by approximately $1.5^\circ$ across most conditions considered but also reduced lift at a fixed angle of attack. Experimental evidence on the OAT15A aerofoil was subsequently provided by \citet{DAguanno2023}, who tested straight and serrated upper trailing-edge flaps using schlieren and PIV techniques. Straight flaps with heights of at least $1.5\%$ chord length substantially attenuated buffet without eliminating it: for instance, the device with a height of $2\%$ chord length halved the shock-motion range and reduced both the mean extent and pulsation of the separated region by more than $25\%$. Serrated flaps were ineffective, indicating that the device must obstruct communication between the separated flow and trailing edge across the full span.

Extending these investigations across several geometries, \citet{Petrocchi2023a} used virtual control surfaces to assess upper trailing-edge flaps and spoilers on the OAT15A, NACA~0012 and V2C aerofoils, together with a finite-span spoiler on an extruded OAT15A wing. Suction-side trailing-edge flaps suppressed buffet when they displaced and weakened the shock sufficiently to prevent shock-foot and trailing-edge separation from merging, whereas spoilers could additionally obstruct disturbances travelling through the separated region. The required device size depended strongly on the aerofoil and severity of buffet, while the finite-span spoiler retained the suppression effect with a smaller drag penalty than its 2D counterpart. 

\begin{figure}
  \centering
    \raisebox{0.3\height}{%
      \includegraphics[width=0.285\textwidth]{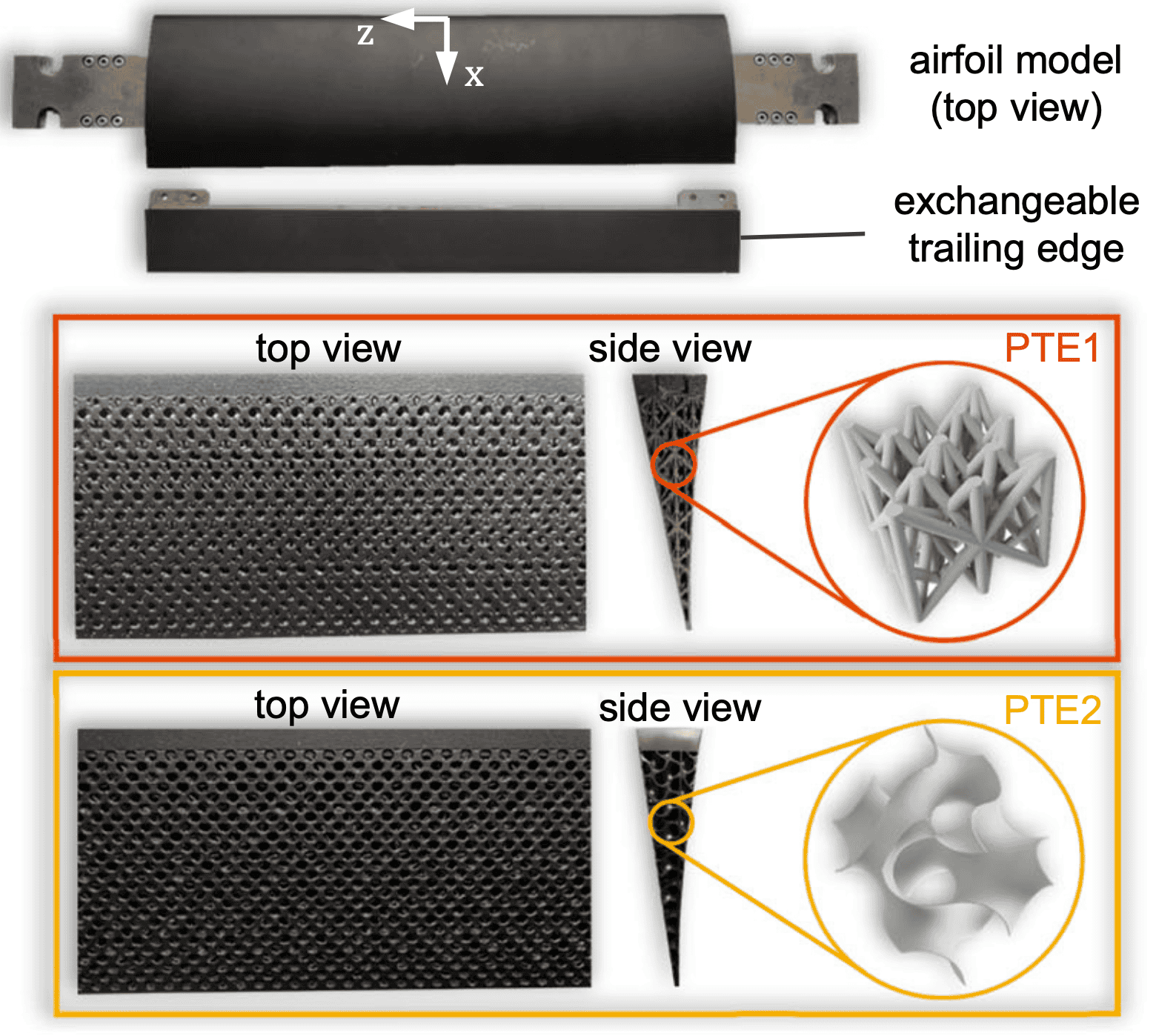}%
    }
    \includegraphics[width=0.65\textwidth]{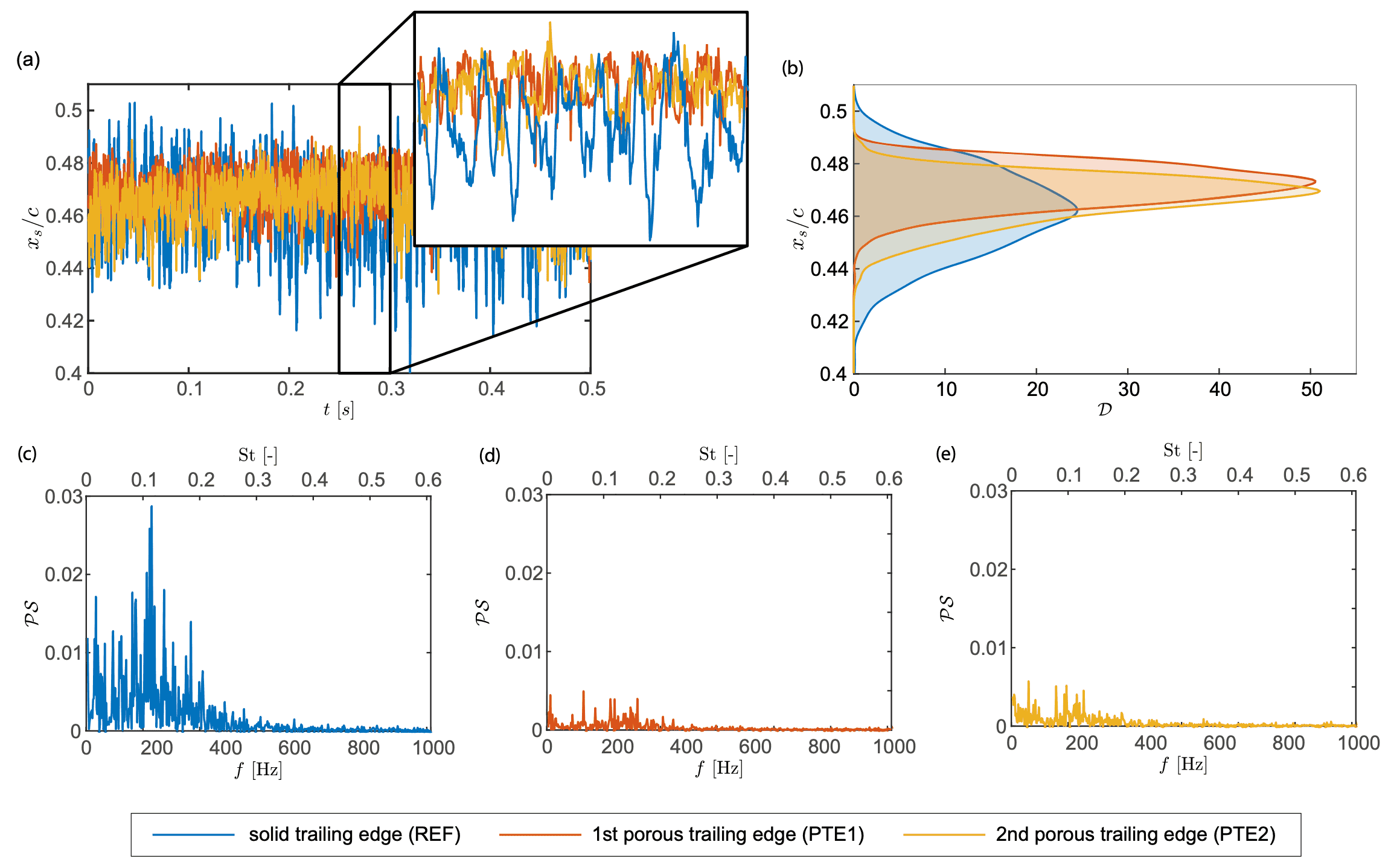}
    \caption{Experimental aerofoil buffet flow control via porous trailing edge materials showing reduced shock unsteadiness compared to solid trailing edge configuration \citep{Lagemann2024}.}
    \label{fig:Lagemann2024}
    \vspace{-0.3cm}
\end{figure}

Other approaches use pressure communication or porous materials near the trailing edge, and prescribed jet or plasma actuation described below, to modify the downstream disturbances and separated flow coupled to the shock dynamics. Among these, \citet{Jiang2019} used RANS-level aerodynamics to examine a `buffet breather', comprising a passage connecting the pressure and suction surfaces near the trailing edge, on the RAE~2822 aerofoil and a finite supercritical wing. The buffet breather concept is not new, however, with its use by several authors dating back to the late 1980s \citep{Mabey1989, Raghunathan1990}, as reviewed by \citet{Lee2001}. In \citet{Jiang2019}, the resulting pressure-driven jet prevented the shock-foot separation from merging with trailing-edge separation, eliminating buffet in the aerofoil calculation and strongly attenuating the wing pressure fluctuations, although with some loss of lift and aerodynamic efficiency. A more recent approach was demonstrated experimentally by \citet{Lagemann2024}, who tested two porous trailing-edge designs on the DRA~2303 aerofoil using BOS and PIV measurements. As shown in Figure~\ref{fig:Lagemann2024}, both designs substantially attenuated shock motion and removed the dominant buffet frequency peak, reducing the standard deviation of the shock position by approximately $45\%$ to $53\%$. Fluid penetration into the porous material thickened the separated boundary layer and reduced its breathing, thereby damping downstream pressure fluctuations coupled to the shock motion. The aerodynamic penalty depended strongly on the internal porous structure: the lattice design reduced lift by approximately $8\%$ and increased drag by $3\%$, whereas the gyroid design produced negligible drag variation and a small lift increase, highlighting the importance of material architecture.

\subsection{Open-loop fluidic jets and plasma actuation}
Fluidic approaches use externally-powered jets or plasmas. 
When the actuation does not respond to the instantaneous flow state and is instead prescribed, they are referred to as open-loop. Tangential blowing was assessed using URANS simulations on the P-184-15SR aerofoil by \citet{Abramova2017}, who found that weak steady blowing downstream of the shock reduced peak pressure fluctuations by $49\%$. Follow-up experiments on the same aerofoil by \cite{Abramova2020} subsequently confirmed that blowing displaced the shock downstream and suppressed shock-induced separation. A similar 2D URANS study on the V2C aerofoil by \citet{Dang2019} found that steady blowing near $40\%$ chord length was more effective than prescribed periodic blowing. 

At a more industrially relevant level, \citet{Sartor2020} presented a multi-code RANS assessment of fluidic trailing-edge control devices. 
The OAT15A aerofoil and AVERT wing-body configuration were used as benchmark cases with available experimental data. Continuous blowing through a slot near the lower trailing edge acted as a fluidic Gurney flap, increasing the rear loading and displacing the shock downstream. On the wing, this reduced the shock-induced separation and improved lift-to-drag ratio, with the advantages increasing with mass-flow rate. Other examples of prescribed open-loop actuation include the plasma VGs tested experimentally by \citet{Sidorenko2019} on an extruded aerofoil. The generated streamwise vortices reduced the amplitude of the buffet-induced shock oscillations, but their effectiveness decreased as the buffet intensity increased, accompanied by higher drag.

Related to the buffet-breather concept \citep{Mabey1989,Raghunathan1990}, \citet{Jia2025} used a powered zero-net-mass-flux jet near the trailing edge of the NASA~SC(2)-0714 aerofoil. Above a critical forcing strength, the low-frequency buffet oscillation was suppressed in the URANS calculations, although appreciable high-frequency pressure fluctuations remained under the controlled conditions. More systematically, \citet{Gao2025} used resolvent analysis to identify a narrow region on the suction surface upstream of the shock foot where prescribed jet forcing most strongly affected the NACA~0012 buffet instability. URANS calculations showed complete suppression of the buffet oscillation when the jet was positioned between approximately $17\%$ and $19\%$ chord for the conditions considered, whereas forcing outside this range was less effective or could amplify the unsteadiness. While these results demonstrate the value of physics-guided actuator placement, their generality across aerofoil geometries and operating conditions remains to be established, particularly because the optimal location is closely tied to the shock position.

\subsection{Closed-loop active flow control}
\label{subsec:activecontrol}
Unlike the prescribed actuation considered above, closed-loop active buffet control uses measurements of the evolving flow or aerodynamic loads to adjust the control input in response to the unsteadiness \citep{Caruana2005,Giannelis2017}. Most recent studies have used feedback-controlled trailing-edge flaps or adaptive shock-control bumps, often coupled to ROMs to avoid the cost of repeatedly evaluating the full unsteady flow.

An early model-based approach was developed by \citet{Gao2017}, who used their system identification process to construct an input-output model linking trailing-edge-flap motion to the unsteady lift and pitching moment. The model captured the dominant unstable buffet oscillation at its characteristic frequency, while balanced truncation removed less important dynamics to produce a compact model suitable for feedback-control design. Feedback controllers based on this ROM suppressed the computed 2D buffet oscillation and remained effective under non-linear disturbances and selected off-design conditions. DMD analysis further showed that the dominant buffet mode became damped under control. Extending this framework, \citet{Gao2025a} later introduced a time-varying ROM that updated the identified flow dynamics as the incoming conditions changed. Of the two adaptive strategies considered, generalised predictive control most consistently suppressed the computed buffet loads and shock oscillation while allowing the flap to return to zero deflection, including under continuously varying angle of attack and Mach number.

Adaptive shock-control bumps have also been explored through closed-loop URANS calculations \citep{Ren2022a,Deng2023}. \citet{Ren2022a} used lift feedback and model-free adaptive control to vary the height of a $20\%$ chord length long smart-skin deformation on the suction surface of the RAE~2822 aerofoil, initially placed between $55\%$ and $75\%$ chord, immediately downstream of the shock-motion range. The computed buffet loads were suppressed for this and other tested actuator positions and height constraints, after which the skin returned to the undeformed shape. Similarly, \citet{Deng2023} varied the height of a $30\%$ chord length long bump on the OAT15A aerofoil, with its crest fixed at the mean shock position near $49\%$ chord, using lift feedback and a gain-and-delay control law. An appropriate phase delay suppressed the computed buffet oscillation despite constraints on the maximum bump height, whereas unsuitable delays produced weaker control or amplified the response.

A more advanced control study was presented by \citet{Ren2026}, who used URANS simulations and DMD to extend combined flap- and bump-based control from aerofoils to unswept and swept finite-wing configurations. The approach explicitly considered both chordwise shock oscillations characteristic of 2D buffet and spanwise-propagating separation cells characteristic of 3D buffet. Narrow-span shock-control bumps targeted the spanwise instability, while a feedback-controlled trailing-edge flap targeted the chordwise oscillation. Neither device consistently suppressed 3D buffet alone, whereas their cooperative use eliminated the computed unsteady loading on the unswept wing and reduced lift fluctuations on the swept AVERT wing by approximately $92\%$. As with many of the preceding control studies, however, the effectiveness and robustness of the approach remain to be demonstrated experimentally, while the need for separate actuators to target the two instability components in this example increases the complexity of practical implementation. Overall, closed-loop active control provides greater adaptability than passive or prescribed approaches, but the evidence remains predominantly numerical, and practical implementation will require experimental validation of sensing, actuator response, robustness and energy requirements.

Viewed across the wide range of control approaches considered here, several recurring physical mechanisms emerge: weakening or redistributing the shock-induced pressure rise, controlling the topology of the separated flow, energising the boundary layer, and disrupting pressure disturbances between the shock and trailing-edge region. Reducing the total extent of separation is not always necessary; preventing shock-induced and trailing-edge separation from merging, or limiting their influence on effective camber, can be sufficient to attenuate buffet. Closed-loop active control offers the additional ability to adapt the actuation to changes in the flow and operating condition, although most demonstrations remain limited to idealised numerical configurations.

An important distinction nevertheless emerges in the level of buffet control demonstrated across these concepts. Complete buffet suppression has primarily been reported for 2D aerofoil configurations using RANS-level approaches, whereas experiments and 3D finite-wing studies more consistently demonstrate onset delay or partial attenuation. Control effectiveness is often sensitive to device position, geometry and operating condition, while penalties in lift, drag or actuation energy remain common. Given that reports of complete suppression originate predominantly from RANS- or URANS-based studies, scale-resolving simulations represent an important step towards establishing whether these predictions persist when reliance on RANS turbulence modelling is reduced and 3D turbulent and separated-flow dynamics are represented more faithfully. Further experimental validation is likewise required to assess robustness in the presence of geometric imperfections, external disturbances and realistic wing flows.

\section{Machine learning for turbulent transonic buffet}
\label{sec:machine_learning}

Machine learning, as part of the wider drive towards artificial intelligence, has entered many areas of transonic-buffet research over the past decade. This growing interest reflects both the importance of buffet to aircraft design \citep{LeClainche2023} and the challenges associated with its experimental and numerical investigation. Various aspects of established unsupervised dimensionality-reduction and modal-feature-extraction techniques, particularly variants of POD and DMD, have already featured prominently in the discussion above. This section therefore focuses on more recent machine-learning approaches, predominantly deep-neural-network-based methods, and their application to flow reconstruction, buffet-onset prediction, shape optimisation, aeroelastic modelling, and control.
These approaches enable the prediction of key spatio-temporal flow features in a matter of seconds, representing a dramatic acceleration compared to classical CFD solvers that require orders of magnitude more computing resources. 
The resulting low computational cost and rapid turnaround make these models attractive tools for real-time systems that can be deployed during the design, certification, and operational phases of the aircraft life cycle.

Accurate machine-learning predictions typically require training on extensive datasets that adequately cover the intended range of flow conditions \citep{Brunton2020}. The parameter space and data volume are therefore critical, necessitating rigorous preparation and validation, including sensitivity analyses of grid resolution, numerical schemes, and time-integration parameters. Most studies are consequently restricted to 2D geometries and rely on computationally cheaper, lower-fidelity (steady or unsteady) RANS simulations. Depending on the research objective, training may involve a few time-resolved datasets or thousands of cases across multiple geometries and operating conditions \citep{Deng2023a, Liu2022, Yang2024, Tan2026}. Although testing is usually performed on representative validation cases, the physical validity of the training data remains an open question, given the well-known limitations of RANS-level aerodynamics in shock-separated buffet flows~\citep{Goncalves2004,Thiery2005,Sansica2025,Sansica2027}. 
This concern is particularly relevant because high-fidelity training data remain uncommon. To date, the only machine-learning study using scale-resolved buffet data is that of \cite{Fukami2025}, based on the WMLES dataset of \cite{Fukushima2018}. Since its aim was to investigate low-dimensional, data-driven representations rather than build a surrogate model across a large parameter space, it achieved high reconstruction accuracy with only two high-fidelity datasets.

Training data are not limited to numerical simulations: although most studies rely on numerical datasets, a growing body of work has trained machine-learning models on wind-tunnel measurements, including conventional unsteady pressure signals, optical uPSP data, and high-speed schlieren images~\citep{Zahn2023,Zahn2024,Kikuchi2024}. 
Wind-tunnel experiments offer high data-acquisition rates once a test is set up, but generating datasets that cover broad parameter spaces involving different geometries, flow regimes and measurement arrangements remains costly. Predictive models trained on experimental data therefore remain a minority.

While most studies use machine learning to emulate flow behaviour from numerical datasets, a complementary line of work seeks to improve the CFD models themselves. An active area of research is the development of machine-learning-assisted turbulence models, to improve RANS predictions through data-driven closure corrections \citep{Duraisamy2019,Beck2021}. For example, \citet{Carduner2026} used a combined field-inversion and machine-learning framework to augment the SA turbulence model with experimental aerofoil data, improving predictions of steady pressure distributions across various flow conditions. Extending such approaches to the unsteady transonic buffet phenomenon, while ensuring robustness and generalisability for complex geometries, remains largely unexplored.

\subsection{Physical consistency and interpretability}

The machine-learning approaches reviewed here differ not only in their architectures and intended applications but also in the aerodynamic information they process. Some operate on steady or time-averaged flow fields and surface distributions, primarily to identify buffet-relevant spatial features or predict onset. Others analyse temporal histories of aerodynamic coefficients or instantaneous flow fields to reconstruct the unsteady buffet dynamics. These distinctions are important when assessing physical consistency and interpretability: approaches based primarily on spatial information may identify regions associated with shock-induced separation, whereas those incorporating temporal information can also reveal the low-dimensional dynamics governing buffet oscillations.

Because model training is strongly driven by error minimisation to achieve accurate predictions, their ability to extrapolate to unseen out-of-distribution cases remains limited. In this sense, these methods are currently used as predictive surrogates rather than tools for discovering new physical mechanisms. This limitation has motivated growing interest in incorporating physical information into machine-learning models to improve robustness, interpretability and extrapolation capability. Early attempts in this direction include the work of \cite{Li2022}, who proposed a data-driven framework based on pressure and skin-friction coefficients rather than on geometric and flow parameters, with the aim to ease extension from aerofoils to finite wings. Other examples include \cite{Ma2024}, who incorporated physics-informed features into neural-network hidden layers, and \cite{Yang2024}, who supplemented the traditional lift-curve-break buffet-onset criterion with separation characteristics. Similarly, \cite{Wang2023, Wang2025} sought to extract physical insights from trained networks to improve model interpretability. Specifically, \cite{Wang2023} leveraged class activation mapping to identify key flow regions, proposing the boundary-layer displacement thickness at the $80\%$ chord location as an indicator for buffet-onset prediction. \cite{Wang2025} investigated correlations between features learnt by a supervised convolutional neural network (CNN) and physical characteristics such as the separation region, shock position, leading-edge suction peak, and post-shock loading.

Although these efforts yield physical interpretations, the underlying models fundamentally remain black boxes. Most of the data-driven methods reviewed here do not explicitly learn the governing equations and, strictly speaking, do not satisfy physical conservation laws or boundary constraints, as discussed by \cite{Meng2024}. Consequently, it remains difficult to determine whether physically plausible predictions arise from reproduction of the correct underlying mechanisms or from learned correlations within the training data. Moreover, because conservation laws are not explicitly enforced, departures from them may be difficult to identify and quantify.

\begin{figure}
  \centering
      \includegraphics[width=0.7\textwidth]{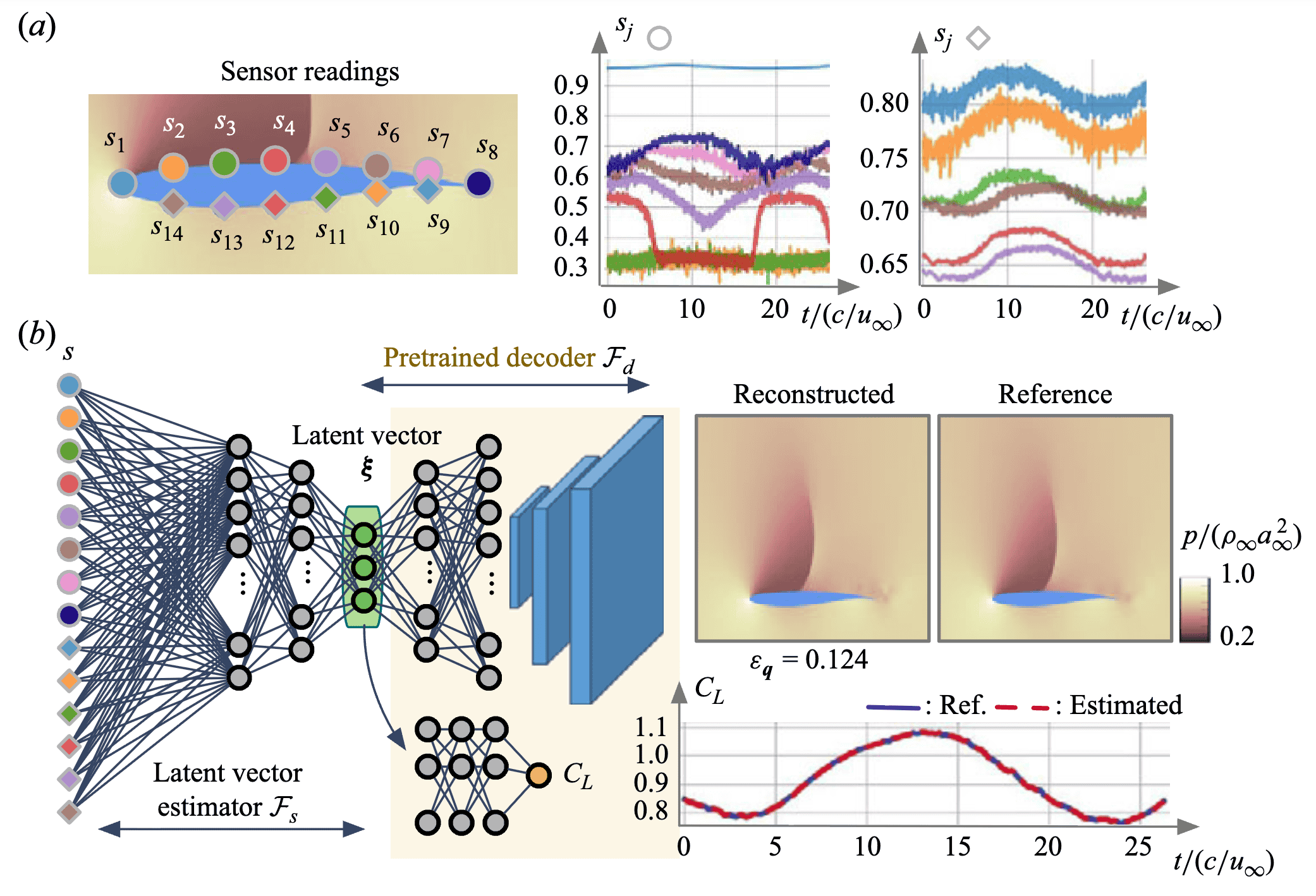}
    \caption{Sparse-sensor-based reconstruction of aerofoil buffet from WMLES data on the OAT15A profile, showing (a) pressure sensors and corresponding time histories and (b) the full state reconstruction, latent vector estimator $\mathcal{F}_s$ and the pre-trained decoder $\mathcal{F}_d$, with the reconstructed flow field \citep{Fukami2025}. \label{fig:Fukami2025}}
\end{figure}

Beyond spatial prediction and buffet-onset assessment, a smaller group of studies has sought compact representations of buffet dynamics and interpretable dynamical models from time-resolved data. Rather than neural networks, \cite{Sansica2022a} applied the sparse identification of non-linear dynamics (SINDy) algorithm to transonic buffet on the OAT15A aerofoil. It was shown that the lift-coefficient time series can be modelled by a simple parameterised Stuart-Landau oscillator. This low-dimensional description was then supplemented with equally parameterised DMD-based state observers, enabling real-time estimation of the entire flow field from predicted lift histories. 
\cite{Fukami2025} also studied the OAT15A aerofoil, using an observable-augmented autoencoder that compressed the buffet dynamics from the WMLES into a latent space of dimension three (Figure~\ref{fig:Fukami2025}), showing that the dominant dynamics can be reconstructed from a minimal set of variables.
Their autoencoder architecture combined CNNs, which captured large-scale spatial structures, with a multi-layer perceptron forming the low-order bottleneck. Unlike a conventional autoencoder, the architecture incorporated a supervised subnetwork that estimated the lift coefficient directly from the latent space. It reproduced the dominant spatio-temporal flow features with the three latent variables, whereas classical linear POD required $85$ modes for comparable accuracy. Using this latent representation, global pressure fields and lift responses were accurately reconstructed from sparse surface-pressure measurements. The model was also evaluated against WMLES data at a Reynolds number excluded from the training set, reproducing the phase evolution of the lift response but underestimating its amplitude.

The trade-off between predictive accuracy, physical interpretability and generalisability underpins the applications reviewed below, from spatio-temporal flow prediction and buffet-onset assessment to aerodynamic optimisation and aeroelastic modelling and control.

\subsection{Spatio-temporal flow field prediction}

Beyond the direct study and prediction of shock buffet, several researchers have developed data-driven frameworks that leverage experimental measurements to enhance transonic aerodynamic analysis and improve consistency between numerical simulations and physical testing. For instance, \cite{Chen2024} proposed an efficient, non-intrusive wind-tunnel wall interference correction method suitable for both steady and unsteady flows around transonic aerofoils. An ensemble Kalman filter coupled with a polynomial chaos expansion surrogate model was employed to identify the effective Mach number and angle of attack that match the experimental state, essentially assimilating experimental measurements to adjust CFD inflow conditions. Comparing uncorrected measurements from wind-tunnel tests on three aerofoils with linear and data-assimilation corrections demonstrated that data assimilation significantly improved predictive agreement. \cite{Kikuchi2024} applied a CNN to high-speed schlieren images of an unswept CRM wing at $Re = 5 \times 10^6$ to extract the unsteady lambda-shock triple-point location, using cross-correlation to determine Kutta wave propagation velocities. Their findings supported a modified Lee's mechanism, which effectively described Kutta wave propagation near buffet onset during low-amplitude shock oscillations. 

Other prominent, buffet-specific examples of predictive models leveraging experimental data were provided by \cite{Zahn2023} and \cite{Zahn2024}, using the XRF-1 configuration tested in ETW. \cite{Zahn2023} applied a long short-term memory (LSTM) neural network directly to unsteady pressure measurements. The LSTM architecture, a specialised class of recurrent neural networks designed for temporal pattern recognition, captures long-term dependencies in physical time series. The network was trained at a specific buffet condition (fixed angle of attack and sensor location) and subsequently generalised to predict pressure histories at different angles of attack and sensor coordinates. For unseen data, an initial segment of the pressure signal was used as a temporal `seed' to establish the local flow dynamics, pressure levels, and frequency characteristics, yielding excellent agreement when compared to wind-tunnel measurements. To scale this approach to high-dimensional spatial fields, \cite{Zahn2024} implemented a hybrid deep-learning ROM composed of a convolutional variational autoencoder and an LSTM network. The autoencoder was deployed for spatial dimensionality reduction of high-resolution experimental uPSP data, the LSTM predicted the temporal evolution, and the decoder reconstructed the corresponding surface pressure distributions. The framework showed robust performance across two different experimental configurations.

\begin{figure}
  \centering
      \includegraphics[width=0.9\textwidth]{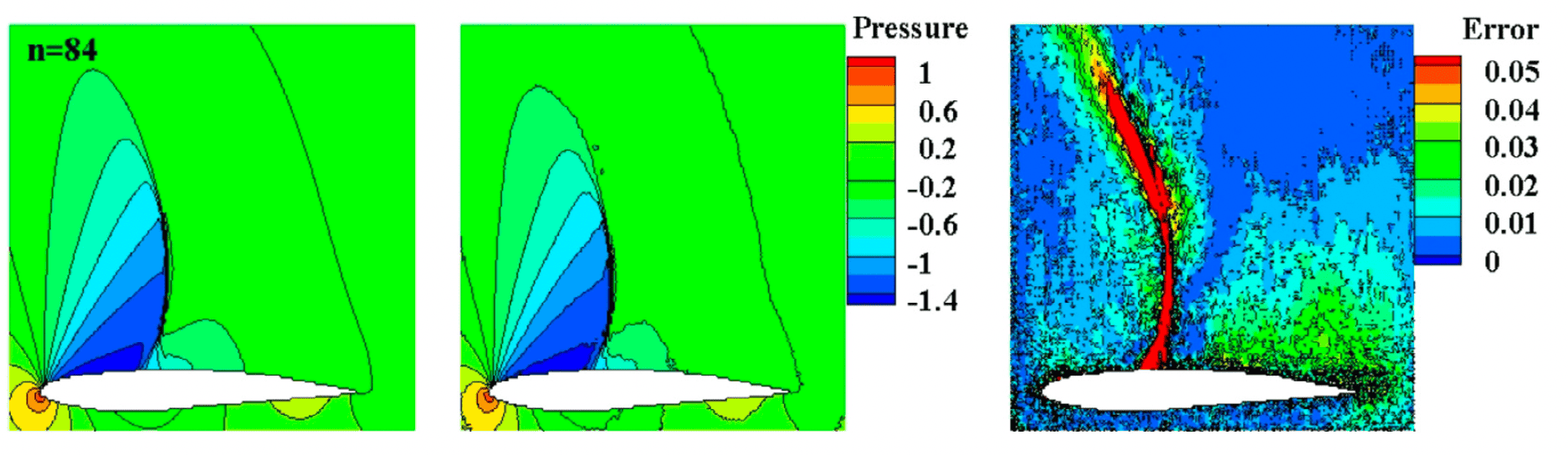}
    \caption{Instantaneous pressure fields for an unseen operating condition obtained from (left) unsteady CFD and (middle) an evolutionary hybrid deep neural network, with (right) the corresponding absolute-error distribution. \citep[Reproduced from][Copyright \textcopyright{} 2022 Elsevier Masson SAS. All rights reserved.]{Liu2022} \label{fig:Liu2022}}
    \vspace{-0.3cm}
\end{figure}

Models trained on numerical data have also been developed. \citet{Liu2022} presented one of the first neural-network-based full-field ROM for transonic buffet. The model employed an encoder-predictor-decoder architecture similar to that later used by~\citet{Zahn2024} for experimental data: a CNN for spatial feature extraction and dimensionality reduction, a convolutional LSTM network for the temporal evolution of the low-dimensional features, and a deconvolutional network to reconstruct the flow variables. The combined network's structure and hyperparameters were specifically optimised to capture the strong non-linearities and high complexity of transonic buffet flow. Although the model demonstrated excellent predictive performance for single-sample (one angle of attack) cases, its generalisation to multi-sample scenarios (multiple angles of attack) revealed that cumulative temporal errors in the recursive prediction loop can degrade long-term accuracy. Similarly, \cite{Meng2024} investigated transonic buffet on the OAT15A aerofoil %under conditions by \cite{Jacquin2009} 
using a Koopman neural operator. The formulation successfully predicted velocity and pressure fields across single- and multi-sample test cases, as well as integrated aerodynamic forces at successive time steps, although it also suffered from error accumulation during long-term iterative marching. An unfortunate % prominent 
trend among these spatio-temporal reconstruction methods is that the largest absolute errors are consistently localised in the vicinity of the shock and within the wake region, where adverse pressure gradients and strong flow separation dominate \citep{Liu2022, Sansica2022a, Meng2024}, as shown in Figure~\ref{fig:Liu2022}. This difficulty largely stems from the bias of standard deep learning models when handling multi-scale phenomena, which typically results in preferential convergence in smooth areas while leaving high-gradient regions severely under-fitted. Together with the error accumulation during recursive temporal prediction, the inaccurate reconstruction of shocks and separated regions therefore remains a major limitation of current buffet ROMs.

Collectively, existing machine-learning models for transonic buffet can be broadly categorised into three groups. The first consists of sequence-learning models, typically based on LSTM architectures, which predict temporal histories of integrated aerodynamic coefficients or local pressure signals from preceding time steps. The second includes latent-space ROMs that combine convolutional encoders, recurrent temporal predictors and flow-field decoders to reconstruct the complete spatio-temporal flow evolution. The third comprises operator-learning frameworks, such as Koopman-based models, which seek to learn the evolution operator governing the dynamics. Despite architectural differences, all three approaches demonstrate substantial reductions in computational cost relative to unsteady CFD, although their accuracy and generalisability remain strongly dependent on the training data and prediction horizon.

\subsection{Buffet onset prediction}
\label{subsub:MLonset}

A critical objective in aerodynamic modelling is determining the buffet boundary. Besides models trained on unsteady data, alternative machine-learning approaches use steady RANS datasets with the lift-curve-break criterion, buffet-state classifiers, GSA or modal decompositions. Accurately reconstructing steady high-gradient flow features is therefore a prerequisite for surrogate-based buffet-onset assessment, since errors near the shock wave and within separated regions may propagate into onset criteria derived from the predicted surface distributions or flow fields. To address this, \cite{Deng2023a} added multi-level wavelet transformations and gradient distribution loss terms to the objective function of a modified vision-transformer encoder-decoder network, improving reconstruction near the shock wave for steady aerofoil predictions. They also used transfer learning, pre-training on a large-scale database before fine-tuning on smaller, geometry-specific datasets, to improve generalisability. Similarly, \cite{Tan2026} introduced a multi-scale operator network for predicting surface-flow distributions. The model takes the aerofoil geometry, angle of attack and surface location as inputs, and several parallel branches process the surface coordinates at different spatial scales, which, the authors reported, allows both smoothly varying regions and localised high-gradient features near the shock wave to be represented accurately. Neither approach predicts buffet onset directly, but both improved steady-flow surrogates from which onset-related shock and separation features can be evaluated.

\begin{figure}
  \centering
      \includegraphics[width=0.4495\textwidth]{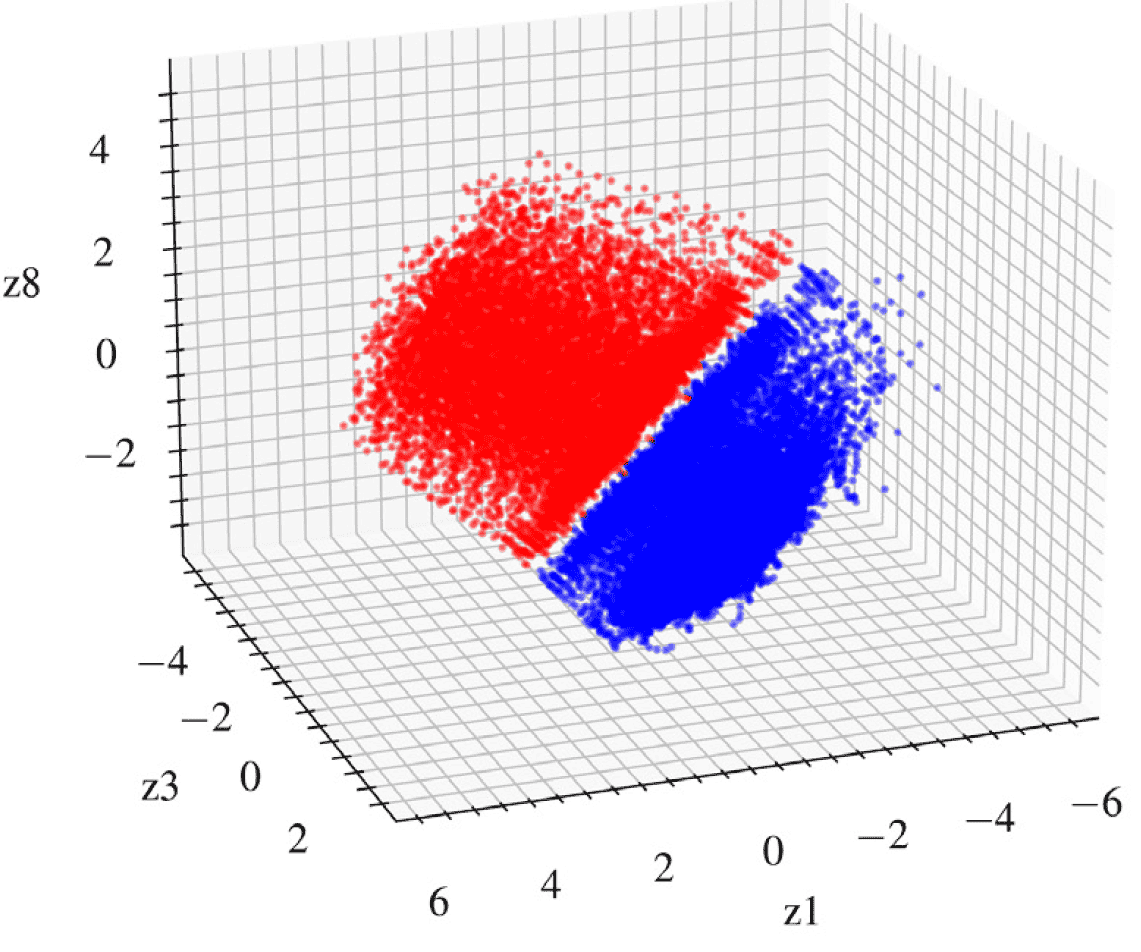}
    \caption{Latent-space representation identified by physics-assisted variational autoencoder. The resulting low-dimensional latent variables clearly separate pre-buffet and post-buffet states extracted from dominant latent flow features ($z_1,z_3,z_8$) in high-dimensional CFD data. \citep[Reprinted from][with the permission of AIP Publishing]{Wang2023}. \label{fig:Wang2023}}
    \vspace{-0.3cm}
\end{figure}

A direct connection between steady-flow reconstruction and buffet-onset prediction was established by \cite{Wang2023}, who proposed a physics-assisted variational autoencoder integrating an unsupervised ROM with a supervised buffet classifier. Training data came from steady RANS simulations across diverse geometries and flow conditions.
The buffet-onset angle was estimated from a prescribed reduction in the lift-curve slope, and steady velocity fields were automatically labelled as pre- or post-onset according to whether their angle of attack lay below or above this threshold. The resulting classifier distinguished the two regimes, showing that steady RANS solutions can characterise the primary shock-induced separation structure, with the reconstructed fields in satisfactory agreement with full-order CFD results. Class activation mapping was used to identify the regions most influential to the prediction, revealing that the latent space concentrates on the post-shock separated boundary-layer region. 
The framework unified feature extraction, flow reconstruction and onset prediction, showing that machine learning can build low-dimensional representations of high-dimensional data while making the network interpretable and demystifying the black-box nature of deep neural networks. Figure~\ref{fig:Wang2023} illustrates that pre- and post-buffet samples occupy distinguishable regions of the latent space. The physical interpretation of the dominant latent variables was established separately and associated them with the post-shock boundary layer and separated-flow regions.

\cite{Wang2025} similarly used steady RANS solutions for onset prediction, combining a supervised CNN classifier with gradient-weighted class activation mapping, random forest algorithms, and statistical analysis. This explainable approach systematically investigated correlations between CNN features and key flow structures (the separation region, shock position, leading-edge suction peak, and post-shock loading), establishing a physically grounded buffet-onset metric for aircraft design. The SINDy-based framework of \cite{Sansica2022a}, discussed previously, offers a complementary means of enriching sparse buffet datasets: after calibration using a small number of unsteady simulations, the parameterised low-order model and associated DMD observers can generate additional operating conditions and reconstruct their flow fields. The distinct value of this simplified modelling strategy lies in its ability to enrich sparse datasets within the buffet regime for novel geometries, as only a few unsteady simulations are required to calibrate the Stuart-Landau coefficients before generating new operating points. 

Buffet onset can also be predicted without reconstructing the complete flow field, either by incorporating selected onset-relevant quantities into the model or by predicting only the surface distributions required by established empirical criteria. 
For the first strategy, \cite{Ma2024} used steady flow data and GSA on the NACA~0012 aerofoil at $M = 0.65$ to $0.80$ and $Re = 3 \times 10^6$ to train a feature-informed neural network. Embedding the shock position and the location and extent of the separation bubble into the hidden layers gave accuracy comparable to standard neural networks for interpolated flow conditions, but achieved markedly better generalisation when extrapolating to unseen, out-of-distribution conditions.
For the second, \cite{Yang2024} avoided direct surrogate modelling, replacing only the expensive steady RANS simulations required by traditional empirical criteria with a pre-trained `prior-UNet' (pUNet) model, that can be applied to design optimisation without retraining. When evaluated on a new aerofoil, the flow fields are rapidly generated by the pUNet, and buffet onset is predicted using the empirical criteria. Specifically, the pUNet was trained on numerical surface distributions evaluated at one cruise condition and approximately 20 off-design angles of attack for each training geometry. Aerofoil geometry, pressure and skin-friction distributions at cruise condition, and the change in angle of attack were the inputs, with the corresponding off-design distributions as supervised targets. The model generated off-design distributions from a single cruise solution, and buffet onset was then estimated using the lift-curve-break criterion supplemented with separation characteristics.

Beyond improving prediction accuracy and efficiency, these approaches provide physically meaningful flow indicators and low-dimensional representations of buffet dynamics suited to design workflows. Trained on aerofoil databases spanning multiple off-design conditions, they generalise promisingly and, as shown in the next subsection, can supply objectives and constraints for buffet-aware shape optimisation.

% Shape optimisation
\subsection{Shape optimisation}

Aerodynamic shape optimisation has long been recognised as an effective means of improving aircraft performance within aerodynamic and operational constraints. Such optimisation methods fall into three broad categories: gradient-based optimisation, global optimisation using surrogate models, and machine-learning-based optimisation. Gradient-based approaches, particularly those relying on adjoint methods (see~\S~\ref{subsec:shape_optimisation}), offer efficiency for high-dimensional design spaces but may converge to local optima. In contrast, global optimisation, such as through a genetic algorithm, explores the design space with a cost-effective surrogate but comes with substantial upfront costs for database generation and model construction.  
The third category comprises learning-based methods, particularly reinforcement learning, in which a trained agent selects design modifications according to the aerodynamic response. 
Machine learning thus plays two roles in aerodynamic optimisation, as a surrogate for CFD or as part of the optimisation strategy itself, both of which suit buffet-constrained design, where evaluating buffet characteristics normally requires many steady and unsteady CFD simulations. The studies reviewed below progress from neural-network surrogates coupled with global optimisation to reinforcement-learning methods.

In the first role, machine-learning models act as surrogates for CFD. For example, \cite{Xu2019} optimised the OAT15A aerofoil using neural-network surrogate models trained on a database from unsteady CFD simulations. Separate surrogates predicted the time-averaged lift and drag coefficients, buffet magnitude and buffet frequency, and these were coupled with a genetic algorithm to perform multi-objective optimisation. 
The buffet-optimal design achieved an approximately $70\%$ reduction in buffet magnitude relative to the baseline aerofoil. 
Subsequent developments shifted from purely geometric surrogate modelling towards physically informed buffet constraints embedded within optimisation algorithms. A notable example is the work of \cite{Li2022}, who proposed a physics-based, data-driven buffet-onset constraint. 
Instead of geometric parameters, their CNN-based method used distributions of pressure and skin-friction coefficients as inputs, enabling the model to learn the key flow physics associated with shock-wave dynamics and flow separation. Trained on over $10^5$ CFD samples from $10^4$ aerofoils, the model predicted a continuous buffet factor usable as a constraint in optimisation. Importantly, generalisation of the model trained on 2D aerofoils to spanwise sections of 3D finite wings, including the NASA CRM and ONERA M6 cases, was demonstrated, illustrating how physically meaningful flow features can improve both model robustness and engineering applicability. Building upon the buffet-onset prediction discussed in~\S~\ref{subsub:MLonset}, \cite{Yang2024} argued that surrogate models for buffet onset often suffer from limited interpretability and uncertain generalisation beyond the training dataset. Instead of directly predicting buffet onset, they integrated their pre-trained flow-field prediction model into a differential evolution optimisation algorithm for buffet-constrained aerodynamic design. Applied to eleven aerofoils, it substantially reduced computational cost relative to CFD-based optimisation while maintaining reliable performance.

In the second role, a reinforcement learning algorithm performs the optimisation. The optimisation process is formulated as a sequential decision-making problem, where the agent iteratively modifies the aerofoil geometry based on the aerodynamic response.
One of the earliest buffet-oriented applications by \cite{Chen2023} coupled a deep deterministic policy gradient algorithm with URANS simulations and aerofoil parameterisation based on class-shape transformation. Unlike previous surrogate models, the reinforcement-learning agent directly explored the aerodynamic design space while minimising buffet intensity, quantified through the variance of the lift coefficient. The buffet-onset angle of attack was increased by approximately $2^\circ$ for the NACA~0012 aerofoil and $1.2^\circ$ for the supercritical RAE~2822 aerofoil, while simultaneously improving aerodynamic efficiency. Consistent with findings from conventional shape optimisation methods (cf. \S~\ref{subsec:shape_optimisation}), the study identified several recurring geometric characteristics among the optimised aerofoils, namely a narrower leading edge, a maximum thickness location near $40\%$ chord length, and a moderately thicker trailing edge. All of these modifications were associated with enhanced buffet resistance.

\begin{figure}
  \centering
      \includegraphics[width=0.8\textwidth]{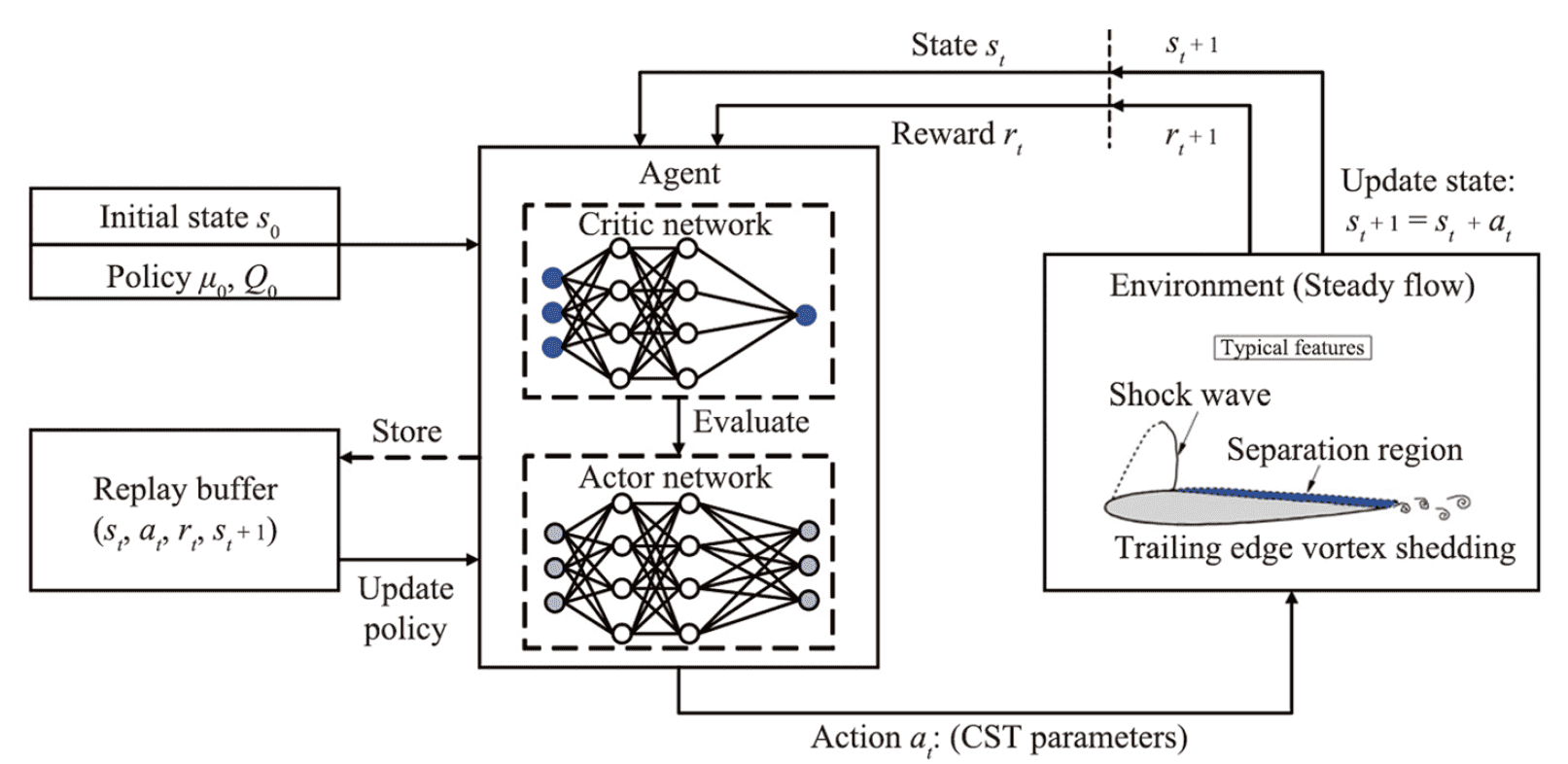}
    \caption{Physics-guided reinforcement learning for buffet suppression through shape optimisation \citep{Ma2026}. \label{fig:Ma2026}}
   \vspace{-0.3cm}
\end{figure}

%More recently, 
Reinforcement-learning approaches have increasingly incorporated explicit physics guidance. In \citet{Chen2023}, URANS-computed aerodynamic responses were used and the optimisation was guided primarily through global quantities, particularly the variance of the lift coefficient as a measure of buffet intensity. \cite{Ma2026} instead proposed a deep deterministic policy gradient framework driven by two steady-flow quantities correlated with buffet onset: shock-wave position and flow-separation ratio. These quantities were identified through an analysis of steady flow fields pre- and post-onset, revealing that buffet emergence is closely associated with inversion of the shock motion and the growth of shock-induced separation regions. As illustrated in Figure~\ref{fig:Ma2026}, the method couples a reinforcement-learning agent with steady RANS simulations, using features extracted from the flow field to guide aerofoil shape modifications. In contrast to approaches guided by global performance metrics or buffet-intensity measures, physically interpretable features link the optimisation objectives to the flow mechanisms of buffet onset. Besides delaying onset and improving aerodynamic performance, this method achieved comparable optimisation results obtained with a genetic algorithm, though at substantially lower computational cost.

% conclusion
These studies show an evolution from early approaches using surrogate-only machine learning to recent methods that incorporate flow physics in the optimisation. This parallels the earlier shift from simple reconstruction to methods that enhance physical consistency and interpretability. 

\subsection{Aeroelastic modelling and control}

A small but growing body of work has extended machine learning to the prediction and control of time-dependent buffet and aeroelastic dynamics. Unlike buffet-onset classification, these methods aim to reproduce unsteady buffet loads and aeroelastic responses and, in some cases, manipulate the flow through closed-loop control.

Early machine-learning surrogates for buffet targeted 2D aerofoils. \citet{Winter2020} extended a non-linear system-identification framework, consisting of a recurrent neuro-fuzzy model in series with a multilayer perceptron, to transonic buffet. The model reproduced the lift response of a forced-pitching NACA~0012 aerofoil at roughly two orders of magnitude lower cost than URANS simulations, although it did not include structural coupling. \citet{Zahn2021} replaced this architecture with a ROM based on an LSTM network, trained on forced-motion URANS data, with Monte Carlo training used to estimate statistical errors. The ROM predicted lift and pitching-moment histories and generally outperformed the neuro-fuzzy model, although its accuracy degraded for excitation amplitudes outside the training range. \citet{Zahn2022} extended the model to simultaneous pitch and heave excitation, at the expense of a roughly $10\%$ lower accuracy. In three dimensions, \citet{Zahn2025} coupled a convolutional autoencoder with an LSTM network to predict surface pressure distributions on the NASA CRM wing under prescribed symmetric and antisymmetric structural eigenmode deformations. Mean square errors were mostly below $3\%$, with local peaks of about $12\%$ at the shock and larger deviations for the antisymmetric mode, while the cost was reduced by up to three orders of magnitude, excluding the generation of the training data.

Moving from forced structural excitation to aeroelastic applications, non-linear machine-learning methods have been developed as an alternative to the linear autoregressive model with exogenous input~\citep{Dou2023,Liu2023} used extensively in~\S~\ref{subsec:aeroelasticity_num2d}. 
\cite{Dou2023} developed an LSTM-based non-linear ROM coupled with a structural equation of motion, predicting the forced-vibration behaviour and frequency lock-in with substantial speed-up over conventional full-order coupled simulations. To reduce the cost of generating large training datasets, \cite{Liu2023} introduced a multi-fidelity data-fusion framework combining Euler and URANS solutions, which cut the training requirements while preserving frequency lock-in amplitudes and non-linear aeroelastic responses. 

In parallel with predictive modelling efforts, machine learning has also been employed directly within closed-loop buffet control. Rather than relying on an explicit ROM, \cite{Ren2020} proposed a data-driven adaptive-control framework based on a radial-basis-function neural network. Using buffet-response measurements as feedback, the controller continuously adjusted its parameters online and successfully suppressed buffet loads across varying flow conditions. \cite{Ren2024} introduced a deep-reinforcement-learning approach capable of controlling both transonic buffet and buffeting. By learning optimal control policies directly through interaction with the aeroelastic system, the method suppressed shock-induced load fluctuations and reduced structural vibrations associated with frequency lock-in without requiring an explicitly identified dynamical model. 

% conclusion
Collectively, these studies show that data-driven models can reproduce non-linear fluid-structure interactions, predict frequency lock-in and support closed-loop buffet control. Extending them to experimentally validated 3D aircraft configurations remains a key step towards real-time aeroelastic monitoring and active load alleviation.

\section{Conclusions and Recommendations}
\label{sec:outlook}

Transonic shock buffet is a multifaceted problem. The previous review~\citep{Giannelis2017} distilled its open topics into five recommendations: to investigate a wider range of aerofoils and reconcile competing descriptions of the aerofoil buffet mechanism; to advance numerical methods and reduced-order modelling; to improve the understanding of buffet on finite wings; to extend fluid-structure interaction studies to representative aircraft structures; and to develop and validate buffet control strategies. Each has since been taken up, with varying degrees of success. Time-resolved optical measurements, global stability and resolvent analyses, and scale-resolving simulations have revealed a richer variety of buffet modes and improved their physical interpretation. Data-driven modal and reduced-order techniques, such as proper orthogonal decomposition, its spectral variant and dynamic mode decomposition have routinely been applied to the resulting large datasets. Buffet-onset delay and buffet suppression have continued to be pursued through shape optimisation and diverse control concepts. Two new topics have emerged: laminar and transitional interactions, which is physics-centred, and machine learning, which is relevant across all the aspects discussed above. 
Five challenges revisit the earlier recommendations in light of this progress: trustworthy reference data and validated tools; a consolidated physical picture of aerofoils, including aeroelastic interactions; reliable prediction of aircraft buffeting boundaries; control; and machine learning as an enabler.

Despite the earlier call to investigate a wider range of aerofoils to generalise findings on buffet, the OAT15A continues to dominate the literature.
Yet even this aerofoil, tested extensively in several facilities at overlapping conditions, shows markedly different onset conditions, shock dynamics and 3D effects between campaigns.
Tracing these differences requires the release of tunnel details, including (but not limited to) test-section geometry, wall boundary-layer properties and inflow conditions, so that simulations can reproduce the wind-tunnel test instead of an idealised free-air case and facility effects and corrections can be quantified.
Experiments should also document side-wall and corner-separation effects in nominally 2D setups, the boundary-layer state on the aerofoil and the model deformation alongside the aerodynamic measurements. Simultaneous surface and off-body measurements (pressure- and temperature-sensitive paint combined with particle image velocimetry, background-oriented or dual-layer schlieren) of transition, shock motion, separation and spanwise flow structure are especially valuable. 
Open, centralised repositories combining experimental and numerical datasets would accelerate validation, uncertainty quantification and data-driven development.
%
%The computational counterpart is validation and uncertainty assessment.
Computational tools need the same scrutiny, in particular a quantified sensitivity to modelling and numerical choices.
RANS-based global stability and resolvent analyses now allow operator-based modal identification up to full-aircraft cases, and early reduced-order formulations point towards a unified buffet-flutter-gust analysis that fits industrial toolchains, despite the known weakness of RANS modelling for strong shock-separation interactions. Both improved eddy-viscosity approaches, including new quadratic constitutive relations and other corrections to conventional linear formulations based on the Boussinesq hypothesis, and alternative closures such as Reynolds-stress models should be investigated. 
These efforts should be accompanied by advances in turbulence models with data-driven closure corrections and transition modelling. Scale-resolving simulations have progressed to wide-span extruded aerofoils and full aircraft, with the largest cases exceeding~$10^{10}$~cells, but hybrid RANS/LES and wall-modelled LES of full aircraft remain technical demonstrations rather than design tools. Predictions remain sensitive to the model formulation, shielding and wall treatment in shock-induced separation and transition, and they depend strongly on grid topology and resolution, time-step choice and statistical convergence.
Future work should therefore advance wall models and robust RANS-LES shielding, while enforcing systematic grid, sampling, and convergence checks.

%\textbf{A consolidated physical picture on aerofoils.} 
The low-frequency shock oscillation is increasingly interpreted as a global instability centred on the shock foot and tightly coupled to downstream separation, distinct from higher-frequency shear-layer and wake modes. Its sustaining mechanism nevertheless remains debated, in particular whether upstream-travelling disturbances are essential to the instability or merely superimposed upon it. Over the last decade, few attempts have been made to consolidate experimental and numerical findings into one coherent explanation, and engagement with alternative viewpoints appears limited despite instant data dissemination. Rather than further isolated datasets and mechanism variants, new studies would benefit from a coordinated community effort: common test cases and agreed criteria, shared data, and consistent analysis methods applied to both experiments and simulations. This would allow the factors driving buffet onset and dynamics to be assessed systematically and genuine physical differences to be separated from those introduced by measurement or analysis methods.
The picture also depends on spanwise extent, boundary-layer state and elasticity. 
% span extent 
Spanwise extent is a physical question as well as a numerical one. On extruded aerofoils, the quasi-2D mode can coexist with quasi-3D, span-periodic buffet cells (reminiscent of low-speed stall cells) of varying wavelengths, which are quasi-stationary when unswept and become travelling, higher-frequency structures under sweep. The buffet cells may remain weak near onset and become prominent only once separation is well developed, but the order of emergence, the coupling and the energy exchange between them remain unresolved. Low-aspect-ratio experiments and narrow-span simulations can constrain or suppress the quasi-3D modes, so statements about the aerofoil mode should specify the spanwise extent. 
% BL state
In cases with laminar and transitional conditions upstream of the interaction, the low-frequency mode appears to share its origin with turbulent buffet, while the boundary-layer state modifies onset, amplitude, shock topology, separation-bubble dynamics and higher-frequency modes. Multi-shock systems and separation-bubble modes occur in specific cases but do not define laminar buffet, and transitional streaks have been shown to disrupt the 2D mode in some cases. Priorities should include unified criteria for single- and multi-shock behaviour and systematic variation of transition location and disturbance environment. Furthermore, almost all non-turbulent studies so far have been restricted to 2D aerofoils on narrow span-periodic domains, so span-extended studies would test whether buffet cells occur in laminar or transitional flow. 
%elastic
Elasticity completes the picture: quasi-2D aeroelastic studies report a reduced onset incidence and frequency lock-in, with broadly similar trends under parametric variation, but differences in profile, flow conditions and structural parameters prevent like-for-like conclusions. A common aeroelastic aerofoil benchmark with prescribed structural parameters is therefore recommended, and freeplay tests under buffet conditions, relating lock-in to certification tolerances, would address a further gap.

%\textbf{From aerofoils to aircraft.} 
Major gaps also exist between canonical aerofoil studies and representative aircraft geometries, and the two have often progressed as separate research streams. Aerofoil studies focus on the fundamental buffet mechanisms, whereas at aircraft level the ultimate test is certification, which requires demonstrating that the aircraft is free from structural vibrations and buffeting within the flight envelope. The practical task is therefore to predict the onset of buffeting, of which shock buffet is one cause, as early as possible in design.
On swept and finite wings, buffet cells are now recognised as the dominant instability near onset. The nature of the often reported low-frequency, long-wavelength mode is unclear. It may be a genuine aerodynamic instability, a deep-buffet manifestation of the quasi-2D aerofoil mode, the result of non-modal amplification, or an aeroelastic effect, and its preferred travelling direction (inboard or outboard) remains unsettled. Onset mechanisms may also differ from those of developed buffet. Buffet cells show remarkably similar Strouhal numbers, wavelengths and convection velocities across aircraft configurations, but whether this holds for configurations with integrated propulsion (including future ultra-high-bypass-ratio and open-rotor architectures), truss-braced wings or highly flexible wings is open, as these may introduce additional aerodynamic interference and fluid-structure coupling.
Real wings are elastic, and the buffet-onset envelope is inherently linked to the structural dynamics, through either a forced buffeting response or a coupled fluid-structure instability. The insights from quasi-2D aeroelastic studies (onset shift, frequency lock-in) hence need to be tested on representative aircraft configurations. The collaborative Benchmark Supercritical Wing test case is a good example of code-to-code and method-to-method comparison including experimental data. Some activities have extended such comparisons to the NASA CRM, but the dynamic aeroelastic cases attracted few contributions, owing to unresolved numerical sensitivities and high computational cost~\citep{Sansica2027}.
Future studies should consequently emphasise predicting the onset of buffeting at the aircraft level.
As with aerofoil experiments, reference datasets from large-scale wind-tunnel campaigns should provide all information needed to reproduce the test numerically, including the test-section geometry, mounting system, model structural properties and deformation, wind-tunnel conditions, and any corrections applied for wind-tunnel interference effects.
The NASA CRM has the most extensive multi-facility experimental database, but it is uneven: the high-Reynolds-number campaigns provide predominantly steady surface pressure, whereas detailed unsteady measurements exist only for a limited set of configurations and conditions, mostly at lower Reynolds numbers. Data at flight Reynolds numbers are scarcer still, leaving the Reynolds-number dependence of onset, buffet cells and separation topology, and the link between wind-tunnel and flight-test buffet boundaries, insufficiently documented. Priorities are therefore unsteady surface and off-body measurements on full-aircraft models at higher Reynolds numbers, including unconventional configurations, to establish the Reynolds-number dependence. Transition-capable scale-resolving simulations validated against these measurements would be needed to predict onset and post-onset dynamics across the flight envelope.

%\textbf{Control and aeroelastic coupling.} 
Control strategies should target, directly or indirectly, the regions and feedback paths governing the instability, including the shock foot, the separated region and post-shock pressure disturbances, so the unresolved mechanism question bears directly on control design. Shape optimisation and passive and active control, though diverse, act through a few recurring mechanisms: weakening or redistributing the shock pressure rise, modifying the separation topology, energising the boundary layer and disrupting pressure disturbances between shock and trailing edge. Reducing the total separation is not always necessary, as preventing shock-induced and trailing-edge separation from merging, or limiting their effect on the effective camber, can suffice. Complete suppression has been reported mainly for 2D aerofoils with RANS-level methods, whereas experiments and finite-wing studies more consistently show onset delay or partial attenuation, with effectiveness sensitive to device geometry, position and operating condition and with penalties in lift, drag, complexity or actuation energy. Scale-resolving simulations and experiments on realistic finite wings should therefore establish whether suppression persists in 3D turbulent separated flow, to assess robustness across the flight envelope and practical requirements (sensing, actuation bandwidth, energy, manufacturability, geometric imperfections) before flight application. Control concepts must also be assessed for interaction with the aeroelastic modes of the wing, which connects this challenge to the two preceding ones. 

%\textbf{Data-driven methods as an enabler.} 
Machine-learning surrogate and reduced-order models have so far been applied mainly to flow and load prediction on 2D aerofoils, with 3D demonstrations still rare, and are often accurate only within the training range. Industrial deployment requires models that are also physically consistent, interpretable, uncertainty-aware and able to extrapolate, which favours physics-informed learning. Open benchmark databases, common uncertainty metrics and validation protocols are needed to evaluate these properties consistently, with particular emphasis on performance outside the training range. 
For the buffet-onset boundary, surrogates must reproduce high-gradient shock and separation features accurately and quantify the margin to onset, and extending them to experimentally validated 3D configurations is a key step towards real-time estimation.
Most training data still come from steady or unsteady RANS simulations, so the open, standardised experimental and scale-resolved databases called for above would allow models to be trained on higher-fidelity data and benchmarked objectively. Machine learning can also support scientific discovery as well as prediction. RANS capability is likely to remain the primary industrial choice, and turbulence closures enhanced by machine learning may improve it, but these closures have mostly been demonstrated for steady flows; training and testing them on scale-resolved data of unsteady shock-separated flow is a natural next step. Combining reduced-order modelling with reinforcement learning also offers new routes to active, closed-loop buffet control and load alleviation, complementing the control concepts above, although demonstrations remain largely limited to simplified configurations.

Although each challenge has its own priorities, all depend on reproducibility and integration across experimental, computational and data-driven studies. Reproducibility starts with releasing data, grids and setups together with a publication wherever possible, so that others can check, compare and build on the work. Integration means that experiments, time-marching simulations, stability and resolvent analyses, reduced-order modelling and machine learning should not develop as parallel activities with incompatible cases and data analysis, but be applied synergistically to shared reference configurations. This should be supported by common best practices for quantifying and reporting uncertainty and by experiments designed to discriminate between competing explanations. Together, these efforts would enable the community to determine which observations are universal, which depend on the configuration, and which originate from the analysis method itself. 
Existing collaborative activities provide a precedent for such coordination, and building on them is essential if the advances of the past decade are to translate into dependable prediction and practical control of transonic buffet on future aircraft.

\printcredits

\section*{Declaration of generative AI and AI-assisted technologies in the manuscript preparation}
During the preparation of this work, the authors used Microsoft Copilot in order to rephrase some of the text for clarity and to improve the discussion. After using this tool/service, the authors reviewed and edited the content as needed and take full responsibility for the content of the published article.

\section*{Acknowledgements}

The authors gratefully acknowledge all authors and publishers who granted permission to reproduce figures in this review. Unless otherwise stated in the figure captions, permission was obtained directly from the original authors or the reproduced material is distributed under a Creative Commons Attribution (CC BY) licence. This work was partially supported by JSPS KAKENHI Grant Number JP26K01133.

\bibliographystyle{cas-model2-names}

\bibliography{buffet_review_bibliography, extra}

\end{document}